%% file: main.tex
\documentclass[10pt]{article}
\usepackage[letterpaper,top=2.1cm,bottom=2.1cm,left=2.4cm,right=2.4cm]{geometry}
\usepackage[T1]{fontenc}
\usepackage[utf8]{inputenc}
\usepackage{lmodern}
\usepackage{amsmath,amssymb,amsthm,mathtools,bm}
\usepackage{graphicx,booktabs,array,longtable,tabularx,float,microtype,enumitem}
\usepackage[svgnames]{xcolor}
\usepackage{tikz}
\usepackage{multirow}
\usetikzlibrary{calc,arrows.meta,positioning,fit,shapes.geometric,decorations.pathreplacing,backgrounds}
\usepackage{aliascnt}
\usepackage[colorlinks=true,allcolors=blue]{hyperref}
\usepackage[capitalize,nameinlink]{cleveref}
\usepackage{siunitx}
\crefname{appsec}{Appendix}{Appendices}
\Crefname{appsec}{Appendix}{Appendices}
\usepackage{caption}
\usepackage{subcaption}
\allowdisplaybreaks[2]
\setlist{itemsep=2pt,topsep=4pt,parsep=0pt}
\newcommand{\sharedtheorem}[2]{\newaliascnt{#1}{theorem}\newtheorem{#1}[#1]{#2}\aliascntresetthe{#1}\crefname{#1}{#2}{#2s}\Crefname{#1}{#2}{#2s}}
\theoremstyle{plain}
\newtheorem{theorem}{Theorem}[section]
\sharedtheorem{proposition}{Proposition}
\sharedtheorem{lemma}{Lemma}
\sharedtheorem{corollary}{Corollary}
\theoremstyle{definition}
\sharedtheorem{definition}{Definition}
\sharedtheorem{example}{Example}
\theoremstyle{remark}
\sharedtheorem{remark}{Remark}
\sharedtheorem{fact}{Fact}
\newcommand{\ket}[1]{\lvert#1\rangle}
\newcommand{\bra}[1]{\langle#1\rvert}

\newcommand{\norm}[1]{\left\lVert#1\right\rVert}
\newcommand{\supp}{\operatorname{supp}}
\newcommand{\PREP}{\operatorname{PREP}}
\newcommand{\SELECT}{\operatorname{SELECT}}
\newcommand{\SWAP}{\operatorname{SWAP}}
\newcommand{\CSWAP}{\operatorname{CSWAP}}
\newcommand{\Toff}{\operatorname{Toff}}
\newcommand{\CNOT}{\operatorname{CNOT}}
\newcommand{\CZ}{\operatorname{CZ}}
\newcommand{\CCZ}{\operatorname{CCZ}}

\newcommand{\JW}{\operatorname{JW}}
\newcommand{\Inv}{\operatorname{Inv}}

\newcommand{\Had}{\mathsf H}
\newcommand{\lamef}{\lambda_{\rm eff}}
\crefname{appendix}{Appendix}{Appendices}

\newcommand{\Gather}{\mathcal R}
\newcommand{\Router}{\mathcal R}
\newcommand{\Rvec}{\bm R}
\definecolor{groupzero}{HTML}{D6E8F5}
\definecolor{groupone}{HTML}{F6DEC3}
\definecolor{grouptwo}{HTML}{D8EBDD}
\definecolor{groupthree}{HTML}{E5DCF2}
\definecolor{inkblue}{HTML}{24557C}
\definecolor{inkred}{HTML}{9B3C34}
\definecolor{seamhigh}{HTML}{C7E6E3}
\definecolor{seamlow}{HTML}{E4D6F1}
\colorlet{g0}{groupzero}
\colorlet{g1}{groupone}
\colorlet{g2}{grouptwo}
\colorlet{g3}{groupthree}
\tikzset{
 gate/.style={draw,fill=white,align=center,minimum height=6mm,inner sep=4pt},
 fixedgate/.style={gate,fill=black!5},
 ctrl/.style={circle,fill=black,inner sep=1.35pt},
 flow/.style={-{Stealth[length=2mm]},thick},
 paneltitle/.style={anchor=west,font=\small\bfseries}
}

\newcommand{\cC}{\mathcal{C}}
\newcommand{\cD}{\mathcal{D}}

\newcommand{\cG}{\mathcal{G}}

\newcommand{\cJ}{\mathcal{J}}
\newcommand{\cK}{\mathcal{K}}

\newcommand{\cP}{\mathcal{P}}
\newcommand{\cQ}{\mathcal{Q}}

\newcommand{\cS}{\mathcal{S}}
\newcommand{\cT}{\mathcal{T}}

\newcommand{\cV}{\mathcal{V}}

\newcommand{\cX}{\mathcal{X}}

\newcommand{\cZ}{\mathcal{Z}}

\newcommand{\mbbZ}{\mathbb{Z}}

\title{Multi-Texture Hamiltonian Quantum Simulation}

\author{
Cristian L. Cortes,\quad
Sam Heavey,\quad
Zheting Jin,\quad
Ryan Levy,
\\[0.35em]
Joseph Peetz,\quad
Modjtaba Shokrian Zini\thanks{\texttt{mshokrianzini@psiquantum.com}. Authors ordered alphabetically.},\quad
William A. Simon
\\[0.7em]
\textit{PsiQuantum, 700 Hansen Way, Palo Alto, CA 94304, USA}
}
\date{}
\hypersetup{pdftitle={Multi-Texture Hamiltonian Quantum Simulation},pdfauthor={}}

\begin{document}
\maketitle
\input{sections/abstract.tex}
\clearpage
\tableofcontents
\clearpage
\input{sections/introduction.tex}
\input{sections/theory.tex}
\input{sections/improvements.tex}

\input{sections/related.tex}

\input{sections/examples.tex}
\input{sections/outlook.tex}

\input{sections/ack_AI.tex}
\clearpage
\appendix
\input{appendices/app_routing.tex}
\input{appendices/app_localdictionary.tex}

\input{appendices/app_spin_ordering.tex}

\input{appendices/app_reuse.tex}
\input{appendices/app_synthillation.tex}

\input{appendices/app_usp.tex}
\input{appendices/app_spin.tex}
\input{appendices/app_hubbard.tex}
\input{appendices/app_resources.tex}

\input{appendices/app_hubbardgse_bounds.tex}

\input{appendices/app_sos.tex}
\input{appendices/app_initialstatesymmetry.tex}
\input{appendices/app_maser/app_maser.tex}

\input{appendices/app_nonlocalinteractions.tex}
\input{appendices/app_downfolded_kernels.tex}
\bibliographystyle{unsrt}
\bibliography{main}
\end{document}

%% file: sections/abstract.tex
\begin{abstract}
Many Hamiltonians of interest in condensed-matter physics are short sums of local operator patterns, each translated across a lattice with spatially varying weights. We call these operators multi-texture Hamiltonians and show how to block-encode them so that the cost of reaching the right place on the lattice is paid once per query, independently of how complicated the local patterns are. The central primitive is the axis-sequential expansion router (ASER), which implements the translation of a bounded region of any lattice of unit cells with $2N+o(N)$ Toffoli gates, where $N$ is the number of system qubits. It comes with a Jordan--Wigner (JW) dynamic encoding that keeps all associated Clifford cost sub-extensive, and it combines naturally with sum-of-squares spectral amplification (SOSSA). Borrowing from recent ideas, an improvement of ASER using multiple so-called selection trees brings the sub-leading non-Clifford cost $o(N)$ down to $O(\log N)$ while keeping ASER's advantage of subextensive Clifford cost. Two major improvements, with no to negligible qubit trade-off, apply to any routed block encoding: reusing the outermost routing layer between consecutive queries, which brings long query sequences to $\sim 1.5N$ routing Toffolis per query; synthillating shared-control Toffolis in batches of four, which saves $\sim 26\%$ of their active volume. We instantiate our algorithm on two frustrated spin models and the Fermi--Hubbard model. For the latter, at extensive energy precision on lattices from $10\times10$ to $120\times120$, a routed SOSSA gives a phase-estimation with up to $\sim 7\times$ and $\sim10\times$ less Toffoli and active-volume compared to a prior baseline. Our circuits also outperform by more than $2\times$ recent router-based block encoding algorithms, and compete with the more performant trotterization-based phase estimation on active volume for sizes up to $20\times 20$.
\end{abstract}

%% file: sections/introduction.tex
\section{Introduction}\label{sec:intro}

Algorithms built on quantum signal processing access a Hamiltonian through a \emph{block encoding}: a unitary circuit whose top-left block, with the ancillas in a fixed state, equals $H/\lambda$ for some normalization $\lambda\ge\norm{H}$~\cite{Low_2019,gilyen2019quantum}. The cost of a simulation is then the product of two numbers. The first is the number of queries to the block encoding, which for energy estimation is proportional to $\lambda$ divided by the target precision. The second is the cost of a single query. For a lattice model with $N$ qubits both numbers grow with the system: $\lambda$ is extensive, and a query must be able to act anywhere on the lattice, which costs at least of order $N$ non-Clifford gates. In the regime where fault-tolerant simulations become scientifically interesting, the leading coefficients of these two factors dominate everything else.

For the two-dimensional Fermi--Hubbard model, which we use as the running example, the standard approach expands $H$ into Pauli strings and visits them with unary iteration~\cite{LinearT}. Its active-volume compilation by Kan and Symons~\cite{kan2024resource} uses about $2.5N$ Toffoli gates per query at a normalization of $4|t|+|U|/4$ per site. Separately, sum-of-squares spectral amplification (SOSSA)~\cite{Low2025SpectrumAmplification,King2025SOSSA} showed that a Hamiltonian written as a sum of squares can be simulated with an effective normalization set by the distance between the energy of interest and a certified lower bound, rather than by $\lambda$.

While we focus on general block encoding, prior works specifically on Fermi--Hubbard using trotterization with tiling include \cite{kivlichan2020improved,campbell2022early,yoshioka2024hunting,kan2024resource}. For more general models, \cite{wang2025quantum} defines different tilings to trotterize nearest-neighbor density-density interaction models. Later in \cref{sec:related,sec:outlook}, we compare our work to the state-of-the-art \cite{Apel2026FH} from this approach, from which we borrow several active volume compilation primitives.

This paper replaces the iteration over terms by a routing step, for a broad class of lattice Hamiltonians that we call \emph{multi-texture Hamiltonians}, and combines it with SOSSA. A texture is a local operator pattern together with a field of weights that says where on the lattice, and how strongly, the pattern appears. Most lattice models are short sums of textures: the Hubbard model is a sum of translated plaquettes, or of translated five-site stars; frustrated spin models are sums of translated bond clusters; spatially varying couplings, superlattices and open boundaries change only the weights. Written this way, a natural block encoding emerges by following two steps. The first depends only on the lattice geometry and is answered by a router, a circuit that brings a chosen region of the lattice to a fixed set of qubits. The second depends only on the local patterns and is answered by a fixed local circuit. One route then serves every term of every texture, so the complexity of the local patterns no longer multiplies the size of the lattice. The same structure is what makes spectral amplification affordable: we only need an SOS for a small texture, whose local encoding is applied only once per query, not once per lattice site, which allows more sophisticated SOS ans\"atze.

Our contributions are the following where we highlight improvements over prior works.
\begin{itemize}
\item \emph{A general router.} The axis-sequential expansion router (ASER) translates any bounded region of a lattice of unit cells, in any dimension. Its gather and scatter routes together use $2N+o(N)$ Toffoli gates (\cref{thm:aser-count}). Borrowing from \cite{SummerJamet2026}, we later generalize this to Multi-tree ASER (MASER\footnote{During the preparation of this manuscript, \cite{SummerJamet2026} and \cite{Liu2026PatchRouting} introduced overlapping solutions. We discuss these in \cref{sec:related}. MASER should not be confused with the maser device (\textit{m}icrowave \textit{a}mplification by \textit{s}timulated \textit{e}mission of \textit{r}adiation).} in \cref{app:maser}) for a $2N+O(\log(N))$ total Toffoli cost; in practice, we find this improvement to be useful for smaller lattice sizes, with the algebra and circuit construction following the same procedure, which is why we keep ASER's presentation in the main text. We also relax the locality requirement to locality in synthetic coordinates, which covers a bounded number of long-range displacements, such as a hopping of range $L/2$ (\cref{app:nonlocalinteractions}); the main text focuses on local kernels.
\item \emph{Fermions at sub-extensive overhead.} Using \cite{Aigner2026DynamicJW}'s insight, a Jordan--Wigner (JW) ordering schedule adapted to the routing axes confines all fermionic encoding switches to sub-extensive Clifford work, and reduces the fermionic signs of a routed operator to a few $Z$ gates on the local region, controlled by a handful of computed bits (\cref{thm:local-signs,thm:encoded-support}). This tackles a cost that was left extensive in the recent router-based block encoding works \cite{SummerJamet2026,Liu2026PatchRouting}.
\item \emph{Routed spectral amplification.} For a Hamiltonian written as a translated sum of squares, one gather per call of the rectangular factor suffices, and the local square roots may have either fermionic parity (\cref{thm:routed-sos,prop:odd-rows}). The very recent work \cite{Liu2026PatchRouting} exploits a low-frustration rewriting of the Hamiltonian differently and we compare our costs to theirs in \cref{tab:liu}.
\item \emph{Three circuit improvements} that apply to routed block encodings in general: reuse of the outermost routing layer between consecutive queries, batched synthillation of Toffolis that share a control qubit, and a joint preparation of uniform states on square and near-square address domains (\cref{sec:improvements}). All these improvements are new to our knowledge and bring the effective active volume contribution of Toffolis to $\sim 1.12N$ in leading order of independently injected Toffolis, compared to $2N$ from \cite{SummerJamet2026,Liu2026PatchRouting}, with no to negligible qubit trade-off.
\item \emph{Applications.} We describe block encodings of the square-lattice $J_1$--$J_2$ model and of a three-shell honeycomb $J$--$K$--$\Gamma$--$\Gamma'$ model, and a complete construction for the Fermi--Hubbard model. For the latter we combine a five-site star, whose exact local SOS circuit has 58 $T$ gates and gives an effective normalization of $1.276$ per site, with a hybrid of ASER and \cite{SummerJamet2026}'s selection trees whose sub-leading non-Clifford cost is $O(\log N)$. Full phase-estimation resource estimates follow in \cref{sec:hubbard-qre}.
\item \emph{Detailed general compilation of the router.} We emphasize that the presentation of the algebra and circuits in this paper are not derived for pedagogical examples only. We present all the components and instructions necessary to have an automated highly efficient compilation and costings for the router of any multi-texture Hamiltonian, tackling a large dictionary of local interactions (see \cref{tab:interaction-signs}), as well as a more efficient PREP of the address register. The remaining components that are asymptotically negligible, like the local block encoding SELECT and PREP can have their own generic compiler (with Pauli LCU and LKS for state preparation \cite{LowSelectSwap2018}), but they can and should be optimized case-by-case (given their impact on the LCU norm), and we discuss in \cref{sec:outlook} a proposal to automate that in future works.
\end{itemize}

A summary of this work's main contributions with references and comparisons is available in \cref{fig:onefiguretorulethemall}.

\input{figures/fig_summary_v3.tex}

\subsection{Multi-texture Hamiltonians}\label{sec:multitexture}

Consider a periodic lattice of unit cells
\begin{equation}
 \mathcal L=\prod_{j=1}^{d}\mathbb Z_{L_j},\qquad V=\prod_{j=1}^dL_j,
\end{equation}
with $d$ coordinate directions and $L_j$ cells along direction $j$. Every cell holds the same $W$ qubits, so the system register has $N=WV$ qubits. Some of them may encode fermionic modes, the others spins or other local degrees of freedom; the spinful Hubbard model on an $L\times L$ square lattice has $W=2$ and $N=2L^2$. Let $T_{\bm R}$ be the \textit{physical} translation by the cell vector $\bm R\in\mathcal L$. \emph{Physical} emphasizes that the sites themselves move, together with their fermions. For fermions, $T_{\bm R}c_{\bm x,\mu}T_{\bm R}^\dagger=c_{\bm x+\bm R,\mu}$, where $c_{\bm x,\mu}$ annihilates mode $\mu$ of cell $\bm x$; written in the occupation basis, $T_{\bm R}$ includes the signs from reordering fermions.

\begin{definition}[Multi-texture Hamiltonian]\label{def:multitexture}
A \emph{texture} is a pair $(K_a,w_a)$ of a Hermitian \emph{kernel} $K_a$, supported on a bounded set of cells, and a real \emph{weight field} $w_a:\mathcal L\to\mathbb R$. A multi-texture Hamiltonian is a sum of weighted translates of a finite number of textures,
\begin{equation}\label{eq:multitexture}
 H=\sum_{a}\sum_{\bm R\in\mathcal L}w_a(\bm R)\,T_{\bm R}K_aT_{\bm R}^\dagger,
 \qquad \bigcup_a\supp K_a\subseteq B,
\end{equation}
where the common \emph{reference box} $B=\prod_j\{0,\ldots,\rho_j-1\}$ is the smallest box that contains the supports of all kernels, and its widths $\rho_j$ do not grow with the lattice. For fermionic models every kernel is parity even.
\end{definition}

The union of the kernel supports can be smaller than $B$: the star occupies five of the nine cells of its $3\times3$ box. Only the widths $\rho_j$, not the number of kernels or their internal complexity, enter the routing cost. \Cref{fig:textures} shows a few textures; the following examples repeat throughout the paper.

\begin{example}[Hubbard plaquettes]\label{ex:plaquette}
In the square grid, the plaquette kernel with hopping $t/2$ at its four edges and onsite repulsion $U/4$ at its four sites, translated uniformly, reproduces the Hubbard model, because every bond lies in two plaquettes and every site in four. A pair of interleaved plaquette sublattices (the two colors of a checkerboard of plaquettes) with complementary onsite patterns gives a two-texture description with the same Hamiltonian and more freedom in the local factors.
\end{example}

\begin{example}[Hubbard stars]\label{ex:star}
A site and its four neighbors form a five-site star. The kernel $K_\star=4(n_{0\uparrow}+n_{0\downarrow}-1)^2-\tfrac12\sum_{j,\sigma}(c^\dagger_{0\sigma}c_{j\sigma}+\mathrm{h.c.})$ reproduces the Hubbard model at $t=1$, $U=8$ up to the term $-4(\widehat N_f-V)$, where $\widehat N_f = \sum_{\mathbf{x}} n_\mathbf{x}$ is the particle number operator. This vanishes in the half-filled sector (\cref{sec:hubbard-star}). Its reference box is $3\times3$.
\end{example}

\begin{example}[Frustrated spin models]\label{ex:spin}
The square-lattice $J_1$--$J_2$ Heisenberg model is a single texture whose kernel lives on a $2\times2$ box and contains two nearest-neighbor and two diagonal exchange terms. The honeycomb $J$--$K$--$\Gamma$--$\Gamma'$ Heisenberg model with three neighbor shells is a single texture on a nine-spin kernel (\cref{sec:j1j2,sec:honeycomb}).
\end{example}

\begin{example}[Models from \emph{ab initio} downfolding]
\label{ex:downfolding}
To construct an effective lattice Hamiltonian for a material, one selects correlated bands near the Fermi level and represents them in a basis of localized Wannier orbitals. In a periodic crystal, the orbitals of cell $\bm R$ are translates of those in the reference cell, $\ket{\bm R,o}=T_{\bm R}\ket{\bm 0,o}$. For the one-particle Hamiltonian $h$, the matrix element for a hop by $\bm\delta$ obeys
\[
  \bra{\bm R,o}h\ket{\bm R+\bm\delta,o'}
  =\bra{\bm 0,o}h\ket{\bm\delta,o'} .
\]
Translating all four orbital centers likewise preserves a two-electron interaction matrix element. For a static model at a fixed spatial cutoff, take one representative of each retained term up to translation. Group them, with their coefficients and Hermitian conjugates as needed, into the kernels $K_a$ of \cref{def:multitexture}. With bulk weights $w_a(\bm R)=1$, the sum over translates in \cref{eq:multitexture} counts each term once. Each box is measured in unit cells and refers to an example truncation. Longer-range screened repulsion or magnetic exchange can enlarge it. More detailed illustrations on a list of examples are included in Appendix~\ref{app:downfolded-kernels}, showing the breadth of interesting models that the definition, and our algorithm, captures.
\end{example}

Notice that despite a translation-based definition, the Hamiltonian definition does not impose translational invariance. All examples above can be taken and changed through non-uniform weights that describe spatially modulated couplings, impurities, and superlattices without changing the kernels. Open boundaries are described by weights that vanish on placements leaving the lattice: we effectively multiply each encoded interaction of a translated kernel by a validity indicator of whether its participating cells cross the open boundary or not.

\begin{figure}[t]
\centering
\begin{tikzpicture}[x=.62cm,y=.62cm,font=\small]
 \foreach \x in {0,...,9}{\foreach \y in {0,...,7}{\fill[gray!55] (\x,\y) circle (1.6pt);}}
 \draw[dashed,thick,gray!70!black] (-.45,-.45) rectangle (2.45,2.45);
 \node[anchor=north west,gray!40!black,font=\scriptsize] at (-.45,-.5) {reference box $B$};
 \draw[very thick,blue!70!black,fill=blue!15,fill opacity=.7] (0,0) rectangle (1,1);
 \foreach \p in {(1,1),(0,1),(2,1),(1,0),(1,2)}{\fill[orange!85!black] \p circle (3pt);}
 \draw[orange!85!black,very thick] (0,1)--(2,1) (1,0)--(1,2);
 \foreach \x/\y/\o in {4/1/.25,6/2/.5,7/5/.9,3/5/.6}{
   \draw[very thick,blue!70!black,fill=blue!45,fill opacity=\o] (\x,\y) rectangle (\x+1,\y+1);}
 \foreach \x/\y in {8/1,5/5}{
   \draw[orange!85!black,very thick] (\x-1,\y)--(\x+1,\y) (\x,\y-1)--(\x,\y+1);
   \foreach \dx/\dy in {0/0,1/0,-1/0,0/1,0/-1}{\fill[orange!85!black] (\x+\dx,\y+\dy) circle (3pt);}}
 \draw[-{Stealth},thick,gray!40!black] (1.2,1.6) .. controls (3,3.6) .. (3.4,4.8) node[midway,left] {$T_{\bm R}$};
 \draw[-{Stealth},thick,gray!40!black] (1.8,0.4) .. controls (3,-.2) .. (3.8,.8) node[midway,below] {$T_{\bm R'}$};
 \node[anchor=west,align=left] at (10.6,5.6) {$\displaystyle H=\sum_a\sum_{\bm R}w_a(\bm R)\,T_{\bm R}K_aT_{\bm R}^\dagger$};
 \node[anchor=west,align=left,text width=6.6cm] at (10.6,3.0) {\textcolor{blue!70!black}{plaquette kernel} $K_1$: hopping on four edges, onsite terms on four sites\\[3pt]
 \textcolor{orange!85!black}{star kernel} $K_2$: a center and its four neighbors\\[3pt]
 shading: weight $w_a(\bm R)$ of each placement};
\end{tikzpicture}
\caption{A multi-texture Hamiltonian written as a weighted sum of two kernels living in a $3 \times 3$ reference box $B$ (dashed). A block encoding needs one circuit that brings any placement of $B$ to fixed qubits, and one local circuit per kernel. For that, the translations $T_{\Rvec}, T_{\Rvec'}$ need to be implemented coherently and efficiently. In the example above $\Rvec=(3,5), \Rvec'=(4,1)$ with two different weights $w_1(\Rvec),w_1(\Rvec')$ illustrated by different shadings. The other plaquettes and stars are the result of other translations.}
\label{fig:textures}
\end{figure}

\subsection{Terminology and cost model}\label{sec:notation}

To discuss the structure of the routers, a particular term that we will use will be that of a `tree'. We wish to clarify this immediately for any future reference.
\begin{definition}[Selection tree]\label{dfn:selection-tree}
Let $n\ge1$ positions, the \emph{leaves}, be indexed by $0,\ldots,n-1$, each holding a \emph{packet}: a set of qubits, of the same size for all leaves. Leaf $0$ is the \emph{root}. For $m=0,\ldots,\lceil\log_2n\rceil-1$, \emph{level} $m$ of the selection tree exchanges the packets at leaves $2^{m+1}j$ and $2^{m+1}j+2^m$ for every $j\ge0$ with $2^{m+1}j+2^m<n$, controlled by bit $m$ of a binary leaf address $\ell$. Applying the levels in the order $m=0,1,\ldots$ moves the packet of leaf $\ell$ to the root; this packet is the \emph{selected} one, and leaf $\ell$ is its \emph{source}. The tree uses $n-1$ packet exchanges for every $n$; when $n$ is not a power of two it is \emph{pruned}, i.e., the exchanges with a leaf $\ge n$ are omitted. The other packets are \emph{spectators}: the tree permutes them, and the inverse tree restores them.
\end{definition}

\begin{remark}\label{rem:ASER_matching_layer}
    As it will be seen later, ASER does not use selection trees; its stages are cyclic shifts restricted to the active region (\cref{prop:line-count}). The column stage of the hybrid router (\cref{app:hybrid}) and every stage of MASER (\cref{app:maser}) use selection trees.
\end{remark}

We next review some algorithm/compilation-related concepts. 
\paragraph{Block encodings.}
A unitary $U$ on ancillas and the system is a block encoding of $A$ with normalization $\lambda$ if $(\bra0\otimes I)U(\ket0\otimes I)=A/\lambda$. For a linear combination $H=\sum_j z_j U_j$ of unitaries, $\lambda=\sum_j|z_j|$, the preparation $\PREP\ket0=\sum_j\sqrt{|z_j|/\lambda}\ket j$ loads the coefficients, and $\SELECT=\sum_j\ket j\!\bra j\otimes e^{i\arg z_j}U_j$ applies the selected unitary; then $\PREP^\dagger\SELECT\PREP$ block-encodes $H$~\cite{LinearT}. Phase estimation on the qubitized walk, which is the block encoding followed by a reflection on the ancilla, resolves an energy to precision $\epsilon$ with $\lceil \pi\lambda/(2\epsilon) \rceil$ queries~\cite{Low_2019}.

\paragraph{Fermions and Jordan--Wigner encodings.}
A JW encoding is fixed by a total order $\mathfrak o$ of the fermionic modes; each mode keeps its own qubit, and
\begin{equation}\label{eq:jw}
 \JW_{\mathfrak o}(c_p)=\Bigl(\prod_{\mathfrak o(q)<\mathfrak o(p)}Z_q\Bigr)\frac{X_p+iY_p}{2}.
\end{equation}
For a set $S$ of modes we write $p_S=\bigoplus_{j\in S}n_j$ for its occupation parity and $P_S=\prod_{j\in S}Z_j=(-1)^{p_S}$ for the parity operator. Two orders $m,m'$ are related by a \emph{JW switch}, the diagonal unitary
\begin{equation}\label{eq:jw-switch}
 \cJ_{\mathfrak o'\leftarrow \mathfrak o}=\prod_{\{p,q\}\in\Inv(\mathfrak o,\mathfrak o')}\CZ_{pq},\qquad
 \JW_{\mathfrak o'}(O)=\cJ_{\mathfrak o'\leftarrow \mathfrak o}\JW_{\mathfrak o}(O)\,\cJ_{\mathfrak o'\leftarrow \mathfrak o}^\dagger,
\end{equation}
where $\Inv(\mathfrak o,\mathfrak o')$ collects the pairs whose relative order differs~\cite{Aigner2026DynamicJW}. An \emph{ordinary} permutation $F_\pi$ moves qubits; the \emph{fermionic} permutation additionally multiplies by the reordering sign, $T_\pi=F_\pi(-1)^{\sum n_pn_q}$, summed over the pairs that $\pi$ inverts.

We call a JW order a \emph{frame}. In the \emph{column-major} frame the modes are listed column by column, in the \emph{rung-major} frame rung by rung (the two sites of a row of the strip), and in the \emph{cyclic} frame of a plaquette around the plaquette; ``spin-slowest'' means that all spin-up modes precede all spin-down modes. The general JW encoding we assume will have the spin and orbitals as the fastest moving variable, while for convenience, in some contexts and examples, we will take the spin as the slowest moving variable. These choices are clarified in the text, and recapped and justified further in \cref{app:spinordering}.

\paragraph{Gates.}
A controlled SWAP (Fredkin) is $\CSWAP_{c;a,b}=\CNOT_{a\to b}\Toff_{c,b\to a}\CNOT_{a\to b}$, one Toffoli and two CNOTs. A \emph{matching layer} is a set of disjoint qubit pairs swapped under a common control; e.g. each level of a selection tree is a matching layer. A temporary AND computes the product of two bits into a fresh qubit and is erased by an $X$ measurement followed by a classically controlled CZ~\cite{Gidney2018Halving}.

\paragraph{Units of work.} A \emph{route}, or pass, is one application of the router: a \emph{gather}, which moves the addressed region onto the reference box, or a \emph{scatter}, which moves it back. A \emph{query} in our block encoding is a gather, a local operation and a scatter: for a usual (`non-SOS') block encoding one call to it, and for spectral amplification one call to $U$ and one to $U^\dagger$, with the reflection between them (\cref{sec:sossa}). A \emph{walk} is a query followed by the reflection on the ancillas, and a \emph{run} is one phase estimation with $Q$ walks, of which only the first is controlled. Consecutive walks meet at an interior \emph{boundary}, where the reuse of \cref{sec:reuse} applies.

\paragraph{Cost metrics.}
We report two metrics. The \emph{Toffoli-equivalent count} converts every non-Clifford operation into Toffolis: a Toffoli, a CCZ, a CSWAP and a temporary-AND computation count one each, a $T$ gate counts one half, as in Kan and Symons~\cite{kan2024resource}, and a rotation synthesized to error $\epsilon_{\rm syn}$ counts half of its mean $T$ count, $0.265\log_2(1/\epsilon_{\rm syn})+2.43$ (\cref{app:resources}). The \emph{active volume} counts the logical space-time blocks used by a computation in the active-volume architecture of Litinski and Nickerson~\cite{litinski2022active}. It includes Clifford operations and is the objective we optimize. We use the primitive costs of that work and of Refs.~\cite{Heavey2026Arithmetic,Apel2026FH} for active volume counting (\cref{app:resources}). Asymptotic statements hold at fixed reference box and fixed synthesis precision. We should also caution against the use of the Toffoli-equivalent count as an apples-to-apples comparison of our algorithm to any non-router algorithm, as our Toffolis will be mostly synthillated differently at lower cost. This will become clear later.

\subsection{Outline}\label{sec:outline}

\Cref{sec:theory} goes over the algebra that supports the algorithm: after an overview, it proves the ASER count and the fermionic sign identity with its JW schedule. \Cref{sec:sossa} adds spectral amplification with routed sums of squares. \Cref{sec:improvements} describes the three circuit improvements. \Cref{sec:related} relates this work to recent constructions published during the preparation of this manuscript, and how it compares in cost and generality. \Cref{sec:examples} applies the algorithm to the two spin models and to the Fermi--Hubbard model, where it progresses from a baseline block encoding to spectral amplification with a star kernel and to the hybrid router, and closes with resource estimates. \Cref{sec:outlook} compares the star with other sum-of-squares factors, discusses the layout of these circuits, and outlines an automated search proposal over the choices made in this paper. Proofs, detailed costings, and some improvements to the theory are in the appendices; Notably, \cref{app:maser} generalizes the router to multiple trees (MASER) and \cref{app:nonlocalinteractions} discusses interactions that are not bounded in the lattice coordinates.

%% file: figures/fig_summary_v3.tex
\begin{figure}[p]
\centering
\resizebox{\linewidth}{!}{\begin{tikzpicture}[x=1cm,y=1cm,font=\footnotesize,
  panel/.style={draw=black!22,fill=white,rounded corners=3pt,line width=0.5pt},
  ptitle/.style={anchor=west,font=\small\bfseries,text=black!88},
  pill/.style={rounded corners=2pt,inner xsep=4pt,inner ysep=2.6pt,line width=0.45pt,align=center},
  body/.style={anchor=north west,inner sep=0pt,font=\scriptsize,align=left},
  tiny/.style={font=\fontsize{6.3}{7.3}\selectfont},
  card/.style={rounded corners=2pt,inner xsep=4pt,inner ysep=3pt,line width=0.45pt,font=\scriptsize,align=left,
    anchor=north west},
  sgate/.style={draw=black!80,fill=white,align=center,inner sep=1.2pt,minimum height=0.30cm,line width=0.45pt,
    font=\scriptsize},
  sfixed/.style={sgate,fill=black!7},
  sctrl/.style={circle,fill=black,inner sep=0.85pt},
  wire/.style={black!65,line width=0.45pt},
  stage/.style={-{Stealth[length=1.8mm,width=1.4mm]},line width=0.7pt,black!70}]

\draw[panel] (0,-6.55) rectangle (6.35,0);
\fill[groupzero!60,rounded corners=3pt] (0.02,-0.50) rectangle (6.33,-0.02);
\node[ptitle] at (0.16,-0.26) {(a) Multi-texture Hamiltonians};

\begin{scope}[shift={(0.46,-3.04)},x=0.33cm,y=0.33cm]
  \foreach \x in {0,...,9}{\foreach \y in {0,...,7}{\fill[gray!55] (\x,\y) circle (0.95pt);}}
  \draw[dashed,thick,gray!70!black] (-.45,-.45) rectangle (2.45,2.45);
  \node[anchor=north west,gray!40!black,tiny,inner sep=0pt] at (-.45,-.62) {reference box $B$};
  \draw[thick,blue!70!black,fill=blue!15,fill opacity=.7] (0,0) rectangle (1,1);
  \draw[orange!85!black,thick] (0,1)--(2,1) (1,0)--(1,2);
  \foreach \p in {(1,1),(0,1),(2,1),(1,0),(1,2)}{\fill[orange!85!black] \p circle (1.7pt);}
  \foreach \x/\y/\o in {4/1/.25,6/2/.5,7/5/.9,3/5/.6}{
    \draw[thick,blue!70!black,fill=blue!45,fill opacity=\o] (\x,\y) rectangle (\x+1,\y+1);}
  \foreach \x/\y in {8/1,5/5}{
    \draw[orange!85!black,thick] (\x-1,\y)--(\x+1,\y) (\x,\y-1)--(\x,\y+1);
    \foreach \dx/\dy in {0/0,1/0,-1/0,0/1,0/-1}{\fill[orange!85!black] (\x+\dx,\y+\dy) circle (1.7pt);}}
  \draw[-{Stealth[length=1.4mm]},semithick,gray!40!black] (1.2,1.6) .. controls (2.8,3.6) .. (3.4,4.8)
    node[midway,above left,tiny,inner sep=0.8pt] {$T_{\bm R}$};
  \draw[-{Stealth[length=1.4mm]},semithick,gray!40!black] (1.8,0.4) .. controls (2.9,-.18) .. (3.8,.8)
    node[pos=0.66,below right,tiny,inner sep=0.4pt,yshift=-1.8pt] {$T_{\bm R'}$};
\end{scope}

\node[body,text width=2.47cm] at (3.68,-0.73) {\textcolor{blue!70!black}{\textbf{plaquette} $K_1$}: four edges and four sites\\[5pt]
  \textcolor{orange!85!black}{\textbf{star} $K_2$}: a site and its four neighbors\\[5pt]
  \textbf{shading}: the weight $w_a(\bm R)$ of each placement};

\node[pill,fill=groupzero!45,draw=inkblue!40,inner xsep=3.5pt,minimum width=5.95cm,font=\scriptsize] at (3.175,-4.10)
  {$H=\sum_{a}\sum_{\bm R}w_a(\bm R)\,T_{\bm R}K_aT_{\bm R}^\dagger,\ \ \supp K_a\subseteq B$};

\node[body,text width=5.95cm] at (0.20,-4.68) {\textbf{Geometry apart from local physics:} one router (gather/scatter) serves all kernels in $B$
  (\cref{def:multitexture}).\\[5pt]
  \textbf{Scope:} varying weights, open boundaries, long-range terms (\cref{app:nonlocalinteractions}), and many
  local interactions (\cref{tab:interaction-signs}).};

\draw[panel] (6.55,-6.55) rectangle (17.0,0);
\fill[groupone!60,rounded corners=3pt] (6.57,-0.50) rectangle (16.98,-0.02);
\node[ptitle] at (6.71,-0.26) {(b) The gather $\mathcal R_{\bm R}^\dagger$ brings any placement of $B$ to fixed qubits};

\node[inner sep=0pt] (imgL) at (8.18,-1.63)
  {\includegraphics[width=1.78cm,trim=833 92 53 434,clip]{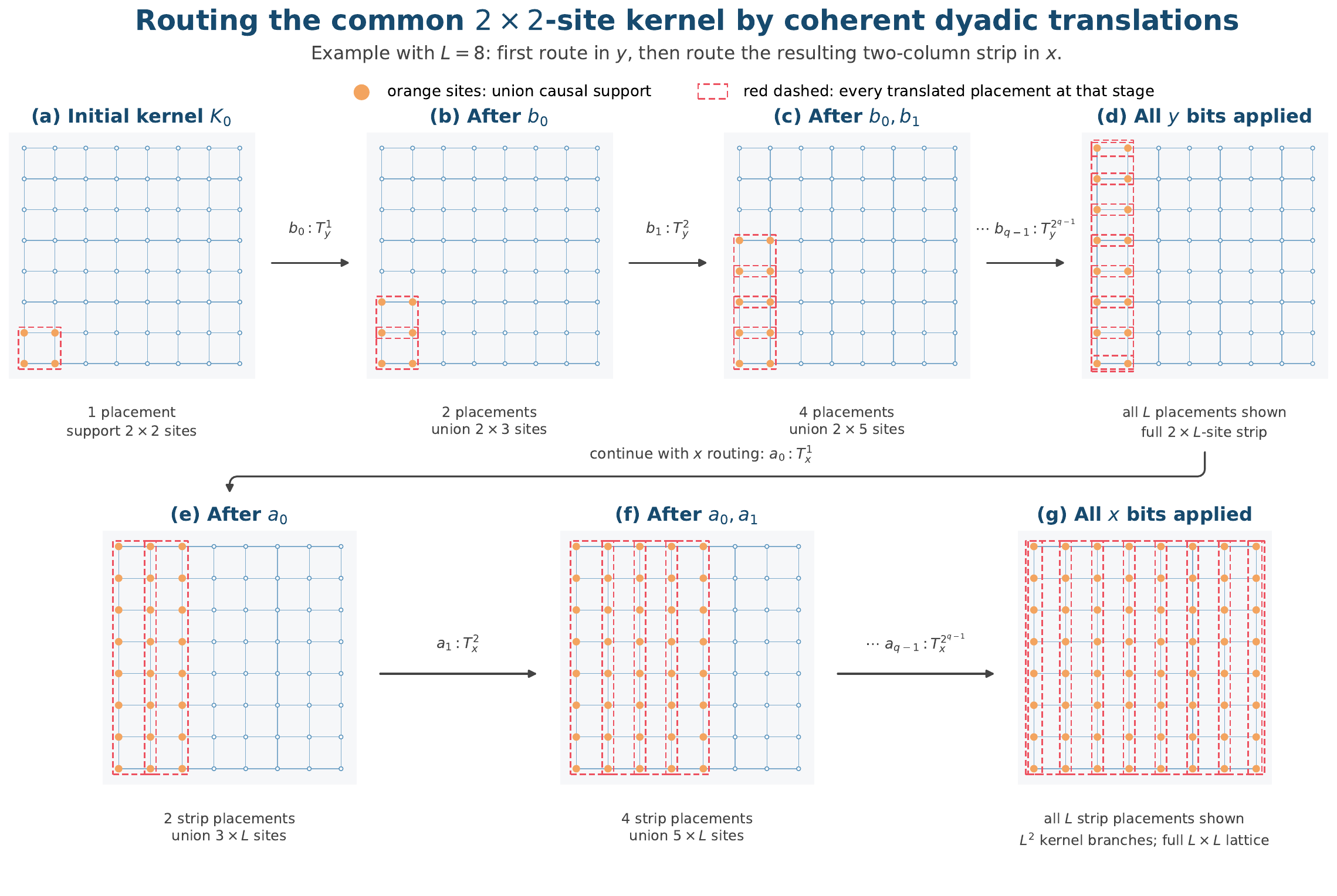}};
\node[inner sep=0pt] (imgS) at (11.72,-1.63)
  {\includegraphics[width=1.78cm,trim=885 424 7 109,clip]{figures/j1_j2_routing_diagram_all_placements.pdf}};
\node[inner sep=0pt] (imgB) at (15.58,-1.63)
  {\includegraphics[width=1.78cm,trim=7 424 885 109,clip]{figures/j1_j2_routing_diagram_all_placements.pdf}};

\draw[stage] ([xshift=6pt,yshift=6pt]imgL.east) -- ([xshift=-6pt,yshift=6pt]imgS.west)
  node[midway,above=2pt] {$F_2^\dagger$} node[midway,below=2pt,tiny] {$x$ address bits};
\draw[stage] ([xshift=6pt,yshift=6pt]imgS.east) -- ([xshift=-6pt,yshift=6pt]imgB.west)
  node[midway,above=2pt] {$\cJ_1^\dagger$, then $F_1^\dagger$} node[midway,below=2pt,tiny] {$y$ address bits};
\node[tiny,align=center,text=black!65] at (13.65,-2.39) {JW switch $\cJ_1$:\\$o(N)$ Cliffords};

\node[tiny,anchor=north,align=center] at ([yshift=-2.5pt]imgL.south) {\textbf{lattice} $\Sigma_2$\\any of the $V$ placements};
\node[tiny,anchor=north,align=center] at ([yshift=-2.5pt]imgS.south) {\textbf{strip} $\Sigma_1$\\two columns};
\node[tiny,anchor=north,align=center] at ([yshift=-2.5pt]imgB.south) {\textbf{reference box} $B$\\fixed qubits};
\draw[-{Stealth[length=1.5mm]},densely dashed,black!55,semithick] (15.58,-3.44) -- (8.18,-3.44)
  node[midway,fill=white,inner sep=2pt,tiny,text=black!70] {scatter $\mathcal R_{\bm R}$: the same stages in reverse};

\node[pill,fill=groupone!45,draw=orange!60!black] (thm) at (11.775,-4.10)
  {$T_{\bm R}U_0T_{\bm R}^\dagger=\mathcal R_{\bm R}\bigl(\sum_{\bm b}\Pi_{\bm b}\,G_{\bm R,\bm b}\,U_0\,G_{\bm R,\bm b}\,
   \Pi_{\bm b}\bigr)\mathcal R_{\bm R}^\dagger$\\[-1pt]
   {\tiny\color{black!70}right to left: gather, local operation with fermionic signs on $B$, scatter}};

\node[body,text width=5.02cm] at (6.75,-4.72) {\textbf{ASER} (\cref{thm:aser-count}): $2N+o(N)$ Toffolis for the gather and the scatter, in any dimension, with no
  grouping of the lattice.\\[3pt]
  \textbf{MASER} (\cref{app:maser}): trees over coordinate groups, $2N+O(\log N)$.};
\node[body,text width=4.74cm] at (12.06,-4.72) {\textbf{Jordan--Wigner (JW) and fermionic signs} (\cref{thm:local-signs,prop:jw-switch}): switching JW order between axes costs
  $o(N)$ \\ Clifford gates, and all fermionic signs become a few $Z$ gates on $B$.};

\draw[panel] (0,-11.35) rectangle (17.0,-6.75);
\fill[grouptwo!65,rounded corners=3pt] (0.02,-7.25) rectangle (16.98,-6.77);
\node[ptitle] at (0.16,-7.01) {(c) Spectral amplification with a routed sum of squares: one gather and one scatter per walk};

\def\ya{-7.72} \def\yb{-8.09} \def\yc{-8.46} \def\yd{-8.83} \def\ye{-9.20} \def\yf{-9.57}
\node[anchor=east,tiny] at (1.98,\ya) {$(a,\bm R,\alpha)$};
\node[anchor=east,tiny] at (1.98,\yb) {records $\bm\omega,\bm g$};
\node[anchor=east,tiny] at (1.98,\yc) {parities $\bm b$};
\node[anchor=east,tiny] at (1.98,\yd) {local signal $\mathsf{loc}$};
\node[anchor=east,tiny] at (1.98,\ye) {$\mathcal S_{\rm loc}$};
\node[anchor=east,tiny] at (1.98,\yf) {$\mathcal S\setminus\mathcal S_{\rm loc}$};
\foreach \wy in {\ya,\yb,\yc,\yd,\ye,\yf}{\draw[wire] (2.04,\wy)--(10.56,\wy);}

\node[sgate,minimum width=1.00cm] (prep) at (2.66,\ya) {$\PREP_{\rm SOS}$};
\node[sgate,minimum width=0.40cm] (w) at (3.52,\yb) {$\mathsf W$};
  \draw (3.52,\ya)--(w.north); \node[sctrl] at (3.52,\ya) {};
\node[sgate,minimum width=0.48cm,minimum height=0.67cm] (f2) at (4.12,{0.5*(\ye+\yf)}) {$F_2^\dagger$};
  \draw (4.12,\ya)--(f2.north); \node[sctrl] at (4.12,\ya) {};
\node[sfixed,minimum width=0.48cm,minimum height=0.67cm] at (4.72,{0.5*(\ye+\yf)}) {$\cJ_1^\dagger$};
\node[sgate,minimum width=0.48cm,minimum height=0.67cm] (f1) at (5.32,{0.5*(\ye+\yf)}) {$F_1^\dagger$};
  \draw (5.32,\ya)--(f1.north); \node[sctrl] at (5.32,\ya) {};
\node[sgate,minimum width=0.62cm,minimum height=0.67cm] (cp) at (6.04,{0.5*(\ye+\yf)}) {$\mathcal C_{\rm par}$};
  \node[draw,circle,fill=white,inner sep=0pt,minimum size=2.3mm] (cpt) at (6.04,\yc) {};
  \draw (cpt.north)--(cpt.south) (cpt.west)--(cpt.east) (cpt.south)--(cp.north);
\node[sgate,minimum width=0.42cm,minimum height=0.67cm] at (6.72,{0.5*(\yb+\yc)}) {$\mathbf G$};
\node[sgate,minimum width=0.42cm] (z) at (7.30,\ye) {$\mathcal Z$};
  \draw (7.30,\yb)--(z.north); \node[sctrl] at (7.30,\yb) {};
\node[sgate,minimum width=0.80cm,minimum height=0.67cm] (ul) at (8.07,{0.5*(\yd+\ye)}) {$U^{\rm loc}_{a\alpha}$};
  \draw (8.07,\ya)--(ul.north); \node[sctrl] at (8.07,\ya) {};
\node[sgate,fill=grouptwo,draw=teal!65!black,line width=0.6pt] (refl) at (9.18,\yd) {$2\Pi_{\rm out}{-}I$};
\node[sgate,fill=groupzero!45,minimum width=0.56cm,minimum height=2.16cm] (udag) at (10.16,{0.5*(\ya+\yf)})
  {$U^\dagger$};

\draw[decorate,decoration={brace,mirror,amplitude=2.6pt},black!75] (3.88,-9.82)--(5.56,-9.82)
  node[midway,below=2.5pt,tiny] {one gather $\mathcal R_{\bm R}^\dagger$};
\draw[decorate,decoration={brace,mirror,amplitude=2.6pt},black!75] (7.67,-9.82)--(8.47,-9.82)
  node[midway,below=2.5pt,tiny,align=center] {local encoding\\of $O_{a\alpha}$};
\draw[decorate,decoration={brace,mirror,amplitude=2.6pt},black!75] (2.16,-10.66)--(8.47,-10.66)
  node[midway,below=2.5pt,tiny] {$U$: block encoding of $\mathcal A/\sqrt s$};

\node[pill,tiny,fill=grouptwo!50,draw=teal!60!black,inner xsep=2.8pt,inner ysep=2.6pt,minimum width=5.94cm]
  at (13.86,-7.79)
  {$H-E_{\rm SOS}=\mathcal A^\dagger\mathcal A,\ \ \lamef=\sqrt{E_{\rm gap}\,(s-E_{\rm gap})}\ll\lambda$};
\node[body,text width=5.94cm] at (10.89,-8.36) {\textbf{One router per call} (\cref{thm:routed-sos}): A walk uses one gather and one scatter, as a direct block encoding does.\\[4.5pt]
  \textbf{Any parity} (\cref{prop:odd-rows}): keeping the records $\bm\omega,\bm g, \bm b$ in the output covers even and odd
  local factors.\\[4.5pt]
  $E_{\rm gap}$: energy gap above the certified lower bound $E_{\rm SOS}$; \\ $s$: normalization of $\mathcal A^\dagger\mathcal A$
  (\cref{eq:lambda-eff}).};

\draw[panel] (0,-18.25) rectangle (7.20,-11.55);
\fill[groupzero!45,rounded corners=3pt] (0.02,-12.05) rectangle (7.18,-11.57);
\node[ptitle] at (0.16,-11.81) {(d) Three circuit improvements {\scriptsize\normalfont\color{black!70}(\cref{sec:improvements})}};

\node[card,draw=inkblue!38,fill=groupzero!24,text width=3.68cm] (c1) at (0.20,-12.27) {\textbf{1.\ Reuse of the outermost layer} (\cref{sec:reuse}): consecutive walks share their outermost router
  stage, and they can be merged: $2N\to1.5N$ routing Toffolis per walk.};
\node[card,draw=violet!42!black,fill=groupthree!28,text width=3.68cm,below=0.16cm of c1.south west,anchor=north west]
  (c2) {\textbf{2.\ Batched synthillation} (\cref{sec:synthillation}): four Toffolis that share a control come from one
  factory with a joint injection, yielding $25.5\%$ less active-volume blocks.};
\node[card,draw=teal!55!black,fill=grouptwo!28,text width=3.68cm,below=0.16cm of c2.south west,anchor=north west]
  (c3) {\textbf{3.\ Joint address preparation} (\cref{sec:usp}): one exact amplitude-amplification step on $L\times L$ or
  $L\times(L-1)$ addresses: two synthesized rotations instead of four.};

\begin{scope}
  \node[font=\scriptsize\bfseries,align=center] at (5.86,-12.37) {Routing per walk};
  \node[tiny,text=black!65,align=center] at (5.86,-12.81) {in independently\\injected Toffolis};
  \def\bbase{-17.98} \def\barscale{1.62}
  \foreach \v/\lab in {0/0,1/N,2/2N}{
    \draw[black!12,thin] (4.70,{\bbase+\v*\barscale})--(6.98,{\bbase+\v*\barscale});
    \draw[black!60,thin] (4.65,{\bbase+\v*\barscale})--(4.70,{\bbase+\v*\barscale});
    \node[anchor=east,tiny,text=black!70,inner sep=1.5pt] at (4.63,{\bbase+\v*\barscale}) {$\lab$};}
  \draw[black!60,thin] (4.70,\bbase)--(4.70,-13.90) (4.70,\bbase)--(6.98,\bbase);
  \foreach \x/\v/\c/\lab/\name in {5.00/2.5/orange!80!black/{2.5N}/{Kan--Symons \cite{kan2024resource}},
                                   5.57/2.0/black!45/{2N}/{(M)ASER},
                                   6.14/1.5/inkblue!80/{1.5N}/{+\,reuse},
                                   6.71/1.117/violet!75!black/{1.12N}/{+\,batches}}{
    \fill[\c] ({\x-0.155},\bbase) rectangle ({\x+0.155},{\bbase+\v*\barscale});
    \node[tiny,anchor=south,inner sep=1.5pt] at (\x,{\bbase+\v*\barscale}) {$\lab$};
    \node[tiny,rotate=90,anchor=west,text=white,inner sep=1pt] at (\x,{\bbase+0.07}) {\name};}
\end{scope}

\draw[panel] (7.40,-18.25) rectangle (17.0,-11.55);
\fill[groupthree!55,rounded corners=3pt] (7.42,-12.05) rectangle (16.98,-11.57);
\node[ptitle] at (7.56,-11.81) {(e) Applications and Fermi--Hubbard estimates {\scriptsize\normalfont\color{black!70}(\cref{sec:examples})}};

\begin{scope}
  \node[font=\scriptsize\bfseries] at (9.74,-12.37) {Normalization per site};
  \def\xz{9.36} \def\barscale{0.19}
  \draw[black!55,thin] (\xz,-14.52)--(\xz,-12.66);
  \foreach \y/\lab/\v/\c/\val in {-12.88/{Pauli LCU~\cite{kan2024resource}}/6.0/orange!80!black/{$6$ ($Q{\approx}1850$)},
                                  -13.35/{$2{\times}2$ plaquette}/4.0/inkblue!80/{$4$ ($Q{\approx}1235$)},
                                  -14.29/{\textbf{five-site star}}/1.276/violet!80!black/{$\mathbf{1.276}$ ($Q{=}395$)}}{
    \node[anchor=east,tiny] at ({\xz-0.06},\y) {\lab};
    \fill[\c] (\xz,{\y-0.13}) rectangle ({\xz+\v*\barscale},{\y+0.13});
    \node[anchor=west,tiny] at ({\xz+\v*\barscale+0.05},\y) {\val};}
  \node[anchor=east,tiny] at ({\xz-0.06},-13.82) {$2{\times}2$ QET~\cite{Liu2026PatchRouting}};
  \fill[teal!30] (\xz,-13.95) rectangle ({\xz+2.30*\barscale},-13.69);
  \fill[teal!65!black] (\xz,-13.95) rectangle ({\xz+1.83*\barscale},-13.69);
  \node[anchor=west,tiny] at ({\xz+2.30*\barscale+0.05},-13.82) {$2.30$--$1.83$};
  \node[tiny,text width=4.28cm,align=left,anchor=north west,text=black!75] at (7.60,-14.80)
    {$\lamef/V$ for the star (SOSSA), $\lambda/V$ for the others; $Q$: walks in one phase-estimation run. The star's
     local circuit has $58$ $T$ gates \\(QET: ${>}4000$ $T$).};
\end{scope}

\node[tiny] at (14.44,-12.37) {Ratio of active volumes (\cref{fig:fh-av})};
\node[inner sep=0pt,anchor=north] at (14.44,-12.60)
  {\includegraphics[width=4.72cm,trim=375 0 0 0,clip]{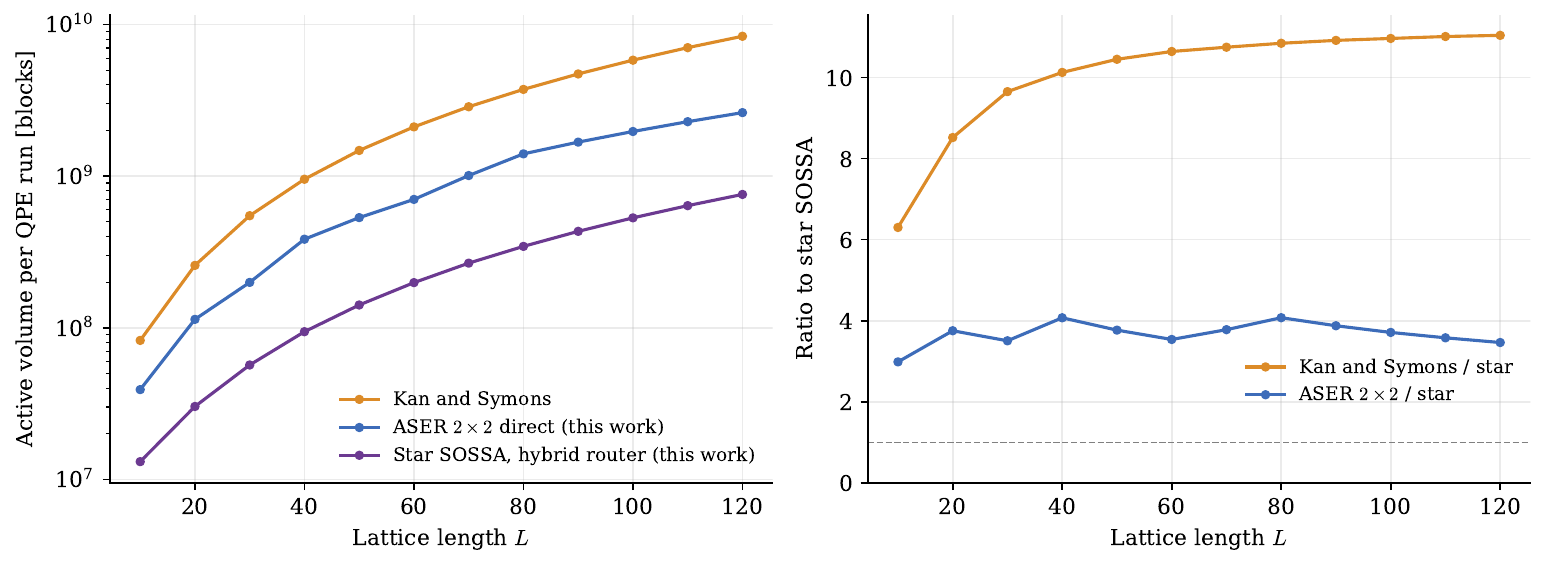}};

\node[card,anchor=south west,draw=violet!38!black,fill=groupthree!30,text width=8.92cm] at (7.60,-17.98) {\textbf{End to end:} $5.0$--$7.7\times$ fewer Toffoli-equivalents than Kan--Symons \\ (\cref{tab:hubbard-qre}),
  $2.1$--$3.2\times$ fewer $T$ gates than recent router-based block encoding \cite{Liu2026PatchRouting} (\cref{tab:liu}), active volume comparable to Trotter-based
  phase estimation~\cite{Apel2026FH} up to $20\times20$.};

\end{tikzpicture}}
\caption{Overview of multi-texture Hamiltonian simulation and the main contributions of this work.
\textbf{(a)}~A multi-texture Hamiltonian (\cref{def:multitexture}) is a weighted sum of translated copies of a few
local operators, the kernels $K_a$, all of which fit in a small reference box $B$; the weights $w_a(\bm R)$ may vary
from place to place.
\textbf{(b)}~A block encoding has to
act on any placement of $B$. The axis-sequential expansion router (ASER) gathers the addressed placement onto fixed
qubits one lattice axis at a time, here from the lattice $\Sigma_2$ to a two-column strip $\Sigma_1$ and then to $B$,
and scatters it back afterwards. For fermions, switching the Jordan--Wigner (JW) order between
the axes costs $o(N)$ Clifford gates, and all fermionic signs reduce to a few $Z$ gates on $B$.
\textbf{(c)}~Sum-of-squares spectral amplification (SOSSA) writes $H-E_{\rm SOS}=\mathcal A^\dagger\mathcal A$ \textit{exactly} with a
certified lower bound $E_{\rm SOS}$ to the ground state energy. Phase estimation then scales with $\lamef(E)=\sqrt{E_{\rm gap}(s-E_{\rm gap})}$, set by the energy gap $E_{\rm gap}$
above $E_{\rm SOS}$, instead of with $\lambda$. Since the routed rows are kept in the output, a
walk needs only one gather and one scatter.
\textbf{(d)}~Three improvements that apply to any routed block encoding bring the routing cost
of a walk from $2N$ Toffolis down to the active volume of $1.12N$ independently injected Toffolis.
\textbf{(e)}~Application to the half-filled Fermi--Hubbard model. A five-site star kernel gives $\lamef/V=1.276$, and the active volume of phase estimation is $6.3$ to $11.0$ times lower than \cite{kan2024resource} and $3.0$ to $4.1$ times lower than for our $2\times2$ plaquette block encoding.}
\label{fig:onefiguretorulethemall}
\end{figure}

%% file: sections/theory.tex
\section{The algebra of the fermionic router}\label{sec:theory}

\subsection{Overview}\label{sec:overview}

Expand each kernel of \cref{eq:multitexture} into local unitaries supported in the reference box, $K_a=\sum_\nu c_{a\nu}U_{a\nu}^{\rm loc}$. The Hamiltonian becomes a linear combination of translated local unitaries,
\begin{equation}\label{eq:lcu}
 H=\sum_{a,\bm R,\nu}z_{a\bm R\nu}\,T_{\bm R}U_{a\nu}^{\rm loc}T_{\bm R}^\dagger,
 \qquad z_{a\bm R\nu}=w_a(\bm R)\,c_{a\nu},
\end{equation}
and its standard block encoding uses $\lambda_H=\sum|z_{a\bm R\nu}|$ and
\begin{equation}\label{eq:direct-prep-marginals}
 \begin{aligned}
 \PREP_H&=\PREP_{\nu\mid a\bm R}\,\PREP_{\bm R\mid a}\,\PREP_a,\\
 \PREP_a\ket0&=\sum_a\sqrt{p_a}\ket a,\\
 \PREP_{\bm R\mid a}\ket{a,0}
 &=\sum_{\bm R}\sqrt{p_{\bm R\mid a}}\ket{a,\bm R},\\
 \PREP_{\nu\mid a\bm R}\ket{a,\bm R,0}
 &=\sum_\nu\sqrt{p_{\nu\mid a\bm R}}\ket{a,\bm R,\nu},
 \qquad p_{a\bm R\nu}=p_a p_{\bm R\mid a}p_{\nu\mid a\bm R}.
 \end{aligned}
\end{equation}
\begin{equation}\label{eq:select-naive}
 \SELECT_H=\sum_{a,\bm R,\nu}\ket{a,\bm R,\nu}\!\bra{a,\bm R,\nu}\otimes e^{i\arg z_{a\bm R\nu}}\,T_{\bm R}U_{a\nu}^{\rm loc}T_{\bm R}^\dagger .
\end{equation}
Here $p_{a\bm R\nu}=|z_{a\bm R\nu}|/\lambda_H$, and the other $p_{-}$ values are the marginals. Compressing the prepared labels gives
\[
 (\bra0\otimes I)\PREP_H^\dagger\SELECT_H\PREP_H(\ket0\otimes I)
 =\frac1{\lambda_H}\sum_{a,\bm R,\nu}
 z_{a\bm R\nu}T_{\bm R}U_{a\nu}^{\rm loc}T_{\bm R}^\dagger=H/\lambda_H.
\]
We shall drop the subscript $H$ when clear from the context. Suppose we have, for every address $\bm R$, a unitary $\mathcal R_{\bm R}$ that acts on every operator supported in $B$ as the translation does, $\mathcal R_{\bm R}U\mathcal R_{\bm R}^\dagger=T_{\bm R}UT_{\bm R}^\dagger$. Collecting these into the address-controlled \emph{router} $\mathcal R=\sum_{\bm R}\ket{\bm R}\!\bra{\bm R}\otimes\mathcal R_{\bm R}$ factorizes the selection:
\begin{equation}\label{eq:select-factor}
 \SELECT=\mathcal R\Bigl(\sum_{a,\nu}\ket{a,\nu}\!\bra{a,\nu}\otimes e^{i\arg z_{a\nu}}\,U_{a\nu}^{\rm loc}\Bigr)\mathcal R^\dagger ,
\end{equation}
where we assumed $w_a(\bm R)\ge0$, so that the phase of $z_{a\bm R\nu}$ is that of $c_{a\nu}$ and does not depend on $\bm R$, and wrote $z_{a\nu}$ for $c_{a\nu}$\footnote{A weight field of both signs can be for example split into the two textures $(K_a,w_a^+)$ and $(-K_a,w_a^-)$; our main examples with periodic boundary will not require this as their weights will just be one.}. Read as a circuit (\cref{fig:direct-detailed}b), the query first \emph{gathers} the selected region onto the reference box with $\mathcal R^\dagger$, applies one local operation chosen by the kernel and term labels, and \emph{scatters} it back with $\mathcal R$. The router depends only on the address and the lattice; the local circuit depends only on the kernel LCU.
Three facts make this useful, and \cref{sec:aser,sec:fermionsJWschedule,sec:sossa} establish them in turn.
\begin{enumerate}
\item \emph{The router can be cheap.} $\mathcal R_{\bm R}$ only has to be correct on the algebra of operators supported in $B$. It can therefore be built from ordinary qubit permutations that move just the region that matters at each step, with $N+o(N)$ controlled exchanges per route (\cref{thm:aser-count}).
\item \emph{Fermions cost little extra.} For fermions the physical translation $T_{\bm R}$ carries exchange signs that an ordinary permutation does not. They do not have to be implemented along the route: they reduce to a fermionic sign operator on the reference box,
\begin{equation}\label{eq:overview-gauge}
 T_{\bm R}UT_{\bm R}^\dagger=\mathcal R_{\bm R}\,D_{\bm R}\,U\,D_{\bm R}\,\mathcal R_{\bm R}^\dagger .
\end{equation}
$D_{\bm R}$ will be compiled with the help of $\mathcal C_{\rm par}$, made of CNOT fan-ins that compute the parity of classically known regions of the lattice, and a local gauge $\mathcal G_{\bm R}$, which, controlled by those records and by address-based flags, implements the fermionic signs with CZs (\cref{thm:local-signs}).
\item \emph{Sums of squares need one route.} If every kernel is a sum of squares, $K_a-e_a=\sum_\alpha O_{a\alpha}^\dagger O_{a\alpha}$, and the weights are non-negative, then
\begin{equation}\label{eq:overview-sos}
 H-E_{\rm SOS}=\mathcal A^\dagger\mathcal A,\qquad
 \mathcal A=\sum_{a,\bm R,\alpha}\sqrt{w_a(\bm R)}\,\ket{a,\bm R,\alpha}\otimes O_{a\alpha}T_{\bm R}^\dagger,
\end{equation}
with $E_{\rm SOS}=\sum_{a,\bm R}w_a(\bm R)e_a$. The rectangular operator $\mathcal A$ needs only the gather; the scatter cancels in $\mathcal A^\dagger\mathcal A$. Block encoding $\mathcal A$ and reflecting about its successful outputs gives a walk whose eigenphases determine the energies with an effective normalization $\lamef$ that can be much smaller than $\lambda$ (\cref{thm:routed-sos}).
\end{enumerate}

\input{figures/figure_direct_BE_detailed.tex}

\subsection{Routing translations: the axis-sequential expansion router (ASER)}\label{sec:aser}
Here, we implicitly assume a non-fermionic system such as those in \cref{ex:spin}. So any permutation like a translation is always an ordinary permutation of the qubits in its range. 

\begin{figure}[t]
\centering
\includegraphics[width=\linewidth]{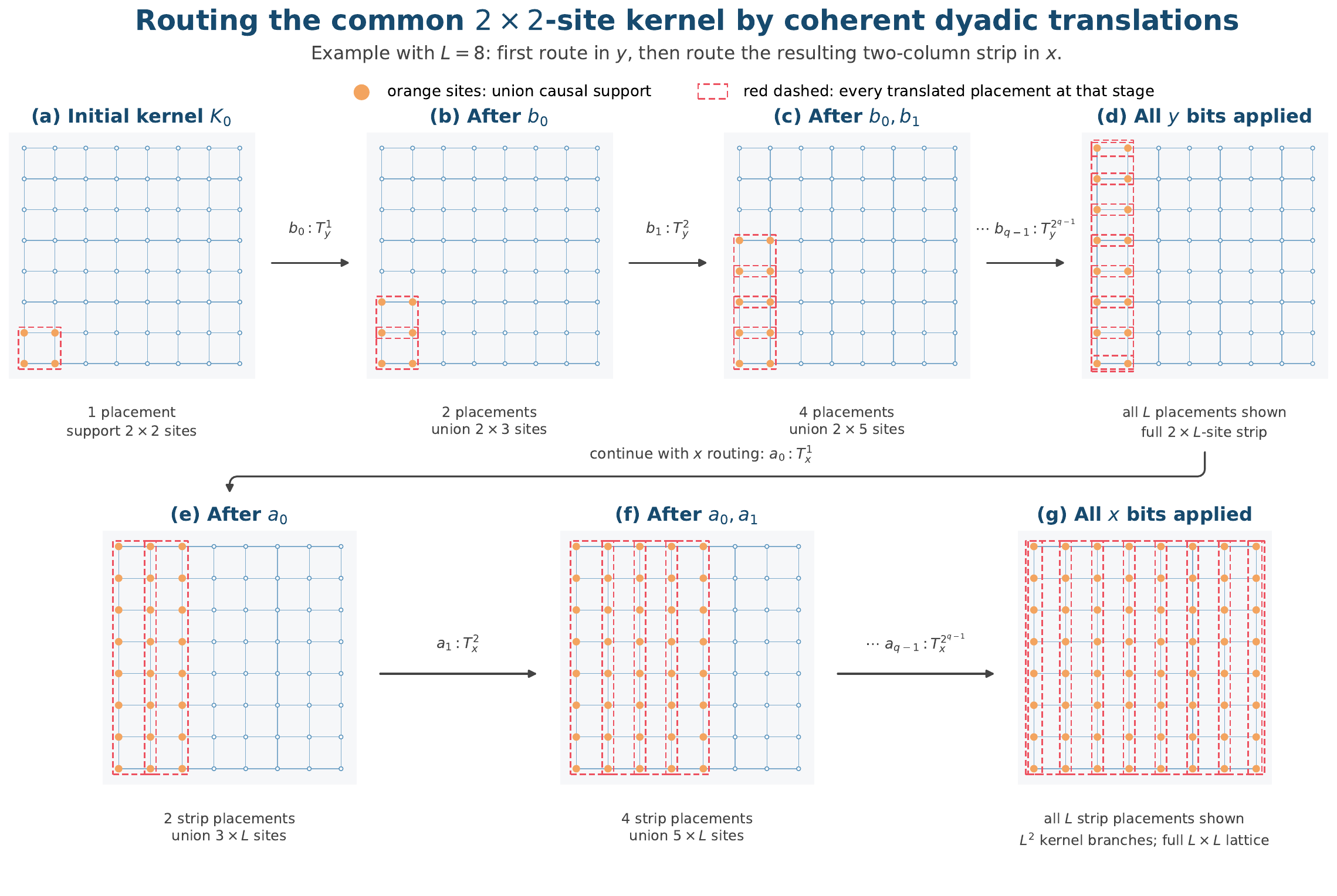}
\caption{Growth of the active region in ASER for a $2\times2$ reference box on an $8\times8$ lattice. Orange sites are the union of all placements reachable with the address bits processed so far; dashed rectangles show individual placements. The $y$ bits first expand the box into a two-column \emph{strip} (the slab after the first axis); the $x$ bits then sweep the strip across the lattice. Only the last axis moves whole columns. This routing is enough already for a non-fermionic example with a kernel living in the $2\times2$ reference box, such as the $J_1-J_2$ model in \cref{sec:j1j2}. For the fermionic Fermi--Hubbard model with a plaquette $2 \times 2$ kernel, we would need Jordan--Wigner switches when moving to the next axis.}
\label{fig:aser-growth}
\end{figure}

\paragraph{The idea.}
Write every coordinate of the address in binary, $R_k=\sum_{m=0}^{q_k-1}2^m(R_k)_{m}$ with $q_k=\lceil\log_2L_k\rceil$ bits. A translation by $\bm R$ is a product of shifts by $2^m$ along axis $k$, each applied when $(R_k)_{m}=1$, i.e. $\prod_{k=1}^{d}\prod_{m:\,(R_k)_{m}=1}T_k^{2^m}$. Implemented literally, every such stage cyclically shifts all $N$ qubits and costs of order $N$ controlled exchanges, so a route would cost of order $N\sum_kq_k$. But the router only has to be right on operators supported in the reference box. Before a given stage, the box can only sit at the placements reachable with the address bits already processed. Call the union of these placements the \emph{active region} $\cK$. A stage that should implement the permutation $\pi$ only needs a replacement $\widetilde\pi$ with
\begin{equation}\label{eq:partial-action}
 \widetilde\pi(\bm x)=\pi(\bm x)\qquad\text{for every cell }\bm x\in \cK ,
\end{equation}
because a permutation that agrees with $\pi$ on $\cK$ conjugates every operator supported in $C$ in the same way. After the stage the active region becomes $\cK\cup\pi(\cK)$, and induction over the address bits gives the correct final placement. ASER processes all bits of one axis before moving to the next. While axis $k$ is processed, the qubits that share a value of coordinate $k$ inside the current slab move together; we recall such a set is called a \emph{packet}. So the active region grows one axis at a time: first a box, then a strip that spans the first axis, then a slab that spans the first two, and so on (\cref{fig:aser-growth}). The cells outside the active region are spectators. They are moved only when this is cheaper than leaving them in place, and the inverse route undoes whatever was done to them.

\paragraph{Completing a partial permutation.}
A stage specifies $\pi$ only on $\cK$. The following facts, proved in \cref{app:routing}, say how to complete it with as few exchanges as possible, and in at most two layers of disjoint exchanges.

\begin{fact}[Minimum-length completion]\label{fact:completion}
The arrows $\bm x\mapsto\pi(\bm x)$, $\bm x\in \cK$, form disjoint paths and closed cycles. Closing every open path into a cycle and fixing all other cells gives a completion with $e-c$ transpositions, where $e=|\cK|$ is the number of arrows and $c$ the number of cycles already closed. No completion uses fewer.
\end{fact}

\begin{lemma}[Two matching layers]\label{lem:two-layers}
Every permutation is a product of two involutions, each consisting of disjoint transpositions. A cycle of length $n$ uses $n-1$ transpositions in total.
\end{lemma}
\begin{proof}
Label the cycle by $j\in\mathbb Z_n$ and put $a(j)=-j$, $b(j)=1-j$. Both are involutions and $b\circ a(j)=j+1$. Disjoint cycles have disjoint supports, so their layers can be merged.
\end{proof}

Each stage is therefore at most two matching layers sharing one address bit as their control, which matters for the improvements of \cref{sec:improvements}. \Cref{fig:aser-1d} works out a line of eight packets.

\begin{proposition}[Line count]\label{prop:line-count}
On a line of $L=2^q$ packets with a reference interval of width $\rho\le L/2+1$, processing the address bits from least to most significant uses
\begin{equation}\label{eq:line-count}
 g(L,\rho)=\sum_{m=0}^{q-2}(2^m+\rho-1)+\frac L2=L-1+(\rho-1)(q-1)
\end{equation}
packet exchanges per route. For general $L$, $g(L,\rho)\le L-1+\lceil\log_2L\rceil(\rho-1)$.
\end{proposition}
The dyadic assumption is for convenience to simplify the theory's exposition. We can and do exactly derive the expression in non-dyadic cases and use them in our QREs.

\begin{theorem}[ASER count]\label{thm:aser-count}
Let the reference box have widths $\rho_j\le L_j/2+1$ and route the axes in the order $1,\ldots,d$. During axis $k$, a \emph{packet} is the set of qubits with a fixed value of coordinate $k$ inside the slab $\Sigma_k=\prod_{j\le k}\mathbb Z_{L_j}\times\prod_{j>k}\{0,\ldots,\rho_j-1\}$; it holds $W\upsilon_k$ qubits with $\upsilon_k=\prod_{j<k}L_j\prod_{j>k}\rho_j$. For dyadic lengths one route, the gather or scatter route, uses
\begin{equation}\label{eq:router-count}
 _N=W\sum_{k=1}^{d}\upsilon_k\bigl[L_k-1+(\rho_k-1)(\log_2L_k-1)\bigr]
\end{equation}
controlled qubit exchanges, and $C^{\rm ASER}_{\CSWAP}=N+o(N)$ as all $L_j\to\infty$ at fixed $d$, $W$ and $\rho_j$. A gather--act--scatter query uses $2C^{\rm ASER}_{\CSWAP}$ Toffolis and $4C^{\rm ASER}_{\CSWAP}$ CNOTs for its exchanges.
\end{theorem}
\begin{proof}
An exchange of two axis-$k$ packets is $W\upsilon_k$ qubit exchanges, and \cref{prop:line-count} counts packet exchanges along each axis. Dividing by $N=W\prod_jL_j$,
\[
 \frac{C^{\rm ASER}_{\CSWAP}}{N}=\sum_{k=1}^d\Bigl(\prod_{j>k}\frac{\rho_j}{L_j}\Bigr)\Bigl[1-\frac1{L_k}+\frac{(\rho_k-1)(\log_2L_k-1)}{L_k}\Bigr].
\]
The last axis contributes $1+o(1)$; every earlier axis carries a factor $\rho_j/L_j\to0$. Each exchange is one Fredkin gate.
\end{proof}

The theorem above makes the main point of the construction: only the last axis, which moves whole slabs, is extensive, and it moves each qubit about once. Selection trees that bring one of $n$ positions to a root need $n-1$ controlled exchanges~\cite{LowSelectSwap2018}, and ASER matches this leading term while serving every kernel in the reference box at once. The sub-leading terms are of order $(N/L_d)\log L_d$: the earlier axes move small packets, and each stage of the last axis needs $\rho_d-1$ exchanges of whole slabs beyond the $L_d-1$ of a selection tree. On a square lattice this is $O(\sqrt N\log N)$. 

So far, we have discussed the non-fermionic ASER, i.e. when there are no fermions or signs and long JW strings to treat, which includes the frustrated spin models in \cref{ex:spin}. The next topic is to address the sign problem in the fermionic case and obtain the fermionic ASER. Henceforth, we will drop the fermionic adjective as it should be clear from the context.

\begin{figure}[t]
\centering
\begin{tikzpicture}[x=.95cm,y=.9cm,font=\small,
 cell/.style={draw,minimum size=.62cm,inner sep=0pt}]
\foreach \row/\m/\act/\shift in {0/0/{0,1}/1,1/1/{0,1,2}/2,2/2/{0,...,4}/4}{
 \begin{scope}[shift={(0,-1.55*\row)}]
 \node[anchor=east,align=right] at (-.5,0) {bit $m=\m$\\[-1pt]{\scriptsize shift by $\shift$}};
 \foreach \x in {0,...,7}{\node[cell] (c\row\x) at (\x,0) {\scriptsize\x};}
 \foreach \x in \act {\node[cell,fill=orange!35] at (\x,0) {\scriptsize\x};}
 \end{scope}}
\draw[-{Stealth},thick,blue!70!black] (0,.35) to[bend left=50] (1,.35);
\draw[-{Stealth},thick,blue!70!black] (1,.35) to[bend left=50] (2,.35);
\draw[-{Stealth},thick,red!70!black,dashed] (2,-.35) to[bend left=40] (0,-.35);
\begin{scope}[shift={(0,-1.55)}]
\draw[-{Stealth},thick,blue!70!black] (0,.35) to[bend left=45] (2,.35);
\draw[-{Stealth},thick,blue!70!black] (2,.35) to[bend left=45] (4,.35);
\draw[-{Stealth},thick,blue!70!black] (1,.35) to[bend left=45] (3,.35);
\draw[-{Stealth},thick,red!70!black,dashed] (4,-.35) to[bend left=35] (0,-.35);
\draw[-{Stealth},thick,red!70!black,dashed] (3,-.35) to[bend left=35] (1,-.35);
\end{scope}
\begin{scope}[shift={(0,-3.1)}]
\draw[-{Stealth},thick,blue!70!black] (0,.35) to[bend left=35] (4,.35);
\draw[-{Stealth},thick,blue!70!black] (4,-.35) to[bend left=35] (0,-.35);
\foreach \x in {1,2,3}{\draw[-{Stealth},thick,blue!70!black] (\x,.35) to[bend left=30] (\x+4,.35);
 \draw[-{Stealth},thick,red!70!black,dashed] (\x+4,-.35) to[bend left=30] (\x,-.35);}
\end{scope}
\node[anchor=west,align=left,text width=5.6cm] at (8.4,-1.5) {\textcolor{orange!70!black}{shaded}: active packets\\
\textcolor{blue!70!black}{solid}: shift required on them\\
\textcolor{red!70!black}{dashed}: closing arrows of the\\ minimum completion\\[3pt]
exchanges per stage: $2,\,3,\,4$\\
total $9=g(8,2)$};
\end{tikzpicture}
\caption{ASER on a line of $L=8$ packets with a reference interval of width $\rho=2$. At each stage, the shift by $2^m$ is only required on the active packets (shaded). Closing each open path into a cycle completes the permutation with the minimum number of exchanges; at the last stage the arrows $0\to4\to0$ already form a closed cycle. Each completed stage splits into at most two layers of disjoint exchanges controlled by the same address bit.}
\label{fig:aser-1d}
\end{figure}

\subsection{Fermionic signs and the Jordan--Wigner schedule}\label{sec:fermionsJWschedule}

For fermions, two things stand between the ordinary router of \cref{thm:aser-count} and the translation. The first is \emph{strings}: in a JW encoding an operator on the reference box carries $Z$ strings over every mode that precedes it in the ordering, and those modes need not lie in the active region. The second is \emph{signs}: moving occupied modes past each other multiplies amplitudes by $-1$, and an ordinary qubit permutation does not. We handle the strings by choosing the JW order adaptively along the route, and the signs by moving them all to the reference box, where they become a diagonal gauge. This section is supported by proofs in \cref{app:signs}.

\paragraph{Keeping strings inside the active region.}
The ordinary restricted permutations of \cref{sec:aser} act correctly on operators supported in the active region, but a JW-encoded operator is supported on its modes \emph{and} on its strings. We choose JW orders $\mathfrak o_1,\ldots,\mathfrak o_d$ adapted to the slabs. Order $\mathfrak o_k$ lists the modes of $\Sigma_k$ first, packet by packet along axis $k$, with the enumeration of $W$ qubits at each site moving the fastest\footnote{This is also usually the convention in JW enumeration, where the spin and the orbitals are the fastest moving variables; in some cases however, like the single-band Fermi--Hubbard we will study, it may be more beneficial to have the spin as the slowest moving variable. This will be clarified in context.}. This order must agree with $\mathfrak o_{k+1}$ outside $\Sigma_k$. In the limit case of $\mathfrak o_1$, where one picks an order for the reference box, we may want to change that order to the one that is best for block encoding the kernel. Between axes we apply the switch $\cJ_k=\cJ_{\mathfrak o_{k+1}\leftarrow \mathfrak o_k}$ of \cref{eq:jw-switch}, which only involves modes inside $\Sigma_k$.

The dynamic JW order we picked allows us to focus only on the fermionic signs caused by wrapping at the periodic seam. To be clear, the \emph{seam} of axis $k$ is the boundary between its coordinates $L_k-1$ and $0$; a packet \emph{wraps} when a shift moves it across the seam. We now show the main identity we use, and then we collect all signs at the reference box. Then, once all the signs are collected there, it is easy to algebraically show that we can restrict all full lattice cyclic translations to the active region they are acting on (\cref{thm:encoded-support}), which gives us the previous section's non-fermionic ASER, along with a subextensive JW Clifford work. This will finish the construction of the fermionic ASER.

\paragraph{One exchange of two blocks.}
Let a region $\Sigma$ consist of two internally contiguous blocks $\Omega_1$ and $\Omega_2$ that are also consecutive in the JW order, and let $D=(-1)^{\widehat N_{\Omega_1}\widehat N_{\Omega_2}}$ be the sign of exchanging them. Split an even operator $O$ supported in $\Sigma$ into the part $O^{(0)}$ that preserves the parity of $\Omega_1$ and the part $O^{(1)}$ that flips it (and therefore also flips the parity of $\Omega_2$). Then,
\begin{equation}\label{eq:block-exchange}
 DOD=O^{(0)}-P_\Sigma O^{(1)},
\end{equation}
since a component that flips both block parities picks up $(-1)^{p_{\Omega_1}p_{\Omega_2}+(p_{\Omega_1}\oplus1)(p_{\Omega_2}\oplus1)}=-P_\Sigma$. On a sector where the parity of $\Sigma$ has a known value $(-1)^b$, this is a conjugation by a diagonal gauge,
\begin{equation}\label{eq:stage-gauge}
 O^{(0)}-(-1)^bO^{(1)}=G\,O\,G,\qquad G=\prod_{p\in\Omega_2}Z_p^{\,1\oplus b},
\end{equation}
because for $b=0$ the gauge $G=P_{\Omega_2}$ anticommutes with $O^{(1)}$, which flips the parity of $\Omega_2$, and commutes with $O^{(0)}$, while for $b=1$ it is the identity. Of note, only the factors of $G$ on modes where $O$ acts matter.

A stage of the router shifts the axis-$k$ packets of a slab cyclically by $2^m$. As a fermionic permutation, this is the ordinary shift times the exchange sign between the packets that wrap around the boundary and those that do not. \cref{eq:block-exchange} therefore applies to every stage separately.

\begin{figure}[t]
\centering
\begin{tikzpicture}[x=.42cm,y=.42cm,font=\small]
\foreach \offset/\heading in {0/Before the first shift,11/After the first shift,22/Pulled back to the box}{
 \begin{scope}[shift={(\offset,0)}]
 \node[align=center] at (3.5,9) {\heading};
 \ifnum\offset=0
  \fill[orange!18] (.5,-.5) rectangle (7.5,1.5);
 \else
  \fill[violet!12] (-.5,.5) rectangle (7.5,7.5);
 \fi
 \draw[step=1,gray!35,thin] (-.5,-.5) grid (7.5,7.5);
 \draw[gray] (-.5,-.5) rectangle (7.5,7.5);
 \foreach \j in {0,...,7}{
  \node[font=\tiny,anchor=north] at (\j,-.7) {\j};
  \node[font=\tiny,anchor=east] at (-.7,\j) {\j};}
 \end{scope}}
\foreach \x/\y/\name/\col in {0/0/a/black!70,1/0/b/orange!75!black,0/1/c/black!70,1/1/d/orange!75!black,
11/0/b/black!70,18/0/a/black!70,11/1/d/violet!80!black,18/1/c/violet!80!black,
22/0/a/black!70,23/0/b/black!70,22/1/c/violet!80!black,23/1/d/violet!80!black}{
 \fill[\col] (\x,\y) circle (.36);
 \node[text=white,font=\scriptsize] at (\x,\y) {$\name$};}
\node[align=center,font=\scriptsize] at (3.5,-2.4) {$x$-wrapping modes: $b,d$};
\node[align=center,font=\scriptsize] at (14.5,-2.4) {$y$-wrapping region holds $c,d$};
\node[align=center,font=\scriptsize] at (25.5,-2.4) {reference labels $c,d$ get the $y$ flag};
\end{tikzpicture}
\caption{Where the signs go, for a $2\times2$ reference box $\{a,b,c,d\}$ on an $8\times8$ lattice and the address $\bm R=(7,7)$. Shading marks the region that wraps around the boundary during each axis. The $x$ shift wraps $b$ and $d$; before the $y$ shift, $c$ and $d$ lie in the wrapping region. Pulling both tests back to the reference box attaches the $x$ flag to $b,d$ and the $y$ flag to $c,d$, so the gauge in \cref{eq:local-signs} acts on these labels only.}
\label{fig:wrapping}
\end{figure}

\paragraph{Collecting the signs at the reference box.}
Order the stages $(k,m)$ by axis $k$ and then by bit $m$. Each stage contributes a gauge of the form \cref{eq:stage-gauge}. Since gauges are diagonal, they can be pulled back through the earlier ordinary permutations to the reference box, where every mode $p$ has a reference coordinate $r_k(p)\in\{0,\ldots,\rho_k-1\}$ along each axis. Along axis $k$ a mode starts at $r_k(p)$, receives positive displacements adding up to $R_k<L_k$, and therefore crosses the boundary at most once. All modes with the same reference coordinate share their crossing, so the accumulated wrap of mode $p$ along axis $k$ is a single \emph{flag} $f_{k,r_k(p)}$, where
\begin{equation}\label{eq:wrap-flags}
 f_{kj}(\bm R)=[R_k\ge L_k-j],\qquad j=1,\ldots,\rho_k-1,\qquad f_{k0}=0 .
\end{equation}
Finally, every stage before axis $k$ acts inside the slab $\Sigma_k$ and preserves its parity. A single parity bit $b_k$ therefore serves all stages of that axis. \Cref{fig:wrapping} illustrates the pullback on a two-dimensional example. Thus, the compilation of the fermionic sign is through an operator $\mathcal{C}_{\text{par}} := \prod_k \prod_{p \in \Sigma_k} \CNOT_{p \to b_k}$, which computes parity bits $b_k$ by CNOT fan-ins over the slabs. We call such a qubit, which stores a classical function of the data or of the address for later use, a \emph{record}. This data is then used as controls together with the flags $f_{kj}$ to implement the gauge $\mathcal G_{\Rvec} = \sum_{\bm b} \ket{\bm b}\bra{\bm b} \otimes G_{\Rvec, \bm b} $ where $G_{\Rvec, \bm b}  = \prod_{p\in B}Z_p^{\,\bigoplus_kf_{k,r_k(p)}(\bm R)\,(1\oplus b_k)}$, with $f_{k,r_k(p)}(\bm R)\,(1\oplus b_k)$ stored in the register $\bm g$, and both are erased by $X$ measurement with a Clifford correction. This composition is also demonstrated in \cref{fig:direct-detailed}b/c; $\mathbf{G}$ and the CZs by $\cZ$ compose $\cG_{\bm R}$.

We have now shown that the signs due to wrapping can be computed at the reference box, not increasing the local operator support beyond the reference box. Thus, we can restrict the translations to their active region, and get

\begin{theorem}[Encoded support]\label{thm:encoded-support}
With orders $\mathfrak o_k$ introduced above, before bit $m$ of axis $k$ every even operator originating in the reference box has its full encoded support, strings included, inside the contiguous packet interval
\begin{equation}\label{eq:active-interval}
 \cK_{k,m}=\prod_{j<k}\mathbb Z_{L_j}\times\{0,\ldots,2^m+\rho_k-2\}\times\prod_{j>k}\{0,\ldots,\rho_j-1\}.   
\end{equation}
Consequently the minimum completions of \cref{fact:completion}, together with the sign correction of \cref{thm:local-signs}, implement the physical translation, with the exchange count of \cref{thm:aser-count}.
\end{theorem}

The proof uses that in the order $\mathfrak o_k$ the set $\cK_{k,m}$ is an interval of whole packets. The JW prefix it shares with the rest of the lattice cancels in every even monomial, and the completion agrees with the full shift on all of $\cK_{k,m}$. Putting all the elements together, this gives us the fermionic ASER compilation theorem:
\begin{theorem}[Fermionic ASER]\label{thm:local-signs}
Let $\mathcal R_{\bm R}$ be the ASER with JW switches between the axes, let $J_0\ket\psi=\ket0_b\ket\psi$ append clean parity records, and let $V_{\bm R}=(I_b\otimes\mathcal R_{\bm R})\,\mathcal C_{\rm par}^\dagger\mathcal G_{\Rvec}(I_b\otimes U_0)\mathcal G_{\Rvec}\mathcal C_{\rm par}\,(I_b\otimes\mathcal R_{\bm R}^\dagger)$. For every even operator $U_0$ on the fermionic modes of the reference box, written in the full-lattice JW encoding,
\begin{equation}\label{eq:local-signs}
 V_{\bm R}J_0=J_0\,T_{\bm R}U_0T_{\bm R}^\dagger ,
\end{equation}
so the circuit acts as the translated operator and returns the records to zero. The gauge $\mathcal G_{\Rvec}$ is controlled by the parity records $\bm b$ and by the flags $f_{kj}(\Rvec)$ of \cref{eq:wrap-flags}; the parity fan-ins and the gauge act on the fermionic modes only.
\end{theorem}
The proof defines $\Pi_{\bm b}$ as the \textit{projection} onto the sector in which the slab parities are $P_{\Sigma_k}=(-1)^{b_k}$. Then given the derivations and definitions above, we have already shown that 
\[
 T_{\bm R}U_0T_{\bm R}^\dagger = \mathcal R_{\bm R}\Bigl(\sum_{\bm b}\Pi_{\bm b}\,G_{\bm R,\bm b}U_0G_{\bm R,\bm b}\,\Pi_{\bm b}\Bigr)\mathcal R_{\bm R}^\dagger.
\]
Thus one demonstrates $\mathcal C_{\rm par}^\dagger\mathcal G_{\Rvec}(I_b\otimes U_0)\mathcal G_{\Rvec}\mathcal C_{\rm par}$ is the coherent implementation of $\sum_{\bm b}\Pi_{\bm b}\,G_{\bm R,\bm b}U_0G_{\bm R,\bm b}\,\Pi_{\bm b}$. The access assumption to the flags in \cref{eq:wrap-flags} is facilitated in practice by the arithmetic computation $\mathsf W$ right after PREP (see \cref{fig:direct-detailed}b). Regarding the cost of the compilation, we derive explicit counts, in particular:
\begin{proposition}[Cost of the JW switches]\label{prop:jw-switch}
Group the modes of $\Sigma_k$ into blocks $(u,b)$, where $u<L_{\le k}=\prod_{j\le k}L_j$ indexes the processed coordinates, $b<\rho_{k+1}$ the next coordinate inside its reference width, and each block holds $W\rho_{>k+1} = W \prod_{j>k+1} \rho_j$ modes. The switch $\cJ_k$ is the phase $(-1)^{\sum_{u<u',\,b>b'}p_{u,b}p_{u',b'}}$ and has a circuit with
\begin{equation}\label{eq:jw-switch-count}
 2L_{\le k}\rho_{k+1}(W\rho_{>k+1}-1)+2(\rho_{k+1}-1)(L_{\le k}-1)\ \CNOT\quad\text{and}\quad\binom{\rho_{k+1}}{2}(L_{\le k}-1)\ \CZ .
\end{equation}
Every proper slab $\Sigma_k$ with $k<d$ has $o(N)$ qubits, so the switches of a route are $o(N)$ Clifford gates.
\end{proposition}
\begin{figure}[ht]
\centering
\resizebox{\linewidth}{!}{\input{figures/fig_jw_switch.tex}}
\caption{The JW switch between axes $k$ and $k+1$ on a slab of $\rho_{k+1}=3$ columns (shaded blue; the gray blocks lie outside the slab). (a) Order $\mathfrak o_k$ runs through the slab row by row, (b) order $\mathfrak o_{k+1}$ column by column. The circled blocks $(1,2)$ and $(3,0)$ appear in opposite orders, so the switch applies $(-1)^{p_{1,2}p_{3,0}}$. (c) The phase is applied row by row. The green brackets mark the prefix parities $r_{2,1}$ and $r_{2,2}$ of columns 1 and 2 over the rows above $u'=3$; the dashed lines are the CZs they apply to the blocks of row 3 in the columns to their left. Over all rows this gives $\binom{\rho_{k+1}}2(L_{\le k}-1)$ CZs.}
\label{fig:jw-switch}
\end{figure}
An illustration behind the count is in \cref{fig:jw-switch} and we refer to the appendix for more details. Note that choosing the external JW order $\mathfrak o_d$ to match the last axis' packets, as above, is part of the schedule.
The extensive Clifford work of a route is therefore the $4C^{\rm ASER}_{\CSWAP}$ CNOTs inside its Fredkin gates; switches, like the parity copies and the gauges, are all subextensive.
Regarding costings for fermionic signs due to wrapping, it is all logarithmic in non-Cliffords: The flags are comparisons of the address with constants, $O(\sum_k\log L_k)$ temporary ANDs; each gauge condition $f_{kj}(1\oplus b_k)$ is one more AND, computed once and used on both sides of the local operation. The cost in Cliffords is mostly from $\mathcal{C}_{\text{par}}$, and subextensive when the global parity $p_{\Sigma_d}$ is classically known, and amortized otherwise (e.g. calculated at the beginning of a quantum phase estimation).

\section{Spectral amplification with routed sums of squares}\label{sec:sossa}

\paragraph{Sum-of-squares spectral amplification.}
Suppose $H-E_{\rm SOS}=\mathcal A^\dagger\mathcal A$ for some rectangular operator $\mathcal A$, and let $U$ block-encode $\mathcal A/\sqrt s$, with right and left signal projectors $\Pi_{\rm in}$ and $\Pi_{\rm out}$ so that $\Pi_{\rm out}U\Pi_{\rm in}=\mathcal A/\sqrt s$. Reflecting about the successful outputs between $U$ and $U^\dagger$ gives a block encoding of a second-degree polynomial,
\begin{equation}\label{eq:sos-reflected}
 \Pi_{\rm in}U^\dagger(2\Pi_{\rm out}-I)U\Pi_{\rm in}=\frac{2H_+}{s}-I,\qquad H_+=H-E_{\rm SOS}.
\end{equation}
The walk $\mathcal W=(2\Pi_{\rm in}-I)U^\dagger(2\Pi_{\rm out}-I)U$ has eigenphases $\pm\varphi$ related to the \textit{shifted} energy by 
\begin{align}\label{eq:phase_shift_estimate}
    E=\tfrac s2(1+\cos\varphi) .
\end{align}
$E$ here would correspond to $E_{\rm gap} = E_{\rm gs} - E_{\rm SOS}$ in the notation of \cite{Low2025SpectrumAmplification,King2025SOSSA}. The precision of energy estimation is governed by the phase sensitivity
\begin{equation}\label{eq:lambda-eff}
 \lamef(E)=\Bigl|\frac{dE}{d\varphi}\Bigr|=\sqrt{E\,(s-E)} .
\end{equation}
For a state whose shifted energy is small compared with $s$, $\lamef\approx\sqrt{Es}$ is much smaller than the half-width $s/2$ that a direct block encoding of the same operator would give. This is the amplification: what matters is how close the energy window lies to the certified lower bound $E_{\rm SOS}$, not the full spectral range. Phase estimation at precision $\epsilon$ needs of order $\pi\lamef/(2\epsilon)$ queries, each query containing one call to $U$ and one to $U^\dagger$. The same access gives low-energy time evolution with a query count set by $\sqrt{s\Delta}$ instead of $s$, for initial states supported in an energy window of width $\Delta$~\cite{ZlokapaSomma2024LowEnergy}.

\paragraph{Routed sums of squares.}
The next observation shows that a routed SOS needs only half of a route per call to $U$.

\begin{theorem}[Routed sum of squares]\label{thm:routed-sos}
Let $O_j$ be operators, $v_j\ge0$ weights and $\mathcal R_j$ unitaries. With orthogonal row labels $\ket j$,
\begin{equation}\label{eq:routed-sos}
 \mathcal A=\sum_j\sqrt{v_j}\,\ket j\otimes O_j\mathcal R_j^\dagger
 \quad\Longrightarrow\quad
 \mathcal A^\dagger\mathcal A=\sum_jv_j\,\mathcal R_jO_j^\dagger O_j\mathcal R_j^\dagger .
\end{equation}
If the local operators have block encodings with normalizations $\lambda_j$, then $\mathcal A$ has a block encoding with normalization $\sqrt s$, $s=\sum_jv_j\lambda_j^2$. For a multi-texture Hamiltonian with non-negative weights and $K_a-e_a=\sum_\alpha O_{a\alpha}^\dagger O_{a\alpha}$, taking $j=(a,\bm R,\alpha)$, $v_j=w_a(\bm R)$ and $\mathcal R_j=T_{\bm R}$ gives $\mathcal A^\dagger\mathcal A=H-E_{\rm SOS}$.
\end{theorem}
\begin{proof}
Distinct row labels are orthogonal, so the cross terms vanish and each row contributes $v_j\mathcal R_jO_j^\dagger O_j\mathcal R_j^\dagger$. For the normalization, prepare $\sum_j\sqrt{v_j\lambda_j^2/s}\ket j$, apply the controlled $\mathcal R_j^\dagger$, then the controlled local block encodings, keeping the row label in the output.
\end{proof}

The row label is part of the output. This is why the output-side route is not needed: a left unitary on a row disappears from $\mathcal A^\dagger\mathcal A$. The theorem needs neither a lattice nor ASER, which will matter when we combine routers in \cref{sec:hubbard-hybrid}. For a uniform texture $s=V\sum_\alpha\lambda_\alpha^2$, so a local SOS factor with a small spectral range lowering $\lambda_\alpha$ and an encoding close to its operator norm is what reduces $s$ and thus $\lamef$.

\paragraph{Fermionic sums of squares.}
For fermionic kernels the square roots $O_{a\alpha}$ need not be even. Linear, cubic, and higher-order operators that have theoretical guarantees for convergence are natural choices~\cite{Hastings2022SOS,Hastings2023SOS}. Every row can be split into its even and odd parts without changing the sum of the Gram operators of an even kernel, and, with a joint encoding, without changing the normalization (\cref{app:odd-rows}), thus making $O_{a\alpha}^\dagger O_{a \alpha}$ always even, where our previous section algebra applies (similar choices are made for the electronic structure SOSSA \cite{Low2025SpectrumAmplification}). This is formalized below, with a compilation detailed in \cref{fig:sos-detailed}.
\begin{proposition}[Homogeneous rows]\label{prop:odd-rows}
Let the local SOS operators be parity homogeneous and let $\bm\omega(\bm R)$ collect the wrap flags and the intermediate bits of the circuit that computes them (Boolean history), which the rows keep as output. The rows
\begin{equation}\label{eq:odd-rows}
 B_{a\bm R\alpha}=\sum_{\bm b}\ket{\bm\omega(\bm R),\bm b}\otimes O_{a\alpha}\,G_{\bm R,\bm b}\,\Pi_{\bm b}\,\mathcal R_{\bm R}^\dagger
\end{equation}
satisfy $\sum_{a,\bm R,\alpha}w_a(\bm R)B_{a\bm R\alpha}^\dagger B_{a\bm R\alpha}=H-E_{\rm SOS}$, with the same normalization $s$. As before, the projection and $G_{\bm R, \bm b}$ are coherently implemented by $\cC_{\rm par}, \cG_{\bm R}$.
\end{proposition}
In the adjoint call (\textit{not} pictured in \cref{fig:sos-detailed}) the parity records may also be erased by measurement similar to \cref{fig:direct-detailed}c, but only when the local encodings preserve or flip the data parity on every branch (see \cref{app:measurement-fixup-sos} for more details).
\input{figures/figure_sos_detailed.tex}
\paragraph{When does an SOS pay off?}
Let a direct block encoding have normalization $\lambda$ and query cost $c_{\rm dir}$, and let the SOS encoding have normalization $s$ and walk cost $c_{\rm amp}$ (the query and its adjoint). For an energy window of width $\Delta$ above the SOS bound, the ratio of the costs of energy estimation is
\begin{equation}\label{eq:cost-ratio}
 \frac{C_{\rm amp}}{C_{\rm dir}}\simeq\frac{c_{\rm amp}}{c_{\rm dir}}\cdot\frac{\sqrt{\Delta \cdot (s-\Delta)}}{\lambda}
\end{equation}
for $\Delta \le s/2$. Because a routed query costs $2N+o(N)$ either way, $c_{\rm amp}/c_{\rm dir}\to1$ for large lattices whenever the other parts of both walks cost $o(N)$, as do the local circuits, the address preparation of uniform or efficiently computable weights; an arbitrary weight field can cost more to prepare. What remains is the normalization ratio. A tight lower bound and an economical local SOS factor are what make spectral amplification profitable, and the multi-texture form allows elaborate local factors to be used at a cost independent of $N$. In practice, especially when considering Early-gen Fault Tolerant Quantum Computers (EFTQC) qubit capacity where $N$ cannot be very large, one has to balance the local encoding cost. This point will become clear in some of our comparisons to \cite{Liu2026PatchRouting}.

%% file: figures/figure_direct_BE_detailed.tex
\begin{figure}[ht]
\centering
\resizebox{\linewidth}{!}{\begin{tikzpicture}[x=1cm,y=1cm,font=\small,
 gate/.style={draw,fill=white,align=center,minimum height=.56cm},
 fixed/.style={gate,fill=black!5},
 heading/.style={anchor=west,font=\bfseries},
 control/.style={circle,fill=black,inner sep=1.5pt}]
\node[heading] at (-2.5,1) {(a) Joint coefficient and address preparation $\PREP_H$};
\foreach \y in {0,-.75,-1.5}{\draw (0,\y)--(16.8,\y);}
\node[anchor=east] at (-.15,0) {$a:\ket0$};
\node[anchor=east] at (-.15,-.75) {$\bm R:\ket0$};
\node[anchor=east] at (-.15,-1.5) {$\nu:\ket0$};
\node[gate,minimum width=2cm] at (2.5,0) {$\PREP_a$};
\node[gate,minimum width=2.5cm] (pr) at (7,-.75) {$\PREP_{\bm R\mid a}$};
\node[control] at (7,0){};\draw (7,0)--(pr.north);
\node[gate,minimum width=3cm] (pn) at (12.5,-1.5) {$\PREP_{\nu\mid a\bm R}$};
\node[control] at (12.5,0){};\node[control] at (12.5,-.75){};\draw (12.5,0)--(pn.north);
\node[anchor=west] at (17,-.75) {$(a,\bm R,\nu)$};

\node[heading] at (-2.5,-2.5) {(b) Prepare, gather, and apply the local operation};
\foreach \y in {-3.25,-4.05,-4.85,-5.65,-6.45,-7.25}{\draw (0,\y)--(16.8,\y);}
\node[anchor=east] at (-.15,-3.25) {$(a,\bm R,\nu):\ket{\bm{0}}$};
\node[anchor=east] at (-.15,-4.05) {$\bm\omega=(\bm f,\bm u):\ket0$};
\node[anchor=east] at (-.15,-4.85) {$\bm g:\ket0$};
\node[anchor=east] at (-.15,-5.65) {$\bm b:\ket0$};
\node[anchor=east] at (-.15,-6.45) {$\mathcal S_{\mathrm{loc}}$};
\node[anchor=east] at (-.15,-7.25) {$\mathcal S\setminus\mathcal S_{\mathrm{loc}}$};
\node[gate,minimum width=1.0cm] at (.7,-3.25) {$\PREP_H$};
\node[gate,minimum width=1.0cm] (w) at (2.2,-4.05) {$\mathsf W$};
\node[control] at (2.2,-3.25){};\draw (2.2,-3.25)--(w.north);
\foreach \x/\lab in {3.8/2,7.1/1}{
 \node[gate,minimum width=1.15cm,minimum height=1.36cm] (f\lab) at (\x,-6.85) {$F_{\lab}^\dagger$};
 \node[control] at (\x,-3.25){};\draw (\x,-3.25)--(f\lab.north);
}
\node[fixed,minimum width=1.1cm,minimum height=1.36cm] at (5.45,-6.85) {$\cJ_1^\dagger$};
\node[gate,minimum width=1.4cm,minimum height=2.16cm] at (8.9,-6.45) {$\mathcal C_{\rm par}$};
\node[gate,minimum width=1.1cm,minimum height=2.22cm] at (10.7,-4.85) {$\mathbf G$};
\node[gate,minimum width=1cm] (z1) at (12.5,-6.45) {$\mathcal Z$};
\node[control] at (12.5,-4.85){};\draw (12.5,-4.85)--(z1.north);
\node[gate,minimum width=2.45cm] (local) at (15,-6.45) {$e^{i\arg z_j}U_{a\nu}^{\rm loc}$};
\node[control] at (15,-3.25){};\draw (15,-3.25)--(local.north);
\draw[decorate,decoration={brace,mirror,amplitude=4pt}] (3.15,-7.7)--(7.75,-7.7);
\node[anchor=north] at (5.45,-7.9) {gather $\mathcal R_{\bm R}^\dagger$};

\node[heading] at (-2.5,-8.95) {(c) Continue: second gauge, corrected fixup, and scatter};
\foreach \y in {-9.7,-10.5,-11.3,-12.1,-12.9,-13.7}{\draw (0,\y)--(16.8,\y);}
\node[anchor=east] at (-.15,-9.7) {$(a,\bm R,\nu)$};
\node[anchor=east] at (-.15,-10.5) {$\bm\omega$};
\node[anchor=east] at (-.15,-11.3) {$\bm g$};
\node[anchor=east] at (-.15,-12.1) {$\bm b$};
\node[anchor=east] at (-.15,-12.9) {$\mathcal S_{\mathrm{loc}}$};
\node[anchor=east] at (-.15,-13.7) {$\mathcal S\setminus\mathcal S_{\mathrm{loc}}$};
\node[gate,minimum width=.9cm] (z2) at (.8,-12.9) {$\mathcal Z$};
\node[control] at (.8,-11.3){};\draw (.8,-11.3)--(z2.north);
\node[gate,minimum width=1.25cm,minimum height=2.22cm] at (2.5,-11.3) {$\mathsf{E}_{\mathbf{G}}$};
\node[gate,minimum width=1.45cm,minimum height=2.16cm] at (4.5,-12.9) {$\mathsf E_{\rm par}$};
\foreach \x/\lab in {6.55/1,10.05/2}{
 \node[gate,minimum width=1.1cm,minimum height=1.36cm] (r\lab) at (\x,-13.3) {$F_{\lab}$};
 \node[control] at (\x,-9.7){};\draw (\x,-9.7)--(r\lab.north);
}
\node[fixed,minimum width=1.1cm,minimum height=1.36cm] at (8.3,-13.3) {$\cJ_1$};
\node[gate,minimum width=1.35cm,minimum height=1.42cm] at (12.25,-10.1) {$\mathsf E_W$};
\node[gate,minimum width=1.5cm] at (15,-9.7) {$\PREP_H^\dagger$};
\node[anchor=west] at (17,-9.7) {signal $\bra0_{(a,\bm R,\nu)}$};
\node[anchor=west] at (17,-10.5) {$\ket0_{\bm\omega}$};
\node[anchor=west] at (17,-11.3) {$\ket0_{\bm g}$};
\node[anchor=west] at (17,-12.1) {$\ket0_{\bm b}$};
\draw[decorate,decoration={brace,mirror,amplitude=4pt}] (5.9,-14.15)--(10.7,-14.15);
\node[anchor=north] at (8.3,-14.35) {scatter $\mathcal R_{\bm R}$};
\end{tikzpicture}}
\caption{An example of a two-dimensional multi-texture Hamiltonian block encoding with ASER with $\cS, \cS_{\rm loc}$ the system and the reference box registers. Panel (a) prepares the joint coefficient distribution. Panels (b) and (c) are consecutive parts of one circuit. The address controls ordinary CSWAP banks $F_j$; $\cJ_1$ interleaves their JW encodings. $\mathsf W$ computes wrapping flags using helper ancillas $\bm u$ of size $O(\log N)$ and retains the Boolean history, $\mathcal C_{\rm par}$ copies reference-interface parities into parity-record $\bm b$ of size $O(1)$, and $\mathbf G$ computes the shared gauge conditions via $O(1)$ Toffolis into the register $\bm g$. Each $\mathcal Z$ fans out CZ gates from those conditions, and this implements the local gauge $\mathcal G_{\bm R}$. The erasure modules $\mathsf{E}_{\mathbf{G}}$, $\mathsf E_{\rm par}$ and $\mathsf E_W$ are the $X$ measurements, classically controlled phase corrections and resets specified in \cref{eq:and-measurement-erase}--\cref{eq:parity-measurement-erase}.}
\label{fig:direct-detailed}
\end{figure}

%% file: figures/fig_jw_switch.tex
\begin{tikzpicture}[x=0.62cm,y=0.62cm,font=\scriptsize,
  off/.style={draw=gray!55,fill=gray!8,minimum size=0.44cm,inner sep=0pt,rounded corners=1pt},
  blk/.style={draw=black!70,fill=SteelBlue!14,minimum size=0.44cm,inner sep=0pt,rounded corners=1pt},
  jw/.style={very thick,-{Stealth[length=4pt]},Crimson!85!black,rounded corners=2pt},
  hot/.style={draw=DarkOrange,line width=1.3pt,circle,minimum size=0.56cm,inner sep=0pt},
  cz/.style={densely dashed,thick,DarkGreen},
  dot/.style={circle,fill=DarkGreen,inner sep=1.2pt}]
\foreach \panel/\dx/\title/\note in {
   a/0/{(a) order $\mathfrak o_k$}/{block $(1,2)$ precedes $(3,0)$},
   b/7.2/{(b) order $\mathfrak o_{k+1}$}/{block $(3,0)$ precedes $(1,2)$},
   c/14.4/{(c) the phase $\cJ_k$}/{CZs from column prefixes into row $u'{=}3$}}{
 \begin{scope}[shift={(\dx,0)}]
  \node[font=\small,anchor=south] at (2.0,0.75) {\title};
  \foreach \u in {0,...,4}{
   \node[anchor=east,gray!60!black] at (-0.5,-\u) {$u{=}\u$};
   \foreach \b in {0,...,4}{
    \ifnum\b<3
     \node[blk] (\panel\u\b) at (\b,-\u) {};
    \else
     \node[off] at (\b,-\u) {};
    \fi}}
  \foreach \b in {0,1,2}{\node[gray!60!black] at (\b,0.65) {$b{=}\b$};}
  \draw[decorate,decoration={brace,amplitude=4pt,mirror},thick] (-0.3,-4.45) -- (2.3,-4.45)
    node[midway,below=4pt] {slab $\Sigma_k$, $\rho_{k+1}=3$};
  \node[anchor=north,align=center] at (2.0,-5.55) {\note};
 \end{scope}}
\draw[jw] (a00.center)--(a01.center)--(a02.center)--(a10.center)--(a11.center)--(a12.center)
  --(a20.center)--(a21.center)--(a22.center)--(a30.center)--(a31.center)--(a32.center)
  --(a40.center)--(a41.center)--(a42.center);
\draw[jw] (b00.center)--(b10.center)--(b20.center)--(b30.center)--(b40.center)--(b01.center)
  --(b11.center)--(b21.center)--(b31.center)--(b41.center)--(b02.center)--(b12.center)
  --(b22.center)--(b32.center)--(b42.center);
\foreach \panel in {a,b}{
 \node[hot] at (\panel12) {};
 \node[hot] at (\panel30) {};}
\draw[decorate,decoration={brace,amplitude=3pt},thick,DarkGreen] (15.8,0.25) -- (15.8,-2.25);
\draw[decorate,decoration={brace,amplitude=3pt},thick,DarkGreen] (16.8,0.25) -- (16.8,-2.25);
\node[dot] (q1) at (15.7,-2.5) {};
\node[dot] (q2) at (16.7,-2.5) {};
\draw[cz] (q1) -- (c30.center);
\draw[cz] (q2) -- (c31.center);
\draw[cz] (q2) to[bend left=14] (c30.center);
\node[hot,draw=DarkGreen] at (c30) {};
\node[hot,draw=DarkGreen] at (c31) {};
\end{tikzpicture}

%% file: figures/figure_sos_detailed.tex
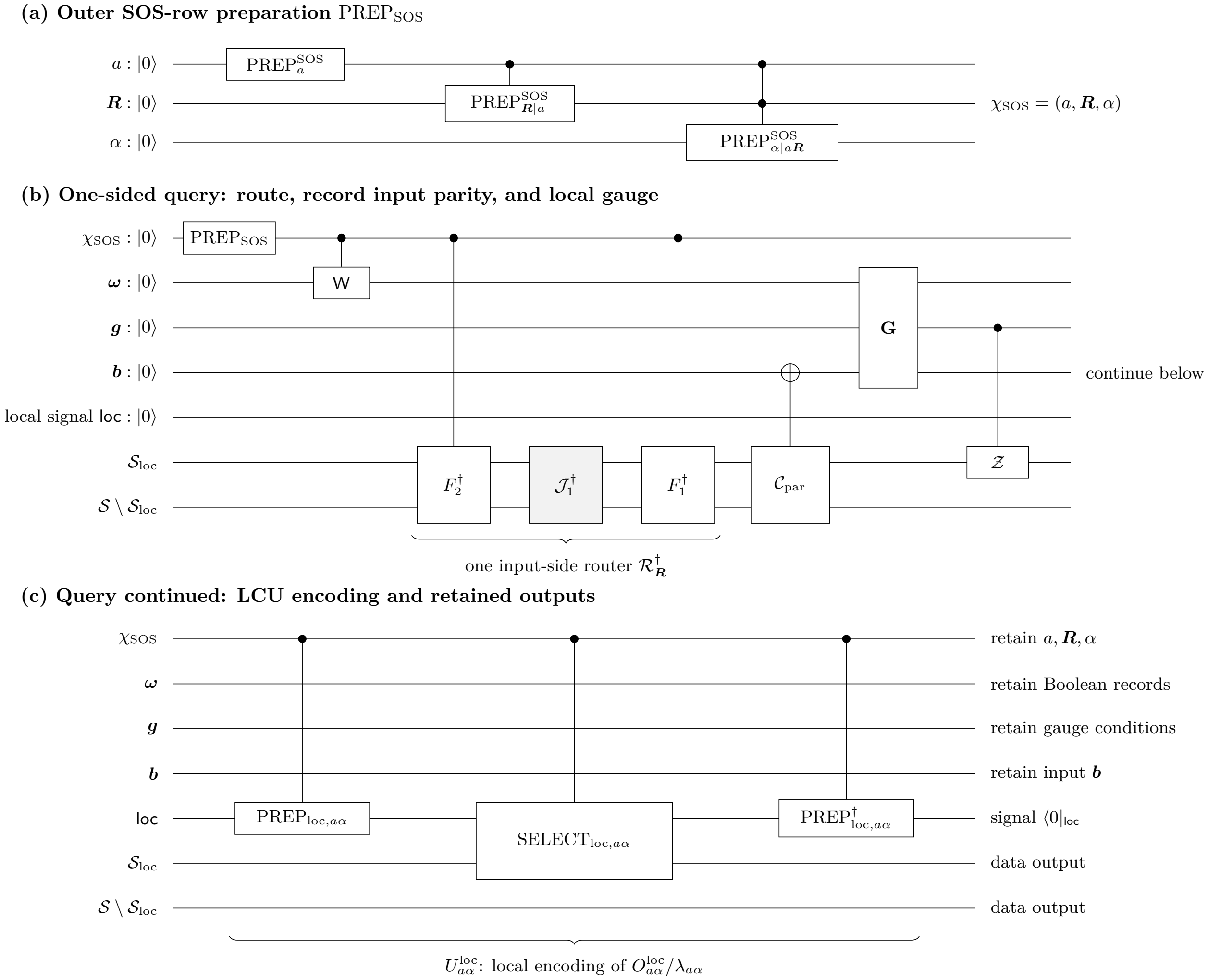
\begin{figure}[ht]
\centering
\resizebox{\linewidth}{!}{\begin{tikzpicture}[x=1cm,y=1cm,font=\small,
 gate/.style={draw,fill=white,align=center,minimum height=.57cm},
 fixed/.style={gate,fill=black!5},
 heading/.style={anchor=west,font=\bfseries},
 control/.style={circle,fill=black,inner sep=1.5pt},
 target/.style={draw,circle,fill=white,inner sep=0pt,minimum size=3.2mm}]
\node[heading] at (-2.85,.9) {(a) Outer SOS-row preparation $\PREP_{\rm SOS}$};
\foreach \yy in {0,-.7,-1.4}{\draw (0,\yy)--(14.3,\yy);}
\node[anchor=east] at (-.15,0) {$a:|0\rangle$};
\node[anchor=east] at (-.15,-.7) {$\bm R:|0\rangle$};
\node[anchor=east] at (-.15,-1.4) {$\alpha:|0\rangle$};
\node[gate,minimum width=2.1cm] at (2,0) {$\PREP_a^{\rm SOS}$};
\node[gate,minimum width=2.3cm] (pr) at (6,-.7) {$\PREP_{\bm R|a}^{\rm SOS}$};
\node[control] at (6,0) {};\draw (6,0)--(pr.north);
\node[gate,minimum width=2.7cm] (pa) at (10.5,-1.4) {$\PREP_{\alpha|a\bm R}^{\rm SOS}$};
\node[control] at (10.5,0) {};\node[control] at (10.5,-.7) {};
\draw (10.5,0)--(pa.north);
\node[anchor=west] at (14.45,-.7) {$\chi_{\rm SOS}=(a,\bm R,\alpha)$};
\node[heading] at (-2.85,-2.35) {(b) One-sided query: route,  record input parity, and local gauge};
\foreach \yy in {-3.1,-3.9,-4.7,-5.5,-6.3,-7.1,-7.9}{\draw (0,\yy)--(16,\yy);}
\node[anchor=east] at (-.15,-3.1) {$\chi_{\rm SOS}:|0\rangle$};
\node[anchor=east] at (-.15,-3.9) {$\bm\omega:|0\rangle$};
\node[anchor=east] at (-.15,-4.7) {$\bm g:|0\rangle$};
\node[anchor=east] at (-.15,-5.5) {$\bm b:|0\rangle$};
\node[anchor=east] at (-.15,-6.3) {local signal $\mathsf{loc}:|0\rangle$};
\node[anchor=east] at (-.15,-7.1) {$\mathcal S_{\mathrm{loc}}$};
\node[anchor=east] at (-.15,-7.9) {$\mathcal S\setminus\mathcal S_{\mathrm{loc}}$};
\node[gate,minimum width=1.4cm] at (1,-3.1) {$\PREP_{\rm SOS}$};
\node[gate,minimum width=1cm] (w) at (3,-3.9) {$\mathsf W$};
\node[control] at (3,-3.1) {};\draw (3,-3.1)--(w.north);
\foreach \xx/\lab in {5/2,9/1}{
 \node[gate,minimum width=1.3cm,minimum height=1.37cm] (route\lab) at (\xx,-7.5) {$F_{\lab}^{\dagger}$};
 \node[control] at (\xx,-3.1) {};\draw (\xx,-3.1)--(route\lab.north);
}
\node[fixed,minimum width=1.3cm,minimum height=1.37cm] at (7,-7.5) {$\cJ_1^{\dagger}$};
\node[gate,minimum width=1.4cm,minimum height=1.37cm] (cp) at (11,-7.5) {$\mathcal C_{\rm par}$};
\node[target] (cpt) at (11,-5.5) {};
\draw (cpt.north)--(cpt.south) (cpt.west)--(cpt.east);
\draw (cpt.south)--(cp.north);
\node[gate,minimum width=1.05cm,minimum height=2.15cm] at (12.75,-4.7) {$\mathbf G$};
\node[gate,minimum width=1.1cm] (g1) at (14.7,-7.1) {$\mathcal Z$};
\node[control] at (14.7,-4.7) {};
\draw (14.7,-4.7)--(g1.north);
\node[anchor=west] at (16.15,-5.5) {continue below};
\draw[decorate,decoration={brace,mirror,amplitude=4pt}]
 (4.25,-8.4)--(9.75,-8.4);
\node[anchor=north] at (7,-8.62) {one input-side router $\mathcal R_{\bm R}^{\dagger}$};
\node[heading] at (-2.85,-9.5) {(c) Query continued: LCU encoding and retained outputs};
\foreach \yy in {-10.25,-11.05,-11.85,-12.65,-13.45,-14.25,-15.05}{\draw (0,\yy)--(14.3,\yy);}
\node[anchor=east] at (-.15,-10.25) {$\chi_{\rm SOS}$};
\node[anchor=east] at (-.15,-11.05) {$\bm\omega$};
\node[anchor=east] at (-.15,-11.85) {$\bm g$};
\node[anchor=east] at (-.15,-12.65) {$\bm b$};
\node[anchor=east] at (-.15,-13.45) {$\mathsf{loc}$};
\node[anchor=east] at (-.15,-14.25) {$\mathcal S_{\mathrm{loc}}$};
\node[anchor=east] at (-.15,-15.05) {$\mathcal S\setminus\mathcal S_{\mathrm{loc}}$};
\node[gate,minimum width=2.4cm] (pl) at (2.3,-13.45) {$\PREP_{{\rm loc},a\alpha}$};
\node[gate,minimum width=3.5cm,minimum height=1.37cm] (sl) at (7.15,-13.85)
 {$\SELECT_{{\rm loc},a\alpha}$};
\node[gate,minimum width=2.4cm] (pli) at (12,-13.45) {$\PREP_{{\rm loc},a\alpha}^{\dagger}$};
\foreach \xx/\target in {2.3/pl,7.15/sl,12/pli}{
 \node[control] at (\xx,-10.25) {};\draw (\xx,-10.25)--(\target.north);
}
\node[anchor=west] at (14.45,-10.25) {retain $a,\bm R,\alpha$};
\node[anchor=west] at (14.45,-11.05) {retain Boolean records};
\node[anchor=west] at (14.45,-11.85) {retain gauge conditions};
\node[anchor=west] at (14.45,-12.65) {retain input $\bm b$};
\node[anchor=west] at (14.45,-13.45) {signal $\langle0|_{\mathsf{loc}}$};
\node[anchor=west] at (14.45,-14.25) {data output};
\node[anchor=west] at (14.45,-15.05) {data output};
\draw[decorate,decoration={brace,mirror,amplitude=4pt}]
 (1,-15.55)--(13.3,-15.55);
\node[anchor=north] at (7.15,-15.77) {$U_{a\alpha}^{\rm loc}$: local encoding of $O_{a\alpha}^{\rm loc}/\lambda_{a\alpha}$};
\end{tikzpicture}
}
\caption{Detailed one-sided SOS-operator encoding, using the same two-axis
ASER as \cref{fig:direct-detailed}.
The outer distribution is $p_{a\bm R\alpha}=w_a(\bm R)\lambda_{a\alpha}^2/s$;
panel (a) prepares its conditional marginals. The panels are one
continuous circuit. The bottom bus in (b) contains the local PREP register $\mathsf{loc}$ and system register $\mathcal S$;
routing, parity copying and the input gauge act trivially on $\mathsf{loc}$.
The work bus contains $\bm\omega=(\bm f,\bm u)$ and $\bm g$:
$\mathsf W$ writes wrapping flags and their Boolean history,
$\mathbf G$ writes shared gauge conditions, and $\mathcal Z$ is the CZ fanout, together implementing $\mathcal G_{\Rvec}$.
Panel (c)
resolves that bus and shows the internal LCU preparation, SELECT and
unpreparation. The outer row, Boolean records and input-parity records remain in
the rectangular output, while $\mathsf{loc}$ is reflected upon. The adjoint reverses the
complete query.}
\label{fig:sos-detailed}
\end{figure}

%% file: sections/improvements.tex
\section{Three circuit improvements}\label{sec:improvements}

The constructions of \cref{sec:theory} fix the leading costs. This section describes three improvements that reduce them further. None is specific to multi-texture Hamiltonians: each applies whenever a circuit has the structure it exploits, and \cref{sec:related} explains how they transfer to other routed block encodings.

\subsection{Reusing the outermost routing layer between queries}\label{sec:reuse}

Phase estimation and signal processing call a block encoding many times in a row. Between two calls sit only operations on ancillas: the inverse preparation, a reflection on the signal register, and the next preparation. The end of one query and the beginning of the next are therefore the same outermost router stage, a product of disjoint SWAPs, applied under one control (or more, in the case of MASER). These mirror occurrences can be merged into one.

\begin{figure}[t]
\centering
\resizebox{.92\linewidth}{!}{\begin{tikzpicture}[x=1cm,y=1cm,font=\small,
 gate/.style={draw,fill=white,align=center,minimum height=.62cm}]
\node[anchor=west,font=\bfseries] at (0,.72) {Two controlled calls};
\foreach \yy in {0,-.9,-1.8}{\draw (0,\yy)--(14.5,\yy);}
\node[anchor=east] at (-.12,0) {system};
\node[anchor=east] at (-.12,-.9) {$c$};
\node[anchor=east] at (-.12,-1.8) {ancillas};
\foreach \xx in {1.5,12.9}{
 \draw (\xx,0)--(\xx,-.9);
 \node[gate,minimum width=1.15cm] at (\xx,0) {$\cT$};
 \fill (\xx,-.9) circle(.055);}
\node[gate,minimum width=1.15cm] at (4,-.9) {$\Had$};
\node[gate,minimum width=1.15cm] at (4,-1.8) {$\mathcal P^\dagger$};
\node[gate,minimum width=3.4cm,minimum height=1.6cm] at (7.2,-1.35) {$I-2\ket{0}\!\bra{0}$};
\node[gate,minimum width=1.15cm] at (10.4,-.9) {$\Had$};
\node[gate,minimum width=1.15cm] at (10.4,-1.8) {$\mathcal P$};
\node[anchor=west,font=\bfseries] at (0,-3.2) {One controlled call};
\foreach \yy in {-4,-4.9,-5.8,-6.7}{\draw (0,\yy)--(14.5,\yy);}
\node[anchor=east] at (-.12,-4) {system};
\node[anchor=east] at (-.12,-4.9) {$c$};
\node[anchor=east] at (-.12,-5.8) {ancillas};
\node[anchor=east] at (-.12,-6.7) {$\tau:\ket0$};
\node[gate,minimum width=1.15cm] at (1.5,-5.8) {$\mathcal P^\dagger$};
\node[gate,minimum width=1.4cm,minimum height=1.55cm] at (3.5,-6.25) {zero\\test};
\node[gate,minimum width=.85cm] at (5.4,-6.7) {$Z$};
\draw (6.9,-6.7)--(6.9,-4.9); \fill (6.9,-6.7) circle(.055);
\node[gate,minimum width=.85cm] at (6.9,-4.9) {$X$};
\draw (8.8,-6.7)--(8.8,-4); \fill (8.8,-6.7) circle(.055);
\node[gate,minimum width=1.15cm] at (8.8,-4) {$\cT$};
\node[gate,minimum width=1.4cm,minimum height=1.55cm] at (10.9,-6.25) {erase};
\node[gate,minimum width=1.15cm] at (12.9,-5.8) {$\mathcal P$};
\end{tikzpicture}}
\caption{Direct contraction of the outermost routing layer $\cT$ across a reflection about the prepared state, \cref{eq:direct-contraction}. The control $c$ is an address qubit that the preparation puts in $\ket+$; $\mathcal P$ prepares the remaining ancillas. The zero test and its measured erasure are those of the reflection itself; only one controlled $\cT$ remains.}
\label{fig:direct-contraction}
\end{figure}
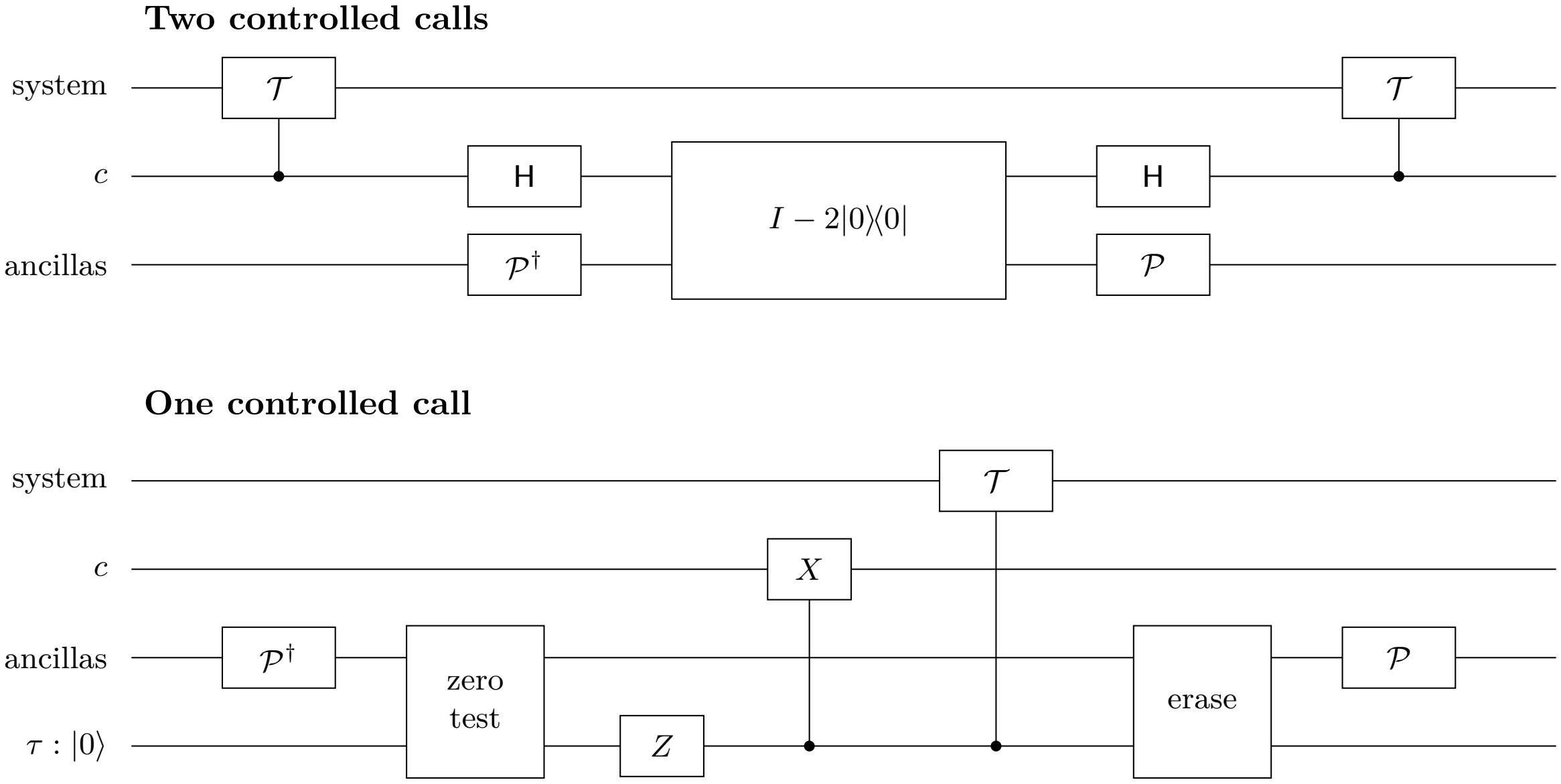

\paragraph{Direct contraction.}
Sometimes, the contraction is quite simple. Suppose the control of $\cT$ is an address qubit $h$ that the preparation puts in $\ket+$ independently of the other registers; for example, this happens in ASER for the top address bit of a dyadic axis length $L = 2^{\lceil\log_2 L\rceil}$. If the middle operation is the reflection about the prepared state, ${\rm Ref}_\psi=I-2\ket+\!\bra+_c\otimes \Pi_\psi$ with $\Pi_\psi$ the projector on the prepared state of the remaining ancillas, then by simple algebra
\begin{equation}\label{eq:direct-contraction}
 \mathsf C_c(\cT)\,{\rm Ref}_\psi\,\mathsf C_c(\cT)=I_c\otimes(I-\Pi_\psi)\otimes I-X_c\otimes \Pi_\psi\otimes \cT .
\end{equation}
The right-hand side needs only one controlled $\cT$. Thus, the implementation is: unprepare the other ancillas, compute the flag $\tau=[\text{ancillas}=0]$, apply $Z_\tau$, $\CNOT_{\tau\to c}$ and $\mathsf C_\tau(\cT)$, erase the flag and prepare again (\cref{fig:direct-contraction}).

\paragraph{Eigenvalue extraction.}
Consider the scenario in \cref{fig:gqsp-overview-placeholder}, where $\mathcal U=\mathsf C_c(\cT)\Theta \mathsf C_c(\cT)$ with $\Theta $ is any unitary on $c$ other ancillas, and even more generally the register $\mathcal S$ on which $T$ acts (system register in our applications), satisfying $[\Theta ,I\otimes \cT]=0$.
In particular, any ancillary-only $\Theta $ satisfies this condition. This situation applies to our block encoding calls sequenced in qubitization, (G)QSP, and other variants \cite{Low_2019,motlagh2024generalized,berry2024doubling}. A fresh work qubit $\tau$ records the eigenvalue of $\cT$ through
\begin{equation}
 E_\cT= \Had_\tau \mathsf C_\tau(\cT)\Had_\tau
     =\Pi_+\otimes I_\tau+\Pi_-\otimes X_\tau,
 \qquad \Pi_\pm=(I\pm \cT)/2.
 \label{seq:extractor}
\end{equation}
The eigenvalue $(-1)^b$ is recorded as $\tau=b$. Replace the two
$\mathsf C_c(\cT)$ calls by two $\CZ_{c,\tau}$ gates surrounding the same $\Theta $.
Then measure $\tau$ in the $X$ basis, with outcome $\mu=0,1$ for
$\ket{\mu_X}=(\ket0+(-1)^\mu\ket1)/\sqrt2$, and apply $\cT^\mu$. Indeed, in the $(-1)^b$ eigenspace each CZ supplies the original
$Z_c^b$, and $\Theta $ preserves that eigenspace. Measurement contributes
$(-1)^{\mu b}/\sqrt2$, so the uncorrected and corrected Kraus
operators are
\begin{equation}
 M_\mu=\frac1{\sqrt2}\cT^\mu\mathcal U,
 \qquad \cT^\mu M_\mu=\frac1{\sqrt2}\mathcal U.
 \label{seq:kraus}
\end{equation}
See \cref{app:reuse} for the derivation. Both outcomes therefore implement the same unitary after correction.

\input{figures/figure_gqsp.tex}

The correction $\cT^\mu$ is a classically controlled qubit
permutation. Indeed, in ASER, the operator $\cT$ is a SWAP tower $\cT=\prod_{j=1}^{k}\SWAP_{u_j,v_j}$ on pairwise-disjoint data-qubit pairs. Thus the correction can be applied as a classical relabeling of logical qubits with no quantum cost.
In MASER, we have several towers each controlled separately with separate ranges, so one can use one eigenvalue record per tower as their involutions commute with one another and the interface $\Theta $ between the router calls. 

Can we do better? In the circuit we price, we have a small simplification \cref{app:reusesimplified}. The aforementioned condition ``commuting with one another'', becomes also the blocker for contracting the smaller towers of the router. While one can formalize and prove this statement, we do not rule out a different and more clever contraction mechanism that could reuse the entire router, or the uncomputation within a block encoding using the data from the computation; in particular, maybe the bridging idea in \cite{SummerJamet2026} could become more practical if its trade-offs can be managed.

\paragraph{Count.}
Let $C^{\rm ASER}_{\CSWAP}$ be the exchange count of one route and $C_{\rm CSWAP}^{\rm out}$ the number of exchanges in the merged layers. A sequence of $Q$ queries then uses
\begin{equation}\label{eq:reuse-count}
 C=2QC^{\rm ASER}_{\CSWAP}-(Q-1)C_{\rm CSWAP}^{\rm out}
\end{equation}
routing Toffolis, since each of the $Q-1$ interior boundaries removes one copy of the merged layers while the first and last queries keep their full routes. For ASER with a dyadic last axis $L_d = 2^{\lceil \log_2 L_d\rceil}$, and for MASER with an even number of leaves, the outermost layer swaps half of the lattice, $C_{\rm CSWAP}^{\rm out}=N/2$. The routing cost per query then tends to $(\tfrac32+\tfrac1{2Q})N \sim 1.5N$.

\paragraph{Matching CNOTs controls and targets.} A smaller but still extensive improvement at the active volume compilation comes from carefully aligning the CNOTs controls and targets in the Fredkin decomposition of subsequent CSWAP towers. This is due to the fact that $n$ independent CNOTs cost $4n$ blocks, while a CNOT with $n$-fanout or fan-in with $n$ targets costs $C_{\rm fan}^{\rm CNOT}(n)=\min(4n, \lceil 3n/2 \rceil +3)$ \cite{Apel2026FH}. For illustration, consider two consecutive CSWAP towers controlled on $c_1,c_2$ with targets $a_1,b_1$ and $a_1,b_2$. One can position the Fredkin decomposition of $\text{CSWAP}_{c_2,a_1\leftrightarrow b_2}\text{CSWAP}_{c_1,a_1\leftrightarrow b_1 }$ so that two CNOTs from $a_1$ to $b_1$ and $b_2$ are sequenced, which saves $8-C_{\rm fan}^{\rm CNOT}(2)=2$ blocks. This pattern can be easily shown to happen $O(N)$ times in a router, thus an extensive savings in active volume. The towers at the boundaries also have matching CNOT layers, which cancel each other, but we do not want to use that because then we would have to reuse a Toffoli tower instead of a CSWAP tower, where correction would no longer be a classical relabeling and can be shown to be a more expensive alternative in active volume.

\subsection{Synthillation of shared-control Toffolis}\label{sec:synthillation}
Every matching layer of a router is a \emph{tower}: many Toffolis, one per exchanged qubit pair, all sharing one control. Such a tower can be implemented by injecting a single phase state and using single qubit Hadamards. For $b_{\rm batch}$ gates sharing the qubit $c$, the state
\begin{equation}\label{eq:shared-resource}
 \ket{\Psi_{b_{\rm batch}}}=\prod_{i=1}^{b_{\rm batch}}\CCZ_{c,x_i,y_i}\ket+^{\otimes(2b_{\rm batch}+1)},
\end{equation}
can be distilled directly from about $4b_{\rm batch}+4$ noisy $T$ states by synthillation~\cite{campbell2017unified}, instead of the independent $8b_{\rm batch}$, and injected by joint $ZZ$ measurements with Clifford corrections. We optimized the distillation code for a large number of $b_{\rm batch}$'s, choosing the check basis and each output row to minimize the total weight of the twenty Pauli-product rotations, and explicitly derive an optimized factory and injection for the Active Volume architecture (\cref{app:synthillation}). One four-gate $b_{\rm batch}=4$ resource, including its injection, costs 140 blocks of active volume, against $4\times47=188$ for four independently injected Toffolis: a saving of $25.5\%$. Batches of two and three cost $75.15$ and $107.53$ blocks, and a dynamic program partitions every tower into batches of one to four for optimal active volume counting. The success probability of each distillation protocol decreases as the batch size is increased, which means the expected active volume of batch sizes larger than 4 start to see smaller AV reductions and eventually are expected to cost more than individual Toffoli injections. In long query sequences the routed Toffolis per query fall to $1.5N$ (\cref{sec:reuse}). With batching they cost the active volume of $1.5\times140/188\,N=1.117N$ independently injected Toffolis.

Each four-gate resource distillation code fails to detect non-trivial errors on the output state with probability $2.7\times10^{-10}$, comparable to the $2.8\times10^{-11}$ per gate of an independently distilled CCZ state \cite{litinski2022active}, so batching does not degrade the logical error budget.

\subsection{Uniform address states on square and near-square domains}\label{sec:usp}

The preparation of a multi-texture block encoding must create a uniform superposition over translation addresses. When $L=L_i=L_j$ and the boundaries are periodic on $i,j$-th axes, the domain is the square $\{0,\ldots,L-1\}^2$. We will not deeply study open boundary applications in this work, but as previously mentioned, our framework applies there as well. One could use a slightly modified weighting of the textures, especially by adding to the LCU fake interactions that make it seem periodic but that cancel in effect ($(+1) + (-1) = 0$). This comes at the cost of increasing the LCU norm sub-extensively (see \cref{app:j1j2} for the $J_1-J_2$ example). There is an alternative however, that applies in our case studies here where textures are composed of interactions with range that are at most nearest neighbor: one can directly prepare an address register on the near-square domain $\{0,\ldots,L-1\}\times\{0,\ldots,L-2\}$. In both of these cases, PREP costs slightly less, which is useful to reduce the T-count, and in a high precision regime for small to mid-size systems, have a non-negligible effect on the cost. Still, the asymptotic reduction achieved here is at best logarithmic.

When the side is not a power of two, the usual approach prepares each coordinate separately by amplitude amplification \cite{LinearT}. That takes two arbitrary-angle rotations per coordinate, and so four rotations for a square. A square can instead be prepared jointly. Factor $L=2^kL_{\rm odd}$ with $L_{\rm odd}$ odd and set $r=\lceil\log_2L_{\rm odd}\rceil$. The $k$ low bits of each coordinate are prepared by Hadamards. On the high bits, Hadamards produce a uniform state $\ket{+}^{\otimes 2r}$ over $2^{2r}$ strings, of which the fraction $p_{\rm good}=L_{\rm odd}^2/2^{2r}$ satisfy the joint condition $e_{\rm good}=[R_x<L_{\rm odd}]\wedge[R_y<L_{\rm odd}]$. Since $2^r/2<L_{\rm odd}\le 2^r$, $p_{\rm good}>1/4$, and one exact amplification step with two selective phases suffices:
\begin{equation}\label{eq:usp-step}
 S_{\ket{+}^{\otimes 2r}}(\varphi)\,S_{e_{\mathrm{good}}}(\varphi)\ket{+}^{\otimes 2r}=ie^{i\varphi/2}\ket{\mathrm{good}},\qquad
 \varphi=2\arcsin\frac1{2\sqrt{p_{\rm good}}},
\end{equation}
where $S_{\ket{\cdot}}(\varphi)=I+(e^{i\varphi}-1)\Pi_{\ket{\cdot}}$ applies the phase $e^{i\varphi}$ to the subspace selected by $\ket{\cdot}$. The invalid amplitude cancels exactly because $1+(z-1)(1-p_{\rm good}+p_{\rm good}z)=0$ for $z=e^{i\varphi}$ (\cref{app:usp}, \cref{fig:usp-circuit}). The near-square domain uses the same construction with the predicate $[R_x<L_{\rm odd}]\wedge([R_y<L_{\rm odd}]\oplus e_y)$, where $e_y$ recognizes the excluded endpoint $y=L-1=2^k(L_{\rm odd}-1) + (2^k-1)$. Its good fraction also exceeds $1/4$. Because this predicate also depends on the low bits of $y$, they belong to the active register, and both selective phases, including the reflection about the start state, act on them. Altogether, as each selective phase is one $R_z$ rotation, the joint preparation uses two rotations instead of four.

%% file: figures/figure_gqsp.tex
\begin{figure}[!t]
\centering
\resizebox{.65\linewidth}{!}{\begin{tikzpicture}[x=1cm,y=1cm,font=\small,
 gate/.style={draw,fill=white,align=center,minimum height=.65cm}]
\node[anchor=west,font=\bfseries] at (0,.65) {Original boundary};
\foreach \yy in {0,-.85,-1.7}{\draw (0,\yy)--(11,\yy);}
\node[anchor=east] at (0,0) {$\mathcal S$};
\node[anchor=east] at (0,-.85) {$c$};
\node[anchor=east] at (0,-1.7) {$a$};
\foreach \xx in {2,9}{
 \draw (\xx,0)--(\xx,-.85);
 \node[gate,minimum width=1.2cm] at (\xx,0) {$\cT$};
 \fill (\xx,-.85) circle(.055);}
\node[gate,minimum width=3.4cm,minimum height=2.4cm]
 at (5.5,-.85) {$\Theta $\\[3pt] $[\Theta ,\cT]=0$};
\node[anchor=west,font=\bfseries] at (0,-3.25) {Measurement-assisted replacement};
\draw (0,-4)--(9.05,-4);
\foreach \yy in {-5,-6,-7}{\draw (0,\yy)--(11,\yy);}
\node[anchor=east] at (0,-4) {$\tau:|0\rangle$};
\node[anchor=east] at (0,-5) {$\mathcal S$};
\node[anchor=east] at (0,-6) {$c$};
\node[anchor=east] at (0,-7) {$a$};
\node[gate,minimum width=1.1cm,minimum height=1.65cm]
 at (1.2,-4.5) {$E_\cT$};
\foreach \xx in {2.6,7.9}{
 \draw (\xx,-4)--(\xx,-6);
 \fill (\xx,-4) circle(.055);
 \fill (\xx,-6) circle(.055);}
\node[gate,minimum width=3.4cm,minimum height=2.65cm]
 at (5.25,-6) {same $\Theta $};
\node[gate,minimum width=.85cm] at (9,-4) {$M_X$};
\node[gate,minimum width=1.1cm] at (10.3,-5) {$\cT^\mu$};
\draw[double,->] (9.45,-4)--(10.3,-4)--(10.3,-4.65);
\node[anchor=south] at (9.9,-3.92) {$\mu$};
\end{tikzpicture}
}
\caption{Replacement of a matching pair of controlled involutions.
The middle unitary $\Theta $ acts on the data register $\mathcal S$, control $c$
and ancillary registers $a$, preserves the eigenspaces of $\cT$, and leaves
the work qubit $\tau$ untouched. The extractor $E_\cT$ records the eigenvalue
of $\cT$ in $\tau$. Two CZ gates supply the original controlled phases;
$X$-basis measurement $M_X$ and the correction $\cT^\mu$ erase the record.
}
\label{fig:gqsp-overview-placeholder}
\end{figure}
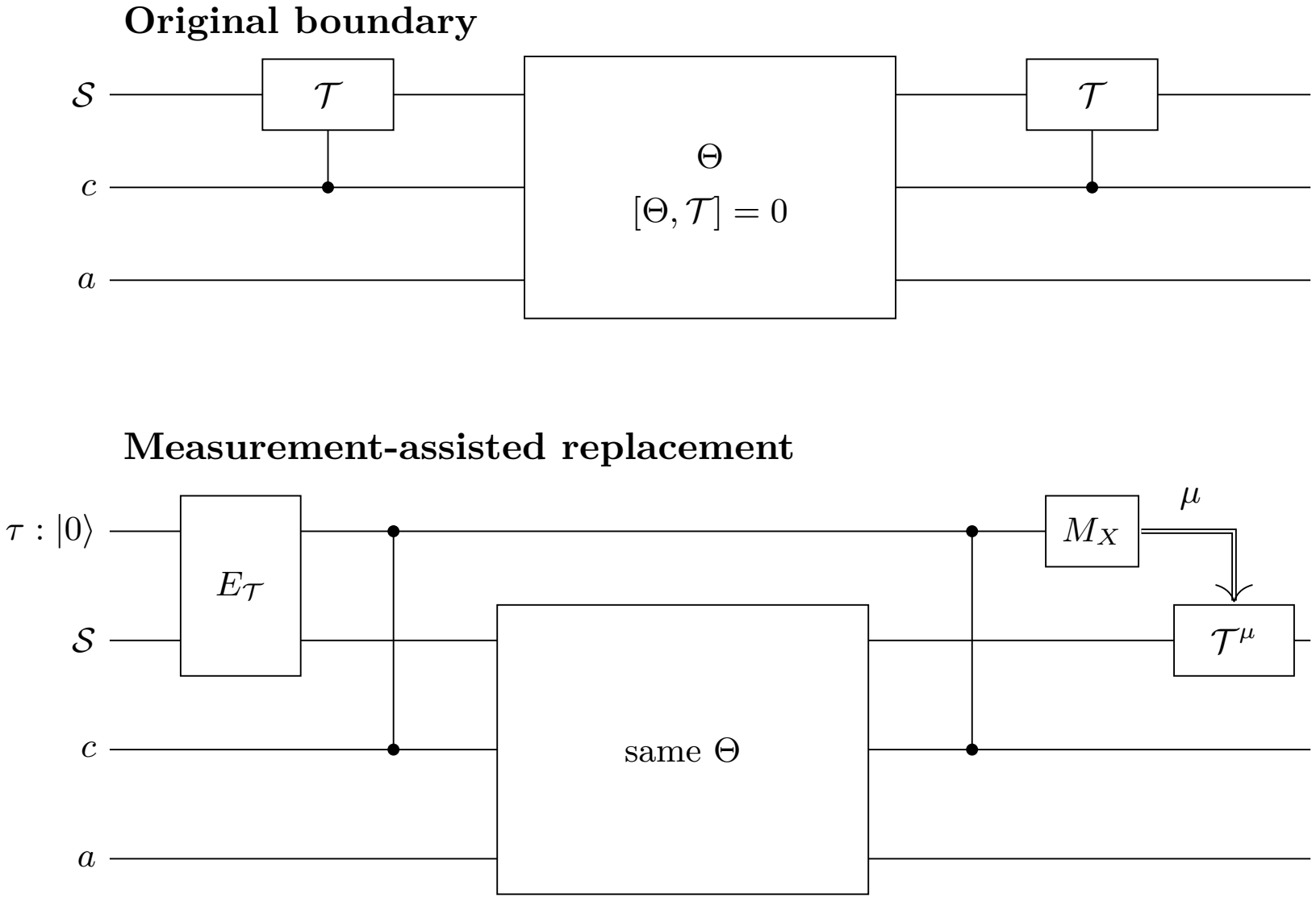

%% file: sections/related.tex
\section{Relation to prior work}\label{sec:related}
Here, we discuss and compare works related to our algorithm and compilation improvements.

\paragraph{Prior simulation of lattice models.}
On the block encoding side, \cite{LinearT} first showed that unary iteration over Pauli terms gives block encodings of lattice Hamiltonians made of hoppings $t_{ij}c_i^\dagger c_j$ and density-density $V_{ij}n_in_j$ interactions with $T$ counts linear in the number of terms. For the Hubbard model, \cite{kan2024resource} compiled it at about $2.5N$ Toffolis per query and a normalization of $4|t|+|U|/4$ per site. \cite{LandahlMorrison2023} gave a stride-two Hubbard selection with $8N$ $T$ gates, equivalent to $2N$ temporary ANDs, the first $2N$ scaling in Toffoli-equivalent costs. On the trotter side, \cite{Apel2026FH} improved on \cite{kan2024resource} and compiled a complete trotterized Fermi--Hubbard energy-estimation algorithm for active-volume architectures and supplied several of the primitive costings we use. To the best of our knowledge, as shown in \cref{sec:hubbard}, our costs on quantum phase estimation (QPE) for Fermi--Hubbard compete or improve on all prior works up to a lattice size of $20 \times 20$.

\paragraph{Routing primitives.} Routing, CSWAP towers and generally the primitives behind moving selected degrees of freedom to fixed positions has many precedents and use beyond the applications in this manuscript that we may not be able to fully cover; this includes SelectSwap networks in QROM and SWAP trees \cite{LowSelectSwap2018}, fermionic selection with swap-up routing \cite{Wan2021SELECT}, and in routed plaquette operators for lattice gauge theory \cite{Draper2026BlockEncoding} or first-quantization-based algorithms where CSWAP towers are used to implement a common action on a fixed workspace \cite{da2025comprehensive}. Our work on CSWAP towers on improved synthillation cost are broadly applicable to these scenarios, and the reuse of the matching CSWAP towers/involutions may also be, assuming two consecutive block encoding calls can be compiled to have mirrored matching involutions at the interface of the two SELECT.

\paragraph{Routing for lattice Hamiltonians: (1) Structured Hamiltonians.}
Summer and Jamet~\cite{SummerJamet2026}\footnote{See the acknowledgments.} write each term of a structured Hamiltonian as $\Pi_j^{-1}P^{(b)}\Pi_j$, a local operator labeled $b$ acting on a fixed target register after a permutation $\Pi_j$ that brings the support $j$ there. Here, $j$ is some abstract notion of ``address''. They color the sites so that no support contains two sites of one color and build one selection tree per color. For one family of supports with a bounded number of colors, their network uses $N+O(1)$ CSWAPs per pass. When the tree controls can be generated with $O(\log N)$ temporary ANDs, routing and unrouting with closed CSWAP pairs costs $8N+O(\log N)$ $T$ gates under their four-$T$ convention, with $O(\log N)$ work qubits. They prove that their count is minimal for pair supports among networks of address-controlled transpositions (same applies to us), and they show that keeping a CSWAP's work bit across the target action (``bridging'') trades $T$ gates for live work qubits. 

We now compare the above to our work. Multi-texture Hamiltonians are a translation-based instance of their systems: $\Pi_j$ is a physical translation and $P^{(b)}$ ranges over the local unitaries of the kernels. Although \cite{SummerJamet2026} studied only Pauli $P^{(b)}$s in their examples, their formalism allows a general local operator in their Eq. (3). Most of our non-overlapping results apply to structured Hamiltonians as they stand, and we state the conditions explicitly.
\begin{itemize}
\item \emph{Routed spectral amplification} (\cref{thm:routed-sos}) needs only that the routers be unitaries. Any permutation network $\Pi_j$, including color-indexed trees, gives a one-route SOS query, so SOSSA applies to structured Hamiltonians whose local operators come with SOS factors.
\item \emph{Reuse of the outermost layer} (\cref{sec:reuse}) applies to every router whose first stage is a matching layer under one or multiple controls, which includes the first and largest commuting layer of selection trees.
\item \emph{Synthillation} (\cref{sec:synthillation}) applies to every tower of CSWAPs that share a control, which is every level of every tree.
\item \emph{Joint uniform preparation} (\cref{sec:usp}) applies whenever the support addresses range over a square or near-square domain on any two axes.
\item The \emph{JW schedule} and the local sign identity (\cref{thm:local-signs,thm:encoded-support}): These are related to the router and its implementation, and help remove the extensive string signs of fermionic transpositions. The routers instantiated in \cite{SummerJamet2026} do not make such coordinated axis-sequential moves, but we can properly deploy the multi-tree/coloring idea as shown in \cref{app:maser}.
\end{itemize}
In \cref{sec:hubbard-hybrid} we combine these ideas for the Hubbard star. Every sub-leading non-Clifford cost becomes $O(\log N)$, while the fermionic Clifford overhead stays $O(\sqrt N)$.

Let us discuss other prior work's router compilation, proposed improvements, and provide some comments on the costings of the router and its applications. ``Bridging'' is proposed to be one way to reduce the Toffoli-equivalent count from $2N$ to $N$. To truly get a net benefit, the tradeoff in both qubit (up to $N$ additional live work qubit) and additional ANDs required for bridging itself need to be suppressed, as concluded in \cite[Sec. IV]{SummerJamet2026}\footnote{Also note: Given classical methods reach and success in lattice Hamiltonian applications, for such applications in EFTQC, one should consider that the EFTQC qubit capacity may be already saturated with the system size, leaving not much room for additional ancillae, especially not extensively many of them.}. The work derives non-Clifford resource estimation. A realistic QRE in most practical architectures would involve a Clifford gate count as well, as Cliffords have a cost too. Unstructured coloring and/or uncoordinated moving of the fermions can cause extensive Jordan--Wigner switch Clifford work, as shown by the authors themselves in their case studies. Such choices become even more important if one wants to be more forward-looking towards fault-tolerant compilation on an architecture, where there is both an opportunity for parallelizing the batches of CSWAP towers and a risk of accruing additional routing cost due to misplacement and unstructured routing of the logical patches made of the hardware physical qubits. 

\paragraph{Routing for lattice Hamiltonians: (2) Patch Hamiltonians and spectral block encoding.}
Liu et al.~\cite{Liu2026PatchRouting}\footnote{See the acknowledgments.} route a patch to a fixed register, act there and route back. Their even/odd selection trees gather columns before selecting rows inside the gathered strip, the same column-then-strip organization for Fermi--Hubbard. In that sense, the axis-sequential idea is also introduced there but we do not see our dynamical switching schedule applied there. Instead, they handle fermions with a \textit{fixed} parity-grouped JW order and interval-parity computations. A central contribution there is the spectral block encoding of the patch either by \textit{direct} diagonalization (which is an instance of an SOS form) or effectively with some overhead by a quantum eigenvalue transformation (QET). The latter is said to be preferred as it avoids the potentially higher cost of a direct diagonalization, especially for larger or denser kernels. 

To compare their findings to us, let us briefly introduce some notations. The effective block encoding normalization for a QPE can be bounded as follows: If $E_{\rm lo}$ and $E_{\rm hi}$ are the sums of the patch lower and higher energy bounds, yielding lower and upper bounds on the true spectrum $[E_{\rm min}, E_{\rm max}]$ of $H$, with the so-called width $E_{\rm hi}-E_{\rm lo}$, then using direct diagonalization of the kernel, one can can achieve an effective normalization $\lamef = \sqrt{(E_{\rm min} -E_{\rm lo})(E_{\rm hi}-E_{\rm min})}$ for QPE. In practice, $E_{\rm min}$ is a classically obtained upper bound for the true value of the ground state energy, which in our notation is $e_{\rm up}$ (see \cref{sec:hubbard-star} for our construction).

As a demonstration, the ideal $2\times2$ Hubbard plaquette has spectral half-width $3.0514$ per site at $t=1$, $U=8$, and an effective normalization $\lamef = 1.714$ per site at the energy density of the half-filled ground state. As shown in \cite{Liu2026PatchRouting}, realizing it through QET costs a headroom that inflates the effective width and thus the effective normalization. With the query count `$N_{\text{QPE}}$' and headrooms `$r_{\rm QET}$' of their Table IX, the effective normalization $\lamef$ can be derived according to their Eq. (100) for an accuracy target of $1\%$ per site: it is approximately $2.30$ per site on a $30\times30$ lattice (QET degree 11), $1.97$ on $60\times60$ (degree 21), $1.87$ on $90\times90$ (degree 35) and $1.83$ on $120\times120$ (degree 39). One could reduce this headroom and achieve closer to optimal effective normalization, but at the cost of a higher degree QET polynomial, which means at the cost of a higher local QET circuit. This trade-off is explicitly pointed out by the authors, and for an optimal trade-off in the case of $2\times 2$ plaquette, the local encoding costs several thousand $T$ gates per query and grows with the degree. In comparison, our five-site star of \cref{sec:hubbard-star} reaches $1.276$ per site with a fixed local circuit of 58 $T$ gates. While this may seem a stark contrast between the two methods, QET may be more useful for systems with kernels that are larger or denser \textit{and} possess a simpler LCU than any SOS. We leave this case-by-case comparison to the future.

\paragraph{Routing for lattice Hamiltonians: (3) Jordan--Wigner scheduling.}
JW scheduling and switches confined to subregions were developed by Aigner et al.~\cite{Aigner2026DynamicJW}, who interleave coordinate-wise routing with adapted encodings.  
They switch between complementary Jordan--Wigner orderings so that different sets of Hubbard hopping terms can be applied locally. For a second-order Trotter step on a two-dimensional qubit grid, they reduce the CNOT count from $O(N^{3/2})$ for standard fermionic swap networks to $O(N)$ while retaining $O(\sqrt{N})$ depth, and give explicit circuits for square, Lieb, and kagome lattices. We use their insight that the Jordan--Wigner ordering can follow the interactions being applied, adapting the ordering to the successively gathered regions of our coherently addressed block encoding. In another relevant study, Constantinides et al.\ study low-depth fermionic routing without ancillas~\cite{Constantinides2025}.

For fermionic multi-texture Hamiltonians, we derive which exchange signs survive conjugation of an arbitrary even kernel in a fixed reference box and implement them through a parity-controlled gauge around the local SELECT. None of the recent works reviewed above combines this reduction with an \textit{explicit} circuit, especially one down to the local gauge, and a subextensive bound on the additional Jordan--Wigner Clifford cost. This explicit and general construction for all fermionic multi-texture Hamiltonian was facilitated by carefully going through the algebra and equations of fermionic translations in the previous sections, methodically tracking the signs, separating them clearly from ordinary permutations, and then compiling them at subextensive cost.

\paragraph{Sums of squares and spectral amplification.}
Spectral amplification for low-energy simulation with optimal time dependence was introduced by \cite{ZlokapaSomma2024LowEnergy}. Combining that with rectangular square-root encodings, this was applied to electronic structure Hamiltonians by Low et al.~\cite{Low2025SpectrumAmplification} and expanded by King et al.~\cite{King2025SOSSA}. \cite{Rubin2026Certificates} construct weighted fermionic SOS certificates and relate them to reduced-density-matrix duality, and show a first study of SOSSA on Fermi--Hubbard models. Hastings~\cite{Hastings2022SOS,Hastings2023SOS,Hastings2024SOS,Hastings2026SOS} showed how perturbative sum-of-squares constructions with linear and cubic fermionic operators tighten lower bounds. Our contribution is to add the routed, one-sided encoding of translated sums of squares with fermionic parity records, and show one practical application. Our Fermi--Hubbard application still does not use the full power of SOS and flexibility on the choice of ansatz which cost is only paid once per query. Preliminary results using higher-degree monomials SOS ansatz show indeed a lower effective normalization than the star construction. However, the cost of a higher active volume for the local encoding makes the star construction the winner for a system size within an EFTQC regime, which is why we are only presenting this construction in this work. 

The work in \cite{Low2025SpectrumAmplification} on molecular Hamiltonians applies to QPE, but it is unknown whether the approximate SOS representation of the Hamiltonian can be used for low energy dynamics, as that requires a careful numerics/analysis beyond just the ground state space. Our framework here uses an exact SOS representation of the kernel, and thus of the Hamiltonian; which means we can leverage it for other low energy dynamics task such as spectroscopy\footnote{The QET option presented by \cite{Liu2026PatchRouting} can also be used, as the spectral amplification theory does not necessarily need an SOS to work \cite[Theorem 1.1]{ZlokapaSomma2024LowEnergy}.}. It is however an interesting and challenging numerical direction for future works, at least for ground state energy estimation, to see if one can relax the exactness requirement of the SOS and obtain more performant SOS for our systems of interest.

\paragraph{Magic-state factories.}
Campbell and Howard~\cite[Sec.~IV.C]{campbell2017unified} gave a synthillation protocol for $b$ CCZ gates sharing one control, using $4b+4$ noisy $T$ states. Steinberg et al.~\cite[Eq.~(33) and Sec.~IV]{steinberg2026tailored} construct the same resource for $b\leq 5$ by joining quantum codes and benchmark its use in surface-code arithmetic circuits. Jacinto et al.~\cite{Jacinto2026Compact} choose check and output representatives to reduce the number of simultaneously active qubits. In  \cref{app:synthillation}, we minimize the total Pauli-rotation weight over check bases and representatives of fixed output cosets, then lay out the four-gate factory and its joint injection in the active-volume architecture of Litinski and Nickerson~\cite{litinski2022active}. Together they cost 140 blocks, compared with 188 for four independently prepared and injected Toffolis. We use these batch costs to compile the shared-control Toffolis in each routing tower.

%% file: sections/examples.tex
\section{Applications}\label{sec:examples}

We now apply the algorithm to three models: the square-lattice $J_1$--$J_2$ Heisenberg model, an extended Kitaev--Heisenberg model on the honeycomb lattice, and the repulsive square-lattice Fermi--Hubbard model. The two spin models show how a fixed local circuit absorbs the complexity of the interactions while the router stays the same; the Fermi--Hubbard model goes all the way to spectral amplification and complete resource estimates. Throughout, we assume periodic boundary conditions unless stated otherwise, and detailed constructions and counts are in \cref{app:spin,app:hubbard,app:resources}.

\subsection{The square-lattice \texorpdfstring{$J_1$--$J_2$}{J1-J2} Heisenberg model}\label{sec:j1j2}

We consider the spin-$\tfrac12$ Heisenberg model on a square lattice, with nearest and next nearest neighbor spin interactions, given as 
\begin{equation}
H_{J_1\text{--}J_2}
=
J_1 \sum_{\langle i,j\rangle}
\mathbf{S}_i \cdot \mathbf{S}_j
+
J_2 \sum_{\langle\!\langle i,j\rangle\!\rangle}
\mathbf{S}_i \cdot \mathbf{S}_j .
\end{equation} 
With antiferromagnetic couplings at the $J_2=J_1/2$ highly frustrated point is thought to host a quantum spin liquid or a valence bond solid phase \cite{bartschi2024potential}. 
The model has one spin $\tfrac12$ per site of an $L\times L$ lattice, $N=L^2$, with exchange $J_1\mathbf S_i\cdot\mathbf S_j$ on nearest-neighbor bonds and $J_2\mathbf S_i\cdot\mathbf S_j$ on the diagonals of every plaquette. Since $\mathbf S_i\cdot\mathbf S_j=\tfrac12\SWAP_{ij}-\tfrac14$, the whole model is a single texture on the $2\times2$ box with sites $00,10,01,11$:
\begin{equation}\label{eq:j1j2-kernel}
 K_0=\frac{J_1}2\bigl(\SWAP_{00,10}+\SWAP_{00,01}\bigr)+\frac{J_2}2\bigl(\SWAP_{00,11}+\SWAP_{10,01}\bigr),
\end{equation}
and $\sum_{\bm R}T_{\bm R}K_0T_{\bm R}^\dagger=H+V(J_1+J_2)/2$.
The four SWAPs are the four terms of the kernel, labeled $E,N,D_+,D_-$. A query prepares the uniform address state together with the term state
\begin{equation}
 \frac{\sqrt{|J_1|}\,(\ket E+\ket N)+\sqrt{|J_2|}\,(\ket{D_+}+\ket{D_-})}{\sqrt{2(|J_1|+|J_2|)}},
\end{equation}
gathers the addressed plaquette onto the reference box, applies the selected SWAP with its sign, and scatters back (\cref{fig:j1j2-circuit}). The normalization is $\lambda=V(|J_1|+|J_2|)$, the router is ASER with $\rho=(2,2)$ and \cref{fig:aser-growth} shows its active region. By \cref{thm:aser-count}, a query uses
\begin{equation}\label{eq:cswap-count-j1j2}
 2(L+2)\bigl(L+\lceil\log_2L\rceil-2+[L \neq 2^q]\bigr)=2N+O(\sqrt N\log N)
\end{equation}
CSWAPs, with $[L \neq 2^q]=1$ if $L$ is not a power of two and $0$ otherwise. The local selection of one of four SWAPs is a fixed Clifford+$T$ circuit. The only rotation synthesis in this circuit are due to PREP.

While we mentioned that periodic boundaries are the main focus, let us make a remark on the open boundaries case, also detailed in \cref{app:j1j2}. This can be handled in two ways. A \emph{direct} preparation loads only valid address--term pairs, on the near-square domains $L\times(L-1)$ for edges and $(L-1)\times(L-1)$ for diagonals, using the joint preparation of \cref{sec:usp}. A \emph{padded} preparation keeps the periodic square and adds one qubit in $\ket+$; the selection multiplies invalid wrap-around branches by $(-1)$ on that qubit, so they cancel in the projected block. Padding has a slightly larger normalization and a simpler preparation; in our estimates not shown here, the two cost about the same, with padding slightly ahead. All compilation improvements in \cref{sec:improvements} apply to both cases.

\input{figures/fig_j1j2_circuit.tex}

\subsection{An extended honeycomb Kitaev-Heisenberg \texorpdfstring{$J$--$K$--$\Gamma$--$\Gamma'$}{J-K-Gamma-Gamma'} model}\label{sec:honeycomb}

\begin{figure}[t]
\centering
\includegraphics[width=\linewidth]{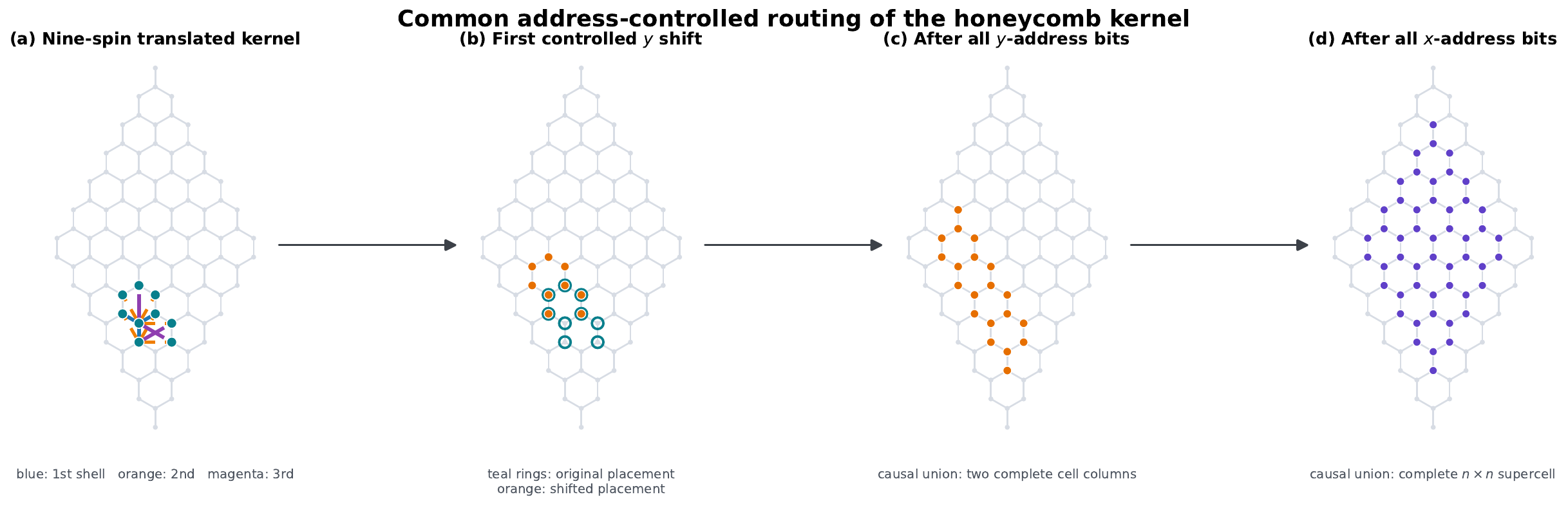}
\caption{The honeycomb model as a single texture. (a) The nine-spin kernel; bonds of the first, second and third shells are shown in blue, orange and magenta. (b) The first controlled shift along $y$; teal rings mark the original placement, orange the shifted one. (c) After all $y$ address bits the active region is two complete columns of unit cells. (d) After the $x$ bits it covers the supercell.}
\label{fig:honeycomb}
\end{figure}

Our second example is a Kitaev-material model on the honeycomb lattice, given by
\begin{equation}
\begin{aligned}
H_{\mathrm{KH}}
={}&
\sum_{m=1}^{3}
\sum_{\gamma\in\{x,y,z\}}
\sum_{\langle i,j\rangle_{\gamma,m}}
\left[
J_m\,\mathbf{S}_i\cdot\mathbf{S}_j
+
K_m\,S_i^\gamma S_j^\gamma
\right]
\\
&+
\sum_{\gamma\in\{x,y,z\}}
\sum_{\langle i,j\rangle_{\gamma,1}}
\Bigl[
\Gamma_1
\left(
S_i^\alpha S_j^\beta
+
S_i^\beta S_j^\alpha
\right)
\\
&\hspace{7em}
+
\Gamma_1'
\left(
S_i^\gamma(S_j^\alpha+S_j^\beta)
+
(S_i^\alpha+S_i^\beta)S_j^\gamma
\right)
\Bigr]
\\
&+
\sqrt{2}\,\eta_b
\sum_i \left(S_i^x-S_i^y\right).
\end{aligned}
\end{equation}
It is built from two-site unit cells $A_{uv},B_{uv}$ of an $n\times n$ supercell, $N=2n^2$. It has Heisenberg and Kitaev couplings $J_m,K_m$ on three neighbor shells $m=1,2,3$, symmetric off-diagonal couplings $\Gamma_1,\Gamma_1'$ on the first $m=1$ shell, and a magnetic field in the honeycomb plane. Each bond carries a direction label $\gamma\in\{x,y,z\}$; with $(\gamma,\alpha,\beta)$ a cyclic permutation of $(x,y,z)$. For illustration, a first-shell bond carries
\begin{equation}
 J_1\mathbf S_i\cdot\mathbf S_l+K_1S_i^\gamma S_l^\gamma+\Gamma_1(S_i^\alpha S_l^\beta+S_i^\beta S_l^\alpha)+\Gamma'_1\bigl[S_i^\gamma(S_l^\alpha+S_l^\beta)+(S_i^\alpha+S_i^\beta)S_l^\gamma\bigr].
\end{equation}
The union of the bonds anchored at one cell, together with the two magnetic field sites of that cell \cite[Sec. 2.2.2., Eq. (11)]{bartschi2024potential}, is a nine-spin kernel (\cref{fig:honeycomb}a), so the model is again a single texture. After replacing Heisenberg terms by SWAPs and each sum $\sigma^\alpha+\sigma^\beta$ by $\sqrt2\,\mathsf d^+_{\alpha\beta}$, with the single-spin unitary $\mathsf d^+_{\alpha\beta}=(\sigma^\alpha+\sigma^\beta)/\sqrt2$, the kernel is a signed sum of 32 local unitaries with exact Clifford+T implementation in eight coefficient classes determined by $J_m,K_m, \Gamma_1,\Gamma_1',\eta_b$ where $J_2 = 0$ \cite[Supp. Tab. II]{laurell2020dynamical} and $\eta_b$ derived from the coefficients of the magnetic field. The local preparation does not have to enumerate them one by one. A three-qubit type register loads the eight magnitudes, and a uniform two-qubit slot register together with one qubit in $\ket+$ distributes each type over its multiplicity of two, three or six records (see \cref{app:honeycomb} and \cref{tab:honeycomb-records}).

The router is ASER on the lattice of unit cells with $W=2$ (\cref{fig:honeycomb}b--d). It uses $N+O(n\log n)$ controlled exchanges per pass, independently of the 32 local terms. Open boundaries are handled as the previous case, and our estimates, not shown here, suggest the padded construction is the simpler and cheaper one.

\subsection{The square lattice Fermi--Hubbard model}\label{sec:hubbard}

We consider the square-lattice Hubbard model at half filling,
\begin{equation}
 H=-t\sum_{\langle i,j\rangle,\sigma}\bigl(c_{i\sigma}^\dagger c_{j\sigma}+\mathrm{h.c.}\bigr)+U\sum_{i}n_{i\uparrow}n_{i\downarrow},
\end{equation}
with $t=1$, $U=8$, $V=L^2$ sites and $N=2V$ qubits, and target an energy precision of $0.0051\,V$ as in \cite{campbell2022early,kan2024resource,Apel2026FH}.At half filling, particle--hole symmetry makes auxiliary-field quantum Monte Carlo (AFQMC) free of the fermion sign problem for this nearest-neighbor square-lattice model. For $U/t=8$, we use the AFQMC estimate of $-0.5247(2)t$ for the ground-state energy per site in the thermodynamic limit~\cite{leblanc2015solutions}. See Appendix~\ref{app:halffillbound} for further discussion on the choice.

We develop the construction in three steps. Each step keeps the previous one's router and changes one ingredient.

\subsubsection{Block encoding on plaquettes}\label{sec:hubbard-direct}

The plaquette texture of \cref{ex:plaquette} has interaction written as $\tfrac U4Z_{i\uparrow}Z_{i\downarrow}$ plus terms proportional to the particle number. The kernel on the $2\times2$ box anchored at address $(0,0)$ is
\begin{equation}
 K_0=-\frac t2\sum_\sigma\sum_{\langle i,j\rangle\in\partial\square}\bigl(c_{i\sigma}^\dagger c_{j\sigma}+\mathrm{h.c.}\bigr)+\frac U{16}\sum_{i\in\square}Z_{i\uparrow}Z_{i\downarrow},
\end{equation}
and its translates add up to $H-\tfrac U2\widehat N_f+\tfrac U4V$ where recall $\widehat N_f$ is the particle number operator. For each spin, the plaquette's hopping matrix has single-particle energies $-t,0,0,t$, and two two-mode fermionic Fourier transforms on its diagonal pairs, followed by one CNOT, turn it into two Pauli terms of magnitude $|t|/2$ (\cref{app:aser-plaquette}). The kernel's normalization is therefore $2|t|+|U|/4$, and the total is $\lambda=(2|t|+|U|/4)V=4V$, compared with $(4|t|+|U|/4)V=6V$ for the Pauli expansion \cite{kan2024resource}. ASER routes the plaquette with $W=2$ and $\rho=(2,2)$, exactly as in \cref{fig:aser-growth}, with twice the CSWAP count of \cref{eq:cswap-count-j1j2} (since $W=2$). The strip Jordan--Wigner switch $C_1$ takes the spin-slowest column-major frame $j_x(\sigma,x,y) = \sigma L^2 + xL + y$ to the spin-slowest rung-major frame $j_y(\sigma, x, y) = \sigma L^2 + 2y + x$. This and its inverse, and the strip-parity operator $\mathcal{C}_{\text{par}}$ computing $p_{\Sigma_1}$ use  $O(L)$ CNOTs and CZs per query. One last JW switch, to the local order $(r_0,r_2,r_1,r_3)$ in which both diagonal pairs are adjacent, and its inverse are needed (\cref{fig:plaquette-circuit}). The gauge $\mathcal G_{\bm R}$ needs one flag per axis and the parities of the two-column strip, one per spin. With reuse of the outermost layer, synthillation and merging of the CNOT layers of consecutive towers, this is the ``ASER $2\times2$'' block encoding to which we compare below (\cref{app:aser-plaquette} has more details).

\subsubsection{Spectral amplification with a five-site star}\label{sec:hubbard-star}

For SOSSA, we need a kernel $K_\star$ that is a sum of squares with an inexpensive local encoding, ideally an SOS that achieves a small spectral range and an inexpensive exact rectangular factor $O_\star^\dagger O_\star= K_\star - \lambda_{\min, \star}$. The star $K_\star$ of \cref{ex:star} is such a kernel, with hopping $-t/2=-1/2$ and onsite $U=8$. Here we give a high-level description of the local encoding and what gains we can expect. The details can be found in \cref{app:star}.

Locally, we assume a spin-major order given by $(\uparrow,\downarrow) \times (\rm{C,N,E,S,W})$ where the letters denote the center and the neighbor sites depending on their direction. Modes 0 and 5 are the two spins of the center, and modes 1 and 6 those of the north site. Only the symmetric combination $b_\sigma=\tfrac12(c_{\rm N\sigma}+c_{\rm E\sigma}+c_{\rm S\sigma}+c_{\rm W\sigma})$ of the four neighbors couples to the center. A rotation $\mathcal V_\star$ of the neighbor modes, three Givens rotations per spin, maps $c_{\rm N\sigma}$ to $b_\sigma$. In the rotated basis,
\begin{equation}\label{eq:star-rotated}
 \mathcal V_\star^\dagger K_\star\mathcal V_\star=2I+2Z_\star-H^{\rm kin}_\star,\qquad Z_\star=Z_0Z_5,\quad H^{\rm kin}_\star=\tfrac12\bigl(X_0X_1+Y_0Y_1+X_5X_6+Y_5Y_6\bigr),
\end{equation}
where modes $0,5$ are the center and $1,6$ the rotated neighbor, for the two spins, in a JW frame with spin the slowest-moving variable. Note $Z_\star^2=I$, $\{Z_\star,H^{\rm kin}_\star\}=0$ and $\norm{H^{\rm kin}_\star}=2$, and the spectrum of $K_\star$ lies in $[\lambda_{\min, \star},\lambda_{\max,\star}]=[2-2\sqrt2,\,2+2\sqrt2]$, with both endpoints attained. The translated star sum equals $H-4(\widehat N_f-V)$, which is $H$ on the half-filled sector, so the SOS bound is $E_{\rm SOS}=\lambda_{\min, \star} V$ and the normalization is $s=(\lambda_{\max,\star}-\lambda_{\min, \star})V=4\sqrt2\,V$. 
At the upper end of the energy window $[E_{\rm SOS},\ e_{\rm up}V]$, which we take as the AFQMC estimation plus one sigma $e_{\rm up}=-0.5247+0.0002=-0.5245$ per site~\cite{HubbardBenchmarkData}\footnote{More precisely, see \href{https://github.com/CQMP/HubbardBenchmarks_Data/blob/master/t1_tprime0/t1_tprime0_U8_n1_T0/E_AFQMC}{AFQMC data}. We take the number at the thermodynamical limit as we QRE large sizes. In the same dataset, the AFQMC result at $10\times 10$ and $18\times 18$ is only 0.0003 and 0.0001 per site away from the thermodynamical limit result.}, has $E_{\rm gap} = e_{\rm up}V - E_{\rm SOS} = (e_{\rm up} - \lambda_{\min, \star})V$ and \cref{eq:lambda-eff} gives
\begin{align}\label{eq:star-lambda}
  \frac{\lamef}{V}=\frac{\sqrt{E_{\rm gap}(s-E_{\rm gap})}}{V}=\sqrt{(e_{\rm up}-\lambda_{\min, \star})(\lambda_{\max,\star}-e_{\rm up})}\approx1.2755 .
\end{align}
The rectangular factor is explicit: With two label qubits, there is a short Clifford+$T$ circuit $U_\star$, built from $\mathcal V_\star$, and other simple primitives such that the label-zero block of $U_\star^\dagger Z_\star U_\star$ equals $(K_\star-2)/(2\sqrt2)$. The local SOS factor is then $O_\star=\sqrt{4\sqrt2}\,\tfrac12(I+Z_\star)U_\star\ket{00}_{\rm lab}$, with $O_\star = \sum_{\mathsf l_\sigma,\mathsf l_\beta} \ket{\mathsf l_\sigma,\mathsf l_\beta} \otimes O_{\mathsf l_\sigma \mathsf l_\beta}$ and $O_\star^\dagger O_\star=K_\star-\lambda_{\min, \star}$ (\cref{fig:star-circuit}). 
Its controlled version uses 58 $T$ gates on ten modes and two labels, with no scratch qubits.

\Cref{tab:hubbard-lambda} puts this value in context. Larger kernels suggest smaller normalizations: Numerics show a non-uniform $3\times3$ kernel may reach $0.896$ per site (\cref{app:sos}). But exact square roots of such kernels are dense operators on up to eighteen modes, likely with far more expensive local circuits. Perhaps the QET approach of \cite{Liu2026PatchRouting} could reduce this cost, but either way the star is a practical point on this trade-off. Its normalization is $26\%$ below that of the ideal $2\times2$ plaquette, $4.7$ times below the Pauli expansion, only 1.42 times that of a $3\times3$ kernel whose exact square root is a dense operator on eighteen modes, and its square root costs less than a hundred $T$ gates.

\begin{table}[t]
\centering\small
\begin{tabular}{lcc}
\toprule
Encoding & normalization per site & local circuit\\
\midrule
Pauli LCU (unary iteration SELECT)~\cite{LinearT,kan2024resource} & $6$ & --\\
$2\times2$ plaquette (\cref{sec:hubbard-direct}) & $4$ & cheap fermionic Fourier transform\\
$2\times2$ plaquette, QET~\cite{Liu2026PatchRouting} & $2.30$--$1.83$ & degree 11--39, $>4000$ $T$\\
$2\times2$ plaquette, spectral SOS & $1.714$ & dense on 8 modes\\
Five-site star, exact SOS (\cref{sec:hubbard-star}) & $1.276$ & 58 $T$\\
\bottomrule
\end{tabular}
\caption{Effective normalizations for the half-filled Hubbard model at $t=1$, $U=8$. Non-SOS encodings use their LCU normalization; spectral amplification uses $\lamef$ of \cref{eq:lambda-eff} at the energy density $e_{\rm up}=-0.5245$. 
The QET range corresponds to lattices from $30\times30$ to $120\times120$, whose optimal polynomial degrees grow with size. The T gate count of the QET was estimated using \cite[Eq. (F11)]{Liu2026PatchRouting} for $d_\star$ equal to the QET degree 11.
}
\label{tab:hubbard-lambda}
\end{table}

\begin{figure}[ht]
\centering
\resizebox{\linewidth}{!}{\input{figures/fig_star_local_circuit.tex}}
\caption{
The star kernel and its controlled reflected SOSSA query $U_\star^\dagger(2\Pi_{\rm out}-I)U_\star$ (\cref{eq:sos-reflected}). This is the circuit of \cite[Fig.~1]{Low2025SpectrumAmplification}: the middle part of that figure, with its block $T_2$ expanded as on its right; their notation is given below the circuit. The ten star modes are the center modes $0,5$, the neighbor modes $1,6$ in the north mapped to $b_\sigma$ by $\mathcal V_\star$, and the remaining neighbor combinations $2$--$4$ and $7$--$9$; $\mathcal V_\star$ acts on the eight neighbor modes only. The labels $\mathsf l_\sigma,\mathsf l_\beta$ are the row labels $\alpha$ of the local SOS factor $O_\star$ and refer to the spin and XX/YY branches. The Hadamards prepare them, and $\mathcal V_\star^\dagger$, the label-controlled exchange $(U^{\rm lab}_\star)^\dagger$ and the $\pi/8$ rotation $R_\star$ complete $U_\star$, which block-encodes $O_\star/\sqrt{4\sqrt2}$. Its successful outputs are those with even parity of the two center modes, $\Pi_{\rm out}=\tfrac12(I+Z_\star)$, so the reflection between $U_\star$ and $U_\star^\dagger$ is the parity $Z_\star=Z_0Z_5$ itself, with no flag qubit. The label-zero block of the circuit is $(K_\star-2)/(2\sqrt2)=2(K_\star-\lambda_{\min,\star})/(4\sqrt2)-I$. Controlling only $Z_\star$ controls the whole query, routing included, since $U^\dagger U=I$ when the control is off. Phase estimation needs this for its first walk only, in the circuit of \cite[Fig.~2]{LinearT}: the other walks are uncontrolled, and the phase register controls their reflections about $\ket{00}$ on the row labels and the address register (\cref{app:resources}). The walks of the low-energy dynamics of \cite{ZlokapaSomma2024LowEnergy} need the control as well. The circuit has 58 $T$ gates with or without it.
}
\label{fig:star-circuit}
\end{figure}

\subsubsection{A hybrid router with logarithmic overhead}\label{sec:hubbard-hybrid}
Next, we describe the hybrid router, with details in \cref{app:hybrid}. The router presentation here is a hybrid of ASER and a multi-tree selection. A fully multi-tree general router (MASER) with lower cost is developed in \cref{app:maser}, and we prefer this hybridization only in this case for the ease of illustration; what we pay in cost is not much, and we still get state-of-the-art results.

\begin{figure}[t]
\centering
\includegraphics[width=\linewidth]{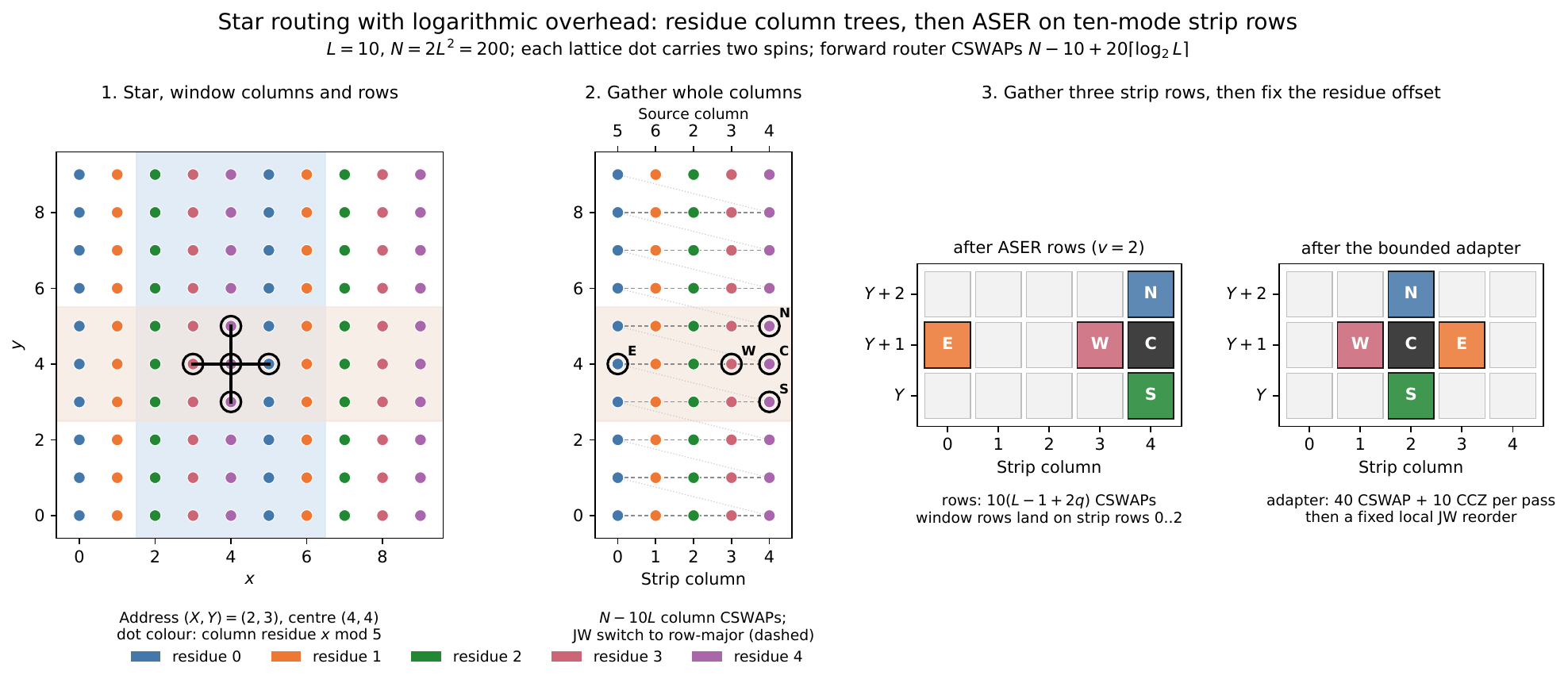}
\caption{The hybrid router at $L=10$ and window corner $(x_0,y_0)=(2,3)$. (1) The star (center $(4,4)$) and its five window columns. (2) Residue-class trees gather whole columns into a five-column strip, each column keeping its residue modulo five; a JW switch then makes the strip row-major. (3) ASER moves the three window rows to the first strip rows; the star appears at an offset fixed by $x_0\bmod5$, which a bounded adapter removes.}
\label{fig:hybrid}
\end{figure}

The star's reference box is $3\times3$. ASER with $\rho=(3,3)$ routes it with $2N+O(\sqrt N\log N)$ Toffolis per query: each stage of the last axis needs two extra exchanges of whole columns beyond the $L-1$ CSWAPs of a selection tree on $L$ sites. This sub-leading term is small, but it adds of order $L\log L$ CSWAPs, a power of $N$. To remove this, we borrow the coloring idea of \cite{SummerJamet2026} for the extensive stage only (\cref{fig:hybrid}), while preserving the axis-sequential nature of the router.

Label each star by the corner $(x_0,y_0)$ of a $5\times3$ window around it, with the center at $(x_0+2,y_0+1)$, so that the window covers columns $x_0,\ldots,x_0+4$ and rows $y_0,y_0+1,y_0+2$, and let $L$ be a multiple of ten (see footnote and \cref{app:star,app:maser} on this condition)\footnote{As implicitly noted in \cite{SummerJamet2026}, most choices of minimal coloring that satisfy the ``clique'' assumption in that work lead to divisibility assumptions on the system size, unless one selects more colors than the size of the kernel (see \cref{remark:smallercoloringpaletteforstar} for more on this). This solution however is not trivially compatible with the axis-sequential nature of the router that we want to preserve for various reasons. The MASER construction in \cref{app:maser} discusses and resolves this by using the minimum number of coordinate groups and no divisibility assumption.}. Five consecutive columns have five different residues modulo five. The route has five stages:
\begin{enumerate}[label=(\roman*)]
\item \emph{Columns.} Five residue-class selection trees, one per residue, bring the window's columns to columns $0,\ldots,4$, keeping their residues. They move whole columns and use $N-10L$ CSWAPs, the only extensive cost.
\item \emph{Strip switch.} A JW switch makes the five-column strip row-major. It costs $O(L)$ Clifford gates and copies the strip parity.
\item \emph{Rows.} ASER with $\rho=3$ moves the window's three rows to the first three strip rows, exchanging ten-mode row packets. It uses $10(L-1+2\lceil\log_2L\rceil)$ CSWAPs and needs no fermionic phase gadgets. Notice the total of CSWAPs is now $N+O(\log(N))$.
\item \emph{Adapter.} The star now sits in the $5\times3$ window at a horizontal offset given by $v=x_0\bmod5$. The \emph{adapter} is a bounded permutation of the gathered region, controlled by a few address bits, that moves every site of the kernel to its fixed position in the local circuit, with the fermionic sign of that permutation. Here, an adapter controlled by $v$ moves it to fixed cells with a fixed number of CSWAPs and CCZs.
\item \emph{Reorder and local encoding.} A \emph{local reorder} is a fixed JW switch on the gathered region into the order that the local circuit uses. A fixed Clifford JW reorder makes the ten star modes the first ten in the order used by $U_\star$.
\end{enumerate}
Like in full ASER, the column, row and seam signs combine into a $Z$ gauge on the five star sites, computed from the address and the strip parity. All column, adapter and gauge controls come from one address-based computation of $O(\log L)$ temporary ANDs (division by five, an increment, and comparisons). Finally, the row controls are the address bits themselves, since we have diagonalized the kernel for the SOS. 

Ultimately, there is a short formula that upper bounds the costs, though we QRE with more precise costings (\cref{prop:hybrid-count}):

\begin{proposition}\label{prop:hybrid-count-simplified}
One walk of the star SOSSA with the hybrid router uses at most
\begin{equation}\label{eq:hybrid-count-simplified}
2N+61\lceil\log_2L\rceil+69
\end{equation}
Toffoli-class operations (CSWAPs, CCZs and temporary ANDs). In addition, it has 58 $T$ gates for the local encoding, and four synthesized rotations for PREP. With reuse of the outermost column layer, a sequence of $Q$ walks uses $(\tfrac32+\tfrac1{2Q})N+O(\log N)$ routing Toffolis per walk.
\end{proposition}
The upper bound above, multiplied by the query counts, can be checked against the more precise Toffoli counts in \cref{tab:full}.

\subsubsection{Resource estimates}\label{sec:hubbard-qre}

We now estimate the cost of one phase-estimation run for the three Hubbard block encodings: the active-volume compilation of Kan and Symons~\cite{kan2024resource} which is an improvement over \cite{LinearT}, our ASER $2\times2$ encoding, and star SOSSA with the hybrid router. All three target the same extensive precision, $\varepsilon_{\rm QPE} \le 0.0051V$, for a ground state with energy density estimated to be at most $e_{\rm up}=-0.5245$. Following common practice, we allow phase estimation with a number of queries that is not a power of two: $Q=\lceil\pi \lambda/(2\varepsilon_{\rm QPE})\rceil$, and we proxy-price the non-power of two quantum Fourier transform as that of an $m=\lceil\log_2Q\rceil$-qubit register. The same convention is used for all three methods. The precision budget is split between phase resolution and the synthesis errors of rotations, and for every method we choose the split that minimizes the active volume over a grid of values (\cref{app:resources}). As in the resource estimates we compare with, this is the cost of one phase-estimation run that returns an eigenphase in the energy window, with the query count of an optimally windowed estimator and the phase and synthesis errors combined in quadrature, for all methods alike; the overlap of the initial state, repetitions and confidence levels are not included
. The star walk includes reuse of the outermost column layer at every interior query boundary and synthillation of all eligible towers. The ASER $2\times2$ encoding includes the same improvements.

\begin{figure}[t]
\centering
\includegraphics[width=\linewidth]{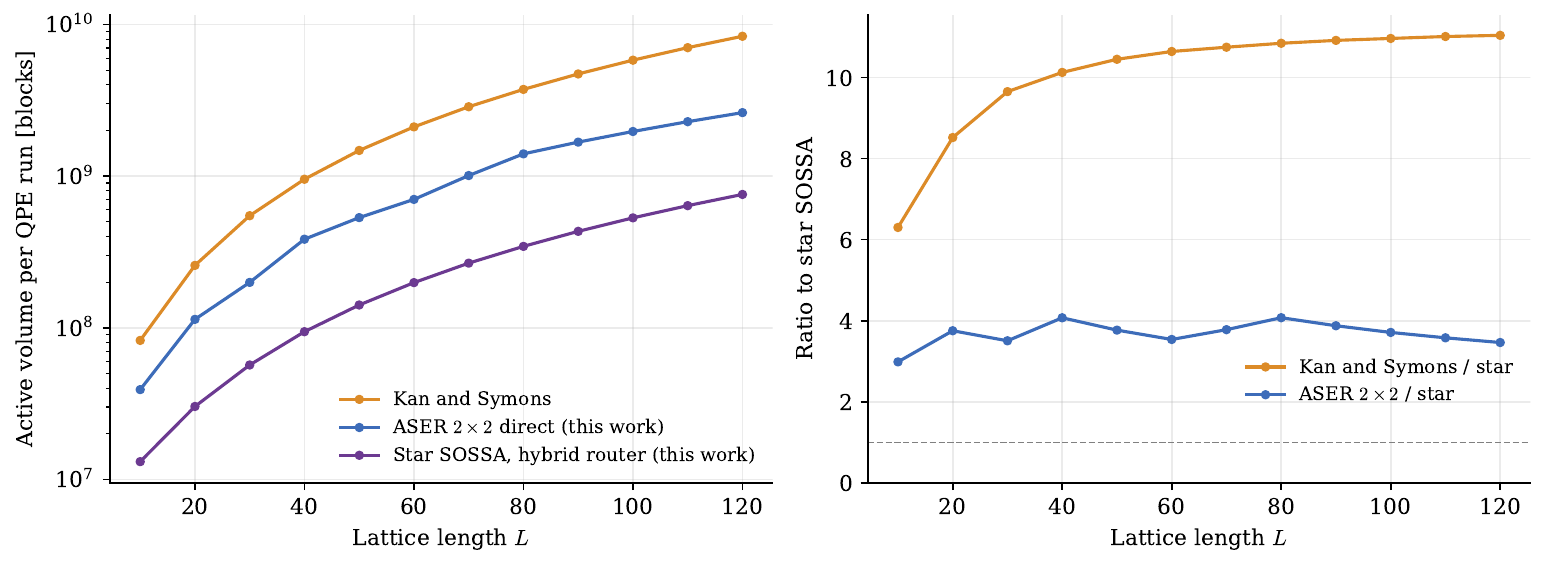}
\caption{Active volume of one phase-estimation run (left) and its ratio to star SOSSA (right). All methods use the same query convention and optimize the same error split.}
\label{fig:fh-av}
\end{figure}

\begin{figure}[t]
\centering
\includegraphics[width=\linewidth]{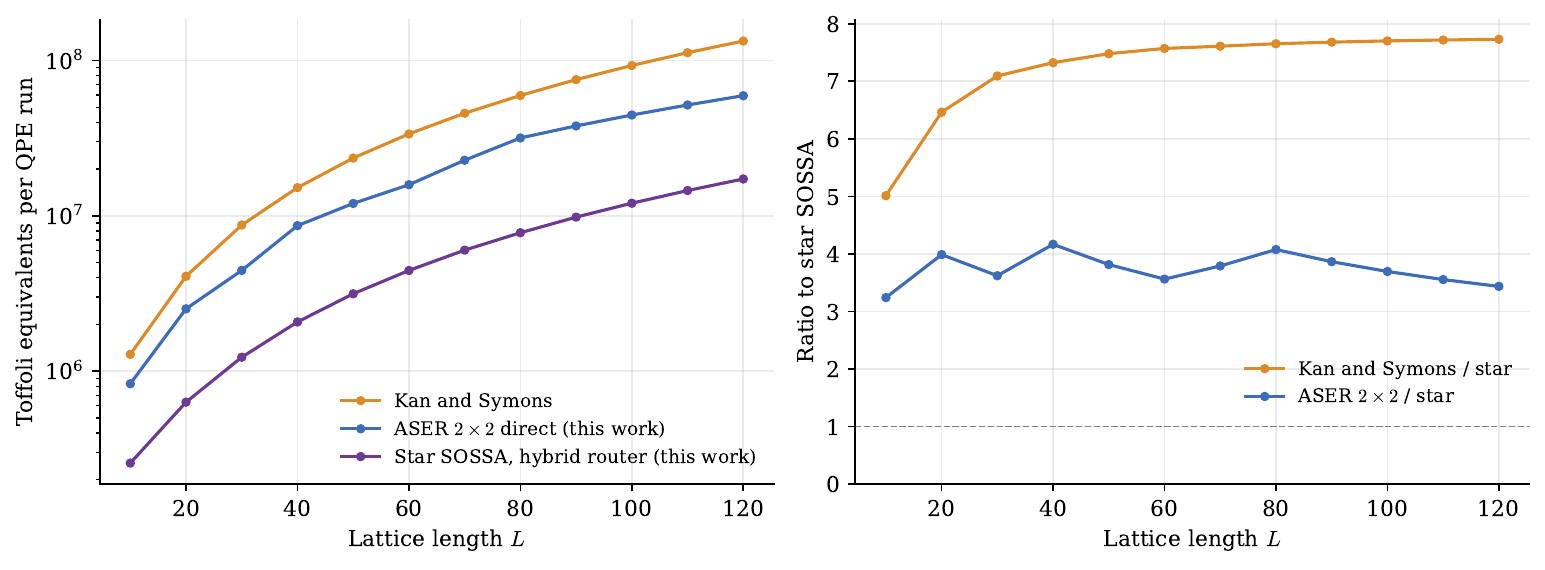}
\caption{Toffoli-equivalent count of one phase-estimation run (left) and its ratio to star SOSSA (right). Toffolis, CCZs, CSWAPs and temporary ANDs count one each, $T$ gates one half (following \cite{kan2024resource}), and synthesized rotations half of their mean $T$ count. We provide comparisons to the recent \cite[Table~IX]{Liu2026PatchRouting} in \cref{tab:liu} at their own precision. Note that the comparison to Kan--Symons Toffoli count is not quite apples-to-apples; Toffolis from that algorithm are of a higher cost than the Toffolis in the rest of the algorithms here, as they cannot be synthillated similarly.}
\label{fig:fh-toffoli}
\end{figure}

\Cref{tab:hubbard-qre} and \cref{fig:fh-av,fig:fh-toffoli} summarize the results and \cref{tab:full,tab:qubits,tab:liu} offer more data and comparison to \cite{Liu2026PatchRouting}. Star SOSSA needs $Q=395$ walks at every size from $L=20$ on ($396$ at $L=10$), compared with $1233$--$1238$ queries for the plaquette encoding and $1849$--$1864$ for Kan and Symons. The stability in the number of queries is due to the independence of $\lceil\pi \lambda/(2\varepsilon_{\rm QPE})\rceil$ from $N=L^2$ as it cancels in $\lambda/\varepsilon_{\rm QPE}$, and the small variance is due to error optimization. Each walk costs roughly as much as one query, because both are dominated by the same $2N$ routing term. For lattices from $10\times10$ to $120\times120$ the complete active volume is $3.0$ to $4.1$ times lower than for the ASER $2\times2$ encoding and $6.3$ to $11.0$ times lower than for Kan and Symons \cite{kan2024resource}. Counted as Toffoli equivalents, with every non-Clifford gate converted to Toffolis, the reductions are $3.2$ to $4.2$ and $5.0$ to $7.7$ times. Against the ASER $2\times2$ encoding, which uses the same primitives, the two ratios agree closely. Against Kan and Symons the active-volume ratio is larger, because our routed Toffolis are synthillated in batches (thus we use less active volume per Toffoli). This batching is not possible in the unary iteration used in their SELECT, which also carries more Clifford work per Toffoli.

\begin{figure}[t]
\centering
\includegraphics[width=\linewidth]{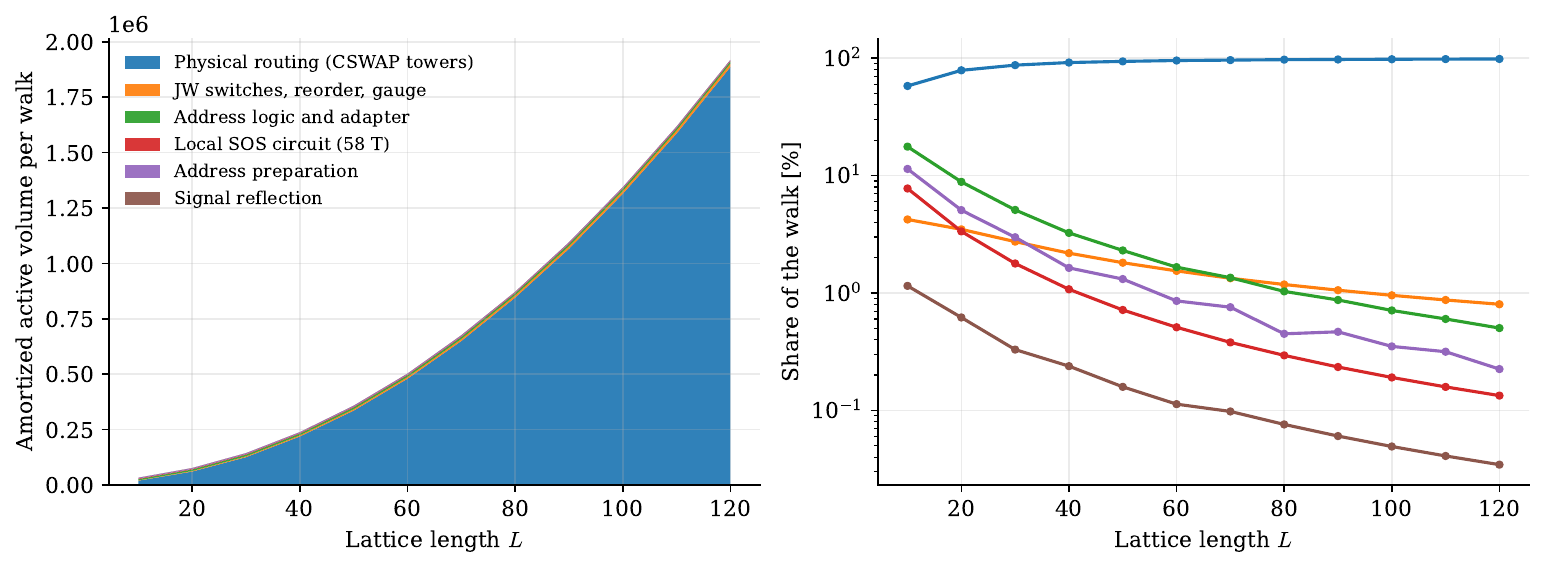}
\caption{Active volume of one star SOSSA walk by circuit function, amortized over the query sequence (left), and the share of each function (right). Routing dominates from small lattices on; every other contribution grows at most like $\sqrt N$, with a smaller coefficient.}
\label{fig:fh-breakdown}
\end{figure}

\Cref{fig:fh-breakdown} shows where the active volume of a star walk goes. Physical routing, the CSWAP towers and their Fredkin CNOTs, is $58\%$ of the walk at $L=10$, $79\%$ at $L=20$ and $98\%$ at $L=120$. The JW switches, reorder and gauge are Clifford work that grows like $L$; the address program to compute the flags and the local encoding, the 58-$T$ local circuit, the preparation of the address and the signal reflection are logarithmic or constant in non-Clifford. Reusing the outermost layer saves $11.6\%$ of the complete active volume at $L=10$ and $24.5\%$ at $L=120$. The algorithm needs $N+O(\log N)$ logical qubits: $257$ at $L=10$ and $28{,}919$ at $L=120$, of which $28{,}800$ are the system.

\begin{table}[t]
\centering\small
\input{tables/fh_results_table.tex}
\caption{One phase-estimation run for the half-filled Hubbard model ($t=1$, $U=8$, precision $0.0051V$, $e_{\rm up}=-0.5245$). $Q$ is the number of star SOSSA walks. The ratio columns divide the cost of each baseline by that of star SOSSA, for active volume and for Toffoli-equivalent counts. The Toffoli ratio to Kan--Symons is not quite apples-to-apples; their Toffolis are generally more expensive as they cannot be synthillated similar to the algorithm in here. This also manifests itself in the higher active volume ratio compared to Toffoli's, as opposed to ASER $2\times 2$'s two similar ratios.}
\label{tab:hubbard-qre}
\end{table}

%% file: figures/fig_j1j2_circuit.tex
\begin{figure}[t]
\centering
\resizebox{.95\linewidth}{!}{\begin{tikzpicture}[x=1cm,y=1cm,font=\small,
 gate/.style={draw,fill=white,align=center,minimum height=.6cm,inner sep=2pt},
 big/.style={draw,fill=white,align=center,inner sep=2pt},
 control/.style={circle,fill=black,inner sep=1.5pt}]
\foreach \yy/\nm in {2.4/{term register $d$},1.6/{address $x$},.8/{address $y$},0/{$\mathcal S_{\mathrm{loc}}$},-.8/{$\mathcal S\setminus\mathcal S_{\mathrm{loc}}$}}{\draw (0,\yy)--(12.6,\yy);\node[anchor=east] at (-.1,\yy) {\nm};}
\node[gate,minimum width=1.6cm] at (1.1,2.4) {$\ket{\chi_J}$};
\node[gate,minimum width=1.6cm,minimum height=1.35cm] at (1.1,1.2) {USP$_{L\times L}$};
\node[big,minimum height=2.95cm,minimum width=1.9cm] at (3.6,.4) {ASER\\gather\\$\mathcal R^\dagger$};
\node[big,minimum height=.6cm,minimum width=2.6cm] (swap) at (6.3,0) {$\SWAP$ on the box};
\node[control] at (6.3,2.4){};\draw (6.3,2.4)--(swap.north);
\node[font=\scriptsize,anchor=south west] at (6.4,2.47) {selected by $d$, with the sign of $J_d$};
\node[big,minimum height=2.95cm,minimum width=1.9cm] at (9.0,.4) {ASER\\scatter\\$\mathcal R$};
\node[gate,minimum width=1.6cm] at (11.5,2.4) {$\ket{\chi_J}^\dagger$};
\node[gate,minimum width=1.6cm,minimum height=1.35cm] at (11.5,1.2) {USP$^\dagger$};
\end{tikzpicture}}
\caption{Block encoding of the $J_1$--$J_2$ model. The preparation loads a uniform translation address and the four-term state $\ket{\chi_J}$; the router moves the addressed $2\times2$ plaquette to the reference box, where one of four SWAPs acts; the route is then undone. A padded open-boundary version adds one qubit in $\ket+$ that cancels invalid wrap-around branches. See \cref{app:j1j2}. Notice the extra simplicity in this circuit compared to other applications: The system register, throughout the entire block encoding above, is only acted upon by CSWAPs, a fact that may be leveraged to reduce execution time (\cref{sec:outlook}); The block encoding would also be Clifford+T exact for particular values of the ratio $|J_2|/|J_1|$.}
\label{fig:j1j2-circuit}
\end{figure}

%% file: figures/fig_star_local_circuit.tex
\begin{tikzpicture}[x=1cm,y=1cm,font=\small,
  gate/.style={draw,fill=white,align=center,minimum height=0.5cm,inner sep=2pt},
  big/.style={draw,fill=white,align=center,inner sep=2pt},
  ctrl/.style={circle,fill,inner sep=1.4pt}]
\begin{scope}[shift={(-6.6,0.2)},scale=0.8]
 \foreach \x in {0,1,2}{\foreach \y in {0,1,2}{\fill[gray!45] (\x,\y) circle (2.5pt);}}
 \draw[dashed,gray] (-.45,-.45) rectangle (2.45,2.45);
 \draw[orange!85!black,very thick] (0,1)--(2,1) (1,0)--(1,2);
 \foreach \p/\l in {(1,1)/C,(1,2)/N,(2,1)/E,(1,0)/S,(0,1)/W}{\fill[orange!85!black] \p circle (6pt);
  \node[white,font=\scriptsize\bfseries] at \p {\l};}
 \node[align=center,font=\scriptsize] at (1,-1.15) {ten modes:\\ five sites $\times$ two spins};
\end{scope}
\foreach \yy/\nm in {3.75/{walk control},3.0/{row label $\mathsf l_\sigma$},2.45/{row label $\mathsf l_\beta$},
                     1.7/{mode $0$: $c_{\rm C\uparrow}$},1.15/{mode $5$: $c_{\rm C\downarrow}$},
                     0.45/{mode $1$: $b_\uparrow$},-0.1/{mode $6$: $b_\downarrow$},
                     -0.85/{modes $2$--$4$, $7$--$9$}}{
 \draw (0,\yy)--(12.6,\yy);
 \node[anchor=east] at (-0.1,\yy) {\nm};}
\draw (0.25,-0.95)--(0.35,-0.75) (12.25,-0.95)--(12.35,-0.75);
\node[font=\scriptsize] at (0.3,-1.1) {6};
\node[gate] at (0.8,3.0) {$\mathsf H$};
\node[gate] at (0.8,2.45) {$\mathsf H$};
\node[big,minimum width=1.0cm,minimum height=1.75cm] at (1.95,-0.2) {$\mathcal V_\star^\dagger$};
\node[big,minimum width=0.9cm,minimum height=3.55cm] at (3.25,1.45) {$(U^{\rm lab}_\star)^\dagger$};
\node[big,minimum width=0.9cm,minimum height=1.75cm] at (4.5,1.08) {$R_\star$};
\node[ctrl] (qc) at (6.3,3.75) {};
\node[gate] (z0) at (6.3,1.7) {$Z$};
\node[gate] (z5) at (6.3,1.15) {$Z$};
\draw (qc)--(z0.north) (z0.south)--(z5.north);
\node[big,minimum width=0.9cm,minimum height=1.75cm] at (8.1,1.08) {$R_\star^\dagger$};
\node[big,minimum width=0.9cm,minimum height=3.55cm] at (9.35,1.45) {$U^{\rm lab}_\star$};
\node[big,minimum width=1.0cm,minimum height=1.75cm] at (10.65,-0.2) {$\mathcal V_\star$};
\node[gate] at (11.8,3.0) {$\mathsf H$};
\node[gate] at (11.8,2.45) {$\mathsf H$};
\draw[decorate,decoration={brace,amplitude=5pt}] (0.45,4.15)--(5.0,4.15) node[midway,above=6pt] {$U_\star$};
\draw[decorate,decoration={brace,amplitude=5pt}] (5.75,4.15)--(6.85,4.15) node[midway,above=6pt] {$2\Pi_{\rm out}-I=Z_\star$};
\draw[decorate,decoration={brace,amplitude=5pt}] (7.6,4.15)--(12.15,4.15) node[midway,above=6pt] {$U_\star^\dagger$};
\draw[decorate,decoration={brace,mirror,amplitude=5pt}] (0.5,-1.35)--(1.1,-1.35) node[midway,below=6pt] {$\ket\alpha$};
\draw[decorate,decoration={brace,mirror,amplitude=5pt}] (1.35,-1.35)--(5.0,-1.35) node[midway,below=6pt] {\textsc{Be}$[O_\alpha]$};
\draw[decorate,decoration={brace,mirror,amplitude=5pt}] (5.75,-1.35)--(6.85,-1.35) node[midway,below=6pt] {REF};
\draw[decorate,decoration={brace,mirror,amplitude=5pt}] (7.6,-1.35)--(11.25,-1.35) node[midway,below=6pt] {\textsc{Be}$[O_\alpha]^\dagger$};
\draw[decorate,decoration={brace,mirror,amplitude=5pt}] (11.5,-1.35)--(12.1,-1.35) node[midway,below=6pt] {$\ket\alpha^\dagger$};
\end{tikzpicture}

%% file: tables/fh_results_table.tex
\begin{tabular}{rrrrrrrr}
\toprule
& & & \multicolumn{2}{c}{Active volume ratio} & & \multicolumn{2}{c}{Toffoli-eq.\ ratio}\\
\cmidrule(lr){4-5}\cmidrule(lr){7-8}
$L$ & $Q$ & Star AV & ASER $2{\times}2$ & Kan--Symons~\cite{kan2024resource} & Star Toffoli eq. & ASER $2{\times}2$ & Kan--Symons~\cite{kan2024resource}\\
\midrule
10 & 396 & $13.10\times10^6$ & 2.99 & 6.30 & $0.26\times10^6$ & 3.24 & 5.01\\
20 & 395 & $30.29\times10^6$ & 3.75 & 8.52 & $0.63\times10^6$ & 3.99 & 6.46\\
40 & 395 & $94.25\times10^6$ & 4.07 & 10.13 & $2.08\times10^6$ & 4.17 & 7.32\\
80 & 395 & $344.31\times10^6$ & 4.07 & 10.84 & $7.79\times10^6$ & 4.08 & 7.65\\
120 & 395 & $757.72\times10^6$ & 3.46 & 11.04 & $17.28\times10^6$ & 3.44 & 7.73\\
\bottomrule
\end{tabular}

%% file: sections/outlook.tex
\section{Future work \& outlook}\label{sec:outlook}

\paragraph{How good is the star?}
To place the star in context, we computed $\lamef$ for other SOS factors of the Hubbard model (\cref{app:sos}). Exact spectral factors on $2\times2$ and $3\times3$ patches give $1.714$ and $1.203$ per site with uniform couplings, and $0.896$ when the couplings of the $3\times3$ patch are redistributed. The star's $1.276$ is within a factor $1.42$ of the best value we found, and its local circuit has 58 $T$ gates where the exact $3\times3$ factors need dense unitaries on eighteen modes. Since a walk costs essentially its routing Toffolis, the total cost scales with $\lamef$ (\cref{eq:cost-ratio}), and the best factor we computed would lower it by at most that factor of $1.42$, provided its local circuit stays small compared with $2N$. The star is therefore a competitive choice for spectral amplification of the Hubbard model. Lower normalizations will likely need larger patches or rows of higher degree: perturbative SOS constructions~\cite{Hastings2022SOS,Hastings2023SOS,Hastings2024SOS,Hastings2026SOS} suggest rows that are higher monomials in fermion operators. All of them fit the routed construction without change.

\paragraph{More aggressive Clifford active volume optimization.}
Although the Clifford contribution is a small fraction of the active volume, it could be reduced further using ZX-calculus \cite{litinski2022active} reducing the extensive Clifford contributions of the Fredkin decomposition of CSWAPs beyond the matching layer of CNOTs discussed in \cref{sec:improvements}. For example, consider the fact that the extensive stage of the mirrored CSWAP towers in computation and uncomputation may have CNOTs with a shared target; a $\text{CSWAP}_{c_1,a_1\leftrightarrow b_1 }$ at the first layer is uncomputed later as $\text{CSWAP}_{c_1,a_1\leftrightarrow b_1 }^\dagger$, and one could take the matching CNOT from $a_1 \to b_1$ in the Fredkin decomposition, and in the ZX diagram version of the circuit, combine that with the CNOT from $a_1\to b_1$ by contraction along the wire $b_1$ on which no other operations act between these two CSWAPs. An alternative would be to leave these CNOTs `separate', and attempt to compile all the CNOTs $a_i \to b_i$ for each CSWAP tower ideally at a single execution step (relevant to next set of optimizations below).

\paragraph{Exploiting state symmetry.} While one could claim that the current block encoding exploits the translation symmetry of the \textit{operator} (assuming the weights of the textures are so), there is a question of whether one could utilize the symmetries of the initial \textit{state} at the level of the compilation of the block encoding. This assumption is particularly relevant in some dynamics and ground state energy estimation tasks of condensed-matter systems of interest, where one knows a priori the symmetry sector of the initial state. First, consider the symmetries, which unlike global translational symmetries, can be written as a sum of local operators $\cQ = \sum_{\bf R} T_{\bf R} \cQ_a T_{\bf R}^\dagger$, where $\cQ_a$ is a localized `version' of the symmetry. These can be already used at the local level to reduce the cost: for example, when writing an SOS and using a uniform kernel, the $\cQ_a$ and thus $\cQ$ can be brought into the SOS optimization to deliver a smaller $E_{\rm gap}$ in the known sector of $\cQ$ in which the initial state lives, this includes of course the particle number $\widehat{N}_f$ which we have already used for the star kernel SOS. For translational symmetries, in \cref{app:initialstatesymmetry}, we show that an attempt to exploit them naturally gives us back the router-based block encoding (with some logarithmic qubit savings) viewed as a QPE of the translation operators conjugating the kernel; Indeed, the controls we have on the dyadically larger towers of SWAPs already hint to a QPE type of calculation in the background. Nevertheless, we cannot claim that there are no alternative ways of exploiting this symmetry of the state, and leave this to future explorations.

\paragraph{Layout and wall time.}
Active volume and Toffoli counts measure the work of a computation, not its duration, and we conjecture that the structure of these circuits leaves substantial room for reducing the wall time. Architecture-aware fault-tolerant compilation maps the walk to the operations supported by a target architecture, places the encoded data, and schedules the routing operations (e.g. for active volume, see \cite{heavey2026scheduler}) together with the production and consumption of resource states.

The logical depth of one block encoding call is $O(\log N)$ and the circuit is unusually sparse in what it does to the system register. In the phase-estimation circuit of \cref{sec:hubbard-qre}, every system qubit outside the five-column strip is touched only by controlled SWAPs, at most $2\lceil\log_2(L/5)\rceil$ per walk. These $N-10L$ qubits are $85\%$ of all logical qubits at $L=40$, $90\%$ at $L=60$ and $95\%$ at $L=120$. These percentages are even higher if we include a gate set of CSWAP, CNOT, CZ, and classically controlled CZ, which would describe the switch and strip parity calculations: Thus only the $5\times 3$ window is omitted and so $(N-30)/N$ of the system qubits remain. A qubit layout matched to the selection trees and the axis-sequential nature of the router, with the towers of each level executed in parallel, could turn the execution of the blocks into a short run time, in particular on architectures whose logical operations are not restricted to nearest neighbors, such as the active-volume architecture~\cite{litinski2022active} and fault-tolerant protocols based on blocklet concatenation~\cite{Litinski2025Blocklet}. Scheduling these circuits on a concrete architecture is a natural next step.

Expanding on the above observation, the circuit is also unusually \textit{simple} in what it does to the system register. Failures and errors at the hardware level of the compilation, for the vast majority of the gates and qubits of these circuits, propagate more predictably thanks to a router with an almost Hamiltonian-agnostic structure as it is to a large extent only dependent on the kernel's shape. This should be studied more in-depth with diagnostic tools developed for different applications, as \cite{granet2025dilution} did so for trotterized quenches: we conjecture that the PREP and local part of the system should be more protected against error (as any error there could lead to a faulty large CSWAP tower), while the rest of the system may be encoded with a smaller physical footprint. Assuming a volume law dilution of error like in \cite{granet2025dilution}, we expect a $O(\log(V))$ difference between the code distance of the highly and lowly protected logical qubits, which can be significant in impact, unlocking applications of larger lattice sizes on EFTQC. Perhaps a more elegant alternative to tweaking the code distance, is to tweak the code itself; choosing a high-rate one that reduces the memory overhead while also leveraging the fact that the gate set applied is a very specific one. As an example, \cite{xu2025batched} conducts such studies with application specifically to lattice Hamiltonian simulation with Trotter where the same rotations are applied to all sites; we now have the same picture, arguably even simpler, in block encoding.

Last but not least, we recall that each four-gate resource state fails with probability $1.9\times10^{-10}$. Over a complete phase-estimation run on Fermi--Hubbard, we observe that the union bound on failures of our shared resources ranges from $2.8\times10^{-5}$ at $L=20$ to $8.2\times10^{-4}$ at $L=120$. These failure probabilities should be compared with the probability of failure that the phase estimation itself is allowed, not with its energy target. If that budget is well above $10^{-3}$, the error targets of the synthillation factories can be relaxed, which would lower their cost; \cref{app:synthillation} studies this possibility in more details.

Overall, we see a lot of opportunities to reduce execution time and foresee that more and more the conversations around QRE and comparisons of applications for EFTQC should consider the possibility that the Toffolis and logical qubits of different algorithms and applications are not necessarily of the same unit of cost, as we have already shown here that different algorithms may not synthillate or compile Toffolis to active volume in the same way.

\paragraph{Away but near half-filling.}
Our QRE, as well as \cite{Liu2026PatchRouting}'s, will change for increased doping, since that changes $e_{\rm up}$. At the more interesting 1/8 doping regime, given the data $e_{\rm up} = -0.765$ from \cite{HubbardBenchmarkData}\footnote{More precisely, see the \href{https://github.com/CQMP/HubbardBenchmarks_Data/blob/master/t1_tprime0/t1_tprime0_U8_n0.875_T0/E_AFQMC.dat}{AFQMC data}. For the doped case, one has to be careful which classical method they use for the upper bound, since AFQMC is not exact away from half-filling, so a multi-messenger methodology should be considered. However in this case, most results closely agree, in the sense that the query count will not change: A collection of these results from the literature, and also some classical lower bounds are in \cref{app:upperboundfh}.}, we estimate $\lamef\approx1.69L^2$, a $33\%$ increase over $1.276L^2$ at half filling, and a similar increase of the total active volume. Away from half filling the translated star sum $H-4(\widehat N_f-V)$ differs from $H$: on the sector $N_f=7V/8$ it equals $H+V/2$, so the SOS bound becomes $E_{\rm SOS}=(\lambda_{\min,\star}-\tfrac12)V$, and \cref{eq:lambda-eff} with $E_{\rm gap}/V=e_{\rm up}-\lambda_{\min,\star}+\tfrac12=0.563$ gives $\lamef/V=1.694$. This brings our cost very close to the $4\times 10^7$ reported in \cite{Apel2026FH} for $20 \times 20$, although our qubit counts are still lower. The knowledge of filling itself may be used in the optimization of the kernel and its SOS, as we did so already for the star. We leave it for future works to explore how this kernel/SOS should change for different fillings.

\paragraph{Comparison to Trotter \cite{Apel2026FH}.} Trotterization for Hubbard models (Fermi--Hubbard, Cuprates, Pnictides) has been shown to achieve the state-of-the-art results for ground state energy estimation for large enough lattice sizes \cite{kan2024resource}. While our QREs point to a competitive active volume for the $20\times 20$ system considered in \cite{Apel2026FH}, there are several nuances in comparing our approach and results with theirs. The trotterization algorithm does not depend on the filling, which may or may not be an advantage; see the previous paragraph. A second nuance is the cost scaling for larger sizes. Trotterization complexity is more sensitive to the error, and an extensive error target is what helps it to achieve almost a stable cost for large lattice sizes around $20\times 20$. On the other hand, our qubitization-based QPE cost will increase linearly in system size. So lattices somewhat larger than $20\times20$ could be cheaper with trotterization. Another nuance that should be noted is the quality of the QREs. QREs from \cite{Apel2026FH} are from verified circuits by Workbench \cite{psiquantum_qdk}, and more importantly, are based on a pessimistic error analysis which may improve when including knowledge about the filling, on at least some subleading contribution to the Trotter error. Trotter error analysis is notoriously hard, and it stands to reason that larger step sizes than those taken in \cite{Apel2026FH} may still achieve the same accuracy but at lower cost, even for $20\times 20$. On the other hand, there is a list of reasons to pursue block encoding, especially for tasks other than QPE. It is already known \cite{kan2024resource} that for more interesting lattice Hamiltonians such as those modeling Cuprates or Pnictides, trotterization scales substantially worse compared to block encoding, making the latter a better choice for larger and larger system sizes as the model Hamiltonian gets more realistic. Furthermore, the favorable cost scaling in Trotter is heavily dependent on the extensive error target. A low-energy dynamics task asking for more precision can be inside the region of quantum advantage for smaller lattice sizes where block encoding performs better even for the simpler Fermi--Hubbard model. The set of potential compilation improvements at execution time similar to those listed above for block encoding may exist for Trotter \cite{xu2025batched}, but this has to be investigated; still, it is noteworthy that the block encoding sparsity and simplicity is more manifest than that of Trotter, where every qubit takes part in every Trotter step equally, and each Trotter step acts with a complex collection of diverse gates. One implication of this structural difference is our ability to pay less active volume per Toffoli thanks to the CSWAP tower synthillation, which is why our higher Toffoli counts at $20\times 20$ (compared to \cite[Table 6]{Apel2026FH}) translate to less active volume. All in all, the true picture is likely gray, and a performant quantum solver will need to optimize and compare both implementations of the oracle for the Hamiltonian before committing to execution.

\paragraph{Where is `gather-act-scatter' optimal?}
\cite{SummerJamet2026} introduced the gather-act-scatter framework for any \textit{structured} Hamiltonian, which is a larger set than our multi-texture Hamiltonians. However, we would like to caution against the notion that our MASER or any of the recent relevant works in this framework are always optimal compared to other algorithms, even for Hamiltonians clearly defined on a lattice. Indeed, we recall that the number of unique texture coefficients can substantially increase the volume cost of PREP, to the point that even for a multi-texture Hamiltonian, PREP is more costly than SELECT. Neither our main contributions, nor the prior work (including \cite{Liu2026PatchRouting} examined below) address this issue. Even for some tempting applications like Dynamical Mean-Field Theory (DMFT) \cite[Sec. III.B.]{SummerJamet2026}, the number of unique coefficients can be almost as large as the system size\footnote{In DMFT, the bath coefficients are derived from a fitting process, which is not known to necessarily deliver any structure in its optimal results. So the coefficients may not only be unique, they may be quite unstructured as well, increasing the lower bound complexity of PREP.}, and one has to investigate whether lowering the cost of PREP is aligned with using this framework which requires a particular LCU format.

\paragraph{Automating the choices.}
Admittedly, our applications did not use more than one texture, and our SOSSA application was also just a spectral encoding; but we believe that is not because the generality of the framework is unnecessary, but rather that we failed to properly explore the vast landscape of optimization. Every step of the Hubbard (and spin) construction involved a choice: the textures (star or plaquettes, uniform or redistributed weights, one texture or more than one), the SOS ansatz, optimization schedule, factors, and their local circuits, the router (ASER, MASER, or a hybrid with the cut placed where packets become short), the JW schedule, and where to apply the three improvements of \cref{sec:improvements}. These choices interact, and the right ones depend on the model, the lattice and the target precision. Each is a well-posed optimization problem with an exact certificate of correctness: textures and weights are constrained only by linear translation identities, SOS factors are certified by their Gram identities and benchmarked according to their extremal eigenvalues, local circuits can be verified on a few modes, routers and JW schedules by propagating Majorana operators through Clifford circuits, and the resources follow from closed-form gate counts. This makes the search well suited to an automated, AI-assisted workflow. Our examples studied here can be seen as a warm-start datapoint for the AI to initialize on in this large landscape. Given a multi-texture Hamiltonian, or more generally a structured one \cite{SummerJamet2026}, such a workflow would propose textures and SOS ansatzes, synthesize and verify their local circuits, choose a hybrid router that keeps the sub-leading costs at $O(\log N)$ for the given lattice, schedule the JW orders, apply the improvements of \cref{sec:improvements}, and minimize the product of $\lamef$ and the walk cost. The star construction shows that the stakes are large. Future iterations could build on this and make an end-to-end fault-tolerant compiler that explores previously mentioned opportunities, and plug this oracle into a tool, like QPE, or dynamics applications such as spectroscopy, quench, etc. and optimize the full circuit directly on wall time. Overall, we see a large number of tunable parameters and an optimization landscape which heavily infers AI-automation in order to build a performant quantum kernel for many model Hamiltonian applications.

\paragraph{Conclusion.}
Writing a lattice Hamiltonian as a short sum of textures lays bare a particular strategy of block encoding: a router brings the right region of the lattice to a fixed place, and a small local circuit acts there. The axis-sequential expansion router does this with a leading term of $2N$ Toffolis for any bounded texture. Its JW schedule keeps the fermionic overhead sub-extensive, and the one-sided routed SOS makes spectral amplification available at the same routing cost. Reuse of the outermost layer, shared-control synthillation and joint uniform preparation lower the constants further, and a hybrid with one tree per column group removes the last power-law sub-leading term and MASER (\cref{app:maser}) does so without divisibility conditions. For the Fermi--Hubbard model these ingredients reduce the cost of energy estimation several-fold relative to previous block encodings, with a star kernel whose normalization is close to that of much more expensive local factors.

%% file: sections/ack_AI.tex
\section*{Acknowledgments}
All authors contributed to the writing and editing of the manuscript. 
We would like to acknowledge Burak \c{S}ahino\u{g}lu, Athena Caesura, Kaiwen Gui, Harriet Apel, Sukin Sim, Jessica Lemieux, Mark Steudtner, and Sam Pallister for useful discussions.

After finishing the improved compilation of ASER with SOSSA for multi-texture Hamiltonians, we became aware of \cite{SummerJamet2026}, which we have discussed the overlaps with in \cref{sec:related}. Later, a low-frustration encoding by \cite{Liu2026PatchRouting} caused additional overlap with our results, and even more recently, \cite{steinberg2026tailored} published a broad set of results that included the particular gate set we targeted for improved synthillation. We were not aware of these works prior to deriving ASER with SOSSA as well as all its compilation improvements. Our numerics or the search for the star kernel were also not influenced by these disclosures. The coloring idea in \cite{SummerJamet2026} was used to generalize ASER to MASER, which had a subleading term improvement to our QREs, negligible as $\log(\sqrt{N})/\sqrt{N}$ as the size grows.

\section*{Declaration of AI usage}
The authors take full responsibility for the content of this paper. AI was used for (cleaner) proofs, presentation, writing code for the distillation factory error analysis, and search. 
AI assisted us in drafting, editing, and reviewing this manuscript, and building the code for verifying the identities/circuits/QREs.

%% file: appendices/app_routing.tex
\section{ASER and fermionic signs: proofs and costs}\label[appsec]{app:routing}

\subsection{Minimum completions and the line count}

\begin{proof}[Proof of \cref{prop:line-count}]
Before bit $m$ the active packets form the interval $\{0,\ldots,2^m+\rho-2\}$, of size $2^m+\rho-1$. For $m\le q-2$ the shift by $2^m$ has no closed cycle inside an interval of at most $L-2^m$ packets, since the extreme points of a full cycle are $L-2^m$ apart; the completion costs $2^m+\rho-1$ exchanges. At $m=q-1$ the shift by $L/2$ consists of transpositions, and the active interval of size $L/2+\rho-1$ contains exactly $\rho-1$ of them already closed, so the completion costs $L/2$ by \cref{fact:completion} wherein $e=L/2+\rho -1$ and $c = \rho -1$. Summing and using $\sum_{m\le q-2}2^m=L/2-1$ gives \cref{eq:line-count}. For general $L$, put $h=2^{q-1}$ and $t=L-h$. In the branch where the top bit is one, the lower address ranges over $0,\ldots,t-1$, so the last stage has at most $t+\rho-1$ active packets and the earlier ones at most $2^m+\rho-1$; the bound follows.
\end{proof}

\subsection{Pulling in the fermionic sign}\label[appsec]{app:signs}

We review some of the materials in the main text to prove \cref{thm:local-signs,thm:encoded-support} in this and the next section, and later we will discuss the actual implementation costs. We first show how to pull back the fermionic sign operator $D_i$ acting at each stage to the local reference box, passing them through the physical permutations as well as the JW switches, and then how these operators are implemented via a parity record $\mathcal{C}_{\text{par}}$ that computes the $p_{\Sigma}$'s, and a gauge $G_{\Rvec, \bm b}$ that computes whether a wrapping happened due to the translation by $\Rvec$ by reading off a wrapping flag and combining that with $p_{\Sigma}$'s values $\bm b$. We will first discuss two simple examples that demonstrate these identities in two dimensions and then we generalize.

\paragraph{Stage signs.}
Let a stage cyclically shift the packets of a slab $\Sigma$ by $2^m$. Split $\Sigma$ into the non-wrapping block $\Omega_1$ and the wrapping block $\Omega_2$ (the last $2^m$ packets). Our JW ordering schedule will always ensure that both are contiguous in the \textit{current} JW order under which the shift is happening. The physical fermionic shift is $T=F\,D$ with $F$ the ordinary shift and $D=(-1)^{\widehat N_{\Omega_1}\widehat N_{\Omega_2}}$. For an even operator $O$ supported in $\Sigma$ and any JW switch $C$ applied afterwards, \cref{eq:block-exchange} gives
\begin{equation}
 C\,T\,O\,T^\dagger C^\dagger=C\,F\bigl(O^{(0)}-P_\Sigma O^{(1)}\bigr)F^\dagger C^\dagger .
\end{equation}
On the parity sector $P_\Sigma=(-1)^b$, the bracket equals $G\,O\,G$ with $G=\prod_{p\in\Omega_2}Z_p^{1\oplus b}$. Although only the factors of $G$ on modes where $O$ acts matter, i.e. $p \in \Omega_2 \cap \text{supp}(O)$, we do not need to introduce this dependence on the texture as that only saves constant cost at the expense of a more complicated compilation for a multi-texture encoding. Lastly, observe that the same gauge serves every operator of the local dictionary in \cref{tab:interaction-signs}.

\paragraph{Example of pulling in the fermionic sign: Two axes.}
Fix an address and an even local unitary $U_0$, written in the first JW order. Let $F_1,F_2$ be the full shifts along the two axes, $D_1,D_2$ their exchange signs, and $C$ the switch between them. Then
\begin{equation}
 U_{\rm tr}=F_2D_2CF_1D_1U_0D_1F_1^\dagger C^\dagger D_2F_2^\dagger
 =(F_2CF_1)\bigl[\overline D_2D_1U_0D_1\overline D_2\bigr](F_2CF_1)^\dagger,
 \qquad \overline D_2=F_1^\dagger D_2F_1,
\end{equation}
because $C$ and $D_2$ are diagonal. Conjugating the diagonal $D_2$ by the ordinary $F_1$ pulls its blocks back by $\pi_1^{-1}$. The two sign tests on reference modes are therefore membership in $\Omega_1$ and in $\pi_1^{-1}(\Omega_2)$, as in \cref{fig:wrapping}.

\paragraph{More than two axes: The formula for the fermionic sign.}
Order the stages $(k,m)$ by axis and bit, let $(R_k)_{m}$ be the address bit of the stage, $\pi_{<(k,m)}$ the product of the earlier (applied) permutations, and $\Omega_{km}=\{\bm x\in\Sigma_k:L_k-2^m\le x_k<L_k\}$ its wrapping region. Pulling every stage sign back to the reference box gives the gauge exponent
\begin{equation}
 g_p(\bm R,\bm b)=\bigoplus_{(k,m)}(R_k)_{m}\,[\pi_{<(k,m)}(p)\in\Omega_{km}]\,(1\oplus b_k)
\end{equation}
for every reference mode $p$, where $b_k$ is the parity bit of $\Sigma_k$.

\paragraph{The gauge expression.}
Along axis $k$ a reference mode starts at $0\le r_k(p)<\rho_k$ and is displaced by $R_k<L_k$ in total, through positive steps. Since $r_k(p)+R_k<2L_k$ it crosses the boundary at most once, and it does so exactly when $R_k+r_k(p)\ge L_k$. Hence $\bigoplus_m(R_k)_{m}[\pi_{<(k,m)}(p)\in\Omega_{km}]=f_{k,r_k(p)}$ with the flags of \cref{eq:wrap-flags}, which depend on $p$ only through its reference coordinate. A full reference box needs $\sum_k(\rho_k-1)$ flags as the $0$-th slice $r_k(p)=0$ of each axis $k$ never gets wrapped around, so its flag is classically known and there is no need to store it. Either way the gauge operator can now be defined as 
$$G_{\bm R,\bm b}=\prod_{p\in B}Z_p^{\,\bigoplus_kf_{k,r_k(p)}(\bm R)\,(1\oplus b_k)} \ .$$

\paragraph{Coherent parity records and the proof of \cref{thm:local-signs}.}
Only one bit $b_k$ per axis $k$ is needed, because all stages before axis $k$ act inside $\Sigma_k$ and preserve its parity. We now compute these bits coherently and complete the proof of \cref{thm:local-signs}. Label the parity sectors of the slabs by bit strings $\bm b=(b_k)_k$, with projectors
\[
 \Pi_{\bm b}=\prod_k\tfrac12\bigl(I+(-1)^{b_k}P_{\Sigma_k}\bigr),
 \qquad
 \Pi_{\bm b'}\Pi_{\bm b}=\delta_{\bm b',\bm b}\Pi_{\bm b},
 \qquad
 \sum_{\bm b}\Pi_{\bm b}=I,
\]
so that $\Pi_{\bm b}$ projects onto $P_{\Sigma_k}=(-1)^{b_k}$ for every $k$. Fix $\Rvec$, suppress it temporarily, and write
\begin{align}\label{eq:paritygaugegivessigns}
 G_{\bm b}:=G_{\Rvec,\bm b},
 \qquad
 \Theta_{\bm b}:=G_{\bm b}U_0G_{\bm b}.
\end{align}
Let $\ket\phi$ denote the data state after gathering, before parity copying. The parity-copy circuit $\mathcal C_{\rm par}:=\prod_k\prod_{p\in\Sigma_k}\CNOT_{p\to b_k}$ adds to each record $b_k$ the occupations of $\Sigma_k$, that is, its parity bit. With $X^{\bm b}:=\bigotimes_kX_k^{b_k}$, where $X_k$ flips the record $b_k$,
\[
 \mathcal C_{\rm par}=\sum_{\bm b}X^{\bm b}\otimes\Pi_{\bm b}.
\]
Every term is Hermitian, and the orthogonality of the projectors gives $\mathcal C_{\rm par}^\dagger=\mathcal C_{\rm par}$ and $\mathcal C_{\rm par}^2=\sum_{\bm b}I_b\otimes\Pi_{\bm b}=I$. In particular, for every bit string $\bm x$ of the records and every data state $\ket\eta$,
\begin{align}\label{eq:cpar-action}
 \mathcal C_{\rm par}^\dagger\bigl(\ket{\bm x}_b\otimes\ket\eta\bigr)
 =\sum_{\bm b}\ket{\bm x\oplus\bm b}_b\otimes\Pi_{\bm b}\ket\eta.
\end{align}
The middle operation preserves each recorded sector: $[\Theta_{\bm b},\Pi_{\bm b'}]=0$ for all $\bm b,\bm b'$. This follows from our assumptions:
\begin{itemize}
\item $U_0$ is parity even and supported inside every recorded enclosing region $\Sigma_k$, so $[U_0,P_{\Sigma_k}]=0$;
\item each $G_{\bm b}$ is a product of $Z$ operators, so $[G_{\bm b},P_{\Sigma_k}]=0$;
\item each $\Pi_{\bm b'}$ is a product of the projectors $\tfrac12\bigl(I+(-1)^{b'_k}P_{\Sigma_k}\bigr)$.
\end{itemize}
Consequently,
\begin{align}\label{eq:sector-preservation}
 \Pi_{\bm b'}\Theta_{\bm b}\Pi_{\bm b}
 =\delta_{\bm b',\bm b}\,\Pi_{\bm b}\Theta_{\bm b}\Pi_{\bm b}.
\end{align}
This is the algebraic statement that a branch starting in sector $\bm b$ cannot finish in a different sector $\bm b'$. Now apply the uncomputation explicitly. After copying the parities and applying gauge--$U_0$--gauge, the state is
\[
 \ket\Psi=\sum_{\bm b}\ket{\bm b}_b\otimes\Theta_{\bm b}\Pi_{\bm b}\ket\phi .
\]
Using \cref{eq:cpar-action,eq:sector-preservation}, its uncomputation is
\[
\begin{aligned}
 \mathcal C_{\rm par}^\dagger\ket\Psi
 &=\sum_{\bm b,\bm b'}\ket{\bm b\oplus\bm b'}_b\otimes\Pi_{\bm b'}\Theta_{\bm b}\Pi_{\bm b}\ket\phi
 \overset{(\ref{eq:sector-preservation})}{=}\sum_{\bm b}\ket{\bm b\oplus\bm b}_b\otimes\Pi_{\bm b}\Theta_{\bm b}\Pi_{\bm b}\ket\phi\\
 &=\ket0_b\otimes\Bigl[\sum_{\bm b}\Pi_{\bm b}G_{\bm b}U_0G_{\bm b}\Pi_{\bm b}\Bigr]\ket\phi .
\end{aligned}
\]
The second parity computation finds the same parities as the first and adds them to themselves, which returns every record to zero. Recalling $\mathcal G_{\Rvec}=\sum_{\bm b}\ket{\bm b}\bra{\bm b}\otimes G_{\Rvec,\bm b}$, the complete clean-input identity is
\[
 \mathcal C_{\rm par}^\dagger\mathcal G_{\Rvec}(I_b\otimes U_0)\mathcal G_{\Rvec}\mathcal C_{\rm par}
 \bigl(\ket0_b\otimes\ket\phi\bigr)
 =\ket0_b\otimes\Bigl[\sum_{\bm b}\Pi_{\bm b}G_{\Rvec,\bm b}U_0G_{\Rvec,\bm b}\Pi_{\bm b}\Bigr]\ket\phi .
\]
Thus we have coherently implemented the required operation in our theorem.

\subsection{Encoded support and causally-restricted permutations}
\textit{After} we have performed all the pull-backs and compilation of the parities and local gauges, only then we can restrict the global shifts to the active region (causal cone) of the reference box. The statement below formalizes the condition to restrict a shift and is used for the proof.

\begin{proposition}[Restricted shift]\label{prop:restricted-shift}
Let a contiguous slab $\Sigma$ contain $L$ ordered packets, $F^{(j)}$ shift them cyclically by $j$, and $O$ be an even operator whose full encoded support (including JW strings) lies in $\Sigma$. Then the physical shift of $O$ is $F^{(j)}(O^{(0)}-P_\Sigma O^{(1)})(F^{(j)})^\dagger$, and any ordinary permutation that agrees with $F^{(j)}$ on the encoded support of $O$ and preserves $\Sigma$ as a set gives the same result.
\end{proposition}
\begin{proof}
Only pairs crossing the non-wrapping and wrapping blocks are inverted, so $T_j=F^{(j)}D$ and \cref{eq:block-exchange} gives the first claim. Conjugation by $P_{\Omega_1}$, a product of $Z$ gates, does not enlarge the support, so a permutation agreeing with $F^{(j)}$ there acts identically on both components and preserves $P_\Sigma$.
\end{proof}

\begin{proof}[Proof of \cref{thm:encoded-support}]
We prove by induction where we assume all shifts have been restricted to the causal cone of the reference box up to the stage $(k,m-1)$. In the order $\mathfrak o_k$, $\cK_{k,m}$ is a contiguous interval of whole axis-$k$ packets. Thus for every even operator on the modes of $\cK_{k,m}$, the JW-encoded support is contained in $\cK_{k,m}$. The minimum completion for any permutation agrees with the shift on all of $\cK_{k,m}$ and preserves $\Sigma_k$, so \cref{prop:restricted-shift} applies and thus we can restrict the shift corresponding to $(k,m)$, and implement it via at most two towers of CSWAPs thanks to \cref{lem:two-layers}. After the stage, the physical support lies in $\cK_{k,m+1}$. After the last bit of axis $k$ it lies in $\Sigma_k=\cK_{k+1,0}$, and the switch $\cJ_k$, a CZ circuit inside $\Sigma_k$, preserves this. This proves the induction step.
\end{proof}
This shows that instead of the whole lattice cyclic translations, we can use ASER, towers of CSWAPs interleaved with JW switches and their uncomputation, all acting on a gradually larger causal cone increased in size by axis-sequential moves.

\subsection{Costs of JW switch circuits}

\begin{proof}[Proof of \cref{prop:jw-switch}]
Two whole blocks are inverted exactly when $u<u'$ and $b>b'$, and their pairwise mode inversions multiply to $(-1)^{p_{u,b}p_{u',b'}}$. To implement the phase, compute each one of the $L_{\le k}\rho_{k+1}$ block's parity into one of its own wires with $W\rho_{>k+1}-1$ CNOTs. For each $0<b<\rho_{k+1}$ compute the prefix parities $r_{u,b}=\bigoplus_{v\le u}p_{v,b}$ with a ladder of $L_{\le k}-1$ CNOTs (into the same selected wires telescopically), and apply $\CZ(r_{u'-1,b},p_{u',b'})$ for all $u'\ge1$ and $b'<b$, and undo the ladder. Then undo the block parities. The two computations and their inverses give the CNOT count and the prefix CZs the CZ count.
\end{proof}

\subsection{Costs of slab parity records, flags, and gauges}\label[appsec]{app:cleanup}

Recall the basics of measurement and fix-up protocols. A bit $h=xy$ computed into a clean qubit obeys
\begin{equation}\label{eq:and-measurement-erase}
 \bra{\mu_X}_h\sum_{x,y}\psi_{xy}\ket{x,y,xy}
 =2^{-1/2}\CZ_{xy}^{\mu}\sum_{x,y}\psi_{xy}\ket{x,y},\qquad
 \ket{\mu_X}=\frac{\ket0+(-1)^\mu\ket1}{\sqrt2}.
\end{equation}
and is erased by measuring it in the $X$ basis: outcome $\mu$ leaves the phase $\CZ_{xy}^\mu$, which a classically controlled CZ removes~\cite{Gidney2018Halving}. For an OR node $h=x\lor y$ the correction is $(Z_xZ_y\CZ_{xy})^\mu$, and for a copied literal $Z_x^\mu$.

\paragraph{Parity records.} The computation $\mathcal C_{\text{par}}^\dagger$ is of course a series of fan-in CNOTs. For the uncomputation, this is the `copied literal' case above. It is implemented by $X$ measurement: an outcome vector $\bm\mu$ leaves the phase $\prod_kP_{\Sigma_k}^{\mu_k}$, which a product of $Z$ gates removes.

\paragraph{Computing all wrapping flags.}
The thresholds in \cref{eq:wrap-flags} are classical constants. For $t=L_k-j>0$, let $v_2(t)$ be the number of trailing zero bits in its binary expansion, let $t_m$ be its bit $m$, and write $q=q_k$. The comparison $R_k\geq t$ has the Boolean recursion
\begin{equation}\label{eq:constant-threshold-circuit}
 z_{v_2(t)}=(R_k)_{v_2(t)},\qquad
 z_m=\begin{cases}(R_k)_{m}\land z_{m-1},&t_m=1,\\
                   (R_k)_{m}\lor z_{m-1},&t_m=0,
       \end{cases}
 \qquad f_{kj}=z_{q-1}.
\end{equation}
A bit above the lowest nonzero threshold bit either enforces equality to a required one or makes the comparison true by exceeding a required zero. This proves the recursion. It uses $q-1-v_2(t)$ binary operations before \textit{sharing}. For example, a dyadic length $L_k= 2^{q_k}$ and $\rho_k\in\{2,3\}$, as $j\in \{1, 2\}$ we have $L_k-j$ being either all ones or with zero at the least significant bit; In these cases, all flags of an axis share one ladder of $q_k-1$ ANDs.

Let $C^{\rm flag}_{\rm AND}$ count distinct binary nodes after sharing, 
and $n_0$ count flag outputs that are copied address bits. For $n_{\bm f}$ distinct flag outputs the number of other Boolean-value qubits is
\begin{equation}\label{eq:wrap-resource-parameters}
 n_{\bm u}=C^{\rm flag}_{\rm AND}-(n_f-n_0),\qquad
 C^{\rm flag}_{\rm AND}\leq\sum_k\sum_{j=1}^{\rho_k-1}
       [q_k-1-v_2(L_k-j)].
\end{equation}
The compiler's shared expression graph fixes the exact count. For dyadic $L_k=2^{q_k}$, a width-two axis needs the all-ones predicate on its $q_k$ bits: $C^{\rm flag}_{\rm AND}=q_k-1$ and $n_u=q_k-2$ for $q_k\geq2$. For width three and $q_k\geq3$, the two flags are the all-ones products on the top $q_k$ and top $q_k-1$ bits. They share one ladder, giving $C^{\rm flag}_{\rm AND}=q_k-1$ and $n_u=q_k-3$. These per-axis counts add. At fixed reference widths, $C^{\rm flag}_{\rm AND},n_{\bm u}=O(\sum_k\log L_k)$ while $n_{\bm f}=O(1)$. One could save on this ancillary count; for example an $r$-controlled Toffoli gate can be implemented with $2r-3$ Toffolis, with one ancilla, but its uncomputation would require the same number of Toffolis.

\paragraph{Implementing the local gauge.}
Put $\mathcal B_{k,j}=\{p\in B:r_k(p)=j\}$. Its contribution is
\begin{equation}\label{eq:gauge-coordinate-groups}
 G_{\bm R,\bm b}
 =\prod_k\prod_{j=1}^{\rho_k-1}
 \left(\prod_{p\in\mathcal B_{k,j}}Z_p\right)^{f_{kj}(1-b_k)}.
\end{equation}
For an unknown parity bit, compute each condition $g_{kj}=f_{kj}(1\oplus b_k)$ once into a clean qubit of $\bm g$: one AND for a recorded parity, and a copy of $f_{kj}$, or nothing, for a known one. Denote this computation by $\mathbf G$, as in \cref{fig:direct-detailed,fig:sos-detailed}, and denote the CZ fanout from these conditions by $\mathcal Z$. Keep the conditions through the local operation and apply the fanout on both sides. Their subsequent $X$-measurement outcomes $\mu_{kj}$ are corrected by
\begin{equation}\label{eq:gauge-measurement-erase}
 \bigl(Z_{f_{kj}}\CZ_{f_{kj},b_k}\bigr)^{\mu_{kj}},
 \qquad f_{kj}(1-b_k)=f_{kj}\oplus f_{kj}b_k.
\end{equation}
Thus a shared condition costs one Toffoli for the entire gauge pair. 
\cref{fig:gauge-measurement} gives the circuit and its correction.
Let $n_{\bm g}=O(1)$ be the register size for $\bm g$, and let
\[
 C_{\rm CZ}^{\rm gauge}=\sum_{\substack{k,j\\\text{active}}}|\mathcal B_{k,j}|
\]
count mode incidences on axes. One fanout uses $C_{\rm CZ}^{\rm gauge}$ CZs. For a uniform fermionic reference box, before known-parity simplifications this is $|B|\sum_k(1-1/\rho_k)$. 

\input{figures/figure_gauge_measurement.tex}

\paragraph{Parity copying and measured erasure.}
Let $\mathcal I_b$ contain the slab parities freshly copied in this query, let $n_b=|\mathcal I_b|$, and put
\[
 n_{k}=|\Sigma_k|,\qquad S_b=\sum_{k\in\mathcal I_b}n_{k}.
\]
$\mathcal C_{\rm par}$ computes them using $S_b$ CNOTs. After the parity-preserving local return, measuring $\bm b$ in the $X$ basis with outcomes $\bm\mu$ gives the data phase
\begin{equation}\label{eq:parity-measurement-erase}
 \sum_{\bm b}(-1)^{\bm\mu\cdot\bm b}\,\Pi_{\bm b}
 =\prod_{k\in\mathcal I_b}P_{\Sigma_k}^{\mu_k}
 =\prod_{p}Z_p^{\,\bigoplus_{k\in\mathcal I_b:\,p\in\Sigma_k}\mu_k},
\end{equation}
where $\bm b$ runs over the values of the fresh records $\mathcal I_b$, and the same product of single-qubit $Z$ gates removes that phase. 

\paragraph{Workspace and complete auxiliary counts.}
The address uses $n_R=\sum_kq_k$ qubits. Beyond it, the displayed schedule has
\begin{equation}\label{eq:auxiliary-qubits}
 n_{\rm aux}=n_{\bm f}+n_{\bm u}+n_b+n_{\bm g}
\end{equation}
qubits for wrapping flags, their Boolean history, fresh slab parities and shared gauge conditions. A known global parity gives $n_b=d-1$ when all proper-slab parities are needed. \cref{tab:auxiliary-counts} counts the chosen measured-fixup implementation. 
\begin{table}[H]
\centering\small
\begin{tabular}{@{}lrrrr@{}}
\toprule
Module, including fixup & Toffoli & CNOT & CZ: coherent; conditional \\
\midrule
Wrap flags and Boolean history & $C^{\rm flag}_{\rm AND}$ & $n_0$ & $0;\ C^{\rm flag}_{\rm AND}$ \\
Shared gauge pair & $n_{\bm g}$ & $0$ & $2C_{\rm CZ}^{\rm gauge};\ n_{\bm g}$ \\
Fresh parity records & $0$ & $S_b$ & $0;\ 0$ \\
\bottomrule
\end{tabular}
\caption{Additional workspace operations for a query for treating the fermionic sign corrections. To explain the last column, in the case of the gauge row, $2C_{\rm CZ}^{\rm gauge}$ CZ gates are coherent fanout gates and $n_{\bm g}$ are classically conditional corrections. The wrap row has $C^{\rm flag}_{\rm AND}$ classically conditional CZ corrections.}
\label{tab:auxiliary-counts}
\end{table}
The total auxiliary Toffoli count is $C^{\rm flag}_{\rm AND}+n_{\bm g}$, the CNOT count is $S_b+n_0$, and there are $2C_{\rm CZ}^{\rm gauge}$ coherent CZs plus at most $C^{\rm flag}_{\rm AND}+n_{\bm g}$ classically conditional CZs. 
\subsubsection{Measurement and fix-up in SOS}\label[appsec]{app:measurement-fixup-sos}
The one-sided SOS call performs the same Boolean openings and parity copies and one $C_{\rm CZ}^{\rm gauge}$-gate fanout, and retains its records; the adjoint call supplies the second fanout and erases the records. The measured erase of a copied parity $P_{\Sigma_k}$ is valid there only if the whole reflected local circuit $M=V^\dagger(2\Pi_{\rm out}-I)V$ commutes with $P_{\Sigma_k}$ on the full signal space, not only on its successful block: the record is copied before $M$ and measured after it, so the branch with outcome $\mu$ applies $P_{\Sigma_k}^\mu MP_{\Sigma_k}^\mu$. It suffices that the local block encoding preserves or flips the data parity on every branch, $VP_{\Sigma_k}=\pm P_{\Sigma_k}V$, as when every term of its LCU has the parity of the row; the gauges commute with $P_{\Sigma_k}$ in any case. The star circuit satisfies this, since each of its gates in \cref{fig:star-circuit} (Givens rotations, mode exchanges, diagonal phases, the two-mode $X$/$Y$ rotation, and the parity $Z_\star$) preserves the data parity. Otherwise the records are erased by the inverse fan-in, one CNOT per copied mode, and become part of the signal register about which the walk reflects.

\subsection{Homogeneous SOS rows}\label[appsec]{app:odd-rows}

Every row can be made parity homogeneous. For an even kernel $K=\sum_\alpha O_\alpha^\dagger O_\alpha$ and the reference-box parity $P_B$, put $O_{\alpha,\eta}=\tfrac12(O_\alpha+(-1)^\eta P_BO_\alpha P_B)$ for $\eta \in \{0,1\}$. Then $P_BO_{\alpha,\eta}P_B=(-1)^\eta O_{\alpha,\eta}$ and $\sum_{\alpha,\eta}O_{\alpha,\eta}^\dagger O_{\alpha,\eta}=\tfrac12(K+P_BKP_B)=K$. Importantly, every $O_{\alpha,\eta}^\dagger O_{\alpha,\eta}$ is even, and previous arguments apply. To be thorough, the normalization is not increased: we keep it by encoding the two parts of a row jointly using a Hadamard on a flag in $\ket+$ that controls the block encoding to be $O_{\alpha,0}$ or $O_{\alpha,1}$.

\begin{proof}[Proof of \cref{prop:odd-rows}]
The records $\ket{\bm\omega(\bm R),\bm b}$ have unit norm, and different $\bm b$ are orthogonal. Hence
\[
 \sum_\alpha B_{a\bm R\alpha}^\dagger B_{a\bm R\alpha}=\mathcal R_{\bm R}\Bigl[\sum_{\bm b}\Pi_{\bm b}G_{\bm R,\bm b}\Bigl(\sum_\alpha O_{a\alpha}^\dagger O_{a\alpha}\Bigr)G_{\bm R,\bm b}\Pi_{\bm b}\Bigr]\mathcal R_{\bm R}^\dagger,
\]
and the bracket contains the even operator $K_a-e_a$, so \cref{thm:local-signs} turns it into $T_{\bm R}(K_a-e_a)T_{\bm R}^\dagger$. Summing with the weights gives $H-E_{\rm SOS}$. Gauges preserve norms and the parity-copy map is an isometry, so the normalization is unchanged.
\end{proof}

%% file: figures/figure_gauge_measurement.tex
\begin{figure}[htbp]
\centering
\begin{tikzpicture}[x=.85cm,y=.85cm,font=\small,
 gate/.style={draw,fill=white,minimum height=.5cm,minimum width=.55cm,align=center},
 dot/.style={circle,fill=black,inner sep=1.5pt},
 odot/.style={circle,draw,fill=white,inner sep=1.5pt}]
\foreach \y/\lab in {0/f_{kj},-.8/b_k,-1.6/g{:}\ket0,-2.4/p_1,-3.2/p_2}{
 \draw (0,\y)--(16,\y);\node[anchor=east] at (-.2,\y) {$\lab$};
}
\draw (1,0)--(1,-1.6);\node[dot] at (1,0){};\node[odot] at (1,-.8){};
\draw[fill=white] (1,-1.6) circle (.13);\draw (.87,-1.6)--(1.13,-1.6);\draw (1,-1.73)--(1,-1.47);
\foreach \xx/\yy in {3/-2.4,4/-3.2,8/-3.2,9/-2.4}{
 \node[dot] at (\xx,-1.6){};\draw (\xx,-1.6)--(\xx,\yy);
 \node[gate] at (\xx,\yy) {$Z$};
}
\node[gate,minimum width=2.0cm,minimum height=1.35cm] at (6,-2.8) {$V_{\rm loc}$};
\node[gate] (meas) at (11,-1.6) {$M_X$};
\node[anchor=west] at (11.5,-1.95) {$\mu$};
\node[gate,minimum width=3cm,minimum height=1.35cm] (fixup) at (14,-.4) {$(Z_f\CZ_{f,b})^{\mu}$};
\draw[double,double distance=1.4pt,-{Stealth}] (meas.east)--(12,-1.6)--(12,-.4)--(fixup.west);
\node[anchor=west] at (16.2,-1.6) {reset};
\node[anchor=north,align=center] at (1,-3.65) {compute\\$g=f_{kj}(1\oplus  b_k)$};
\node[anchor=north] at (3.5,-3.65) {$\mathcal Z$};
\node[anchor=north] at (8.5,-3.65) {$\mathcal Z$};
\node[anchor=north,align=center] at (13.1,-3.65) {measure $g$ and correct\\its two parent qubits};
\end{tikzpicture}
\caption{A shared gauge condition across the complete local operation. Here $r_k(p_1)=r_k(p_2)=j$; further matching modes receive the same CZ fanout. The open control tests $b_k=0$. One Toffoli computes the condition, which survives both fanouts, and an $X$ measurement with the displayed Clifford correction erases it. For a non-SOS query $V_{\rm loc}=U^{\rm loc}$; for SOSSA it is $U_{\rm loc}^\dagger\mathrm{REF}\,U_{\rm loc}$ where REF is the reflection about the successful outputs of $U_{\rm loc}$ (the local signal of \cref{fig:sos-detailed}, or $Z_\star$ for the star, \cref{fig:star-circuit}). Other wrapping and parity groups are handled identically.}
\label{fig:gauge-measurement}
\end{figure}
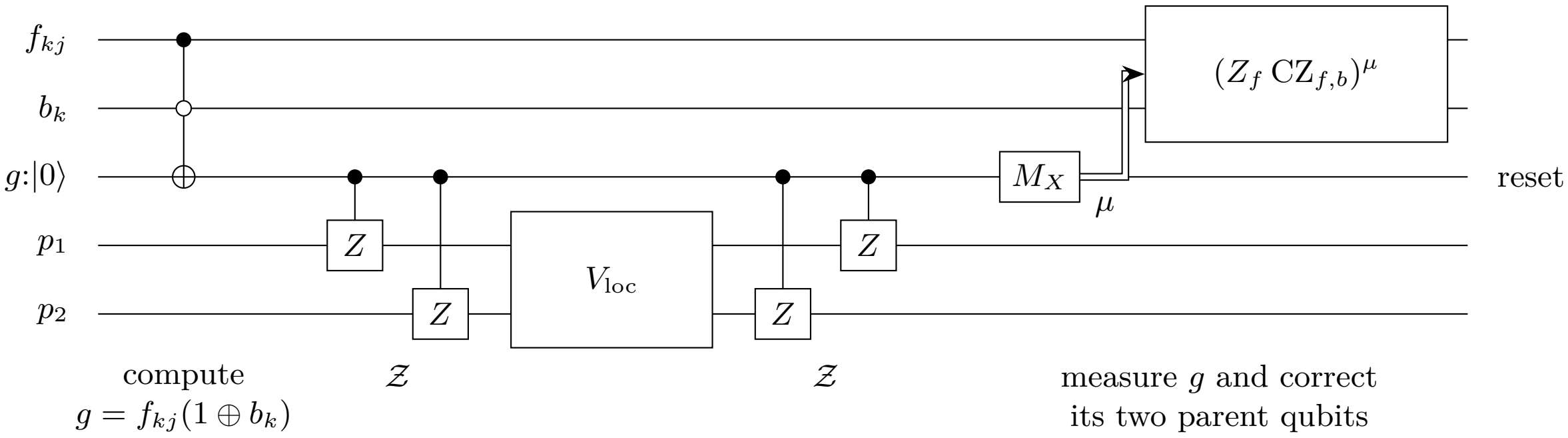

%% file: appendices/app_localdictionary.tex
\section{Local interaction dictionary and its signs}\label[appsec]{app:localdictionary}
To showcase the generality of our framework and complete the instructions needed to instantiate it for a large collection of interesting Hamiltonians, we present the many types of interactions our framework can address, and how the sign due to fermionic permutation can be calculated for each. This list is non-exhaustive.

First, we recall some equations. Let $\eta_M(\bm r)$ be the number of creation or annihilation factors of interaction $M$ in cell $\bm r$, modulo two. Its \emph{odd-cell footprint} is the set with $\eta_M(\bm r)=1$. Every even monomial, possibly multiplied by \textit{direct}-spin operators, meaning acting on a spin stored directly on qubits (outside the JW encoding), follows the single rule below where $\Sigma$ is the disjoint union of two contiguous blocks $\Omega_1,\Omega_2$:
\begin{equation}\label{eq:interaction-sign-rule}
 \mathrm{Odd}_{\Omega_1}(M)=\bigoplus_{\bm r\in \Omega_1}\eta_M(\bm r),\qquad
 D_{\Omega_1\Omega_2}MD_{\Omega_1\Omega_2}=(-P_\Sigma)^{\mathrm{Odd}_{\Omega_1}(M)}M.
\end{equation}
\cref{tab:interaction-signs} lists the interaction families that form the basis of a large collection of interesting Hamiltonians in condensed-matter physics. We define the notations and terminology in the table. $i,j$ denote cells, $o,o'$ internal orbital/spin labels, $n_i$ a local density, and $\bm S_i$ a direct-spin operator. An electronic spin/orbital observable and its exchange interaction have the forms
\[
 \cX_i[M]=\sum_{o,o'}c_{io}^\dagger M_{oo'}c_{io'},\qquad
 H_{\rm ex}(i,j)=J_{ij}\cX_i[M]\cX_j[M'],
\]
where $M,M'$ are fixed Hermitian matrices acting on the internal labels and $J_{ij}$ is the coupling. Spin observables use Pauli spin matrices divided by two; orbital observables use the corresponding orbital matrices. Thus $\cX_i[M]$ is an electronic bilinear, distinct from the single-qubit Pauli $X_i$.

For orbitals $o,o'$ in the same cell, define the electronic spin and an onsite Hund exchange by
\[
 \bm s_{io}=\tfrac12\sum_{\sigma,\tau}
 c_{io\sigma}^\dagger\bm\sigma_{\sigma\tau}c_{io\tau},
 \qquad
 H_{\rm Hund}(i)=\sum_{o<o'}J^{\rm H}_{oo'}\,\bm s_{io}\cdot\bm s_{io'}.
\]
Here $\bm\sigma=(\sigma_x,\sigma_y,\sigma_z)$ are the two-dimensional Pauli matrices, and the signed $J^{\rm H}_{oo'}$ absorbs the coupling convention. Onsite pair hopping is $c_{io\uparrow}^\dagger c_{io\downarrow}^\dagger c_{io'\downarrow}c_{io'\uparrow}+\mathrm{h.c.}$. Both expressions contain four fermionic factors in one cell.

A projected operator is $\widetilde c_{io\sigma}=c_{io\sigma}(1-n_{io\bar\sigma})$, with $\bar\sigma$ the opposite spin. The pair operator $\Delta_{io,jo'}=c_{io\uparrow}c_{jo'\downarrow}-c_{io\downarrow}c_{jo'\uparrow}$ has one fermionic factor at each endpoint. Each table entry also applies to its Hermitian conjugate. 

For one spinful orbital per cell, the full $t$--$J$ bond interaction combines projected hopping and exchange:
\begin{equation}
 h_{ij}^{tJ}
 =-t_{ij}\sum_{\sigma=\uparrow,\downarrow}
 \left(
   \widetilde c_{i\sigma}^{\dagger}\widetilde c_{j\sigma}
   +\widetilde c_{j\sigma}^{\dagger}\widetilde c_{i\sigma}
 \right)
 +J_{ij}\left(\bm s_i\cdot\bm s_j-\frac14 n_i n_j\right).
 \label{eq:tJ-bond}
\end{equation}
Here $t_{ij}$ and $J_{ij}$ are real hopping and exchange couplings,
\[
 n_i=\sum_\sigma c_{i\sigma}^{\dagger}c_{i\sigma},
 \qquad
 \bm s_i=\frac12\sum_{\sigma,\tau}
 c_{i\sigma}^{\dagger}\bm\sigma_{\sigma\tau}c_{i\tau},
\]
and $\bm s_i$ is the electronic spin. The model acts in the subspace with no doubly occupied cells, $n_{i\uparrow}n_{i\downarrow}|\psi\rangle=0$ for every $i$. The Hamiltonian is $H_{tJ}=\sum_{\langle i,j\rangle}h_{ij}^{tJ}$, with each interacting pair counted once. The projected hopping has odd-cell footprint $\{i,j\}$ and follows the hopping sign rule under $D_{AB}$. Both the spin-exchange and density terms are fermion-parity even in each cell and are unchanged under $D_{AB}$.

For four distinct cells $1,2,3,4$, the pair-ring term defines
\[
\Delta_{13}^\dagger\Delta_{24} + \text{h.c.} \propto (c_{1o_1\uparrow}^\dagger c_{3o_3\downarrow}^\dagger -c_{1o_1\downarrow}^\dagger c_{3o_3\uparrow}^\dagger)(c_{4o_4\downarrow} c_{2o_2\uparrow} -c_{4o_4\uparrow} c_{2o_2\downarrow}) + \text{h.c.}
\]

\begingroup
\small\renewcommand{\arraystretch}{1.16}
\begin{longtable}{@{}>{\raggedright\arraybackslash}p{.32\linewidth}>{\raggedright\arraybackslash}p{.31\linewidth}>{\raggedright\arraybackslash}p{.31\linewidth}@{}}
\caption{Exchange signs for local interaction families, all an instantiation of the last row's rule. ``Separated'' means an odd number of footprint cells lies in $\Omega_1$.}\label{tab:interaction-signs}\\
\toprule
Interaction & Odd-cell footprint & Multiplier under $D_{AB}$ \\
\midrule\endfirsthead
\toprule Interaction & Odd-cell footprint & Multiplier under $D_{AB}$ \\
\midrule\endhead
\bottomrule\endfoot
Onsite density, Hubbard $U$, interorbital density & Empty & $1$ \\
Onsite crystal field or atomic spin--orbit coupling, $c_{io}^\dagger h_{oo'}c_{io'}$ & Empty & $1$ \\
Hopping $c_{io}^\dagger c_{jo'}$, including spin/orbital changing & $i,j$ & $-P_\Sigma$ if separated; otherwise $1$ \\
Onsite pairing $c_{io}^\dagger c_{io'}^\dagger$ & Empty & $1$ \\
Intersite pairing $c_{io}^\dagger c_{jo'}^\dagger$ & $i,j$ & Same as hopping \\
Intersite density $n_i n_j$ & Empty & $1$ \\
Onsite Hund exchange or pair hopping & Empty (four factors in one cell) & $1$ \\
Electronic spin/orbital exchange $\cX_i[M]\cX_j[M']$ & Empty (two factors per cell) & $1$ \\
Direct-spin Heisenberg, XYZ, or $J$--$K$--$\Gamma$--$\Gamma'$ & No fermionic factors & $1$ \\
Onsite Kondo $\bm S_i\cdot\bm s_i$, with electronic spin $\bm s_i$ & Empty (one onsite bilinear) & $1$ \\
Projected or density-assisted hopping, $\widetilde c_{io}^\dagger\widetilde c_{jo'}$ & $i,j$ & Same as hopping \\
Full $t$--$J$ interaction & Hopping: $i,j$; exchange: empty & Apply the two rules to the respective components \\
Quartic distribution $4$ or $2+2$ across cells & Empty & $1$ \\
Quartic distribution $3+1$ or $2+1+1$ & The two cells with odd fermionic multiplicity & Same as hopping \\
Quartic distribution $1+1+1+1$ & All four cells & $-P_\Sigma$ for a $1+3$ cut; $1$ for $0+4$ or $2+2$ \\
Pair ring $\Delta_{13}^\dagger\Delta_{24}$ on four distinct cells & All four vertices & $1$ for an axis cut separating $2+2$; $-P_\Sigma$ for $1+3$ \\
General even fermionic monomial, with any direct-spin factors & Cells with odd fermionic multiplicity & $(-P_\Sigma)^{\mathrm{Odd}_{\Omega_1}(M)}$ from \cref{eq:interaction-sign-rule} \\
\end{longtable}
\endgroup

%% file: appendices/app_spin_ordering.tex
\section{Spin-minor and spin-major Jordan--Wigner orders}\label[appsec]{app:spinordering}
Here, we will review the seemingly inconsistent choices we made regarding the JW ordering as it pertains to spin, and explain why in each case we did so.
\begin{itemize}
\item \emph{General construction: spin-minor.} The JW order lists the modes of each unit cell consecutively, so spin is the fastest index. For the star this is the external order of \cref{app:hybrid}: mode $(x,y,\sigma)$ on wire $2(xL+y)+\sigma$, so a column is a block of $2L$ consecutive modes and a site a block of two.
\item \emph{ASER $2\times2$: spin-major from the start.} We use $j(\sigma,x,y)=\sigma L^2+xL+y$, all modes of one spin before those of the other, and switch the gathered strip to $\sigma L^2+2y+x$. The two spin species are then two copies of a spinless problem: the same towers route both, the strip parities and the gauge are per spin (\cref{app:aser-plaquette}), and the interaction $Z_{r\uparrow}Z_{r\downarrow}$ carries no string.
\item \emph{Star: spin-minor up to the local circuit, then spin-major.} The local circuit of \cref{app:star} uses $C,N,E,S,W$ for spin up and then for spin down, because the star couples the two spins only through the center parity $Z_{C\uparrow}Z_{C\downarrow}$ and the label-controlled spin exchange; the neighbor rotations act within one spin. The local reorder of \cref{app:hybrid} converts between the orders with a fixed Clifford circuit.
\end{itemize}
Both last choices are \textit{conveniences} for this model: the hopping preserves spin, the interaction is diagonal, and the leading routing cost is the same in either order. However, spin-major is a \textit{poor} general choice. A term that changes spin, of which are quite a few in \cref{tab:interaction-signs}, such as $c^\dagger_{i\uparrow}c_{j\downarrow}$ from spin--orbit coupling or a transverse field, couples the two halves of the chain: its JW string runs over about $N/2$ modes, and its support splits into two distant pieces that the router would have to bring together separately. In the spin-minor order every local term, spin-changing or not, acts on a bounded segment of the chain once its unit cells are routed. Inside the reference box any order costs $O(1)$, so the local order can be chosen for the local circuit.

%% file: appendices/app_reuse.tex
\section{Reuse of the outermost layer: eigenvalue extraction}\label[appsec]{app:reuse}
For the sake of completeness, we show the linear algebra behind the eigenvalue extraction. Let \(\mathsf{sys}\) denote all registers on which \(\Theta \) acts, including \(c\) and the system register. Keep the fresh qubit \(\tau\) as the last tensor factor. Assume
\[
\cT=\cT^\dagger,\qquad \cT^2=I,\qquad [\Theta,\cT]=0,
\]
and define
\[
\Pi_b=\frac{I+(-1)^b\cT}{2},\qquad b\in\{0,1\}.
\]
Thus \(\cT \Pi_b=(-1)^b\Pi_b\), \(\Pi_0+\Pi_1=I\), and \([\Theta ,\Pi_b]=0\). Writing \(C=\mathsf C_c(\cT)\),
\[
C=|0\rangle\langle0|_c\otimes I
  +|1\rangle\langle1|_c\otimes \cT,
\]
we have
\[
C\Pi_b=Z_c^b\Pi_b.
\]
Consequently, for the desired unitary \(\mathcal U=C\Theta C\),
\begin{align}
\mathcal U \Pi_b &=C\Theta Z_c^b\Pi_b =C\Pi_b\Theta Z_c^b =Z_c^b\Pi_b\Theta Z_c^b\nonumber \\
&=Z_c^b\Theta Z_c^b\Pi_b.\label{eq:reuse-sector}
\end{align}
We used commutation with \(\Pi_b\); we do not assume that \(\Theta \) commutes with \(Z_c\). Extract the eigenvalue into \(\tau\) with
\[
E_\cT=\Pi_0\otimes I_\tau+\Pi_1\otimes X_\tau.
\]
For an arbitrary input \(|\psi\rangle_{\mathsf{sys}}\),
\[
E_\cT\bigl(|\psi\rangle|0\rangle_\tau\bigr)
=\sum_{b=0}^1 \Pi_b|\psi\rangle|b\rangle_\tau.
\]
We now apply the two CZ gates around \(\Theta \). Since
\[
CZ_{c,\tau}=\sum_{b=0}^1Z_c^b\otimes|b\rangle\langle b|_\tau,
\]
the state evolves as
\[
\begin{aligned}
E_\cT\bigl(|\psi\rangle|0\rangle_\tau\bigr) &= \sum_b\Pi_b|\psi\rangle|b\rangle
\xrightarrow{CZ_{c,\tau}}
\sum_bZ_c^b\Pi_b|\psi\rangle|b\rangle \xrightarrow{\Theta \otimes I_\tau}
\sum_b\Theta Z_c^b\Pi_b|\psi\rangle|b\rangle \xrightarrow{CZ_{c,\tau}}
\sum_bZ_c^b\Theta Z_c^b\Pi_b|\psi\rangle|b\rangle\\
&\overset{(\ref{eq:reuse-sector})}{=}
\sum_b\mathcal U \Pi_b|\psi\rangle|b\rangle.
\end{aligned}
\]
Then we take the measurement bra to obtain the Kraus operator. For outcome \(\mu\in\{0,1\}\), the measured \(X\)-basis vector is
\[
|\mu_X\rangle
=\frac{|0\rangle+(-1)^\mu|1\rangle}{\sqrt2},
\qquad
\langle\mu_X|b\rangle=\frac{(-1)^{\mu b}}{\sqrt2}.
\]
The unnormalized conditional data state is \(M_\mu|\psi\rangle\), where, directly from the circuit,
\[
M_\mu
=(I_{\mathsf{sys}}\otimes\langle\mu_X|)
\,CZ_{c,\tau}(\Theta \otimes I_\tau)CZ_{c,\tau}E_\cT\,
(I_{\mathsf{sys}}\otimes|0\rangle).
\]
Using previous equations,
\[
\begin{aligned}
M_\mu|\psi\rangle
&=\sum_b\langle\mu_X|b\rangle\,\mathcal U \Pi_b|\psi\rangle=\frac1{\sqrt2}\mathcal U
   \bigl(\Pi_0+(-1)^\mu \Pi_1\bigr)|\psi\rangle=\frac1{\sqrt2}\mathcal U \cT^\mu|\psi\rangle=\frac1{\sqrt2}\cT^\mu\mathcal U|\psi\rangle.
\end{aligned}
\]
Here \(\Pi_0+\Pi_1=I\), \(\Pi_0-\Pi_1=\cT\), and the last step uses \([\mathcal U,\cT]=0\). Therefore
\[
M_\mu=\frac1{\sqrt2}\cT^\mu\mathcal U.
\]
Lastly, we apply the outcome-dependent correction. Applying \(\cT^\mu\) gives the corrected Kraus operator
\[
\cT^\mu M_\mu
=\frac1{\sqrt2}\cT^{2\mu}\mathcal U
=\frac1{\sqrt2}\mathcal U.
\]
For a normalized input, each outcome has probability
\[
\Pr(\mu)=\langle\psi|M_\mu^\dagger M_\mu|\psi\rangle=\frac12.
\]
After conditioning and normalizing, either corrected branch is exactly \(\mathcal U|\psi\rangle\), including when \(|\psi\rangle\) is a superposition of the two eigenspaces of \(\cT\).

\subsection{Small simplification to the reuse circuit}
\begin{figure}[ht]
\centering
\resizebox{0.92\linewidth}{!}{\input{figures/fig_record_circuit.tex}}
\caption{The record of one residue tree at an interior boundary. (a) Textbook phase estimation of the tower $\cT$ on the record $\tau$, with $\CZ$ kickbacks from the controls $c$ before and $c'$ after the middle operation $\Theta $. (b) The circuit that is costed, obtained from (a) with $\Had\CZ\Had=\CNOT$: the record-controlled tower stands where the scatter's level-0 tower was, and the next gather starts at level 1.}
\label{fig:record}
\end{figure}
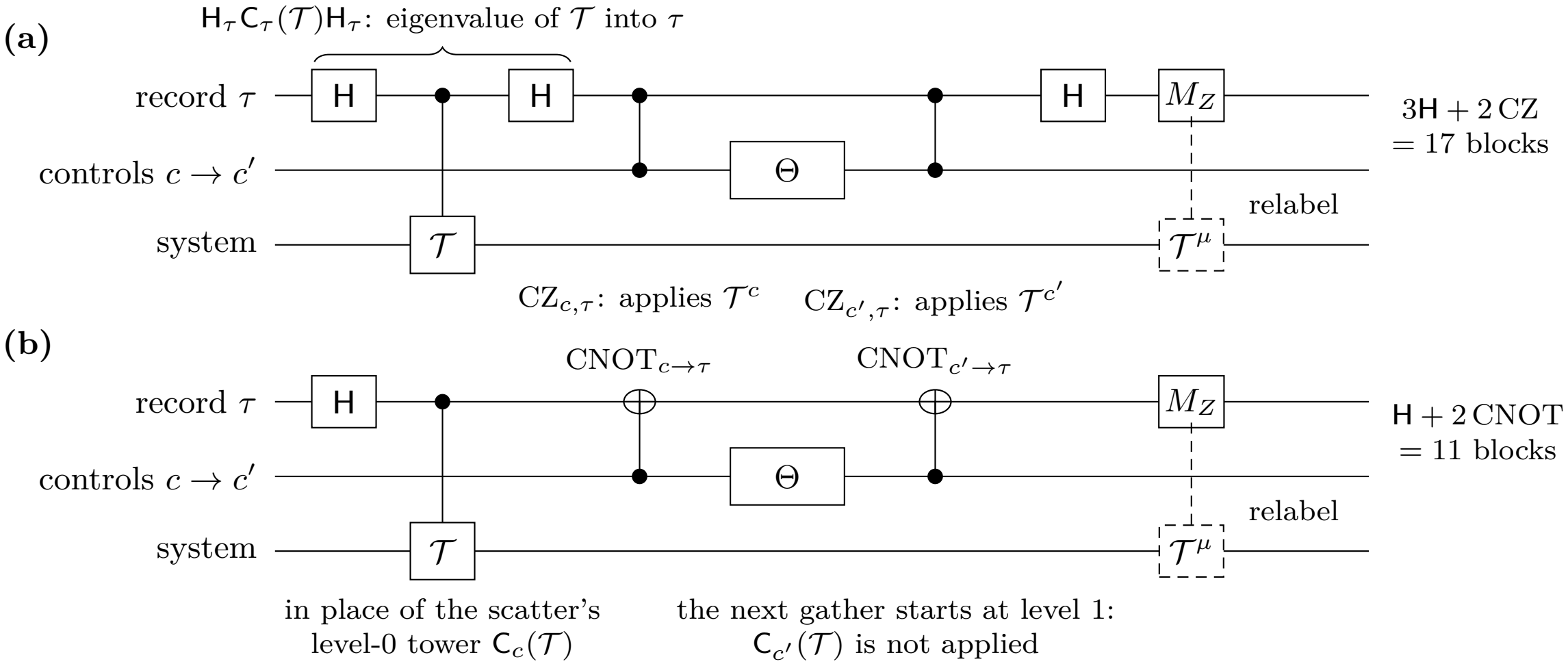

\label[appsec]{app:reusesimplified}
In our QREs, a small simplification is made to the reuse circuit, later also used in \cref{sec:resources}. The reuse is really a phase estimation of $\cT$ on the record. In its textbook form $\Had_\tau\mathsf C_\tau(\cT)\Had_\tau$ writes the eigenvalue into $\tau$, controlled-$Z$ gates from $c$ and $c'$ (which is the value of the control after application of $\Theta $) apply the two controlled calls as phases, and a Hadamard precedes the measurement. Because $\Had_\tau\CZ_{c,\tau}\Had_\tau=\CNOT_{c\to \tau}$ and $\Theta $ does not act on $\tau$, these Hadamards cancel in pairs, which leaves one Hadamard and two CNOTs per record. This is illustrated in \cref{fig:record}.

%% file: figures/fig_record_circuit.tex
\begin{tikzpicture}[x=0.95cm,y=0.72cm,
  gate/.style={draw,fill=white,minimum width=0.62cm,minimum height=0.5cm,inner sep=1.5pt,font=\small},
  ctrldot/.style={circle,fill,inner sep=1.5pt},
  lbl/.style={font=\small,anchor=east},
  note/.style={font=\footnotesize,align=center}]
 \foreach \oy/\panel in {0/a,-4.1/b}{
  \begin{scope}[shift={(0,\oy)}]
   \foreach \y/\name in {2/{record $\tau$},1/{controls $c\to c'$},0/{system}}{
     \draw (0.3,\y)--(11.4,\y);
     \node[lbl] at (0.25,\y) {\name};}
   \node[font=\small\bfseries,anchor=west] at (-2.6,2.75) {(\panel)};
   \node[gate] at (1,2) {$\Had$};
   \draw (2,2)--(2,0); \node[ctrldot] at (2,2) {};
   \node[gate,minimum height=0.55cm] at (2,0) {$\cT$};
   \node[gate,minimum width=1.1cm,minimum height=0.55cm] at (5.5,1) {$\Theta$};
   \node[gate] at (9.6,2) {$M_Z$};
   \draw[densely dashed] (9.6,1.72)--(9.6,0.28);
   \node[gate,densely dashed] at (9.6,0) {$\cT^{\mu}$};
   \node[note,anchor=west] at (10.05,0.55) {relabel};
  \end{scope}}
 \node[gate] at (3,2) {$\Had$};
 \draw (4,2)--(4,1); \node[ctrldot] at (4,2) {}; \node[ctrldot] at (4,1) {};
 \draw (7,2)--(7,1); \node[ctrldot] at (7,2) {}; \node[ctrldot] at (7,1) {};
 \node[gate] at (8.4,2) {$\Had$};
 \draw[decorate,decoration={brace,amplitude=4pt}] (0.7,2.45)--(3.3,2.45)
   node[midway,above=4pt,note] {$\Had_\tau\mathsf C_\tau(\cT)\Had_\tau$: eigenvalue of $\cT$ into $\tau$};
 \node[note] at (4,-0.75) {$\CZ_{c,\tau}$: applies $\cT^{c}$};
 \node[note] at (7,-0.75) {$\CZ_{c',\tau}$: applies $\cT^{c'}$};
 \node[note,anchor=west] at (11.5,1.6) {$3\Had+2\CZ$\\$=17$ blocks};
 \begin{scope}[shift={(0,-4.1)}]
  \draw (4,2)--(4,1); \node[ctrldot] at (4,1) {};
  \draw (4,2) circle (0.16); \draw (3.84,2)--(4.16,2) (4,1.84)--(4,2.16);
  \draw (7,2)--(7,1); \node[ctrldot] at (7,1) {};
  \draw (7,2) circle (0.16); \draw (6.84,2)--(7.16,2) (7,1.84)--(7,2.16);
  \node[note] at (2,-1.05) {in place of the scatter's\\level-0 tower $\mathsf C_c(\cT)$};
  \node[note] at (4,2.55) {$\CNOT_{c\to \tau}$};
  \node[note] at (7,2.55) {$\CNOT_{c'\to \tau}$};
  \node[note] at (6.6,-1.05) {the next gather starts at level 1:\\$\mathsf C_{c'}(\cT)$ is not applied};
  \node[note,anchor=west] at (11.5,1.6) {$\Had+2\CNOT$\\$=11$ blocks};
 \end{scope}
\end{tikzpicture}

%% file: appendices/app_synthillation.tex
\section{Shared-control synthillation}\label[appsec]{app:synthillation}

For $b_{\rm batch}$ gates sharing the qubit $c$, the resource state of \cref{eq:shared-resource} implements $\prod_i\CCZ_{c,x_i,y_i}$ by teleportation. Campbell and Howard showed how to distill such states directly from $4b_{\rm batch}+4$ noisy $T$ states~\cite[Sec.~IV.C]{campbell2017unified} instead of the independent $8b_{\rm batch}$.

\paragraph{Minimizing PPR weights.}
A distillation circuit of this type prepares $\ket+$ on $k$ output and $r$ check qubits, applies $n_T$ commuting $\pi/8$ Pauli-product rotations (PPRs), which are of the form $\exp(-i \epsilon_j\pi P_j/8)$ where $P_j=\bigotimes_iZ_i^{\mathsf G_{ij}}$ and $\epsilon_j \in \{-1,1\}$, and post-selects the checks. Write $\mathsf G=\binom{\mathsf K}{\mathsf S}$ with output rows $\mathsf K$ and check rows $\mathsf S$. The transformations
\begin{equation}
 \mathsf S'=\mathsf B\mathsf S,\qquad \mathsf K'=\mathsf K+\mathsf A\mathsf S,\qquad \mathsf B\in{\rm GL}(r,\mathbb F_2),\ \mathsf A\in\mathbb F_2^{k\times r}
\end{equation}
preserve the check space and the coset of every output row. Hence they leave the acceptance probability and the accepted logical errors unchanged: for an input error vector $\bm e$ the syndrome becomes $\mathsf B\mathsf S\bm e$ and the logical error $\mathsf K\bm e+\mathsf A\mathsf S\bm e$. At the circuit level, we first choose a basis of the check space that minimizes the total Hamming weight of $\mathsf S$. This change of basis can be implemented by row operations among the check rows, using CNOTs between check qubits. Let $U$ denote the Pauli-product rotation circuit in this basis, including any Clifford correction. Immediately after $U$, we insert a CNOT network $V$ in which each CNOT has a logical qubit as its control and a check qubit as its target. These CNOTs can be absorbed into the final $X=+1$ postselection on their targets, so inserting $V$ preserves the accepted output. We then commute $V$ backwards through $U$, giving $VU=(VUV^\dagger)V$. In the conjugated circuit $VUV^\dagger$, each CNOT adds its target check row to its control logical row. We can therefore add any linear combination of the chosen $\mathsf S$ rows to each $\mathsf K$ row, and we choose a minimum-weight representative for each logical row independently. Finally, the CNOTs at the input are absorbed because their check targets are prepared in $\ket{+}$. The resulting circuit implements the same accepted output with minimum total Hamming weight of $\mathsf G$ within this equivalence class.

\begin{figure}[ht]
\centering
\includegraphics[width=.9\linewidth]{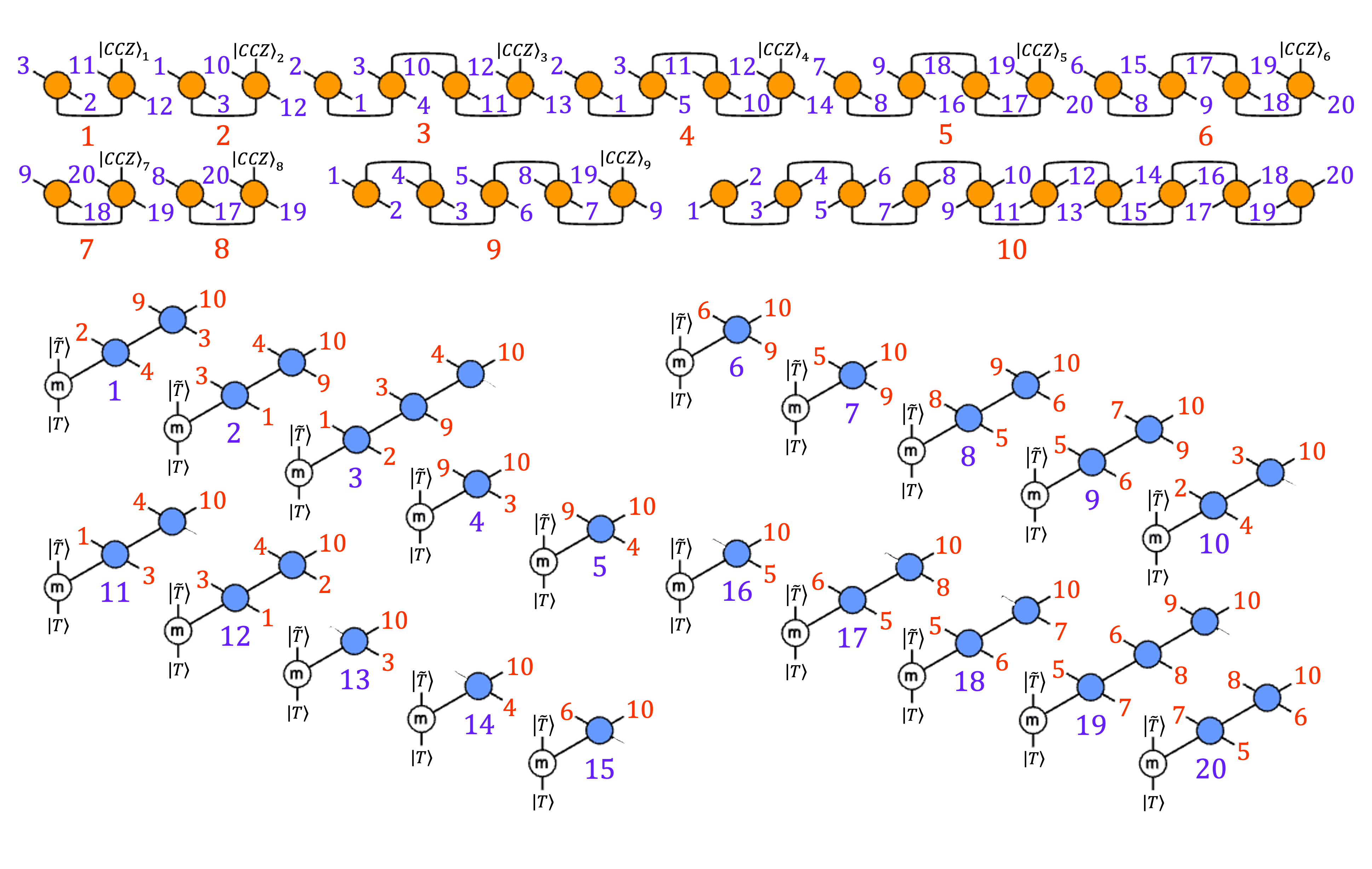}
\caption{Layout of the four-gate shared-control factory: the orange $Z$ spider islands are labeled with red-orange numbers corresponding to qubits 1-10. Qubit 10 is the check qubit and had no output as it is measured in the $X$ basis. The blue $X$ spider islands are labeled with blue-purple numbers corresponding to the 20 PPRs in the distillation circuit. The M blocks are the same as the magic state blocks from Figure 19c in \cite{litinski2022active} and take $T$ state inputs and output stale $T$ states, which are reactively measured in the $X$ basis if no correction is needed or the $Z$ basis otherwise. The legs with numbers show how the islands connect. Each spider corresponds to a surface code spacetime block, the diagonal legs are mergers, and the vertical connections correspond to Bell state preparations or measurements. There are $93$ spiders in total, therefore, a full distance $b_{batch}=4$ factory costs 93 $(d,d,d)$ blocks.}
\label{fig:factory}
\end{figure}

\paragraph{The four-gate factory.}
For $b_{\rm batch}=4$ there are nine output qubits, one check qubit and twenty rotations, with the supports of \cref{tab:shared-four}. Qubit 9 is the shared qubit and the pairs $(1,2),(3,4),(5,6),(7,8)$ are the other qubits of the four gates. With $\epsilon_j=-1$ for $j\in\{1,2,6,7,12,13,14,17,18,19\}$ and $+1$ otherwise, the phase of the rotations on a computational state $\bm z\in\mathbb F_2^{10}$ satisfies
\begin{equation}
 \sum_{j=1}^{20}\epsilon_j\,(\mathsf G_{:,j}\cdot\bm z\bmod2)\equiv4z_9(z_1z_2+z_3z_4+z_5z_6+z_7z_8)\pmod8,
\end{equation}
which we checked on all $2^{10}$ strings. After accepting the $X$ outcome $+1$ on qubit 10, the output is exactly $\ket{\Psi_4}$ with no residual Clifford phase. The row weights add up to $78$, of which $58$ are in the output rows. \Cref{fig:factory} shows the factory layout.

\begin{table}[h]
\centering\small
\begin{tabular}{clc}
\toprule
Row & Nonzero columns of $\mathsf G$ & Weight\\
\midrule
1 & $2,3,11,12$ & 4\\
2 & $1,3,10,12$ & 4\\
3 & $1,2,3,4,10,11,12,13$ & 8\\
4 & $1,2,3,5,10,11,12,14$ & 8\\
5 & $7,8,9,16,17,18,19,20$ & 8\\
6 & $6,8,9,15,17,18,19,20$ & 8\\
7 & $9,18,19,20$ & 4\\
8 & $8,17,19,20$ & 4\\
9 & $1,2,3,4,5,6,7,8,9,19$ & 10\\
10 (check) & $1,\ldots,20$ & 20\\
\bottomrule
\end{tabular}
\caption{Rotation supports of the four-gate shared-control factory. Rows 1--9 are output rows, row 10 the check.}
\label{tab:shared-four}
\end{table}

\paragraph{State injection.}
The state is injected by measuring $ZZ$ between each data qubit and its resource qubit, then the resource qubits in the $X$ basis. With $ZZ$ outcomes $(-1)^a$ on the shared qubit and $(-1)^{\beta_i},(-1)^{\gamma_i}$ on the pair $(x_i,y_i)$, and $X$ outcomes $\bm\nu$, the correction is, up to a global phase or classically correctable bit flip,
\begin{equation}
 Z^{\bm\nu}\,Z_c^{\bigoplus_i\beta_i\gamma_i}\prod_{i=1}^bZ_{x_i}^{a\gamma_i}Z_{y_i}^{a\beta_i}\,\CZ_{x_i,y_i}^a\,\CZ_{c,y_i}^{\beta_i}\,\CZ_{c,x_i}^{\gamma_i}.
\end{equation}
It is obtained by taking the Boolean difference of $c\sum_ix_iy_i$ at the measured shift; the cubic terms cancel and only Clifford corrections remain.

\begin{figure}[ht]
\centering
\includegraphics[width=.9\linewidth]{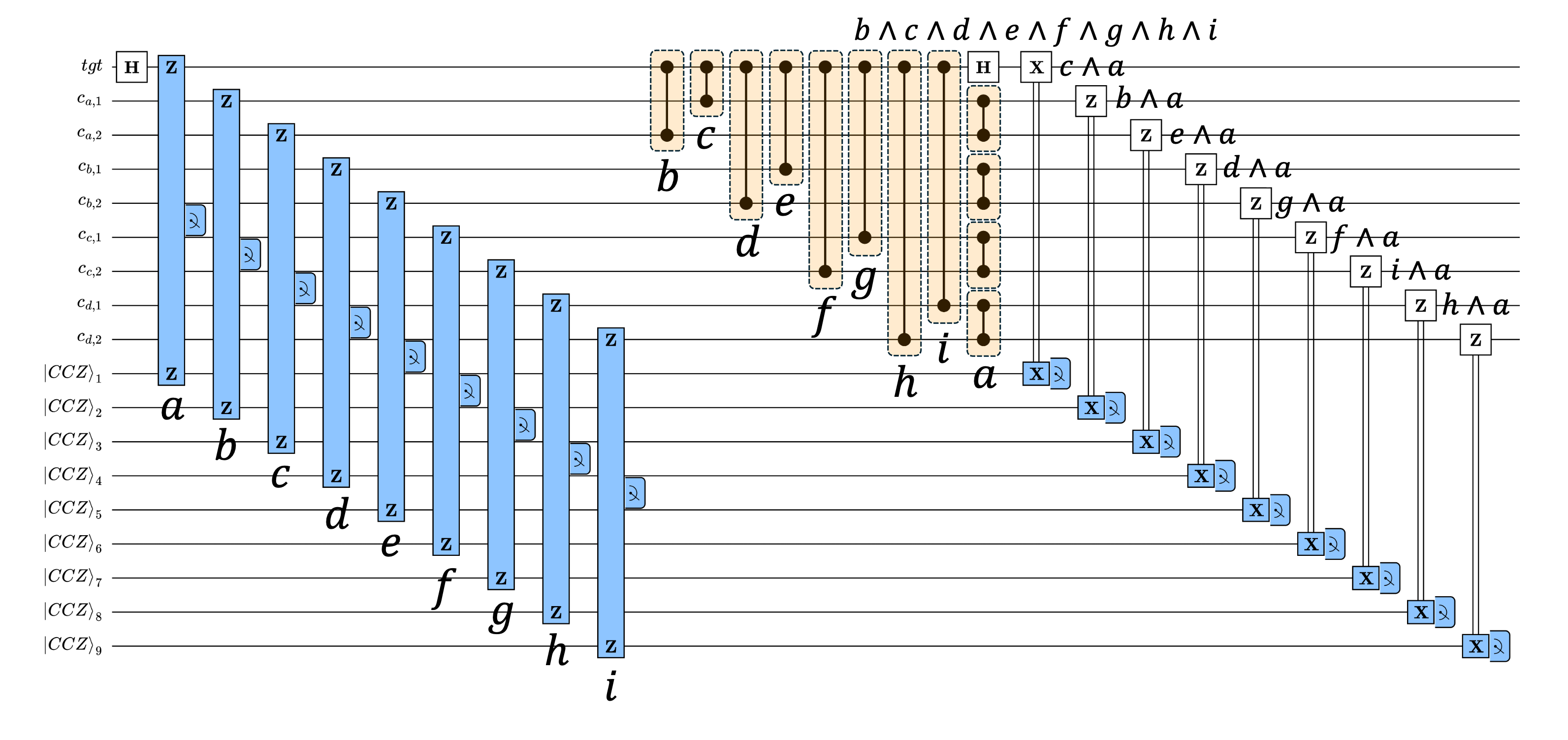}
\caption{Joint injection of a shared-control resource state. The lettered blue boxes are Pauli product $ZZ$ measurements, whose outcomes determine the presence of reactive CZ gates in the dashed boxes; the single qubit blue boxes are $X$ basis measurements and their outcomes, combined with the $ZZ$ measurements, determine the presence of the Pauli corrections (white boxes); H boxes are Hadamard gates. The drawing shows $b_{\rm batch}=4$, but can be generalized to other batch sizes by following the pattern.}
\label{fig:injection}
\end{figure}

\begin{figure}[ht]
\centering
\includegraphics[width=.8\linewidth]{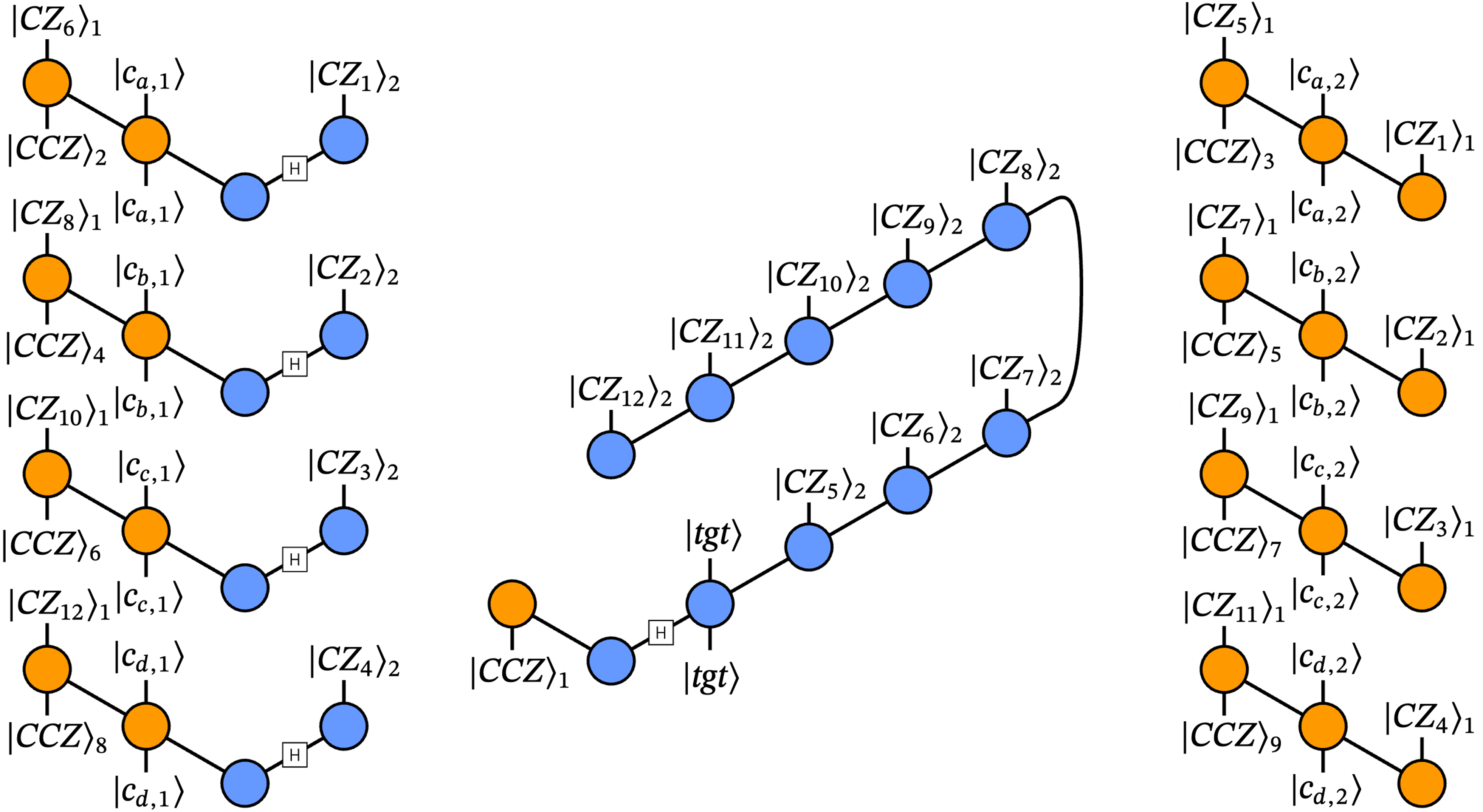}
\caption{The orientated ZX diagram for the $b_{batch}=4$ injection circuit shown in \cref{fig:injection}. The $\ket{CZ_i}_1$ and $\ket{CZ_i}_2$ are reactively measured in the bell basis if their corresponding CZ correction is required, else they are measured in the the $X$ and $Z$ basis respectively. $i\le4$ correspond to the CZ dependent on outcome $a$, $i=5$ to $b$, $i=6$ to $c$, $i=7$ to $d$, $i=8$ to $e$, $i=9$ to $f$, $i=10$ to $g$, $i=11$ to $h$, $i=12$ to $i$. In total there are 39 spiders corresponding to 39 blocks.}
\label{fig:injection_zx}
\end{figure}

The layout of \cref{fig:injection} gives an injection volume of $9b_{\rm batch}+3$ blocks, see \cref{fig:injection_zx}. The conditional CZ gates are either teleported into the circuit with a Bell measurement or removed using single qubit measurements as in Figure 14 of \cite{litinski2022active}.

\paragraph{Active volume.}
The drawn factory contains $93$ spiders, corresponding to 93 blocks. However, the height of each block (temporal axis) can be halved while maintaining a $O(10^{-10})$ logical error rate, increasing from $1.90\times10^{-10}$, the error rate of the distillation code, to $2.74\times10^{-10}$. This halves the volume to $93/2$. Each of its twenty input $T$ states costs $35/(16\cdot0.985)$ blocks: they are the inexpensive first-stage states of the two-stage construction of Litinski and Nickerson~\cite[Sec.~5]{litinski2022active}, not the final high-fidelity $T$ resource priced at 25 blocks elsewhere in this paper. The distillation protocol has the acceptance probability $p_4=0.9999788$ and an injection volume of 39. We add, a conservative, 10 blocks to capture overheads related to the noisy $T$ state preparations, which are used to create the twenty once-distilled $T$ states. The total active volume needed to compute 4 Toffolis which share the same target is 
\begin{equation}
 V_4=\frac{93/2+20\cdot35/(16\cdot0.985)}{p_4}+39+10=139.92\approx140 .
\end{equation}
Four independent CCZ preparations and injections cost $4(35+12)=188$ blocks, so the batch saves $25.5\%$. Batches of two and three cost $75.15$ and $107.53$ blocks. For a tower of $n$ gates the cheapest partition follows from $A_{\rm part}(n)=\min_{1\le j\le\min(4,n)}\{A_{\rm part}(n-j)+A_j\}$ with $(A_1,\ldots,A_4)=(47,75.15,107.53,140)$.

\paragraph{Errors.} The distillation protocol involves two error detecting codes, the distillation code itself and the surface code that protects the Clifford distillation circuit. The overall logical error rate (LER) is a product of these codes and is limited by the weaker code. For example, if the Clifford circuit has an LER much lower than the distillation code, the overall LER is approximately the LER of the distillation code. Here we fix the distillation code at $d=2$ and tune the surface code distances.

The LER of the distillation code is quadratic in the error rate $p$ of its input $T$ states, about $28.1p^2$, $66.1p^2$, $120p^2$ and $190p^2$ for batches of one to four gates. The inputs are first-stage $T$ states with $p\approx10^{-6}$, which for a physical Pauli error rate of $p_{phys}=10^{-3}$, gives output errors $\epsilon_b$ of $2.81\times10^{-11}$, $6.61\times10^{-11}$, $1.20\times10^{-10}$ and $1.90\times10^{-10}$. Halving the measurement distance of the distillation circuit raises the logical error rates to $3.72\times10^{-11}$, $9.13\times10^{-11}$, $1.71\times10^{-10}$ and $2.74\times10^{-10}$, respectively, under our conservative error model A (described below). This halves the distillation volume while keeping the error rates within the same order of magnitude.

The four-gate value is $1.7$ and $1.8$ times the union bound of four such resources for the full and half measurement distance factories, respectively. So batching increases the logical error per gate but it is still negligible at these error rates. Each error refers to a whole batch resource and is not multiplied by the number of gates in it. If $F_j$ resources of size $j$ are consumed, the failure probability from shared resources is at most $\sum_jF_j\epsilon_j$. For the Hubbard construction of \cref{sec:hubbard}, we have reported these results in the main text.

\paragraph{Further optimization of active volume.} If we budget 1\% for failure-probability to the CSWAP towers we can target an error rate $O(10^{-7})$ for smaller lattice sizes, which is significantly lower than the distillation code LER. Therefore, we investigated lowering the three distances of each surface code spacetime block $(d_Z,d_X,d_M)$ to reduce the volume of the factory. To estimate LERs, we use two analytic logical-error models of the factory's spacetime blocks (which correspond to \cref{fig:factory}), both with per-chain rates from Litinski's circuit-level fit $p_L(d) = 0.1(100p)^{\lceil d/2 \rceil}$: Model A treats each block as an isolated patch, and Model B finds the fault classes of the glued blocks on an axis-aligned surface-code lattice. Both are checked against a phenomenological-noise lattice simulation at small distance.

\begin{itemize}
    \item \textbf{Model A}. Model A treats each spacetime block as an independent surface-code patch whose merged faces act as boundaries, so an error string that ends on a merged face counts as a logical fault of that block even where the merge makes it correctable. Each block's faults are charged at Litinski's rate for its dimensions. The model is conservative: in full lattice simulation comparisons, $d=6$--$12$, it overestimates the logical error rate, by $1.7$--$460\times$.
    \item \textbf{Model B}. Model B evaluates logical faults on the merged layout rather than on isolated blocks: on the axis-aligned lattice, it finds the shortest error chains between each pair of boundaries and charges each at the rate of a memory block of that length, per end point. It keeps temporal chains and every chain between two opposite free faces of one block, corner to corner included, and neglects the rest, such as those that turn a corner into a neighboring block. Against phenomenological-noise lattice simulations of 20 factory layouts at $d=6$--$12$, Model B agrees within a factor of two ($0.5$--$1.7\times$). At $d=32$, adding every neglected chain our search finds would raise our layout's logical error rate by up to $1.75\times$ with Litinski's $p_L$. Most of the increase comes from $(d/4+2)$-long chains that flip a PPR outcome, and no neglected chain shorter than $d/2+2$ has a logical effect that Model B lacks.
\end{itemize}

Both models use the logical error rates of rectangular surface code patches given in \cite{Litinski2019magicstate}. For a square distance-$d$ patch under circuit-level noise with physical error rate $p$, the logical error rate per code cycle is approximated as
\begin{equation}
    p_L(p, d) = 0.1\,(100\,p)^{(d+1)/2},
    \label{eq:pL_square}
\end{equation}
which is split evenly between logical $X$ and $Z$ errors. We treat each spacetime block as a $d_X \times d_Z$ patch held for $d_m$ code cycles, where $d_X$ ($d_Z$) is the code distance against logical $X$ ($Z$) errors and $d_m$ is the temporal distance. The probabilities of logical $X$ and $Z$ errors over the block are then
\begin{align}
    p_X(p, d_X, d_Z, d_m) &= \frac{1}{2}\,\frac{d_Z\, d_m}{d_X}\, p_L(p, d_X), \label{eq:pX_block}\\
    p_Z(p, d_X, d_Z, d_m) &= \frac{1}{2}\,\frac{d_X\, d_m}{d_Z}\, p_L(p, d_Z). \label{eq:pZ_block}
\end{align}
The exponent is set by the distance of the corresponding logical operator. The ratios $d_Z/d_X$ and $d_X/d_Z$ account for the change in the number of minimum-weight error strings compared with a square patch, and the factor $d_m$ counts the code cycles. In blocks where a lattice-surgery measurement is performed, time-like error strings of length $d_m$ can flip the measurement outcome. The number of such strings scales with the spatial area $d_X d_Z$ of the block, so they occur with probability
\begin{equation}
    p_M(p, d_X, d_Z, d_m) = \frac{1}{2}\,\frac{d_X\, d_Z}{d_m}\, p_L(p, d_m).
    \label{eq:pM_block}
\end{equation}
We assume that the $T$ state inputs have error rates of $10^{-6}$. We summarize the results in \cref{tab:optimal_factory}. We find that the total volume for $b_{batch}=4$ can be reduced by $\approx46\%$ according to Model B and $\approx40\%$ for Model A. Note, that the output patches are not all full distance $d\times d$ patches, however, the output states can be grown to full distance in one code cycle or immediately injected into the main computation via lattice surgery without issue.

\begin{table}[t]
  \centering
  \caption{We calculate distillation factory LERs for Model A and B, where $p_{phys}=10^{-3}$; the distillation code has distance 2, $b_{batch}\in\{1,2,3,4\}$, the base surface code distance is $d=32$, and input $T$ states have error rate $10^{-6}$. Model A uses $(d,d,d/2)$ M blocks, $(d/4,d/2,d/2)$ blocks for the check qubits Z island (island 10 in \cref{fig:factory}), and $(d/2,d/2,d/2)$ everywhere else. Model B has $(d/2,d/2,d/2)$ M blocks, $(d/4,d/2,d/2)$ for the check qubits Z island and the $X$ spider PPR islands, and $(d/2,d/2,d/2)$ everywhere else. The full volume is the cost of distillation plus injection. The na\"ive volume uses $b_{batch}=1$ factories with blocks of dimension $(d,d,d/2)$ to distill and inject CCZ states separately.}
  \label{tab:optimal_factory}
  \begin{tabular}{c l c c c c c}
    \toprule
    $N$ & Model & LER & $P(\mathrm{accept})$ & Distillation vol.\ ($d^3$) & Full vol.\ ($d^3$) & Na\"ive vol. ($d^3$) \\
    \midrule
    \multirow{2}{*}{1} & A: isolated blocks & $2.85 \times 10^{-7}$ & 0.9988 & 23.29 & 39.29  & \multirow{2}{*}{47} \\
                       & B: merged blocks   & $5.34 \times 10^{-8}$ & 0.9993 & 20.16 & 36.16  &                     \\
    \midrule
    \multirow{2}{*}{2} & A: isolated blocks & $5.38 \times 10^{-7}$ & 0.9981 & 36.22 & 63.22  & \multirow{2}{*}{94} \\
                       & B: merged blocks   & $1.02 \times 10^{-7}$ & 0.9989 & 30.81 & 57.81  &                     \\
    \midrule
    \multirow{2}{*}{3} & A: isolated blocks & $9.82 \times 10^{-7}$ & 0.9974 & 49.66 & 87.66  & \multirow{2}{*}{141} \\
                       & B: merged blocks   & $1.85 \times 10^{-7}$ & 0.9985 & 42.10 & 80.10  &                      \\
    \midrule
    \multirow{2}{*}{4} & A: isolated blocks & $1.43 \times 10^{-6}$ & 0.9968 & 63.12 & 112.12 & \multirow{2}{*}{188} \\
                       & B: merged blocks   & $2.71 \times 10^{-7}$ & 0.9981 & 53.39 & 102.39 &                      \\
    \bottomrule
  \end{tabular}
\end{table}

%% file: appendices/app_usp.tex
\section{Uniform states on square and near-square domains}\label[appsec]{app:usp}

\begin{figure}[ht]
\centering
\resizebox{\linewidth}{!}{\input{figures/fig_usp_circuit.tex}}
\caption{Joint preparation of the uniform address state, for $L=2^kL_{\rm odd}$ with $L_{\rm odd}$ odd and $r=\lceil\log_2L_{\rm odd}\rceil$; each coordinate is split into $r$ high and $k$ low bits, $x=2^kR_x+b_x$ and $y=2^kR_y+b_y$. (a) On the square domain, Hadamards on all $2(r+k)$ address qubits leave the fraction $p_\square=L_{\rm odd}^2/2^{2r}>\frac14$ of the high-bit strings with $e_\square=[R_x<L_{\rm odd}]\wedge[R_y<L_{\rm odd}]$. One exact amplitude-amplification step on the $2r$ high bits, the selective phase $S_{e_\square}(\varphi)$ followed by the reflection $\Had^{\otimes 2r}S_0(\varphi)\Had^{\otimes 2r}$ about the start state with $\varphi=2\arcsin(1/(2\sqrt{p_\square}))$, leaves the uniform state on $\{0,\ldots,L-1\}^2$, up to the global phase $ie^{i\varphi/2}$ (\cref{eq:usp-step}). (b) On the near-square domain the low bits $b_y$ join the active register and the predicate is $e_{\rm rect}=[R_x<L_{\rm odd}]\wedge([R_y<L_{\rm odd}]\oplus e_y)$, where $e_y=[R_y=L_{\rm odd}-1]\wedge[b_y=2^k-1]$ recognizes the excluded row $y=L-1$; both selective phases act on all $2r+k$ active bits. (c) A selective phase computes its condition into a flag with temporary ANDs, applies $R_z(\varphi)$ to the flag, which is $\mathrm{diag}(1,e^{i\varphi})$ up to a known phase, and erases the flag and the ANDs by measurement; the condition of $S_0$ is the zero test of the active bits. 
(d) A comparison $[R<L_{\rm odd}]$ runs from the least significant bit on fresh borrow bits: $\beta_1=1-R_0$, and each further bit costs one AND, $\beta_{i+1}=(1-R_i)\beta_i$ if bit $i$ of $L_{\rm odd}$ is zero and $\beta_{i+1}=1-R_i(1-\beta_i)$ if it is one; open circles are controls on $\ket0$. 
A preparation uses two rotations and $4r-2$ temporary ANDs on the square domain, and $r+2k-1$ more on the near-square domain.}
\label{fig:usp-circuit}
\end{figure}
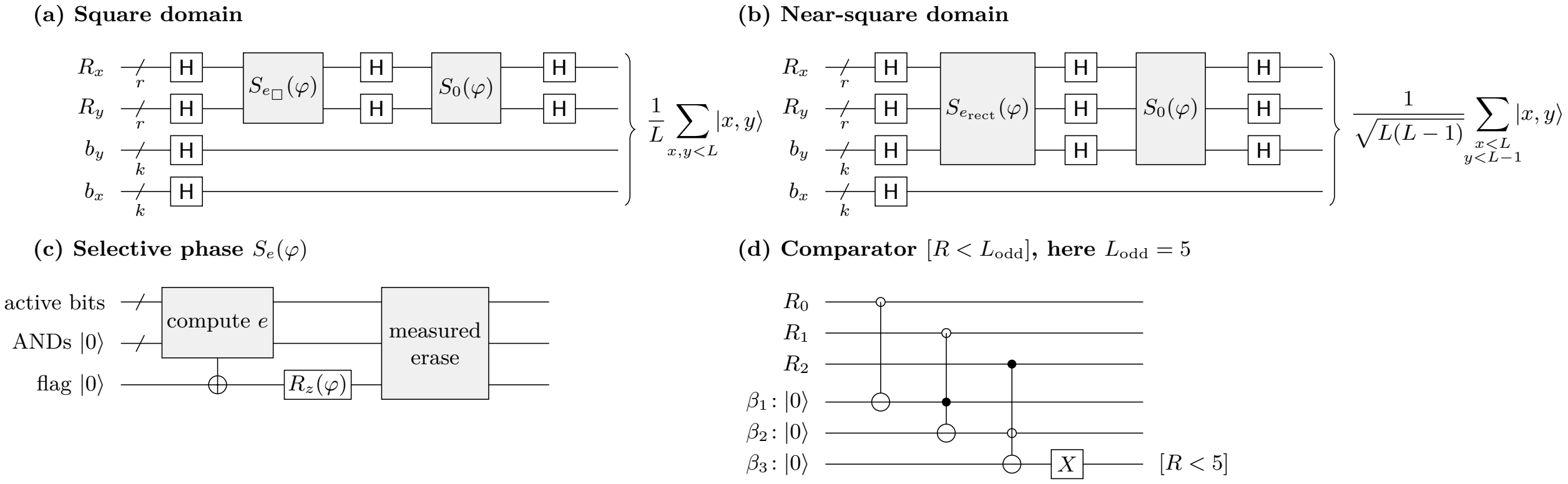

Let $L=2^kL_{\rm odd}$ with $L_{\rm odd}$ odd, $r=\lceil\log_2L_{\rm odd}\rceil$. Split each coordinate into high and low bits, $x=2^kR_x+b_x$ and $y=2^kR_y+b_y$, with $R_x,R_y<2^r$ held in $r$-qubit registers and $b_x,b_y<2^k$ in $k$-qubit registers. \Cref{fig:usp-circuit} shows the circuit. It is close to \cite[Fig.~12]{LinearT}, which amplifies each coordinate separately; here one amplification step acts on the whole (near-)square domain, with the flags this requires.

\paragraph{Square domain.}
The target is $L^{-1}\sum_{x,y<L}\ket{x,y}$. The low bits are unrestricted and are prepared by Hadamards. On the high bits the valid strings satisfy
\begin{equation}
 e_\square=[R_x<L_{\rm odd}]\wedge[R_y<L_{\rm odd}],\qquad p_\square=\frac{L_{\rm odd}^2}{2^{2r}}>\frac14\quad(L_{\rm odd}>1),
\end{equation}
where the inequality follows from $2^r/2<L_{\rm odd}\le 2^r$. If $L_{\rm odd}=1$ the Hadamards alone prepare the state.

\paragraph{Near-square domain.}
For $L\ge2$ the target is $[L(L-1)]^{-1/2}\sum_{x<L}\sum_{y<L-1}\ket{x,y}$. The register $b_x$ stays unrestricted; $R_x,R_y,b_y$ take part in the amplification. The excluded endpoint $y=L-1$ has high bits $L_{\rm odd}-1$ and low bits all one, hence:
\begin{align}
 e_y=[y=L-1] = [R_y=L_{\rm odd}-1]\wedge&[b_y=2^k-1],\qquad e_{\rm rect}=[R_x<L_{\rm odd}]\wedge\bigl([R_y<L_{\rm odd}]\oplus e_y\bigr) \nonumber \\
 p_{\rm rect}&=\frac{L_{\rm odd}(L_{\rm odd}-2^{-k})}{2^{2r}}.
\end{align}
The endpoint condition implies $R_y<L_{\rm odd}$, so the XOR removes exactly that endpoint; there are $L_{\rm odd}(2^kL_{\rm odd}-1)$ good strings among $2^{2r}2^k$. For odd $L_{\rm odd}>1$, $L_{\rm odd}\ge 2^r/2+1$ and $L_{\rm odd}-2^{-k}\ge 2^r/2$, so $p_{\rm rect}>1/4$. For $L_{\rm odd}=1$, $p_{\rm rect}=1-2^{-k}\ge\frac12$.

\paragraph{The exact two-phase step.}
Let $n_{\rm act}$ be the number of active bits, $2r$ on the square and $2r+k$ on the near-square, and $\ket{+}^{\otimes n_{\rm act}}$ their Hadamard state, and $p_{\rm good}$ its good fraction, so that $\ket{+}^{\otimes n_{\rm act}}=\sqrt{p_{\rm good}}\ket G+\sqrt{1-p_{\rm good}}\ket{\bar G}$ with normalized good and bad parts. With $S_{G}(\varphi)=I+(e^{i\varphi}-1)\Pi_G$ and $S_{\ket{+}^{\otimes n_{\rm act}}}(\varphi)=I+(e^{i\varphi}-1)\Pi_{\ket{+}^{\otimes n_{\rm act}}}$, and for $p_{\rm good}\ge1/4$,
\begin{equation}
 \varphi=2\arcsin\frac1{2\sqrt{p_{\rm good}}}\quad\Longrightarrow\quad S_{\ket{+}^{\otimes n_{\rm act}}}(\varphi)S_G(\varphi)\ket{+}^{\otimes n_{\rm act}}=ie^{i\varphi/2}\ket G .
\end{equation}
Indeed, put $z=e^{i\varphi}$. The bad amplitude divided by $\sqrt{1-p_{\rm good}}$ is $1+(z-1)(1-p_{\rm good}+p_{\rm good}z)=z\,[1-2p_{\rm good}+p_{\rm good}(z+z^{-1})]$, which vanishes because $z+z^{-1}=2\cos\varphi=2-1/p_{\rm good}$. The good amplitude is then $\sqrt{p_{\rm good}}(z-1)=ie^{i\varphi/2}$. 

Overall, a joint preparation therefore uses two arbitrary-angle rotations, whereas preparing the two coordinates independently uses four whenever both need amplification.

\paragraph{Boolean circuits.}
A comparison $x<L_{\rm odd}$ with an odd constant is evaluated least-significant bit first: the borrow starts at $1-x_0$, and each further bit costs one AND, $b_{i+1}=(1-x_i)b_i$ if $(L_{\rm odd})_i=0$ and $b_{i+1}=1-x_i(1-b_i)$ if $(L_{\rm odd})_i=1$. The two comparisons and their conjunction use $2r-1$ ANDs, and the zero test on the $2r$ active bits uses $2r-1$ more. Over the preparation PREP and its inverse $\PREP^\dagger$ in the block encoding, the square domain uses $8r-4$ temporary ANDs, four CNOTs, $12r+4k$ Hadamards and four rotations. Each AND is erased by measurement before the next Hadamard layer. Its operands are unchanged until then, so its correction merges with the computation, at 47 blocks of active volume per pair \cite{litinski2022active}. Per preparation, the near-square domain needs $r+k-1$ further ANDs for the endpoint test, $k$ for the longer zero test and $2k$ more Hadamards; PREP and $\PREP^\dagger$ together need twice that.

%% file: figures/fig_usp_circuit.tex
\begin{tikzpicture}[x=1cm,y=1cm,font=\small,
  gate/.style={draw,fill=white,align=center,minimum height=0.42cm,minimum width=0.46cm,inner sep=1.5pt},
  phase/.style={draw,fill=gray!12,align=center,inner sep=2pt},
  ctrl/.style={circle,fill,inner sep=1.3pt},
  octrl/.style={circle,draw,fill=white,inner sep=1.3pt},
  title/.style={anchor=west,font=\small\bfseries}]
\begin{scope}
\node[title] at (-1.4,0.75) {(a) Square domain};
\foreach \y/\lab/\n in {0/{R_x}/r,-0.6/{R_y}/r,-1.2/{b_y}/k,-1.8/{b_x}/k}{
  \draw (0,\y)--(7.2,\y);
  \node[anchor=east] at (-0.1,\y) {$\lab$};
  \draw (0.22,\y-0.12)--(0.34,\y+0.12);
  \node[font=\scriptsize,anchor=north] at (0.28,\y-0.06) {$\n$};
  \node[gate] at (0.95,\y) {$\mathsf H$};}
\node[phase,minimum width=1.0cm,minimum height=1.02cm] at (2.35,-0.3) {$S_{e_\square}(\varphi)$};
\node[phase,minimum width=1.0cm,minimum height=1.02cm] at (5.0,-0.3) {$S_{0}(\varphi)$};
\foreach \x in {3.7,6.35}{\foreach \y in {0,-0.6}{\node[gate] at (\x,\y) {$\mathsf H$};}}
\draw[decorate,decoration={brace,amplitude=4pt}] (7.3,0.2)--(7.3,-2.0)
  node[midway,right=5pt,align=left] {$\displaystyle\frac1L\!\sum_{x,y<L}\!\ket{x,y}$};
\end{scope}
\begin{scope}[xshift=10.2cm]
\node[title] at (-1.4,0.75) {(b) Near-square domain};
\foreach \y/\lab/\n in {0/{R_x}/r,-0.6/{R_y}/r,-1.2/{b_y}/k,-1.8/{b_x}/k}{
  \draw (0,\y)--(7.2,\y);
  \node[anchor=east] at (-0.1,\y) {$\lab$};
  \draw (0.22,\y-0.12)--(0.34,\y+0.12);
  \node[font=\scriptsize,anchor=north] at (0.28,\y-0.06) {$\n$};
  \node[gate] at (0.95,\y) {$\mathsf H$};}
\node[phase,minimum width=1.0cm,minimum height=1.62cm] at (2.35,-0.6) {$S_{e_{\rm rect}}(\varphi)$};
\node[phase,minimum width=1.0cm,minimum height=1.62cm] at (5.0,-0.6) {$S_{0}(\varphi)$};
\foreach \x in {3.7,6.35}{\foreach \y in {0,-0.6,-1.2}{\node[gate] at (\x,\y) {$\mathsf H$};}}
\draw[decorate,decoration={brace,amplitude=4pt}] (7.3,0.2)--(7.3,-2.0)
  node[midway,right=5pt,align=left] {$\displaystyle\frac{1}{\sqrt{L(L-1)}}\!\!\sum_{\substack{x<L\\ y<L-1}}\!\!\ket{x,y}$};
\end{scope}
\begin{scope}[yshift=-3.4cm]
\node[title] at (-1.4,0.75) {(c) Selective phase $S_e(\varphi)$};
\foreach \y/\lab in {0/{active bits},-0.6/{ANDs $\ket{0}$},-1.2/{flag $\ket0$}}{
  \draw (0,\y)--(6.2,\y);
  \node[anchor=east] at (-0.1,\y) {\lab};}
\draw (0.22,-0.12)--(0.34,0.12);
\draw (0.22,-0.72)--(0.34,-0.48);
\node[phase,minimum width=1.25cm,minimum height=1.02cm] (cmp) at (1.4,-0.3) {compute $e$};
\draw (1.4,-0.81)--(1.4,-1.33);
\draw[fill=white] (1.4,-1.2) circle (.13);
\draw (1.27,-1.2)--(1.53,-1.2) (1.4,-1.33)--(1.4,-1.07);
\node[gate] at (2.85,-1.2) {$R_z(\varphi)$};
\node[phase,minimum width=1.55cm,minimum height=1.62cm,align=center] at (4.55,-0.6) {measured\\erase};
\end{scope}
\begin{scope}[xshift=10.2cm,yshift=-3.4cm]
\node[title] at (-1.4,0.75) {(d) Comparator $[R<L_{\rm odd}]$, here $L_{\rm odd}=5$};
\foreach \y/\lab in {0/{R_0},-0.45/{R_1},-0.9/{R_2},-1.45/{\beta_1\!:\ket0},-1.9/{\beta_2\!:\ket0},-2.35/{\beta_3\!:\ket0}}{
  \draw (0,\y)--(4.6,\y);
  \node[anchor=east] at (-0.1,\y) {$\lab$};}
\node[octrl] at (0.8,0) {};
\draw (0.8,0)--(0.8,-1.58);
\draw[fill=white] (0.8,-1.45) circle (.13); \draw (0.67,-1.45)--(0.93,-1.45);
\node[octrl] at (1.75,-0.45) {}; \node[ctrl] at (1.75,-1.45) {};
\draw (1.75,-0.45)--(1.75,-2.03);
\draw[fill=white] (1.75,-1.9) circle (.13); \draw (1.62,-1.9)--(1.88,-1.9);
\node[ctrl] at (2.7,-0.9) {}; \node[octrl] at (2.7,-1.9) {};
\draw (2.7,-0.9)--(2.7,-2.48);
\draw[fill=white] (2.7,-2.35) circle (.13); \draw (2.57,-2.35)--(2.83,-2.35);
\node[gate] at (3.5,-2.35) {$X$};
\node[anchor=west] at (4.7,-2.35) {$[R<5]$};
\end{scope}
\end{tikzpicture}

%% file: appendices/app_spin.tex
\section{Details of the spin examples}\label[appsec]{app:spin}

\subsection{The \texorpdfstring{$J_1$--$J_2$}{J1-J2} model}\label[appsec]{app:j1j2}

The kernel of \cref{eq:j1j2-kernel} has four terms with coefficients $\lambda_E=\lambda_N=J_1/2$ and $\lambda_{D_\pm}=J_2/2$, acting on the pairs $E=(00,10)$, $N=(00,01)$, $D_+=(00,11)$ and $D_-=(10,01)$ of the reference box. The preparation uses $|\lambda_d|$ and the selection applies $\operatorname{sgn}\lambda_d$. Write $\ket{U_M}$ for the uniform state on $M$ labels.

\paragraph{Periodic boundaries.}
The preparation is $\ket{U_L}_a\ket{U_L}_b\ket{\chi_J}_d$, with $\ket{\chi_J}$ the term state of \cref{sec:j1j2}, and the normalization is $\lambda_{\rm PBC}=L^2(|J_1|+|J_2|)$ for $L\ge3$. The square address state is prepared jointly (\cref{sec:usp}).

\paragraph{Open boundaries, direct (non-padded).}
Only valid address--term pairs are loaded:
\begin{equation}
 \frac{\sqrt{|J_1|L(L-1)}\,\bigl(\ket E\ket{A_E}+\ket N\ket{A_N}\bigr)+\sqrt{|J_2|}\,(L-1)\bigl(\ket{D_+}\ket{A_{D}}+\ket{D_-}\ket{A_{D}}\bigr)}{\sqrt{2\lambda_{\rm OBC}}},
\end{equation}
with $\ket{A_E}=\ket{U_{L-1}}_a\ket{U_L}_b$, $\ket{A_N}=\ket{U_L}_a\ket{U_{L-1}}_b$, $\ket{A_D}=\ket{U_{L-1}}_a\ket{U_{L-1}}_b$, and $\lambda_{\rm OBC}=|J_1|L(L-1)+|J_2|(L-1)^2$. The two axial address states differ by an exchange of the coordinate registers: prepare $\ket{A_E}$ for both and apply a CSWAP tower of $q$ gates controlled by $[d=N]$. The near-square states use the joint preparation of \cref{sec:usp}.

\paragraph{Open boundaries, padded.}
Keep the periodic square, add a qubit $c$ in $\ket+$, and let the selection apply $(-1)^{c\,\iota_d(a,b)}$ with the invalidity bit
\begin{equation}
 \iota_E=[a=L-1],\qquad \iota_N=[b=L-1],\qquad \iota_{D_\pm}=[a=L-1]\lor[b=L-1].
\end{equation}
Projecting $c$ back onto $\ket+$ multiplies each branch by $\tfrac12\sum_c(-1)^{c\iota}=[\iota=0]$, so the invalid wrap-around branches cancel exactly. The normalization grows by an $O(L)$ boundary term, $\lambda_{\rm pad}=L^2(|J_1|+|J_2|)=\lambda_{\rm OBC}+|J_1|L+|J_2|(2L-1)$.

\paragraph{Router.}
ASER routes the four-site box first along $y$, in packets of two sites, and then along $x$, in packets of whole columns, which gives the active region of \cref{fig:aser-growth}. By \cref{thm:aser-count} a query uses $2(L+2)(L+\lceil\log_2L\rceil-2+[L \neq 2^q])$ CSWAPs, the same for all three boundary treatments. The selection of one of four SWAPs on the reference box, with its sign, is a fixed Clifford+$T$ circuit, done with e.g. unary iteration controlling the SWAPs operations.

\subsection{The honeycomb model}\label[appsec]{app:honeycomb}

Let $A_{uv},B_{uv}$ be the two spins of cell $(u,v)$ of an $n\times n$ supercell, $A_0=A_{00}$ and $B_0=B_{00}$. The anchored bonds of \cref{tab:honeycomb-shells} define the direction labels $\gamma\in\{x,y,z\}$ of each neighbor shell $j$; in shell 2 every entry appears once with $C=A$ and once with $C=B$. Writing $E_{\gamma,j}$ for the translated bonds and $\mathsf d^\pm_{\alpha\beta}=(\sigma^\alpha\pm\sigma^\beta)/\sqrt2$, the Hamiltonian is
\begin{equation}
 H_{\rm hc}=\sum_{j=1}^3\sum_{\gamma}\sum_{\{i,l\}\in E_{\gamma,j}}h_{\gamma,j}(i,l)+\eta_b\sum_i\mathsf d^-_{xy,i},
\end{equation}
where $h_{\gamma,j}$ contains $J_j\mathbf S_i\cdot\mathbf S_l+K_jS_i^\gamma S_l^\gamma$ and, for $j=1$, the $\Gamma_1$ and $\Gamma_1'$ terms displayed in \cref{sec:honeycomb}; the field points along $(S^x-S^y)/\sqrt2$ with strength $2\eta_b$ in spin units.

\begin{table}[ht]
\centering\small
\begin{tabular}{c@{\quad}ccc}
\toprule
Shell $j$ & $x$ bond & $y$ bond & $z$ bond\\
\midrule
1 & $B_0,A_{01}$ & $B_0,A_{10}$ & $A_0,B_0$\\
2 & $C_0,C_{10}$ & $C_0,C_{01}$ & $C_0,C_{1,-1}$\\
3 & $B_0,A_{1,-1}$ & $A_0,B_{1,-1}$ & $B_0,A_{11}$\\
\bottomrule
\end{tabular}
\caption{Anchored bonds of the three neighbor shells. $A_0=A_{00},B_0=B_{00}$, and $C$ is once $A$ and once $B$.}
\label{tab:honeycomb-shells}
\end{table}

\paragraph{Local terms.}
Replace each Heisenberg term by $J_j\SWAP/2-J_j/4$ (constant energy shifts to be restored), and use $\sigma^\alpha+\sigma^\beta=\sqrt2\,\mathsf d^+_{\alpha\beta}$ in the $\Gamma_1'$ term. The kernel is then a signed sum of 32 local unitaries in eight classes (\cref{tab:honeycomb-records}) when $J_2=0$. Distinct Pauli axes anticommute, so $(\mathsf d^\pm_{\alpha\beta})^2=I$, and the single-spin unitaries have short Clifford+$T$ forms: $\mathsf d^\pm_{xy}=R_z(\pm\pi/4)XR_z(\mp\pi/4)$, $\mathsf d^+_{zx}=\Had$ and $\mathsf d^+_{yz}=R_z(\pi/2)\Had R_z(-\pi/2)$.

\begin{table}[ht]
\centering\small
\begin{tabular}{llc}
\toprule
Local terms & Coefficient & Multiplicity\\
\midrule
Shell-1 SWAP & $J_1/2$ & 3\\
Shell-1 $\sigma^\gamma_i\sigma^\gamma_l$ & $K_1/4$ & 3\\
$\sigma^\alpha_i\sigma^\beta_l$, $\sigma^\beta_i\sigma^\alpha_l$ & $\Gamma_1/4$ & 6\\
$\sigma^\gamma_i\mathsf d^+_{\alpha\beta,l}$, $\mathsf d^+_{\alpha\beta,i}\sigma^\gamma_l$ & $\Gamma_1'/(2\sqrt2)$ & 6\\
Shell-2 $\sigma^\gamma_i\sigma^\gamma_l$ & $K_2/4$ & 6\\
Shell-3 SWAP & $J_3/2$ & 3\\
Shell-3 $\sigma^\gamma_i\sigma^\gamma_l$ & $K_3/4$ & 3\\
Reference-cell $\mathsf d^-_{xy}$ & $\eta_b$ & 2\\
\bottomrule
\end{tabular}
\caption{The 32 local terms of the honeycomb kernel in eight coefficient classes. Shell-2 Heisenberg terms are absent in the parameter sets we considered ($J_2=0$); a non-zero $J_2$ adds a class of multiplicity six.}
\label{tab:honeycomb-records}
\end{table}

\paragraph{Local preparation.}
With $c_\tau$ and $M_\tau$ the coefficient and multiplicity of class $\tau=0,\ldots,7$, the local state is
\begin{equation}
 \ket{\chi_{\rm loc}}=\frac1{\sqrt{\lambda_{\rm cell}}}\sum_{\tau=0}^7\sqrt{M_\tau|c_\tau|}\,\ket\tau\ket{U_3}\ket+,\qquad \lambda_{\rm cell}=\sum_\tau M_\tau|c_\tau| .
\end{equation}
For multiplicity six the slot register $\ket{U_3}$ and the extra qubit select six different terms; for multiplicity three the extra qubit duplicates each slot record; for the two field terms the slot register triples each site. Every record therefore receives weight $|c_\tau|/\lambda_{\rm cell}$, and SELECT supplies its sign.

\paragraph{Router and the local encoding.}
The nine-spin kernel spans a bounded box of unit cells; ASER with $W=2$ routes it in $N+O(n\log n)$ controlled exchanges per pass (\cref{fig:honeycomb}). For open boundaries a direct and padded construction are possible similar to $J_1-J_2$, with the latter using one square address module plus an offset-controlled cancellation phase. The local encoding selects one of the 32 terms of \cref{tab:honeycomb-records} with the local state above and applies it with its sign.

%% file: appendices/app_hubbard.tex
\section{Details of the Fermi--Hubbard constructions}\label[appsec]{app:hubbard}

\subsection{Block encoding on plaquettes with ASER}\label[appsec]{app:aser-plaquette}

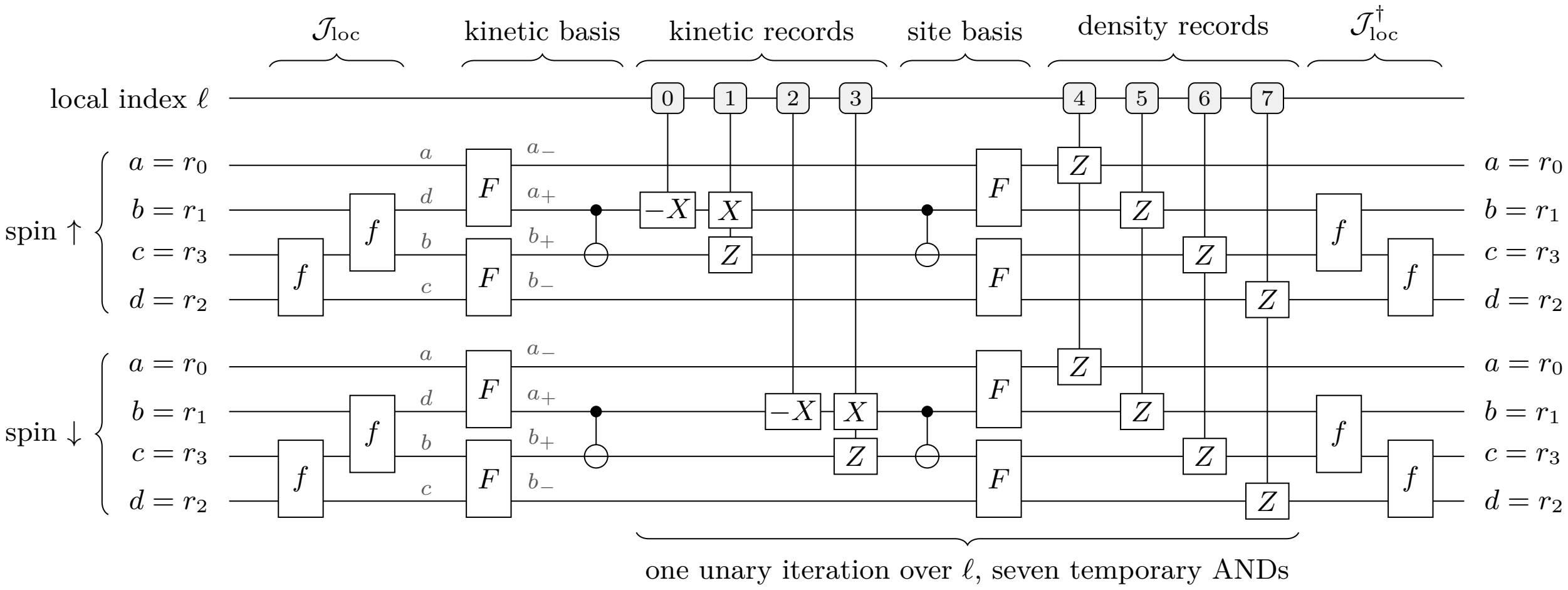
\begin{figure}[ht]
\centering
\resizebox{\linewidth}{!}{\input{figures/fig_plaquette_local_circuit.tex}}
\caption{Local circuit of the ASER $2\times2$ encoding; it acts between the two gauges of \cref{thm:local-signs}. The wires of each spin enter in the routed rung-major order $(a,b,c,d)=(r_0,r_1,r_3,r_2)$. $\mathcal J_{\rm loc}$ moves mode $d$ past $c$ and $b$ with two fermionic swaps $f$ of adjacent modes (a SWAP, which is a relabeling, and a CZ), so that both diagonal pairs $(r_0,r_2)$ and $(r_1,r_3)$ are adjacent, as after the first fSWAP of \cite[Fig.~15(a)]{Apel2026FH}. The two-mode fermionic Fourier transforms $F$ put the symmetric modes $a_+$ and $b_+$ on the inner wires, and the CNOT turns their bond into $-\tfrac t2X_{a_+}(I-Z_{b_+})$; gray labels give the mode on each wire. The boxes on the index wire select the record $\ell$: for $t>0$, $-X_{a_+\sigma}$ and $X_{a_+\sigma}Z_{b_+\sigma}$ for the two spins, then $Z_{r\uparrow}Z_{r\downarrow}$ for the four sites. The eight records form one unary iteration; the basis change between its two halves acts on the data only, and the density records could equally come first.}
\label{fig:plaquette-circuit}
\end{figure}

The plaquette kernel of \cref{sec:hubbard-direct} is placed at all $V$ anchors with uniform weight. For each spin, the hopping part is $-\tfrac t2$ times the adjacency matrix of the four-site ring $r_0r_1r_2r_3$, with single-particle energies $-t,0,0,t$. Two two-mode fermionic Fourier transforms, on the diagonal pairs $(r_0,r_2)$ and $(r_1,r_3)$, map the ring onto the single bond $-t(a_+^\dagger b_++\mathrm{h.c.})$ between the symmetric modes $a_+=(c_{r_0}+c_{r_2})/\sqrt2$ and $b_+=(c_{r_1}+c_{r_3})/\sqrt2$, and a CNOT from $a_+$ to $b_+$ turns this bond into $-\tfrac t2X_{a_+}(I-Z_{b_+})$. The local selection therefore chooses among eight terms: $X_{a_+\sigma}$ and $X_{a_+\sigma}Z_{b_+\sigma}$ with coefficients $\mp t/2$ for each spin, and $Z_{r\uparrow}Z_{r\downarrow}$ with coefficient $U/16$ for the four sites. The kernel normalization is $2|t|+|U|/4$. A unary iteration over the three local index bits selects the record with seven temporary ANDs, and controlled Paulis apply it: eight CNOTs and ten CZs, including the unconditional CNOTs around the kinetic terms, plus eight CZs that change the routed rung-major order $(a,b,c,d)=(r_0,r_1,r_3,r_2)$ to $(a,d,b,c)$, in which both diagonal pairs are adjacent: per spin and direction, mode $d$ passes $b$ and $c$, two CZs with the common endpoint $d$. A query applies eight two-mode fermionic Fourier transforms and keeps the two families of records apart (\cref{fig:plaquette-circuit}): the transforms, two per spin, and the CNOT enter the kinetic basis, the four kinetic records act, the inverse transforms return to the site basis, and the four density records $Z_{r\uparrow}Z_{r\downarrow}$ act there. Each transform is compiled as in \cite[Fig. 15]{Apel2026FH}: a pair of $\pi/8$ Pauli product rotations $X\otimes X$ and $Y\otimes Y$ and an outer $\pi/4$ $Z$ rotation, 69 blocks with two $T$ gates. The transforms therefore cost 552 blocks and sixteen $T$ gates per query.

\paragraph{Router.}
ASER uses $W=2$ and $\rho=(2,2)$, routing first along $y$ in packets of four qubits and then along $x$ in packets of whole columns ($2L$ qubits), so that one route uses $C^{\rm ASER}_{\CSWAP}=2(L+2)(L+q-2+[L \neq 2^q])$ CSWAPs. Reuse of the outermost layer subtracts the selected $x$ tower at every interior boundary.

\paragraph{Signs.}
\Cref{thm:local-signs} needs one wrap flag per axis, $[R_x=L-1]$ and $[R_y=L-1]$, and the gauge conditions $f_k(1\oplus b_{k\sigma})$ for the two axes and the two spins. They use at most $2(q-1)+4$ temporary ANDs, $q-1$ per flag and one per condition; with the promise $R_k\le L-1$, a flag needs only $\mathrm{popcount}(L-1)-1$.
It needs also the parities of the two-column strip, one per spin. Each is copied by a fan-in of $L+1$ inputs: the $L$ modes of column 0 and the running record of column 1 kept by the JW switch, which receives one more update after the last row so that it covers the whole column. 
For our QRE here, we shall assume that we know the parities of the global spin in each sector  $N_\uparrow,N_\downarrow$ (by default we only know their sum, which is even since $L$ is even); this is an advantage for this baseline QRE, and either way, this record can be provided coherently at amortized cost. 
Together with these records, the JW switch between the axes and its inverse use $12L+4$ CNOTs and $4L-4$ CZs across both spins, and the gauge applies $8+4n_{\rm even}$ CZs, where $n_{\rm even}\le2$ counts the spin sectors of even parity. Eight further CZs make both diagonal pairs adjacent (see above).

\paragraph{Active volume improvements.}
The routed Toffolis are synthillated in batches (\cref{sec:synthillation}). The Fredkin CNOTs of each uninterrupted sequence of towers are merged by choosing their orientations jointly, which cancels matching layers and combines compatible fanouts. The address preparation uses the square-domain routine of \cref{sec:usp}. These choices define the ``ASER $2\times2$'' resource model used in \cref{sec:hubbard-qre}.

\subsection{The star kernel and its local circuit}\label[appsec]{app:star}

\paragraph{Spectrum.}
We recall the definitions. $K_\star$ is the star kernel as defined in \cref{ex:star}, and
\[Z_\star=Z_0Z_5,\quad H^{\rm kin}_\star=\tfrac12\bigl(X_0X_1+Y_0Y_1+X_5X_6+Y_5Y_6\bigr).
\]
The neighbor rotation $\mathcal V_\star$ is implemented, for each spin, by the Givens rotations $G_{13}(-\pi/4)$, $G_{12}(-\pi/4)$, $G_{34}(-\pi/4)$ in this order, with $G_{ij}(\theta)=\exp[\theta(c_i^\dagger c_j-c_j^\dagger c_i)]$; non-adjacent rotations keep their JW strings. It maps $c_1\mapsto b_\uparrow$ and $c_6\mapsto b_\downarrow$. Since $4(n_{0\uparrow}+n_{0\downarrow}-1)^2=8n_{0\uparrow}n_{0\downarrow}-4n_0+4$, the rotated kernel is \cref{eq:star-rotated}. Every $P\in\{X_0X_1,Y_0Y_1,X_5X_6,Y_5Y_6\}$ anticommutes with $Z_\star=Z_0Z_5$, so $(2Z_\star-H^{\rm kin}_\star)^2=4+(H^{\rm kin}_\star)^2$.

Write $H^{\rm kin}_\star=H^{\rm kin}_{\star,\uparrow}+H^{\rm kin}_{\star,\downarrow}$ with $H^{\rm kin}_{\star,\uparrow}=\tfrac12(X_0X_1+Y_0Y_1)$, the hopping $c_0^\dagger c_1+\mathrm{h.c.}$, which has eigenvalues $-1,0,0,1$. The two spin parts commute, so $H^{\rm kin}_\star$ has eigenvalues in $\{-2,\dots,2\}$, $(H^{\rm kin}_\star)^2\in\{0,1,4\}$, and $(2Z_\star-H^{\rm kin}_\star)^2\in\{4,5,8\}$. The spectrum of $2Z_\star-H^{\rm kin}_\star$ therefore lies in $\{\pm2,\pm\sqrt5,\pm2\sqrt2\}$. Both extremes are attained: if $H^{\rm kin}_\star\psi=2\psi$, then $H^{\rm kin}_\star(Z_\star\psi)=-2Z_\star\psi$ by anticommutation, and on the span of $\psi$ and $Z_\star\psi$ the operator $2Z_\star-H^{\rm kin}_\star$ is the matrix $\bigl(\begin{smallmatrix}-2&2\\2&2\end{smallmatrix}\bigr)$, with eigenvalues $\pm2\sqrt2$. Thus the corresponding low and high-end of the spectrum for $K_\star$ are $\lambda_{\min,\star}=2-2\sqrt{2}, \lambda_{\max,\star} =2+2\sqrt{2}$.

\paragraph{Local factor.}
Use spin-major local indices $0,\ldots,4$ (center, north, east, south, west) and $5,\ldots,9$, and two label qubits $\mathsf l_\sigma,\mathsf l_\beta$ selecting the spin and the $XX/YY$ branch. Let $U^{\rm lab}_\star$ apply $S_0S_1$ controlled by $\mathsf l_\beta$, followed by $\SWAP_{0,5}\SWAP_{1,6}$ controlled by $\mathsf l_\sigma$, and set
\begin{equation}
 R_\star=e^{-i\pi Y_0X_1Z_5/8},\qquad U_\star=R_\star (U^{\rm lab}_\star)^\dagger\Had_{\mathsf l_\sigma}\Had_{\mathsf l_\beta}\mathcal V_\star^\dagger,\qquad B_\star=U_\star^\dagger Z_\star U_\star .
\end{equation}
We have $R_\star^\dagger Z_\star R_\star=(Z_\star-X_0X_1)/\sqrt2$: For $P=Y_0X_1Z_5$, we have $\{Z_\star,P\}=0$ and thus $e^{i\theta P} Z_\star e^{-i\theta P} = e^{2i\theta P}Z_\star = \cos (2\theta) Z_\star + i \sin(2\theta)PZ_\star$. Also $iPZ_\star=-X_0X_1$ and we substitute $\theta = \pi/8$.

$U^{\rm lab}_\star=\mathsf C_{\mathsf l_\sigma}(\SWAP_{05}\SWAP_{16})\,\mathsf C_{\mathsf l_\beta}(S_0S_1)$ leaves $Z_\star$ invariant ($S$ commutes with $Z$, and the swaps exchange $Z_0$ and $Z_5$). Since $SXS^\dagger=Y$, conjugation by $\mathsf C_{\mathsf l_\beta}(S_0S_1)$ turns $X_0X_1$ into $Y_0Y_1$ when $\mathsf l_\beta=1$; the swaps then move either term to modes $5,6$ when $\mathsf l_\sigma=1$. Hence, as a controlled operator,
\begin{equation}
U^{\rm lab}_\star\,(Z_\star-X_0X_1)\,(U^{\rm lab}_\star)^\dagger=\sum_{\mathsf l_\sigma, \mathsf l_\beta}\ket{\mathsf l_\sigma, \mathsf l_\beta}\!\bra{\mathsf l_\sigma, \mathsf l_\beta}\otimes(Z_\star-P_{\mathsf l_\sigma \mathsf l_\beta}),
\end{equation}
with $P_{00}=X_0X_1$, $P_{01}=Y_0Y_1$, $P_{10}=X_5X_6$ and $P_{11}=Y_5Y_6$. Put together with $R_\star$ and the Hadamards in $U_\star$, this proves the label-zero block $\bra{00}B_\star\ket{00}$ is $\cV_\star \frac{\frac14 (\sum (Z_\star-P_{\mathsf l_\sigma \mathsf l_\beta}))}{\sqrt{2}} \cV_\star^\dagger = \cV_\star \frac{(2Z_\star-H^{\rm kin}_\star)}{2\sqrt{2}} \cV_\star^\dagger  = (K_\star-2)/(2\sqrt2)$ as $\sum P_{\mathsf l_\sigma \mathsf l_\beta}=2H^{\rm kin}_\star$. Hence, with $\iota_0=\ket{00}_{\rm lab}\otimes I$ and $\Pi_+=\tfrac12(I+Z_\star)$,
\begin{equation}
 O_\star=\sqrt{4\sqrt2}\,\Pi_+U_\star \iota_0,\qquad O_\star^\dagger O_\star=2\sqrt{2}(I+\bra{00}B_\star\ket{00}) = K_\star-\lambda_{\min,\star},
\end{equation}
is a rectangular local SOS factor whose output keeps both labels. 

\paragraph{Gate inventory.}
Parity-conjugated $T$ gates implement the required Pauli rotations, and common-control phases of the controlled $S$ and Fredkin gates are merged. $U_\star$ uses 29 $T$ gates. Controlling only the two central $Z$ factors of $Z_\star$ gives the controlled local signal with 58 $T$, 108 CNOT, 2 CZ, 98 Hadamard, 37 $S$ and one $Z$ gates on ten modes and two labels, with no scratch qubits. Its active volume is 2569 blocks. 

\subsection{The hybrid router}\label[appsec]{app:hybrid}
While the ASER $2\times2$ construction above does not require any divisibility condition, our assumption for the hybrid router is that $10 |L$. Divisibility by five provides the five residue classes of columns used by the column stage; evenness simplifies four further steps that will become clear later. First, at half filling the lattice holds $N_f=L^2$ fermions, an even number, so the global fermion parity is $+1$ and the seam signs of \cref{lem:hyb-column} need no parity record. Second, each residue tree has an even number $h=L/5$ of leaves, so its outermost level consists of $h/2$ disjoint column exchanges and the five outermost towers exchange exactly half of the lattice, $C_{\rm CSWAP}^{\rm out}=N/2$; these are the towers reused between queries (\cref{sec:reuse}), and the lowest leaf bits of the address program need no AND (\cref{par:addcomp_aser_hybridize}). Third, the last stage of the row router meets the active rows only in rows $0$ and $1$, which gives the exact count of \cref{lem:hyb-rows}. Fourth, the row wrap flags reduce to tests on $y_0\gg1$. None of these steps requires evenness in principle, but without it each needs a separate and slightly more expensive construction. Either way, as noted in the main text, the full MASER construction in \cref{app:maser} avoids these conditions and we chose this slightly more expensive and conditioned hybrid ASER only for its easier illustration.

\paragraph{Conventions.}
Mode $(x,y,\sigma)$ occupies wire $2(xL+y)+\sigma$, and the external JW order is the wire order, so a column is a block of $2L$ consecutive modes and a site a block of two. A star is labeled by the corner $(x_0,y_0)$ of its window $\mathfrak W_{x_0,y_0}$: its center is $(x_0+2,y_0+1)$, its window columns are $x_0,\ldots,x_0+4$ and its window rows $y_0,y_0+1,y_0+2$. Put $q=\lceil\log_2L\rceil$, $h=L/5$, $q_h=\lceil\log_2h\rceil$ and $x_0=5u+v$ with $0\le v<5$. Label the five star sites by their roles $\kappa \in \{\rm {C,N,E,S,W}\}$, with column offsets $\rm{col(W)}=1$, and $\rm{col(C)},\rm{col(N)},\rm{col(S)} = 2$, and $\rm{col(E)}=3$ and row offsets $\rm{row(S)}=0$, and $\rm{row(W)},\rm{row(C)}, \rm{row(E)}=1$, $\rm{row(N)}=2$ inside the window. For a Majorana $a$ on the star, $\kappa(a)$ denotes the role of its site.

The gather consists of an address compilation and five stages: column trees, strip switch, row stage, adapter and local reorder; it is followed by the gauge.

We use two general lemmas. Let packets $\Omega_1,\ldots,\Omega_M$ be consecutive in the JW order, $\pi$ permute packets of equal size keeping their internal order, $F_\pi$ be the ordinary qubit permutation and $T_\pi$ the fermionic one, and $\Inv_\pi(i)=\{k:(i<k)\ne(\pi(i)<\pi(k))\}$. In this section, we state the sign identities for Majorana operators, $\gamma_{2p}=c_p+c_p^\dagger$ and $\gamma_{2p+1}=-i(c_p-c_p^\dagger)$, rather than for ladder operators, explained further below.

\begin{lemma}\label{lem:packet}
$T_\pi=F_\pi(-1)^{\varphi_\pi}$ with $\varphi_\pi=\sum_{i<k,\,\pi(i)>\pi(k)}p_{\Omega_i}p_{\Omega_k}$, evaluated before the permutation. For Majoranas $a\in \Omega_i$ and $b\in \Omega_k$, $i\ne k$,
\begin{equation}
 F_\pi\,\JW(\gamma_a\gamma_b)\,F_\pi^\dagger=(-1)^{[k\in\Inv_\pi(i)]}\,\JW(\gamma_{\pi a}\gamma_{\pi b})\prod_{l\in\Inv_\pi(i)\triangle\Inv_\pi(k)}P_{\pi(\Omega_l)},
\end{equation}
and for $a,b$ in one packet the conjugation is exact.
\end{lemma}
\begin{proof}
The first claim is the reordering sign of a product of creation operators. For the second, $\gamma_a$ flips $p_{\Omega_i}$ only, changing $\varphi_\pi$ by $\sum_{l\in\Inv(i)}p_{\Omega_l}$, so $(-1)^\varphi\gamma_a(-1)^\varphi=\gamma_a\prod_{l\in\Inv(i)}P_{\Omega_l}$. Moving this product across $\gamma_b$ gives the sign, and $T_\pi$ transports everything exactly.
\end{proof}

Under the Jordan--Wigner encoding every Majorana operator is a single Pauli string, and for a fixed address every stage of the router is a Clifford circuit: controlled SWAPs with classical controls, CNOTs and CZs. A Clifford circuit maps a Pauli string to a single Pauli string up to a sign, which is exactly what \cref{lem:packet} tracks; a ladder operator is a sum of two strings and would require following both. The local kernel and its circuit remain written with ladder operators; the Majorana form is used only for the proofs.

\begin{lemma}\label{lem:commuting}
Let a walk contain $\mathcal R^\dagger(GBG^\dagger)\mathcal R$ with $B$ even on the ten star modes and $G$ diagonal. If $D'$ is diagonal and depends only on non-star occupations and on the total star parity, replacing $\mathcal R$ by $D'\,\mathcal R$ leaves the walk unchanged.
\end{lemma}
\begin{proof}
    Given the stated conditions, $D'$ obviously commutes with both $G$ and $B$.
\end{proof}
The lemma is used twice: a phase term may be dropped when it is a product of two non-star parities, or a product of the total star parity with non-star parities.

\paragraph{Column stage.}
For residue $r$, the columns $r,r+5,\ldots,r+5(h-1)$ are the leaves of a pruned binary selection tree whose level-$t$ exchanges $(j,j+2^t)$, $j\equiv0\pmod{2^{t+1}}$, $j+2^t<h$, are controlled by bit $t$ of the requested leaf. The window column of residue $r$ inside $\mathfrak W_{x_0,y_0}$ is $5u+r+5[r<v]$, so tree $r$ requests
\begin{equation}\label{eq:hyb-leaf}
 \ell_r=(u+[r<v])\bmod h .
\end{equation}
The five trees use $5(h-1)\cdot2L=N-10L$ CSWAPs and leave window $\mathfrak W_{x_0,y_0}$'s column of residue $k$ in strip column $(v+k)\bmod5$.

\begin{figure}[ht]
\centering
\resizebox{\linewidth}{!}{\input{figures/fig_column_seam.tex}}
\caption{The column stage for $L=20$ and $v=x_0\bmod5=3$. Top rows: column packets in the external JW order; bottom rows: positions after the column stage (strip $\Sigma$ first, then the non-window columns). (a) Away from the seam, W and C exchange their order and the factor of a W--C bilinear is $-P_\Sigma$. (b) At the seam the window order is preserved, but W passes every non-window column, giving $P_{\rm glob}P_\Sigma$ where $P_{\rm glob} = (-1)^{{\widehat N}_f}$. On the even global-parity sector $P_{\rm glob}=+1$, which is the focus for us at half-filling as $L^2$ is even, we get $P_{\rm glob}P_\Sigma = (-1) \cdot (- P_\Sigma)$, captured by the seam flag $e_{\rm W}$ in the example above.}
\label{fig:colorseam}
\end{figure}
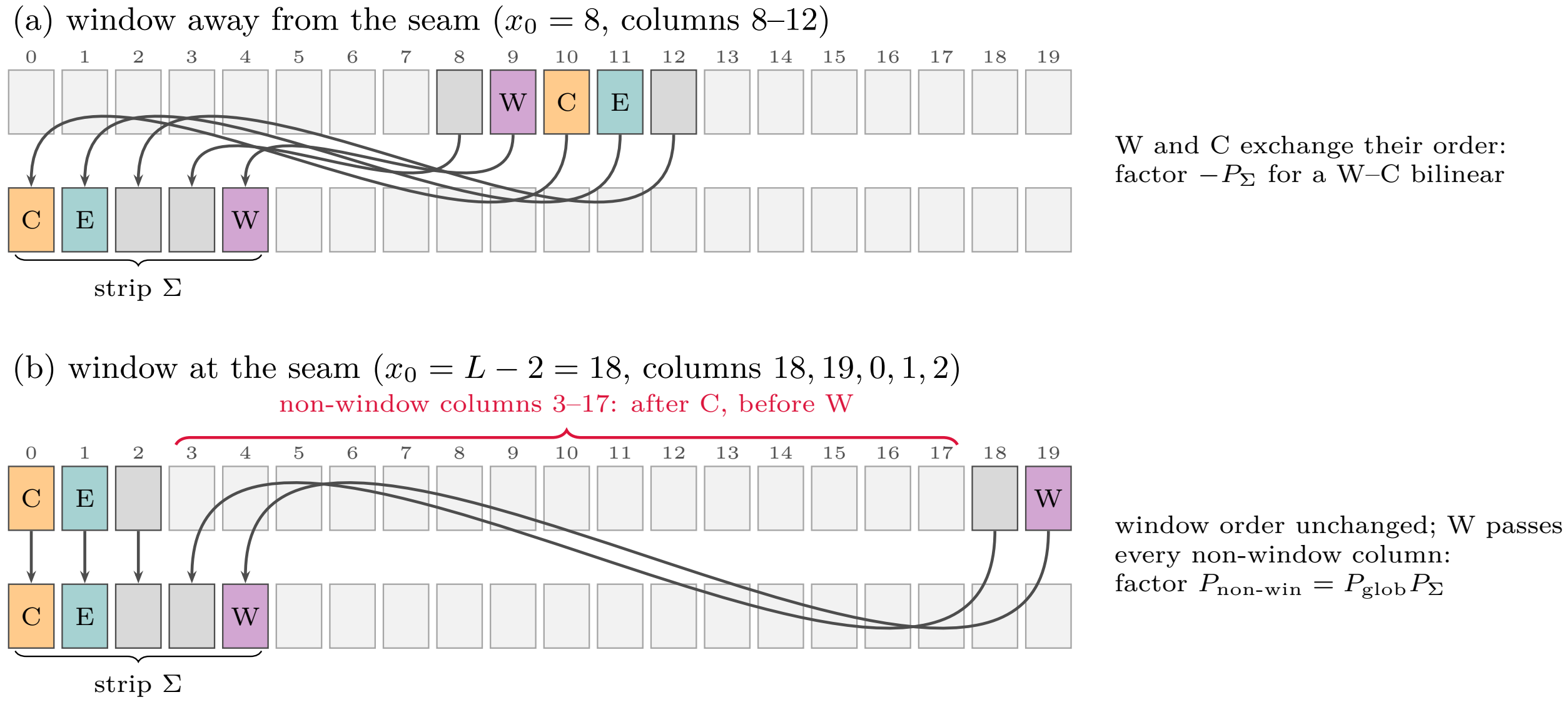

\begin{lemma}\label{lem:hyb-column}
Let $v = x_0 \bmod 5$ and, for each role $\kappa$, let  $\omega_\kappa=[\mathrm{col}(\kappa)\ge5-v]$.  Also define the $e$-flags for the roles as $e_{\rm W}=[x_0=L-2]$, $e_{\rm E}=[x_0=L-3]$  (the center in column $0$ or $L-1$), and $e_\kappa = 0$ otherwise. For Majoranas $a,b$ on star sites with different roles $\kappa(a) \neq \kappa(b)$, the column stage of the router multiplies $\JW(\gamma_a\gamma_b)$ by $(-1)^{e_{\kappa(a)}\oplus e_{\kappa(b)}}(-P_\Sigma)^{w_{\kappa(a)}\oplus w_{\kappa(b)}}$, where $P_\Sigma$ is the parity of the five-column strip, on the even global-parity sector when $e\ne0$.
\end{lemma}
\begin{proof}
Apply \cref{lem:packet} to the column packets. Away from the seam every non-window column ends at a position $\ge5$, so it is inverted with each window column exactly when it precedes the window; these terms cancel in $\Inv(k)\triangle\Inv(k')$. Inside the window the permutation is the cyclic rotation by $v$ (recall $k \to (v+k) \bmod 5$). With $I_v=\{v_{\rm wrap}:v_{\rm wrap}\ge5-v\}$, $\Inv(k)=I_v$ for $k\notin I_v$, and $\Inv(k)=\{0,\ldots,4\}\setminus I_v$ for $k\in I_v$. Two star columns on the same side give no factor; columns on opposite sides give the whole window, whose image is the strip, and the sign $-1$. At the seam, the complementary interval of non-window columns contributes the global parity times $P_\Sigma$, which gives the flags $e_W,e_E$ on the even global-parity sector. \cref{fig:colorseam} and its caption shows this more clearly.
\end{proof}
\paragraph{Strip switch.}
Inside the strip, change the order $(x,y,\sigma)$ to $(y,x,\sigma)$. Two strip modes are inverted exactly when $x<x'$ and $y>y'$, so the switch is the phase $\varphi_\Sigma=\sum_{x<x'}\sum_{y'<y}p_{x,y}\,p_{x',y'}$. This and the next routing (row stage) have been studied before in ASER.

\begin{lemma}\label{lem:hyb-switch}
Scan the rows $y=0,\ldots,L-1$ with four clean records $r_1,\ldots,r_4$. For $y\ge1$ apply, for each $x'$, a CZ fanout from $r_{x'}$ to the $2x'$ modes of row $y$ in columns $x<x'$; for $y\le L-2$ then fan the two modes of site $(x',y)$ into $r_{x'}$. Erase the records by $X$ measurement. The circuit equals $(-1)^{\varphi_\Sigma}$.
One further fan-in of the four records, the last row and column 0 copies the strip parity, at $3L+21$ blocks.
\end{lemma}
\begin{proof}
Before row $y$'s fanouts, $r_{x'}=\bigoplus_{y'<y}p_{x',y'}$, so they add $p_{x,y}r_{x'}$ for all $x<x'$, which sums to $\varphi_\Sigma$. The active volume uses the fanout costs $4C_{\rm fan}^{\rm CNOT}(2)+C_{\rm fan}^{\rm CZ}(2)+C_{\rm fan}^{\rm CZ}(4)+C_{\rm fan}^{\rm CZ}(6)+C_{\rm fan}^{\rm CZ}(8)=24+38=62$ per row of \cite{Apel2026FH}. The circuit is diagonal, hence its own inverse.
\end{proof}

\paragraph{Row stage.}
In the row-major frame the strip rows are ten-mode packets. ASER with $\rho=3$ processes the bits of $y_0$, stage $m$ controlled directly by the address bit $m$ of $y_0$. Theorem below is similar to prior ASER results. We would like to reprove it as we use Majoranas instead of ladder operators.

\begin{lemma}[Row stage]\label{lem:hyb-rows}
(a) For $L\equiv0\pmod{10}$ the stages contain $2^m+2$ exchanges for $m<q-1$ and $L-2^{q-1}+2$ for $m=q-1$, in total $L-1+2q$ row exchanges, i.e.\ $10(L-1+2q)$ CSWAPs. (b) With $f_j=[y_0+j\ge L]$, the row stage multiplies $\JW(\gamma_a\gamma_b)$ for Majoranas in window rows $j\ne j'$ by $(-P_\Sigma)^{f_j\oplus f_{j'}}$.
\end{lemma}
\begin{proof}
(a) For $1\le m<q-1$ the active rows are $\{0,\ldots,2^m+1\}$ and the shift by $2^m$ has $2^m$ starting rows. The two lowest start chains of three rows, the others chains of two, and closing them takes $(2^m-2)+4$ exchanges; $m=0$ is one four-cycle with three. For $m=q-1$, let $a=L-2^{q-1}+2$. Because $L$ is even and not a power of two, the shifted set meets the active rows only in $\{0,1\}$. The starts $2,\ldots,a-3$ close into transpositions and the starts $a-2,a-1$ into three-cycles, giving $a$ exchanges. Summing gives $L-1+2q$. (b) The window rows go to strip rows $0,1,2$ and the others to rows $\ge3$. The inversion set of a non-wrapped window row consists of the non-window rows before it, the same for all non-wrapped rows, and every wrapped window row; that of a wrapped row consists of the non-wrapped window rows. Rows on the same side give no factor. Rows on opposite sides, which occur only when a row wraps and every non-window row precedes the non-wrapped rows, give the symmetric difference of all strip rows, whose parity is $P_\Sigma$, and the sign $-1$.
\end{proof}

\paragraph{Hybrid ASER.}
We can now gather all the signs and establish the hybrid ASER theorem:
\begin{theorem}[Hybrid ASER]\label{thm:hyb-gather}
Let $\bm R=(x_0,y_0)$ be the window corner, $b$ the recorded strip parity, $f_j=[y_0+j\ge L]$ for $j=0,1,2$ the row wrap flags, and define for each role
\[
g_\kappa=\omega_\kappa(1\oplus b)\oplus e_\kappa\oplus f_{\mathrm{row}(\kappa)}(1\oplus b),
\]
with $\omega_\kappa$ and $e_\kappa$ as in \cref{lem:hyb-column}. Let $G=\prod_{\kappa,\sigma}Z_{\kappa\sigma}^{\,g_\kappa}$, where $Z_{\kappa\sigma}$ acts on the local wire of the mode with role $\kappa$ and spin $\sigma$. Then the gather $\mathcal R_{\bm R}^\dagger$ satisfies
\[
\mathcal R_{\bm R}\,\JW\bigl(T_{\bm R}O T_{\bm R}^\dagger\bigr)\,\mathcal R_{\bm R}^\dagger=G\,\JW_{\rm loc}(O)\,G
\]
for every even operator $O$ on the star, on the sector $P_\Sigma=(-1)^b$; when the center lies in column $0$ or $L-1$ ($x_0=L-2$ or $L-3$), on the intersection of that sector with the even global-parity sector.
\end{theorem}
\begin{proof}
Both sides are multiplicative and even operators are generated by Majorana bilinears. For $\gamma_a\gamma_b$ with $\kappa(a)\ne\kappa(b)$ the column and row stages contribute the factors of \cref{lem:hyb-column,lem:hyb-rows}, the strip switch is an exact JW switch, and the adapter and reorder are exact up to dropped phases that commute with every star bilinear. On the sector $P_\Sigma=(-1)^b$ these factors equal $(-1)^{g_{\kappa(a)}\oplus g_{\kappa(b)}}$, which is conjugation by $G$; bilinears within one role acquire no factor.
\end{proof}

\paragraph{Adapter signs.}
The above established the router. Next, we tackle the local part, which is made of the adapter and the local encoding of the star. The latter is already compiled in \cref{fig:star-circuit} and \cref{app:star}. The adapter signs, reorder, and gauge are our focus. 

After the row stage the window is the $5\times3$ block of strip rows $0,1,2$; its fifteen sites have row-major ranks $5y+x$. With $c=(v+2)\bmod5$ the star occupies $\rm S=(c,0)$, $\rm W=(c-1,1)$, $\rm C=(c,1)$, $\rm E=(c+1,1)$, $\rm N=(c,2)$, and for $v=0$ these are the fixed sites $(2,0),(1,1),(2,1),(3,1),(2,2)$. For $v\ne0$ let $\pi_v$ transpose $(c,0)\leftrightarrow(2,0)$ and $(c,2)\leftrightarrow(2,2)$ and move the three row-1 star sites to $(1,1),(2,1),(3,1)$ by the cheaper completion: five transpositions in two matching layers, 40 mode CSWAPs per pass in total, controlled by $z_v=[x_0\bmod5=v]$.

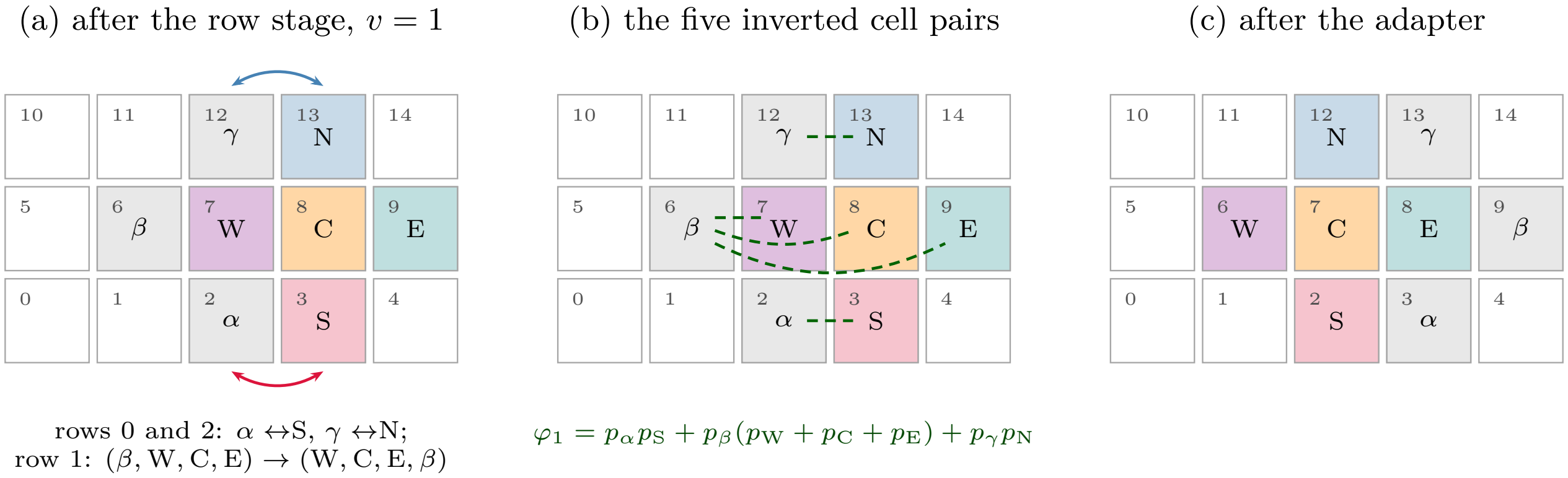
\begin{figure}[ht]
\centering
\resizebox{\linewidth}{!}{\input{figures/fig_adapter_v1.tex}}
\caption{The adapter for $v=1$. (a) After the row stage the star sits around column 3; $\alpha,\beta,\gamma$ are the non-star cells it exchanges with. (b) The five cell pairs whose order the adapter reverses, giving $\varphi_1$. (c) After the adapter the star is on its fixed cells. We can add any phase that depends only on non-star parity and star parities, as allowed by \cref{lem:commuting}. Adding $P_\star p_\gamma$ to $\varphi_1$ removes $p_\gamma p_{\rm N}$ and leaves $(p_\alpha+p_\gamma)p_{\rm S}+(p_\beta+p_\gamma)(p_{\rm W}+p_{\rm C}+p_{\rm E})$, the two rows of \cref{tab:adapter}.}
\label{fig:adapter}
\end{figure}

\begin{lemma}[Adapter sign]\label{lem:hyb-adapter}
Let $\varphi_v$ be the packet sign of $\pi_v$ (\cref{lem:packet}). After modifying with the terms allowed by \cref{lem:commuting}, the remaining quadratic form in the fifteen site parities has symplectic rank $4,6,6,4$ for $v=1,2,3,4$ and factorizes as $\sum_j\bm{\epsilon}_{v,j}\bm{\epsilon}'_{v,j}$ with the factors of \cref{tab:adapter}; the linear remainders vanish. The four signs need ten CCZ gates per pass.
\end{lemma}
\begin{proof}
The sites of the $v$-star become the star after the remaining stages and the other sites remain non-star, so the dropped/added terms are of the form allowed by \cref{lem:commuting}. In particular for any sign formula, we are allowed to add $P_\star p_o$ for any of the $2^{10}$ possibilities for $p_o$ being the parity of the 10 non-star sites in the $5\times 3$ window. The table \cref{tab:adapter} describes $z_v\bm{\epsilon}\bm{\epsilon}'$ in a factorized way,
so that each product $z_v\bm{\epsilon}\bm{\epsilon}'$ is one CCZ on two helpers loaded by fan-ins. The companion \cref{fig:adapter} and its caption show the operations when $v=1$ and how to leverage \cref{lem:commuting} for factorization. To verify the table for any other $v$, we would compute the original sign value, and subtract it from that of the table; in each instance, the result will be of the form $P_\star p_o$,  possibly plus a quadratic form in the non-star parities alone, which also commutes with the even local operation.
\end{proof}

\begin{table}[h]
\centering\small
\begin{tabular}{cll}
\toprule
$v$ & $\bm{\epsilon}$ (sites $(x,y)$) & $\bm{\epsilon}'$ (sites $(x,y)$)\\
\midrule
1 & $(2,0)+(2,2)$ & $(3,0)$\\
  & $(1,1)+(2,2)$ & $(2,1)+(3,1)+(4,1)$\\
\midrule
2 & $(2,0)+(3,0)+(2,2)+(3,2)$ & $(4,0)$\\
  & $(0,1)$ & $(1,1)+(3,1)+(4,1)+(2,2)+(3,2)$\\
  & $(2,1)+(2,2)+(3,2)$ & $(3,1)+(4,1)$\\
\midrule
3 & $(0,0)$ & $(1,0)+(2,0)+(1,2)+(2,2)$\\
  & $(0,1)+(1,1)$ & $(2,1)+(4,1)+(1,2)+(2,2)$\\
  & $(3,1)+(1,2)+(2,2)$ & $(4,1)$\\
\midrule
4 & $(1,0)$ & $(2,0)+(2,2)$\\
  & $(0,1)+(1,1)+(2,1)$ & $(3,1)+(2,2)$\\
\bottomrule
\end{tabular}
\caption{Reduced adapter signs $\sum_j\bm{\epsilon}_{v,j}\bm{\epsilon}'_{v,j}$; a sum of sites denotes the parity of their modes. Each row is one CCZ controlled by $z_v = [x_0 \bmod 5 = v]$.}
\label{tab:adapter}
\end{table}

\begin{figure}[ht]
\centering
\resizebox{\linewidth}{!}{\input{figures/fig_local_reorder.tex}}
\caption{The local reorder. Left: the window after the adapter, with the window ranks of the two modes of every cell; the star cells are orange. With the reference $\mu_0={\rm S}$ the dropped term $p_{\rm star}a_{\rm S}$ removes the gray cells, W, C and E need the parity $p_1$ of the blue cells, and N needs $p_1\oplus p_2$, adding the yellow cells. Right: one accumulator applies $\sum_\mu n_\mu (a_\mu \oplus a_{\rm S})$; 24 fixed CZs account for the reordering of the star modes among themselves.}
\label{fig:reorder}
\end{figure}
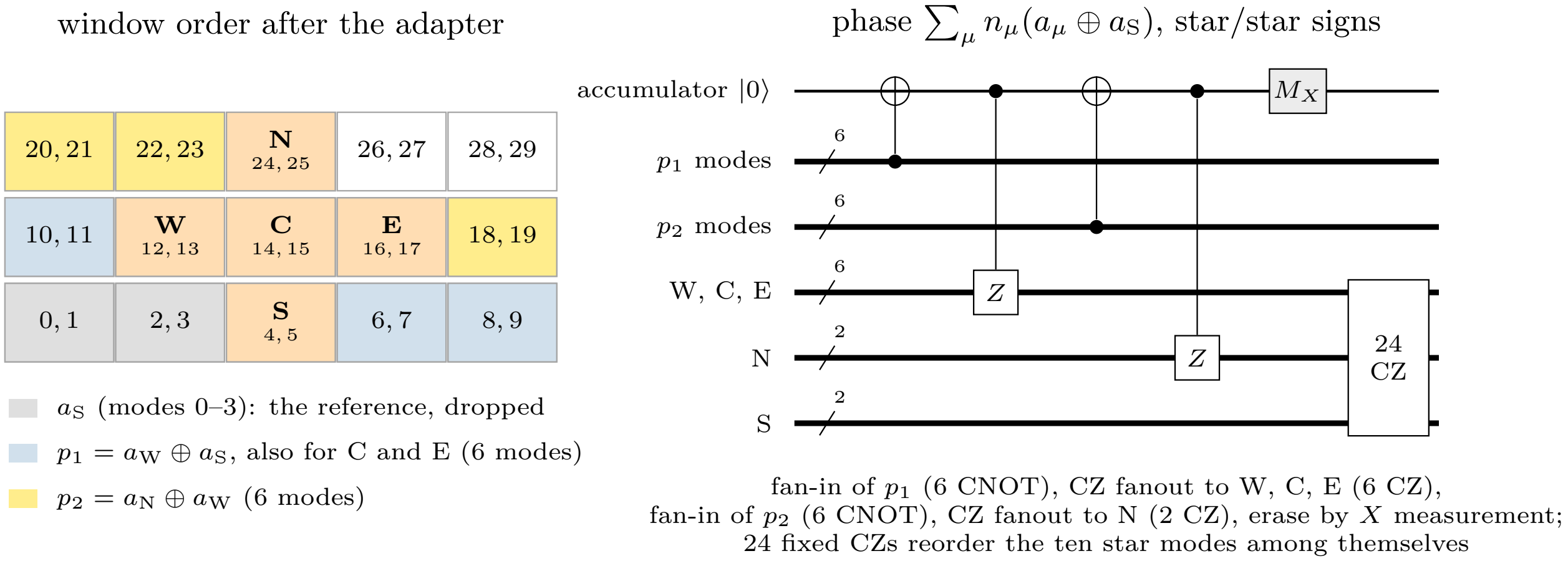

\paragraph{Adapter reorder and gauge.}
The last stage changes the spin-minor window order to the local order: the ten star modes first, in the spin-major order $(\uparrow,\downarrow) \times(C,N,E,S,W)$, then the twenty other window modes in window order. Its star/non-star phase is $\sum_\mu n_\mu a_\mu$, with $a_\mu$ the parity of the non-star window modes before $\mu$. We are allowed to add $p_{\rm star}a_{\mu_0}$ for a reference mode $\mu_0$ (\cref{lem:commuting}), which yields $\sum_\mu n_\mu (a_\mu\oplus a_{\mu_0})$. With a favorable choice of $\mu_0$ the reorder uses one accumulator, 12 CNOTs and 32 CZs, 90 blocks per pass as shown in \cref{fig:reorder}.

\paragraph{Address compilation.}\label[appsec]{par:addcomp_aser_hybridize}
All column, adapter and gauge controls are Boolean functions of $(x_0,y_0)$ and $b$, computed by one straight-line compilation of temporary ANDs and XORs. We assumed that we had access to a number of address-based functions in the prior results. Below, we discuss their computation.
\begin{enumerate}[label=(\roman*),leftmargin=2.2em]
\item \emph{Division by five}. Simple ordinary binary long division, except we will store the remainder as one-hot bits instead of encoding it in $\lceil \log_2 5\rceil = 3$ bits. We start with the most significant bit first, with a one-hot remainder $z_0,\ldots,z_4$ (initially $z_0=1$). Assume we have processed the division up to some bits, defining the integer $5u'+v'$ so far. The next bit $(x_0)_{\rm next}$ defines a new integer $2(5u'+v') + (x_0)_{\rm next}$. so the new remainder is $(2v'+(x_0)_{\rm next})\bmod5$ and the next quotient bit is $\lfloor(2v'+(x_0)_{\rm next})/5\rfloor\in\{0,1\}$. So for the quantum circuit implementation, for the next bit $(x_0)_{\rm next}$ put $G_k=z_k\wedge (x_0)_{\rm next}$; since $\sum_k G_k=(x_0)_{\rm next}$, the last live $G_k$ is an XOR, so a step costs at most four ANDs (in other words, compute the last one as $G_4 = (x_0)_{\rm next} \oplus (\bigoplus_{i=0}^3 G_i)$). Then, using \cref{tab:division_by_five} that goes over each case, we have $z_0'=z_0\oplus G_0\oplus G_2$, $z_1'=G_0\oplus z_3\oplus G_3$, $z_2'=z_1\oplus G_1\oplus G_3$, $z_3'=G_1\oplus z_4\oplus G_4$, $z_4'=z_2\oplus G_2\oplus G_4$, and the quotient bit is $G_2\oplus z_3\oplus z_4$. At the end $z_v = [v = x_0 \bmod 5]$ and $u=\lfloor x_0/5 \rfloor$. The first, second, and third iteration use zero, one, and three ANDs and the rest at most 4; in total, at most $0+1+3+4(q-3) = 4q-8$ ANDs are used here.
\item \emph{Leaves.} Compute $u^+=(u+1)\bmod h$ with a carry chain (costing at most $\max(q_h-2,0)$ ANDs) and the wrap test $e_h=[u=h-1]$ (XOR the constant $h$ under $e_h$ when $h$ is not a power of two) costing at most $q_h-1$ (since $u\le h-1$, the AND of the bits of $u$ that are one in $h-1$ suffices, $\mathrm{popcount}(h-1)-1$ ANDs, as in our implementation). With $\delta=u\oplus u^+$ and $[r<v]=z_{r+1}\oplus\cdots\oplus z_4$, $\ell_r=u\oplus([r<v]\wedge\delta)$ for $r<4$ and $\ell_4=u$, which is \cref{eq:hyb-leaf}. Since $h$ is even, $\delta_0=1$ and the lowest leaf bits need no AND. This all needs an additional $4(q_h-1)$. In total, at most $6q_h-6$.
\item \emph{Seams and column gauge.} $e_{\rm W}=e_h\wedge z_3$, $e_{\rm E}=e_h\wedge z_2$, $w_{\rm W}=z_4$, $w_{\rm C}=z_3\oplus z_4$, $w_{\rm E}=z_2\oplus z_3\oplus z_4$, and $\beta_\kappa=(\omega_\kappa\wedge\bar b)\oplus e_\kappa$ for $\kappa\in \{ \rm{W,C,E}\}$. This is 5 ANDs.
\item \emph{Row flags.} Since $L$ is even, $f_2=[y_0\ge L-2]$ is the equality of $y_0\gg1$ (bit-shift) with $(L-2)/2$ (since $(y_0\gg1)\le(L-2)/2$ this equality is the AND of the bits of $y_0\gg1$ that are one in $(L-2)/2$), and $f_1=f_2\wedge (y_0)_0$; then $g_j=f_j\wedge\bar b$, and the five gauge bits are XORs. This is at most $q+1$ ANDs.
\end{enumerate}

\begin{table}[t]
    \centering
    \begin{tabular}{c|cc}
        \hline
        Current remainder $v'$ & $x=0$ & $x=1$ \\
        \hline
        $0$ & $(0,0)$ & $(1,0)$ \\
        $1$ & $(2,0)$ & $(3,0)$ \\
        $2$ & $(4,0)$ & $(0,1)$ \\
        $3$ & $(1,1)$ & $(2,1)$ \\
        $4$ & $(3,1)$ & $(4,1)$ \\
        \hline
    \end{tabular}
    \caption{State transitions for binary division by five.
    For each current remainder $v'$ and incoming bit $x$,
    the table specifies $(v_{\rm new},q_{\rm new})$, where
    $v_{\rm new}=(2v'+x)\bmod 5$ is the updated remainder and
    $q_{\rm new}=\lfloor(2v'+x)/5\rfloor$ is the next quotient bit.
    The input bits are processed from most to least significant.}
    \label{tab:division_by_five}
\end{table}

The compilation 
uses in general at most $C^{\rm addr}_{\rm AND}(L)\le 5q+6q_h-8$ ANDs with a general breakdown of $4q-8, 6q_h-6, 5$, and $q+1$. Five ANDs depend on $b$; they are computed after the strip switch has copied $b$ and erased before $b$, which is erased while the strip is still gathered. The program stores only the address bits and the outputs of its ANDs; every other intermediate value is an XOR of these stored bits. When an operand of an AND is such an XOR, it is first loaded into one of two helper qubits by a CNOT fan-in. Because the measured erase of an AND applies a CZ between its two operands, the same fan-ins are repeated at the erase.

\begin{proposition}\label{prop:hybrid-count}
One walk of the star SOSSA with the hybrid router uses
\begin{equation}\label{eq:hybrid-count}
 2N+42q+8r+C^{\rm addr}_{\rm AND}(L)+77\ \le\ 2N+61\lceil\log_2L\rceil+69
\end{equation}
Toffoli-class operations (CSWAPs, CCZs and temporary ANDs), where $q=\lceil\log_2L\rceil$, $r = \lceil \log_2 L_{\rm odd} \rceil \le q$ comes from the uniform preparation where $L_{\rm odd}$ is the largest odd divisor of $L$ and $C^{\rm addr}_{\rm AND}(L)\le5q+6\lceil\log_2(L/5)\rceil-8$ counts the address-based computation. In addition, it has 58 $T$ gates and four synthesized rotations. With reuse of the outermost column layer, a sequence of $Q$ walks uses $(\tfrac32+\tfrac1{2Q})N+O(\log N)$ routing Toffolis per walk.
\end{proposition}

\begin{proof}
Per pass the router uses $N-10L$ column CSWAPs and $10(L-1+2q)$ row CSWAPs (\cref{lem:hyb-rows}), and the adapter 40 CSWAPs and 10 CCZs (\cref{lem:hyb-adapter}); two passes give $2N-20+40q+80$ CSWAPs and 20 CCZs. The address compilation adds $C^{\rm addr}_{\rm AND}(L)$ temporary ANDs, the signal reflection on the $2q+2$ address and label qubits adds $2q+1$, when the phase register controls it and $2q$ otherwise, and the preparation of the address and its inverse add $8r-4$ (\cref{app:usp}). The strip switch, parity copy, reorder and gauge are Clifford. Summing gives $2N+42q+8r+C^{\rm addr}_{\rm AND}(L)+77$, and $r\le q$, $q_h\le q$ give the bound. The local circuit contributes 58 $T$ gates and the preparation four rotations. Reuse of the outermost column layer is \cref{eq:reuse-count} with $C_{\rm CSWAP}^{\rm out}=N/2$.
\end{proof}

%% file: figures/fig_plaquette_local_circuit.tex
\begin{tikzpicture}[x=1cm,y=1cm,font=\small,
  gate/.style={draw,fill=white,align=center,minimum height=0.4cm,minimum width=0.48cm,inner sep=1pt},
  pair/.style={draw,fill=white,align=center,minimum width=0.5cm,minimum height=0.86cm,inner sep=1pt},
  sel/.style={draw,rounded corners=2pt,fill=gray!12,font=\scriptsize,minimum width=0.36cm,minimum height=0.34cm,inner sep=1pt},
  ctrl/.style={circle,fill,inner sep=1.3pt},
  note/.style={font=\scriptsize,text=gray!70!black}]
\draw (0,0)--(13.8,0);
\node[anchor=east] at (-0.1,0) {local index $\ell$};
\foreach \y/\lab in {-0.75/{a=r_0},-1.25/{b=r_1},-1.75/{c=r_3},-2.25/{d=r_2}}{
  \draw (0,\y)--(13.8,\y);
  \node[anchor=east] at (-0.1,\y) {$\lab$};
  \node[anchor=west] at (13.9,\y) {$\lab$};}
\foreach \y/\lab in {-3.0/{a=r_0},-3.5/{b=r_1},-4.0/{c=r_3},-4.5/{d=r_2}}{
  \draw (0,\y)--(13.8,\y);
  \node[anchor=east] at (-0.1,\y) {$\lab$};
  \node[anchor=west] at (13.9,\y) {$\lab$};}
\draw[decorate,decoration={brace,amplitude=4pt}] (-1.35,-2.4)--(-1.35,-0.6) node[midway,left=5pt] {spin $\uparrow$};
\draw[decorate,decoration={brace,amplitude=4pt}] (-1.35,-4.65)--(-1.35,-2.85) node[midway,left=5pt] {spin $\downarrow$};
\foreach \o in {0,-2.25}{
  \node[pair] at (0.8,{-2.0+\o}) {$f$};
  \node[pair] at (1.6,{-1.5+\o}) {$f$};
  \foreach \y/\lab in {-0.75/a,-1.25/d,-1.75/b,-2.25/c}{\node[note,above] at (2.2,{\y+\o-0.05}) {$\lab$};}
  \node[pair] at (2.9,{-1.0+\o}) {$F$};
  \node[pair] at (2.9,{-2.0+\o}) {$F$};
  \foreach \y/\lab in {-0.75/a_-,-1.25/a_+,-1.75/b_+,-2.25/b_-}{\node[note,above] at (3.5,{\y+\o-0.05}) {$\lab$};}
  \foreach \x in {4.1,7.8}{
    \node[ctrl] at (\x,{-1.25+\o}) {};
    \draw (\x,{-1.25+\o})--(\x,{-1.88+\o});
    \draw[fill=white] (\x,{-1.75+\o}) circle (.13);
    \draw (\x-.13,{-1.75+\o})--(\x+.13,{-1.75+\o});}
  \node[pair] at (8.6,{-1.0+\o}) {$F$};
  \node[pair] at (8.6,{-2.0+\o}) {$F$};
  \node[pair] at (12.4,{-1.5+\o}) {$f$};
  \node[pair] at (13.2,{-2.0+\o}) {$f$};
}
\foreach \x/\l/\o/\k in {4.9/0/0/1,5.6/1/0/2,6.3/2/-2.25/1,7.0/3/-2.25/2}{
  \ifnum\k=1
    \draw (\x,0)--(\x,{-1.25+\o});
    \node[gate] at (\x,{-1.25+\o}) {$-X$};
  \else
    \draw (\x,0)--(\x,{-1.75+\o});
    \node[gate] at (\x,{-1.25+\o}) {$X$};
    \node[gate] at (\x,{-1.75+\o}) {$Z$};
  \fi
  \node[sel] at (\x,0) {$\l$};}
\foreach \x/\l/\y in {9.5/4/-0.75,10.2/5/-1.25,10.9/6/-1.75,11.6/7/-2.25}{
  \draw (\x,0)--(\x,{\y-2.25});
  \node[gate] at (\x,\y) {$Z$};
  \node[gate] at (\x,{\y-2.25}) {$Z$};
  \node[sel] at (\x,0) {$\l$};}
\draw[decorate,decoration={brace,amplitude=4pt}] (0.45,0.35)--(1.95,0.35) node[midway,above=5pt] {$\mathcal J_{\rm loc}$};
\draw[decorate,decoration={brace,amplitude=4pt}] (2.6,0.35)--(4.4,0.35) node[midway,above=5pt] {kinetic basis};
\draw[decorate,decoration={brace,amplitude=4pt}] (4.55,0.35)--(7.35,0.35) node[midway,above=5pt] {kinetic records};
\draw[decorate,decoration={brace,amplitude=4pt}] (7.5,0.35)--(8.95,0.35) node[midway,above=5pt] {site basis};
\draw[decorate,decoration={brace,amplitude=4pt}] (9.15,0.35)--(11.95,0.35) node[midway,above=5pt] {density records};
\draw[decorate,decoration={brace,amplitude=4pt}] (12.05,0.35)--(13.55,0.35) node[midway,above=5pt] {$\mathcal J_{\rm loc}^\dagger$};
\draw[decorate,decoration={brace,mirror,amplitude=4pt}] (4.55,-4.85)--(11.95,-4.85)
  node[midway,below=5pt] {one unary iteration over $\ell$, seven temporary ANDs};
\end{tikzpicture}

%% file: figures/fig_column_seam.tex
\begin{tikzpicture}[x=0.52cm,y=0.52cm,font=\scriptsize,
  col/.style={draw=gray!70,fill=gray!10,minimum width=0.44cm,minimum height=0.62cm,inner sep=0pt},
  win/.style={draw=black!70,fill=gray!30,minimum width=0.44cm,minimum height=0.62cm,inner sep=0pt},
  roleW/.style={win,fill=Purple!35},roleC/.style={win,fill=DarkOrange!45},roleE/.style={win,fill=Teal!35},
  mv/.style={-{Stealth[length=3.5pt]},thick,black!70}]
\node[font=\small,anchor=west] at (-0.6,2.1) {(a) window away from the seam ($x_0=8$, columns $8$--$12$)};
\foreach \c in {0,...,19}{
 \ifnum\c=9 \node[roleW] (ta\c) at (\c,0.6) {W};
 \else\ifnum\c=10 \node[roleC] (ta\c) at (\c,0.6) {C};
 \else\ifnum\c=11 \node[roleE] (ta\c) at (\c,0.6) {E};
 \else\ifnum\c=8 \node[win] (ta\c) at (\c,0.6) {};
 \else\ifnum\c=12 \node[win] (ta\c) at (\c,0.6) {};
 \else \node[col] (ta\c) at (\c,0.6) {};
 \fi\fi\fi\fi\fi
 \node[gray!60!black,font=\tiny] at (\c,1.45) {\c};}
\node[roleC] (ba0) at (0,-1.6) {C}; \node[roleE] (ba1) at (1,-1.6) {E}; \node[win] (ba2) at (2,-1.6) {};
\node[win] (ba3) at (3,-1.6) {}; \node[roleW] (ba4) at (4,-1.6) {W};
\foreach \p in {5,...,19}{\node[col] (ba\p) at (\p,-1.6) {};}
\draw[mv] (ta8.south) to[out=-90,in=90] (ba3.north);
\draw[mv] (ta9.south) to[out=-90,in=90] (ba4.north);
\draw[mv] (ta10.south) to[out=-90,in=90] (ba0.north);
\draw[mv] (ta11.south) to[out=-90,in=90] (ba1.north);
\draw[mv] (ta12.south) to[out=-90,in=90] (ba2.north);
\draw[decorate,decoration={brace,amplitude=3pt,mirror}] (-0.3,-2.25)--(4.3,-2.25) node[midway,below=3pt] {strip $\Sigma$};
\node[anchor=west,align=left] at (20.0,-0.5) {W and C exchange their order:\\ factor $-P_\Sigma$ for a W--C bilinear};
\begin{scope}[shift={(0,-7.4)}]
\node[font=\small,anchor=west] at (-0.6,3.0) {(b) window at the seam ($x_0=L-2=18$, columns $18,19,0,1,2$)};
\foreach \c in {0,...,19}{
 \ifnum\c=19 \node[roleW] (tb\c) at (\c,0.6) {W};
 \else\ifnum\c=0 \node[roleC] (tb\c) at (\c,0.6) {C};
 \else\ifnum\c=1 \node[roleE] (tb\c) at (\c,0.6) {E};
 \else\ifnum\c=2 \node[win] (tb\c) at (\c,0.6) {};
 \else\ifnum\c=18 \node[win] (tb\c) at (\c,0.6) {};
 \else \node[col] (tb\c) at (\c,0.6) {};
 \fi\fi\fi\fi\fi
 \node[gray!60!black,font=\tiny] at (\c,1.45) {\c};}
\node[roleC] (bb0) at (0,-1.6) {C}; \node[roleE] (bb1) at (1,-1.6) {E}; \node[win] (bb2) at (2,-1.6) {};
\node[win] (bb3) at (3,-1.6) {}; \node[roleW] (bb4) at (4,-1.6) {W};
\foreach \p in {5,...,19}{\node[col] (bb\p) at (\p,-1.6) {};}
\draw[mv] (tb0.south) -- (bb0.north);
\draw[mv] (tb1.south) -- (bb1.north);
\draw[mv] (tb2.south) -- (bb2.north);
\draw[mv] (tb18.south) to[out=-90,in=90] (bb3.north);
\draw[mv] (tb19.south) to[out=-90,in=90] (bb4.north);
\draw[decorate,decoration={brace,amplitude=4pt},thick,Crimson] (2.7,1.6)--(17.3,1.6)
  node[midway,above=4pt,Crimson] {non-window columns $3$--$17$: after C, before W};
\draw[decorate,decoration={brace,amplitude=3pt,mirror}] (-0.3,-2.25)--(4.3,-2.25) node[midway,below=3pt] {strip $\Sigma$};
\node[anchor=west,align=left] at (20.0,-0.5) {window order unchanged; W passes\\ every non-window column:\\
 factor $P_{\rm non\text{-}win}=P_{\rm glob}P_\Sigma$};
\end{scope}
\end{tikzpicture}

%% file: figures/fig_adapter_v1.tex
\begin{tikzpicture}[x=0.9cm,y=0.9cm,font=\scriptsize,
  cell/.style={draw=gray!70,minimum size=0.82cm,inner sep=0pt},
  roleS/.style={cell,fill=Crimson!25},roleW/.style={cell,fill=Purple!25},roleC/.style={cell,fill=DarkOrange!35},
  roleE/.style={cell,fill=Teal!25},roleN/.style={cell,fill=SteelBlue!30},ns/.style={cell,fill=gray!18},
  sw/.style={{Stealth[length=3.5pt]}-{Stealth[length=3.5pt]},thick},
  inv/.style={densely dashed,thick,DarkGreen}]
\foreach \dx/\title in {0/{(a) after the row stage, $v=1$},6/{(b) the five inverted cell pairs},
                        12/{(c) after the adapter}}{
 \node[font=\small] at (\dx+2,3.25) {\title};
 \foreach \x in {0,...,4}{\foreach \y in {0,1,2}{\node[cell] at (\dx+\x,\y) {};}}}
\foreach \dx in {0,6}{
 \node[roleS] at (\dx+3,0) {S}; \node[roleW] at (\dx+2,1) {W}; \node[roleC] at (\dx+3,1) {C};
 \node[roleE] at (\dx+4,1) {E}; \node[roleN] at (\dx+3,2) {N};
 \node[ns] at (\dx+2,0) {$\alpha$}; \node[ns] at (\dx+1,1) {$\beta$}; \node[ns] at (\dx+2,2) {$\gamma$};}
\draw[sw,Crimson] (2,-0.55) to[bend right=30] (3,-0.55);
\draw[sw,SteelBlue] (2,2.55) to[bend left=30] (3,2.55);
\node[anchor=north,align=center] at (2,-0.95) {rows 0 and 2: $\alpha\leftrightarrow$S, $\gamma\leftrightarrow$N;\\
 row 1: $(\beta,\mathrm W,\mathrm C,\mathrm E)\to(\mathrm W,\mathrm C,\mathrm E,\beta)$};
\draw[inv] (8.25,0)--(8.75,0);
\draw[inv] (7.25,1.12)--(7.75,1.12);
\draw[inv] (7.25,0.98) to[bend right=20] (8.75,0.98);
\draw[inv] (7.25,0.84) to[bend right=26] (9.75,0.84);
\draw[inv] (8.25,2)--(8.75,2);
\node[anchor=north,align=center,DarkGreen!70!black] at (8,-0.95) {$\varphi_1=p_\alpha p_{\rm S}+p_\beta(p_{\rm W}+p_{\rm C}+p_{\rm E})+p_\gamma p_{\rm N}$};
\node[roleS] at (14,0) {S}; \node[roleW] at (13,1) {W}; \node[roleC] at (14,1) {C}; \node[roleE] at (15,1) {E}; \node[roleN] at (14,2) {N};
\node[ns] at (15,0) {$\alpha$}; \node[ns] at (16,1) {$\beta$}; \node[ns] at (15,2) {$\gamma$};
\foreach \dx in {0,6,12}{\foreach \x in {0,...,4}{\foreach \y in {0,1,2}{
 \pgfmathtruncatemacro{\r}{5*\y+\x}
 \node[gray!60!black,font=\tiny,anchor=north west] at (\dx+\x-0.44,\y+0.44) {\r};}}}
\end{tikzpicture}

%% file: figures/fig_local_reorder.tex
\begin{tikzpicture}[x=1cm,y=1cm,font=\scriptsize,
  cell/.style={draw=gray!70,minimum width=1.08cm,minimum height=0.78cm,inner sep=0pt,align=center},
  star/.style={cell,fill=DarkOrange!30},
  ref/.style={cell,fill=gray!25},d1/.style={cell,fill=SteelBlue!25},d2/.style={cell,fill=Gold!45},
  wire/.style={thick},bund/.style={line width=1.6pt},
  ctrl/.style={circle,fill,inner sep=1.4pt},
  targ/.style={circle,draw,inner sep=0pt,minimum size=0.28cm},
  gate/.style={draw,fill=white,minimum size=0.44cm,inner sep=1pt}]
\node[font=\small] at (2.2,2.95) {window order after the adapter};
\foreach \x in {0,...,4}{\foreach \y in {0,1,2}{
 \pgfmathtruncatemacro{\a}{10*\y+2*\x}\pgfmathtruncatemacro{\b}{\a+1}
 \node[cell] at (1.1*\x,0.85*\y) {\a,\,\b};}}
\foreach \x/\y in {0/0,1/0}{
 \pgfmathtruncatemacro{\a}{10*\y+2*\x}\pgfmathtruncatemacro{\b}{\a+1}
 \node[ref] at (1.1*\x,0.85*\y) {\a,\,\b};}
\foreach \x/\y in {3/0,4/0,0/1}{
 \pgfmathtruncatemacro{\a}{10*\y+2*\x}\pgfmathtruncatemacro{\b}{\a+1}
 \node[d1] at (1.1*\x,0.85*\y) {\a,\,\b};}
\foreach \x/\y in {4/1,0/2,1/2}{
 \pgfmathtruncatemacro{\a}{10*\y+2*\x}\pgfmathtruncatemacro{\b}{\a+1}
 \node[d2] at (1.1*\x,0.85*\y) {\a,\,\b};}
\foreach \x/\y/\r in {2/0/S,1/1/W,2/1/C,3/1/E,2/2/N}{
 \pgfmathtruncatemacro{\a}{10*\y+2*\x}\pgfmathtruncatemacro{\b}{\a+1}
 \node[star] at (1.1*\x,0.85*\y) {\textbf{\r}\\[-2pt]{\tiny\a,\,\b}};}
\foreach \yy/\col/\txt in {-0.85/gray!25/{$a_{\rm S}$ (modes $0$--$3$): the reference, dropped},
                           -1.3/SteelBlue!25/{$p_1=a_{\rm W}\oplus a_{\rm S}$, also for C and E (6 modes)},
                           -1.75/Gold!45/{$p_2=a_{\rm N}\oplus a_{\rm W}$ (6 modes)}}{
 \fill[\col] (-0.5,\yy-0.09) rectangle (-0.22,\yy+0.09);
 \node[anchor=west] at (-0.15,\yy) {\txt};}
\begin{scope}[shift={(7.3,0)}]
\node[font=\small] at (3.1,2.95) {phase $\sum_\mu n_\mu(a_\mu\oplus a_{\rm S})$, star/star signs};
\foreach \yy/\nm/\bw in {2.3/{accumulator $\ket0$}/0,1.6/{$p_1$ modes}/6,0.95/{$p_2$ modes}/6,
                         0.3/{W, C, E}/6,-0.35/{N}/2,-1.0/{S}/2}{
 \ifnum\bw=0
  \draw[wire] (0,\yy)--(6.4,\yy);
 \else
  \draw[bund] (0,\yy)--(6.4,\yy);
  \draw (0.25,\yy-0.12)--(0.4,\yy+0.12);
  \node[font=\tiny,anchor=south] at (0.45,\yy+0.08) {\bw};
 \fi
 \node[anchor=east] at (-0.1,\yy) {\nm};}
\node[targ] (t1) at (1.0,2.3) {}; \draw (t1.north)--(t1.south) (t1.west)--(t1.east);
\node[ctrl] (c1) at (1.0,1.6) {}; \draw (c1)--(t1.south);
\node[ctrl] (c2) at (2.0,2.3) {}; \node[gate] (z2) at (2.0,0.3) {$Z$}; \draw (c2)--(z2.north);
\node[targ] (t3) at (3.0,2.3) {}; \draw (t3.north)--(t3.south) (t3.west)--(t3.east);
\node[ctrl] (c3) at (3.0,0.95) {}; \draw (c3)--(t3.south);
\node[ctrl] (c4) at (4.0,2.3) {}; \node[gate] (z4) at (4.0,-0.35) {$Z$}; \draw (c4)--(z4.north);
\node[gate,fill=gray!15] at (5.0,2.3) {$M_X$};
\node[draw,fill=white,minimum width=0.8cm,minimum height=1.55cm,align=center] at (5.9,-0.35) {24\\CZ};
\node[anchor=north,align=center] at (3.1,-1.4) {fan-in of $p_1$ (6 CNOT), CZ fanout to W, C, E (6 CZ),\\
 fan-in of $p_2$ (6 CNOT), CZ fanout to N (2 CZ), erase by $X$ measurement;\\
 24 fixed CZs reorder the ten star modes among themselves};
\end{scope}
\end{tikzpicture}

%% file: appendices/app_resources.tex
\section{Resource model}\label[appsec]{app:resources}

\subsection{Active-volume primitives}

We price operations with the active-volume model of Litinski and Nickerson~\cite[Table 1]{litinski2022active}: a $T$ resource state costs $C_T=25$ blocks and a CCZ state $C_{\rm CCZ}=35$; an independently injected Toffoli costs $12+C_{\rm CCZ}=47$, a $T$ gate $28.5$, a CNOT or CZ four, a Hadamard three, an $S$ gate five and a classically controlled CZ five. A temporary AND and its measured erase cost 49 blocks~\cite{Heavey2026Arithmetic}. They cost 47 when the operands are unchanged until the erase, so that the correction commutes back to the computation, as for the predicates of the uniform preparation and the ladder of the signal reflection. CNOT and CZ fanouts to $n$ targets cost $C_{\rm fan}^{\rm CNOT}(n)=\min(4n,\lceil3n/2\rceil+3)$ and $C_{\rm fan}^{\rm CZ}(n)=\min(4n,\lceil3n/2\rceil+2)$~\cite{Apel2026FH}. Towers of Toffolis that share a control are partitioned into synthillated batches (\cref{app:synthillation}). Along every uninterrupted sequence of towers on the same packets, the orientations of the Fredkin CNOTs are chosen jointly, which cancels matching layers and merges compatible fanouts. Arbitrary rotations at error $\epsilon_{\rm syn}$ are synthesized with a catalytic repeat-until-success construction of active volume $\lceil3+\tfrac{b}{40}(305+6C_{\rm CCZ}+24C_T)\rceil$, where $b=\lceil\log_2(\pi/\epsilon_{\rm syn})\rceil$. This construction prices active volume only. Gate counts use the $T$-count-optimal repeat-until-success circuits of \cite{Kliuchnikov2023Shorter}, as in \cite{kan2024resource}, with a mean of $0.53\log_2(1/\epsilon_{\rm syn})+4.86$ $T$ gates and no CCZ per rotation.

\subsection{Phase estimation}

For star SOSSA, \cref{eq:star-lambda} relates energy and phase with derivative at most $\lamef/V$ over the energy window, and second derivative at most $a=2\sqrt2$ per site. A phase error $h$ therefore produces an energy error of at most $V(\frac\lamef V|h|+ah^2/2)$, and the tolerance
\begin{equation}
 \delta_\theta=\frac{2\varepsilon}{\frac\lamef V+\sqrt{(\frac\lamef V)^2+2a\varepsilon}}=0.003981\ \text{rad},\qquad\varepsilon=0.0051,
\end{equation}
suffices throughout the window, independently of $L$. The above is a slightly stricter analysis as it incorporates the second-order term, and yields a slightly higher query count than the normally used $\frac{\varepsilon}{\frac\lamef V} \approx 0.0039984$\footnote{\cite{Low2025SpectrumAmplification} uses this count for electronic structure applications QRE, and offers a more detailed analysis in their appendix H. As a rule of thumb, one has to be careful if the query count obtained in first order is very low, as in that regime the first order formula may not be applicable.}. A fraction $o$ of the squared budget goes to phase resolution and the rest to synthesis: $\delta_{\rm QPE}=\sqrt o\,\delta_\theta$ and $\epsilon_{\rm syn}=\sqrt{1-o}\,\delta_\theta$. Phase estimation uses
\begin{equation}
 Q=\Bigl\lceil\frac{\pi}{2\delta_{\rm QPE}}\Bigr\rceil,\qquad m_{\rm QPE}= \lceil\log_2Q\rceil,
\end{equation}
that is, a number of walks that need not be a power of two, with a quantum Fourier transform priced on $m_{\rm QPE}$ qubits. The Fourier transform uses a once-prepared phase-gradient state of $m_{\rm QPE}+1$ qubits with $m_{\rm QPE}-2$ rotations, and the synthesis budget is shared as $\epsilon_{\rm walk}/n_{\rm rot-walk}=\epsilon_{\rm grad}=\epsilon_{\rm syn}/(Qn_{\rm rot-walk}+m_{\rm QPE}-2)$ where $n_{\rm rot-walk}$ is the number of synthesized rotations in a walk. Indeed, since the cost of a rotation grows as $\log(1/\epsilon)$, equal shares minimize the total cost of synthesis for a fixed sum of errors. The active volume of a run is
\begin{equation}
 A_{\rm run}=QA_{\rm walk}+A_{\rm ctrl}-(Q-1)\Delta A_{\rm reuse}+50(m_{\rm QPE}^2-1)+1+A_{\rm grad},
\end{equation}
where $A_{\rm walk}$ is the active volume of an uncontrolled walk, $A_{\rm ctrl}$ is the additional cost for controlling the first walk\footnote{Only the first walk is controlled, to resolve the phase modulo $\pi$; for star SOSSA this means controlling $Z_\star$ (\cref{fig:star-circuit}). Each controlled reflection merges with the reflection that ends the neighboring walk, so a run contains $Q$ reflections, of which $m_{\rm QPE}$ are controlled, by one phase qubit or by the parity of two, at one more temporary AND each. For star SOSSA, the controls add $A_{\rm ctrl}=47m_{\rm QPE}+8(m_{\rm QPE}-1)+5$ blocks: these are ANDs, two CNOTs for each parity, and the two CZs of the first walk.}, $\Delta A_{\rm reuse}$ is the active volume saved by reusing the outermost layer at one boundary, and $50(m_{\rm QPE}^2-1)+1$ blocks account for the window function ($m_{\rm QPE}$ Hadamards, so $3m_{\rm QPE}$ blocks) and the active volume of the Fourier transform, which cost $50(m_{\rm QPE}^2-1)-3m_{\rm QPE}+1$ \cite[Table 1]{litinski2022active}. 

For the hybrid router, reuse acts on the first levels of the five residue column trees. At each interior boundary the scatter of one walk applies these five towers controlled by five records in $\ket+$ instead of by their address controls, each record then receives $\CNOT_{c\to q}$ before the middle operation and $\CNOT_{c'\to q}$ after it and is measured, and the gather of the next walk starts at its second level (\cref{sec:reuse}). The saving $\Delta A_{\rm reuse}$ is therefore the synthillated injection of the five first-level towers that the gather no longer applies, plus the resulting change in the merged CNOT volume of the gather, minus $55=5\times (3 + 4 +4)$ blocks for the five records, one Hadamard and two CNOTs each; the measurements and the relabeled corrections cost nothing. Without reuse, the circuit applies every tower directly, and contains no records, and $\Delta A_{\rm reuse}=0$.

The logical qubit count is $N+2q+2+m_{\rm QPE}+\max(w_{\rm clean},2m_{\rm QPE}+1)$, with $w_{\rm clean}$ the largest clean workspace during the walks which is $\max(w_{A}+7, 2q+6, 2r+9)$ where $w_{A},r$ are defined in \cref{tab:workspace}. The second argument is the workspace of the Fourier transform, which runs once after the last walk and reuses the clean workspace of the walks: each set of its controlled rotations is one controlled addition into an $(m_{\rm QPE}+1)$-qubit phase-gradient register \cite[Fig. 25]{litinski2022active}, and the adder \cite{Gidney2018Halving} needs at most $m_{\rm QPE}$ carry qubits. Preparing the gradient state needs $m_{\rm QPE}+4$ qubits, fewer than $2m_{\rm QPE}+1$. For star SOSSA, $w_{\rm clean}$ is the larger term at every size. For every method we evaluate $o=0.001,0.002,\ldots,0.999$ and keep the value that minimizes the active volume. For star SOSSA, the optimum is always at $o>0.99$.

For the non-SOS encodings we follow the usual convention and bound the slope of $E=\lambda_{\rm LCU}\cos\varphi$ by $\lambda_{\rm LCU}$, so their phase tolerance is the energy precision divided by $\lambda_{\rm LCU}$. They use the same query convention, the same Fourier transform with its phase-gradient state, the same division of the synthesis budget, with $n_{\rm rot\text{-}walk}$ the rotations of one query (ten for Kan and Symons, two when $L$ is a power of two, and four for the ASER $2\times2$ encoding), and the same scan over $o$.

\subsection{Toffoli-equivalent counts}

Toffoli-equivalent counts are counts of non-Clifford gates: a Toffoli, CCZ, CSWAP or temporary AND counts one, a $T$ gate one half, and a rotation at error $\epsilon_{\rm syn}$ counts $0.265\log_2(1/\epsilon_{\rm syn})+2.43$, half of its mean $T$ count, all consistent with the prior work \cite{kan2024resource}. For star SOSSA the count per run adds, over all walks, the CSWAPs, CCZs and temporary ANDs of \cref{prop:hybrid-count}, with one AND less in each of the $Q-m_{\rm QPE}$ uncontrolled reflections, and half of the $T$ gates, 58 per walk plus those of the four rotations, minus $N/2$ for every interior boundary; the Fourier transform adds $m_{\rm QPE}^2-1$ Toffolis and the phase-gradient state of the Fourier transform its $T$ gate and its rotations. For the baselines we count the non-Clifford gates of each construction at the error per call of each run, and the Fourier transform with its phase-gradient state as for star SOSSA; their first walk takes one more AND in the selection.

For the Kan--Symons encoding, the selection uses $5L^2-2$ Toffolis. The preparation and its inverse each contain one $R_y$ rotation, a controlled Hadamard (two $T$ gates), a controlled incrementer modulo $L$ with $q-2$ Toffolis\footnote{a controlled increment by a classical number: like them, we do not price the wrap from $L-1$ to $0$ when $L$ is not a power of two, which favors their encoding.}, compiled as in \cite{kan2024resource}, CSWAP layers of $2q$ and $2q+1$ Toffolis, and two uniform preparations of two rotations and $3r$ Toffolis each, where $r = \lceil \log_2 L_{\rm odd}\rceil$ with $L_{\rm odd}$ the odd part of $L$. The uniform preparations use the borrow-chain comparisons of \cref{app:usp}, $2(r-1)$ Toffolis, plus $r+2$ for the zero test of their reflection and the controls of their rotations.

For the ASER $2\times2$ encoding, the routing CSWAPs after reuse of its outermost layer are added to $2(q-1)+4$ ANDs for the flags and seam conditions, seven for the local table, the uniform preparation costs similar to above, and sixteen $T$ gates for the local Fourier transform.

\subsection{Workspace}
In \cref{tab:workspace}, we share the \textit{live} work qubit counts as our subroutines proceed.
\begin{table}[ht]
\centering\small
\begin{tabular}{lr}
\toprule
Stage of a star SOSSA walk & live work qubits\\
\midrule
Column trees (address program) & $w_A$\\
Strip switch, with its records and the strip parity & $w_A+5$\\
Row stage (\cref{lem:hyb-rows}) & $w_A+1$\\
Adapter, with sign helpers & $w_A+7$\\
Local reorder, local circuit and gauge & $w_A+2$\\
Signal reflection & $2q+1$\\
Address preparation, with rotation buffers & $2r+4$\\
Boundary with reuse records & $5+\max\{w_A,2q+1,2r+4\}$\\
\bottomrule
\end{tabular}
\caption{Live workspace beyond the $N$ system qubits and the $2q+2$ address and label qubits. The address program keeps $w_A=C^{\rm addr}_{\rm AND}(L)+n_{\rm copy}(L)+2$ qubits throughout the walk: the outputs of its ANDs, the $n_{\rm copy}(L)$ router controls that are XORs of several stored bits and are copied into fresh qubits, and two helpers for operands of ANDs (\cref{par:addcomp_aser_hybridize}). The copied controls are the $5q_h$ leaf bits of the residue trees, the residue flags $z_1,\ldots,z_4$ and four of the five gauge bits, so $n_{\rm copy}(L)=5q_h+8$.
The strip switch adds its four records and the strip parity $b$ (\cref{lem:hyb-switch}), the adapter adds six helpers for the three CCZ factors of its sign (\cref{lem:hyb-adapter}), and the local reorder one accumulator. $r=\lceil\log_2L_{\rm odd}\rceil$ is for the address preparation.
}
\label{tab:workspace}
\end{table}

\subsection{Complete results}\label[appsec]{app:completeresults}
We share more results for the Fermi--Hubbard QRE in \cref{tab:full,tab:qubits,tab:liu}.

\emph{Comparison with the counts of Kan and Symons.} Our estimates for the Kan--Symons encoding differ from their own counts in \cite{kan2024resource} in three respects; the block encoding circuit is the same.
\begin{enumerate}
    \item \emph{Walk steps.} Their Eq.~(11) bounds the number of walk steps by $2^{m_{\rm QPE}}<\pi\lambda/(\sqrt x\,\Delta E)$, the worst case of rounding the register size $m_{\rm QPE}$ of their Eq.~(10) up to an integer, and uses this bound as the count. With the same error model, $\lceil\pi\lambda/(2\sqrt x\,\Delta E)\rceil$ walk steps suffice when the number of walks need not be a power of two. We use this convention for all methods (\cref{sec:hubbard-qre}), so it does not affect the comparison, but it makes our walk counts for their encoding smaller than theirs by a factor close to two.
    \item \emph{Rotations and uniform preparations.} For $L$ not a power of two, each preparation step of their circuit contains one $R_y$ rotation and two uniform preparations, one per coordinate, each with two $R_z$ rotations and $2\lceil\log_2L_{\rm odd}\rceil-2$ Toffolis. A walk step therefore contains ten rotations, and $8(\lceil\log_2L_{\rm odd}\rceil-1)$ Toffolis in its uniform preparations, whereas their Eqs.~(23) and~(25) count six rotations and $4\lceil\log_2L_{\rm odd}\rceil$ Toffolis, as for one uniform preparation per preparation step. We count ten rotations and both uniform preparations.
    \item \emph{Parts they neglect.} We include the reflection on the signal register with the controls of phase estimation, the window state, and the Fourier transform.
\end{enumerate}

Items (2) and (3) make our count per walk step larger than theirs at every lattice size. Our smaller totals therefore come entirely from the convention for the number of walk steps, which is common to all methods.

\emph{Comparisons with \cite[Table~IX]{Liu2026PatchRouting}}. \cite{Liu2026PatchRouting} provide T-gate counts QRE, and target $1\%$ per site QPE error as opposed to our $0.51\%$. To compare without rescaling either estimate, we evaluate star SOSSA at that target, which needs 203 queries at every size, and count four $T$ gates per Toffoli-class operation (CSWAP, Toffoli, CCZ and temporary AND), as they do, plus the literal $T$ gates and the mean $T$ count of the synthesized rotations (\cref{tab:liu}). Their estimates exceed ours by factors of $3.22$, $2.48$, $2.24$ and $2.12$ for $L=30$, $60$, $90$ and $120$. The improved compilation and the effective normalization of the star are partly responsible: asymptotically $2/1.5\times1.714/1.276\sim1.79$, and at smaller lattice sizes $2/1.5\times2.30/1.276\sim2.40$ because of the QET overhead.

\begin{table}[ht]
\centering\small
\input{tables/fh_full_table.tex}
\caption{One phase-estimation run for every lattice size of the sweep. The last column is the reduction of the star's active volume obtained by reusing the outermost column layer compared to the alternative which prices both whole outer towers at query boundary, and shows convergence to the expected $25\%$ reduction in active volume ($2N \to 1.5N$), as Toffolis dominate the active volume.}
\label{tab:full}
\end{table}

\begin{table}[ht]
\centering\small
\input{tables/fh_qubit_table.tex}
\caption{Logical qubits of one phase-estimation run, for the runs of \cref{tab:full}. All three methods share the $N=2L^2$ system qubits. The qubits beyond $N$ are the phase register ($m_{\rm QPE}=9$ for star SOSSA and $11$ for both baselines at every size) and the ancillas of the walk at their peak: for star SOSSA, the $2q+2$ address and label qubits and the clean workspace $w_{\rm clean}$ (\cref{app:resources}); for the baselines, the larger of the ancillas of their block encodings and the signal register with the work qubits of its reflection. Star SOSSA needs $18$ to $64$ qubits more than ASER $2\times2$ and $7$ to $45$ more than Kan--Symons, $0.2\%$ of the total at $L=120$.}
\label{tab:qubits}
\end{table}

\begin{table}[ht]
\centering\small
\input{tables/liu_comparison.tex}
\caption{Our star SOSSA at the energy target of Liu et al.\ ($\Delta E=0.01\,tL^2$, $U/t=8$), in $T$ gates with four per Toffoli-class operation, against their \cite[Table IX]{Liu2026PatchRouting}.}
\label{tab:liu}
\end{table}

\subsection{Reproducibility}
Every gate count that enters our estimates is given in closed form in this paper, either exactly or as an upper bound, and the active volume follows from the primitive prices of \cref{app:resources}. Our code implementation refines a few of these counts. First, a test that a register promised to hold at most $c$ equals $c$, as in the wrap tests and row flags of \cref{par:addcomp_aser_hybridize} and the seam flags of \cref{app:aser-plaquette}, uses $\mathrm{popcount}(c)-1$ ANDs, which it shares with the carry chain of the leaf increment where possible. For $L\le400$ the address program then uses only constantly few ANDs less than the bound $C^{\rm addr}_{\rm AND}(L)\le5q+6q_h-8$. Second, the batches of two and three synthillated Toffolis are priced with an injection of $12b-(b-1)$ blocks, which gives the prices of \cref{app:synthillation}. Third, as discussed in the main text, the CNOTs of the Fredkin decompositions are merged across consecutive towers (\cref{sec:reuse}); without the merging, the active volume is an upper bound. Using even the coarsest stated bounds instead of these refinements changes the Toffoli and active volume count of a query by amounts well below the threshold to change our conclusions; as a sanity check, one can compute with e.g. \cref{prop:hybrid-count} (replacing $2N$ by $1.5N \times 140/188 \approx 1.117N$, the routed Toffolis per query with reuse at the optimized batched synthillation cost) and compare to \cref{tab:full}.

%% file: tables/fh_full_table.tex
\begin{tabular}{rrrrrrrrr}
\toprule
& \multicolumn{3}{c}{Active volume [$10^6$ blocks]} & \multicolumn{3}{c}{Toffoli equivalents [$10^6$]} & \multicolumn{2}{c}{Star}\\
\cmidrule(lr){2-4}\cmidrule(lr){5-7}\cmidrule(lr){8-9}
$L$ & Star & ASER $2{\times}2$ & Kan--Symons~\cite{kan2024resource} & Star & ASER $2{\times}2$ & Kan--Symons~\cite{kan2024resource} & qubits & reuse saving\\
\midrule
10 & 13.10 & 39.1 & 82.6 & 0.256 & 0.83 & 1.28 & 257 & 11.6\%\\
20 & 30.29 & 113.7 & 258.0 & 0.632 & 2.52 & 4.09 & 874 & 18.3\%\\
30 & 56.85 & 199.3 & 548.7 & 1.231 & 4.46 & 8.73 & 1,885 & 21.3\%\\
40 & 94.25 & 383.9 & 954.3 & 2.076 & 8.65 & 15.20 & 3,291 & 22.4\%\\
50 & 141.39 & 532.8 & 1477.4 & 3.151 & 12.02 & 23.57 & 5,100 & 23.2\%\\
60 & 198.55 & 702.5 & 2112.9 & 4.454 & 15.87 & 33.72 & 7,302 & 23.6\%\\
70 & 266.95 & 1009.0 & 2868.8 & 6.019 & 22.82 & 45.80 & 9,907 & 23.9\%\\
80 & 344.31 & 1402.9 & 3733.7 & 7.789 & 31.75 & 59.60 & 12,908 & 24.1\%\\
90 & 432.50 & 1676.6 & 4720.8 & 9.817 & 37.94 & 75.39 & 16,317 & 24.2\%\\
100 & 530.82 & 1970.3 & 5819.3 & 12.067 & 44.60 & 92.93 & 20,117 & 24.3\%\\
110 & 638.99 & 2286.9 & 7035.7 & 14.561 & 51.76 & 112.37 & 24,319 & 24.4\%\\
120 & 757.72 & 2623.9 & 8364.7 & 17.283 & 59.39 & 133.59 & 28,919 & 24.5\%\\
\bottomrule
\end{tabular}

%% file: tables/fh_qubit_table.tex
\begin{tabular}{rrrrrrrr}
\toprule
& & \multicolumn{2}{c}{Star SOSSA} & \multicolumn{2}{c}{ASER $2{\times}2$} & \multicolumn{2}{c}{Kan--Symons~\cite{kan2024resource}}\\
\cmidrule(lr){3-4}\cmidrule(lr){5-6}\cmidrule(lr){7-8}
$L$ & $N$ & beyond $N$ & total & beyond $N$ & total & beyond $N$ & total\\
\midrule
10 & 200 & 57 & 257 & 39 & 239 & 50 & 250\\
20 & 800 & 74 & 874 & 43 & 843 & 58 & 858\\
30 & 1,800 & 85 & 1,885 & 47 & 1,847 & 58 & 1,858\\
40 & 3,200 & 91 & 3,291 & 47 & 3,247 & 66 & 3,266\\
50 & 5,000 & 100 & 5,100 & 49 & 5,049 & 66 & 5,066\\
60 & 7,200 & 102 & 7,302 & 51 & 7,251 & 66 & 7,266\\
70 & 9,800 & 107 & 9,907 & 53 & 9,853 & 74 & 9,874\\
80 & 12,800 & 108 & 12,908 & 51 & 12,851 & 74 & 12,874\\
90 & 16,200 & 117 & 16,317 & 55 & 16,255 & 74 & 16,274\\
100 & 20,000 & 117 & 20,117 & 53 & 20,053 & 74 & 20,074\\
110 & 24,200 & 119 & 24,319 & 57 & 24,257 & 74 & 24,274\\
120 & 28,800 & 119 & 28,919 & 55 & 28,855 & 74 & 28,874\\
\bottomrule
\end{tabular}

%% file: tables/liu_comparison.tex
\begin{tabular}{lrrrr}
\toprule
$L$ & 30 & 60 & 90 & 120\\
\midrule
Star SOSSA, queries & 203 & 203 & 203 & 203\\
Star SOSSA, $T$ [$10^6$] & 2.50 & 9.14 & 20.17 & 35.53\\
Liu et al., $T$ [$10^6$] & 8.06 & 22.70 & 45.10 & 75.20\\
Ratio & 3.22 & 2.48 & 2.24 & 2.12\\
\bottomrule
\end{tabular}

%% file: appendices/app_hubbardgse_bounds.tex
\section{Upper and lower bounds for doped Fermi--Hubbard ground state energy}\label[appsec]{app:upperboundfh}

\subsection{Half-Filling}\label{app:halffillbound}

In the main text for the Hubbard model at $U=8$ and $n=1$, we use the thermodynamic limit extrapolated energy of AFQMC from \cite{leblanc2015solutions} of $-0.5247(2)$ per site, which is calculated using twist-averaged boundary conditions (TABC). Twist-averaged and periodic boundary conditions (PBC) give the same bulk energy density, although their finite-lattice energies can differ.
To determine the effect of the thermodynamic limit quantity and a finite lattice, we look at the benchmark of \cite{Qin2016}.
There, we see that using AFQMC the authors find a PBC $10 \times 10$ and $16 \times 16$ energy per site of $-0.5254(3)$ and $-0.52434(12)$ respectively, which differs very little from their updated TABC extrapolation $-0.5243(2)$. 

The two finite-lattice central estimates lie on opposite sides of $e_{\rm up}=-0.5245$, which we use as an assumed upper endpoint for the lattices in our resource estimates. To gauge the sensitivity to this choice, we raise $e_{\rm up}$ to $-0.5241$, the upper end of the bulk interval quoted in \cite{Qin2016}, which increases the star normalization $\lambda_{\rm eff}/V$ from $1.2755$ to $1.2763$, or about $0.06\%$. This corresponds to an extra star walk and an increase in the active volume by about 0.25\% at our $0.0051V$ precision target, which while quantitatively changes some estimates does not change any conclusions of the paper. 

\subsection{Doped -- Variational upper bounds}

For the $16 \times 16$ Hubbard model at $U=8$ and $n=7/8$, we collects some recent variational results from the literature in \cref{tab:1616variational}. We can see that for the pure Hubbard model ($t^\prime = 0$), variational methods have obtained about an additional 1\% lower in energy, with extrapolations lowering the energy $O(10^{-3})t$ per site. 

To mirror the setup of the main text of having a thermodynamic limit value, we have to instead use extrapolated values found in the next section. 

\begin{table*}[ht]
\centering
\small
\sisetup{group-digits=false}
\begin{tabular}{@{}l S[table-format=-1.6(2)] @{\qquad} l S[table-format=-1.5(2)]@{}}
\toprule
\multicolumn{4}{@{}l}{\textbf{Non-extrapolated}} \\
\multicolumn{2}{c}{$t'/t=0$} & \multicolumn{2}{c}{$t'/t=-0.2$} \\
\cmidrule(r){1-2}\cmidrule(l){3-4}
NN-GPEPS \cite{Chi2026}                   & -0.760115(11) & MR-nVAFQMC \cite{Shang2026}               & -0.7466(38) \\
MR-nVAFQMC \cite{Shang2026}               & -0.7589(19)   & Pfaffian Backflow+sym \cite{Chen2026}     & -0.74533(1) \\
BCS Backflow+sym \cite{Chen2026}          & -0.75878(2)   & SBP \cite{Rende2026}                      & -0.74411(1) \\
VAFQMC \cite{sorella2023systematically}   & -0.75865(3)   &   &  \\
fPEPS ($D=16$) \cite{Chen2026}            & -0.7545(15)   & & \\
\midrule
\multicolumn{4}{@{}l}{\textbf{Extrapolated}\quad $t'/t=0$} \\
NN-GPEPS (zero variance) \cite{Chi2026} & -0.7622(7)  & & \\
fPEPS ($D\to\infty$) \cite{Chen2026}   & -0.7602(14) & & \\
\bottomrule
\end{tabular}
\caption{Ground-state energies per site (in units of $t$) for the periodic
$16\times16$ Hubbard model at $U/t=8$ and $n=7/8$, ordered by central value.
The suffix +sym denotes symmetry projection. Parentheses give uncertainties
in the last digits.}
\label{tab:1616variational}
\end{table*}

\subsubsection{Cylinder and thermodynamic limit extrapolations}

Only some classical methods have carefully extrapolated the ground state energy to the thermodynamic limit (here for the pure Hubbard model only), shown in  \cref{tab:hubbard-tdl} a selection from the literature.

\begin{table*}[ht]
\centering
\begin{tabular}{
  l
  c 
  S[table-format=-1.5(2)]
  S[table-format=-1.5(2)]
  S[table-format=-1.5(2)]
}
\toprule
Methods
& {Year}
& \multicolumn{1}{c}{$4\times\infty$}
& \multicolumn{1}{c}{$6\times\infty$}
& \multicolumn{1}{c}{$\infty\times\infty$} \\
\midrule
AFQMC \cite{Zheng2017}
& 2017 & -0.7680(1) & -0.7653(3) & -0.766(1) \\

DMRG \cite{Zheng2017,leblanc2015solutions}
& 2015/2017 & -0.76598(3) & -0.7627(5) & -0.759(4) \\

DMET \cite{Zheng2016,Zheng2017}
& 2016/2017 & {} & {} & -0.77063(1) \\

iPEPS \cite{Zheng2017}
& 2017 & {} & {} & -0.7673(20) \\

VMC+backflow \cite{Tocchio2019}
& 2019 & {} & -0.7483(1) & -0.74884(1) \\

VAFQMC \cite{sorella2023systematically}
& 2023 & -0.76276(5) & -0.75867(3) & -0.75842(5) \\

VAFQMC, $T_{\rm eff}\to 0$ \cite{sorella2023systematically}
& 2023 & -0.7654(1) & -0.7618(1) & -0.7605(1) \\
\bottomrule
\end{tabular}
\caption{Comparison of extrapolated ground-state energies per site for the square-lattice Hubbard model at $U/t=8$ and $n=7/8$.
The $4\times\infty$ and $6\times\infty$ columns denote infinite-length cylinder estimates. The $\infty\times\infty$ column denotes direct or extrapolated 2D thermodynamic limit estimates. DMRG results are extrapolated out to at most width 6, DMET results are from an $8\times 2$ SF cell, and iPEPS includes bond-dimension extrapolation.}
\label{tab:hubbard-tdl}
\end{table*}

From this we can see that if we take AFQMC's energy as a reasonable guess, we may want to set the potential window to $E_0\in [-0.772,-0.758]$ to properly encompass the range, an order of $O(0.01t)$. However, we do not see these results to strongly impact the resource estimates unless the kernel changes to one with a much tighter spectral range around $E_0$.  

\subsection{Lower bounds}

\Cref{tab:hubbard_lower_bounds} compares lower bounds on the ground-state energy per site at half filling ($n=1$) and hole dope case ($n=7/8$). At half filling, our nonuniform $3\times3$ SOS kernel gives a competitive $-0.678731t$ per site. The $K=7$ bootstrap of~\cite{Han2020} gives the tightest lower bound in the table, $-0.565t$ per site; they also extrapolate to $K\to\infty$, estimating $-0.54(2)t$ per site, with uncontrolled extrapolation error.  

At $n=7/8$, reusing the half-filled nonuniform $3\times3$ kernel gives a lower bound of $-1.178731t$ per site. Reoptimizing the kernel at this filling raises the bound to $-0.966536t$ per site, about $0.0057t$ above the four-plaquette Anderson bound. Han's $K=7$ bootstrap bound of $-0.867t$ per site is tighter by a further $0.100t$ per site~\cite{Han2020}.

We note that the optimized nonuniform kernel for the hole doped case is optimized for maximizing the lower bound, rather than being optimal for the circuit. Compared to the query optimal non-uniform kernel, this is about 0.82\% higher in normalization.

\begin{table*}[htbp]
\centering\small
\begin{tabular}{@{}l S[table-format=-1.6] S[table-format=-1.6]@{}}
\toprule
Method & {Half filling ($n=1$)} & {Hole doping ($n=7/8$)} \\
\midrule
Free-fermion floor, $16\times16$ periodic         & -1.610884 & -1.609695 \\
Free-fermion floor, thermodynamic limit           & -1.621139 & -1.607770 \\
\addlinespace
Anderson, uniform $3\times3$ \cite{Valent1991} (canonical)          & -0.796690 & -1.031007 \\
Anderson, four plaquettes $3\times 3$ \cite{Valent1991} (grand canonical)       & -0.725695 & -0.972189 \\
Bootstrap, $K=7$ \cite{Han2020}                   & -0.565    & -0.867    \\
\midrule
\multicolumn{3}{@{}l}{\textbf{Sum of squares (this work)}} \\
Five-site star                                    & -0.828427 & -1.328427 \\
Uniform $2\times2$                                & -1.051374 & -1.551374 \\
Uniform $3\times3$                                & -0.796690 & -1.296690 \\
Nonuniform $3\times3$, half-filled kernel         & -0.678731 & -1.178731 \\
Nonuniform $3\times3$, optimized at $n=7/8$       & {---}     & -0.966536 \\
\bottomrule
\end{tabular}
\caption{Lower bounds on the ground-state energy per site, in units of $t$, for the pure square-lattice Hubbard model at $U/t=8$ and $t'=0$. Entries are rounded and refer to the thermodynamic limit unless a finite lattice is specified.}
\label{tab:hubbard_lower_bounds}
\end{table*}

%% file: appendices/app_sos.tex
\section{Sum-of-squares factors for the Hubbard model}\label[appsec]{app:sos}

This appendix collects the numerics behind \cref{tab:hubbard-lambda} and \cref{sec:outlook}: exact spectral factors on square patches, with uniform and non-uniform couplings. All of them use $t=1$, $U=8$ and half filling. Each kernel's translates add up to $H$ up to a constant and a multiple of $\widehat N_f-VI$, which vanishes at half filling. Every SOS bound $E_{\rm SOS}$ below includes the constant, so it is a lower bound on the energy of $H$ in that sector, in the same convention as the star of \cref{sec:hubbard-star}. The energy window extends to $e_{\rm up}=-0.5245$ per site as in the main text. With $E_{\rm gap}/V=e_{\rm up}-E_{\rm SOS}/V$ and $s/V$ the normalization of the SOS encoding per site, we recall that \cref{eq:lambda-eff} gives
\begin{equation}\label{eq:sos-lambda-site}
 \frac{\lamef}{V}=\sqrt{\frac{E_{\rm gap}}{V}\Bigl(\frac sV-\frac{E_{\rm gap}}{V}\Bigr)}.
\end{equation}
For the lowest eigenstate $\psi_0$ of $H$, the gap between its energy and the bound is the residual of the rows,
\begin{equation}\label{eq:sos-residual}
 E_0-E_{\rm SOS}=\norm{\mathcal A\psi_0}^2=\sum_{a,\bm R,\alpha}w_a(\bm R)\,\norm{O_{a\alpha}T_{\bm R}^\dagger\psi_0}^2,
\end{equation}
so good rows nearly annihilate the low-energy states, while the way the rows are encoded determines $s$. This describes a main trade-off of a more expressive SOS ansatz \cite{Hastings2026SOS} and its encoding cost.

\subsection{Exact spectral factors on square patches}\label[appsec]{app:sos-spectral}

On an open $k\times k$ patch $\cP$, consider kernels with bond-dependent hopping and site-dependent repulsion,
\begin{equation}\label{eq:sos-patch-kernel}
 K_c=-\sum_{\langle i,j\rangle\subset \cP,\sigma}t_{ij}\bigl(c_{i\sigma}^\dagger c_{j\sigma}+{\rm h.c.}\bigr)+\sum_{i\in \cP}U_i\Bigl[n_{i\uparrow}n_{i\downarrow}-\frac{n_{i\uparrow}+n_{i\downarrow}-1}2\Bigr].
\end{equation}
Every site of the lattice occupies each of the $k^2$ positions of the patch once among the translates, and every bond each of its bond positions once, so the translates reproduce the Hubbard couplings when the repulsions of all positions add up to $U$ and the hoppings of the positions of each bond orientation add up to $t$. The uniform kernels use $U_i=U/k^2$ and $t_{ij}=t/[k(k-1)]$. On the $3\times3$ patch, symmetry under the square group leaves five classes: the repulsion $U_C$ of the center, $U_E$ of the four edge centers and $U_K$ of the four corners, the hopping $t_I$ of the four bonds at the center and $t_O$ of the eight others. The translation conditions are $U_C+4U_E+4U_K=8$ and $2t_I+4t_O=1$, and then
\begin{equation}
 \sum_{\bm R}T_{\bm R}K_cT_{\bm R}^\dagger=H-4\bigl(\widehat N_f-VI\bigr).
\end{equation}

\paragraph{Spectral factor.}
With $\lambda_{\min}$ and $\lambda_{\max}$ the lowest and highest eigenvalues of $K_c$, the single row $O=\sqrt{K_c-\lambda_{\min} I}$ gives $E_{\rm SOS}=V\lambda_{\min}$, and a joint encoding of the root with normalization $\sqrt{\lambda_{\max}-\lambda_{\min}}$ gives $s=V(\lambda_{\max}-\lambda_{\min})$. The root is a dense operator on the $2k^2$ modes of the patch.

\paragraph{Extremal eigenvalues.}
The kernel conserves $N_\uparrow$ and $N_\downarrow$. On the $3\times3$ patch, its $2^{18}$-dimensional space splits into 100 sectors $(N_\uparrow,N_\downarrow)\in\{0,\ldots,9\}^2$ of dimension $\binom9{N_\uparrow}\binom9{N_\downarrow}$, the largest $126^2=15{,}876$. In every sector we computed the lowest and the highest eigenvalue, by dense diagonalization up to dimension 220 and by the Lanczos method otherwise, with a residual tolerance of $10^{-10}$. For the kernel in here, the largest residual was $9.8\times10^{-11}$.

\paragraph{Coupling values.}
\Cref{tab:sos-nonuniform} lists the coefficients and \cref{tab:sos-spectral} the resulting normalizations.

\begin{table}[ht]
\centering\small
\begin{tabular}{lrr}
\toprule
Coefficient class & Multiplicity & Value\\
\midrule
Repulsion, center $U_C$ & 1 & $4.3669885885$\\
Repulsion, edge centers $U_E$ & 4 & $0.8506050175$\\
Repulsion, corners $U_K$ & 4 & $0.0576478354$\\
Hopping, bonds at the center $t_I$ & 4 & $0.3504253252$\\
Hopping, other bonds $t_O$ & 8 & $0.0747873374$\\
\bottomrule
\end{tabular}
\caption{Non-uniform $3\times3$ kernel. The values satisfy $U_C+4U_E+4U_K=8$ and $2t_I+4t_O=1$; uniform couplings would be $U_i=8/9$ and $t_{ij}=1/6$.}
\label{tab:sos-nonuniform}
\end{table}

\begin{table}[ht]
\centering\small
\begin{tabular}{lrrrrl}
\toprule
Kernel & $E_{\rm SOS}/V$ & $s/V$ & $E_{\rm gap}/V$ & $\lamef/V$ & Local circuit\\
\midrule
Five-site star (\cref{sec:hubbard-star}) & $-0.828427$ & $5.656854$ & $0.303927$ & $1.275500$ & 58 $T$ gates\\
Uniform $2\times2$ & $-1.051374$ & $6.102748$ & $0.526874$ & $1.713997$ & dense, 8 modes\\
Uniform $3\times3$ & $-0.796690$ & $5.593380$ & $0.272190$ & $1.203484$ & dense, 18 modes\\
Non-uniform $3\times3$ & $-0.678731$ & $5.357462$ & $0.154231$ & $0.895823$ & dense, 18 modes\\
\bottomrule
\end{tabular}
\caption{Spectral SOS factors from numerically computed spectral endpoints at $t=1$, $U=8$ and $e_{\rm up}=-0.5245$. For the star, $E_{\rm SOS}/V=2-2\sqrt2$ and $s/V=4\sqrt2$ are exact. Compare the $E_{\rm SOS}$ to $e_{\rm up}$ from AFQMC $-0.5245$, and consider the trade-off between lower $\lamef$ and the local circuit costs. A reasonable circuit cost may be achievable for the uniform and non-uniform kernels with QET \cite{Liu2026PatchRouting}, however, based on the results already available there for the uniform $2\times 2$ kernel, we expect the star to remain the cheaper choice, since the QET encoding of the uniform $2\times2$ kernel alone needs more than 4000 $T$ gates (see \cref{tab:liu} and \cref{app:completeresults}).}
\label{tab:sos-spectral}
\end{table}

%% file: appendices/app_initialstatesymmetry.tex
\section{Translational symmetry of the initial state}\label[appsec]{app:initialstatesymmetry}

For a single-texture Hamiltonian on an $L\times L$ lattice, assume the initial state lives in a particular symmetry sector like $T_x = T_y = +1$ where $T_x,T_y$ are translations of the whole lattice by one unit. One can show $\Pi_{+1}H\Pi_{+1} = L^2 \Pi_{+1} K\Pi_{+1}$ where $K$ is the kernel and $\Pi_{+1}=\Pi_{T_x=+1, T_y = +1}$ is the projection into that eigenspace. Thus, block encoding $\Pi_{+1} K\Pi_{+1}$ would give the same time-evolution in that subspace, with an $L^2$ rescaling of the time-evolution and thus $L^2$ scaling of the query count.

It is possible to `effectively' block-encode $\Pi_{+1} K\Pi_{+1}$ in qubitization/(G)QSP by a simple tweak: We assume a Hermitian block encoding of $K$, and we augment the reflection $(1-2\ket{0}\bra{0}_{\rm PREP})$ of the walk operator acting on the PREP ancillas to $(1-2\ket{0}\bra{0}_{\rm PREP}\otimes \Pi_{+1})$. By simple linear algebra, it can be shown that this implements the (G)QSP polynomial but for $\Pi_{+1}K\Pi_{+1}$. As to how to implement $(1-2\ket{0}\bra{0}_{\rm PREP}\otimes \Pi_{+1})$, we note that $\Pi_{+1}$ can be viewed as a QPE conjugating the reflection on $\ket{0}_{\rm PREP} \otimes \ket{+1}_{T_x,T_y}$, where $\ket{\cdot}_{T_x,T_y}$ is the QPE phase register.  

Note that is already what the router looks like in implementation. Indeed, for the sake of illustration, consider the example of a $J_1-J_2$ periodic $L\times L$ model with dyadic $L=2^{\lceil \log_2 L\rceil}$. In this case, going back to the original formulation of the router with whole lattice translations (before restricting them to the causal cone of the reference box), we are implementing powers of two of translations of one unit along $x$ or $y$, controlled on a qubit of the address register, which is a uniform superposition (because $L$ is dyadic). This is almost a QPE, if one were to include a QFT after the transformations. The advantage gained in the previous case however, is that the qubits used to do QPE for $T_x$ can be seen to be cleaned and thus can be reused for $T_y$. Thus, the address register in the original router block encoding of size $\sum_i \lceil \log_2 L_i\rceil $ is replaced by one with size $\max_i \lceil \log_2 L_i\rceil$ once we know the initial state symmetry. This is a logarithmic saving of qubits, but one needs to also consider the QFT costs. For these reasons, the potential gains do not look attractive enough to do a QRE for this proposal.

%% file: appendices/app_maser/app_maser.tex
\section{MASER: Multi-tree ASER}\label[appsec]{app:maser}
MASER keeps the structure of ASER: axes are gathered one at a time, a JW switch follows each axis, and all exchange signs are applied as one gauge at the gathered interface. It changes one main thing and some other smaller gauging aspects that follow later from that change: Each stage is a set of selection trees, one per group of coordinates, instead of a cyclic shift restricted to the active region, so an axis uses $L_i-\chi_i$ packet exchanges, where $\chi_i$ is the number of groups on axis $i$, and the stage CSWAP counts telescope (\cref{eq:telescoping}) to give $N+o(\log N)$ for one pass.

\subsection{Summary}
Following \cite{SummerJamet2026}, we provide an explicit construction of a multi-tree version of axis-sequential expansion routing (MASER) for operators supported in a fixed box of a periodic lattice. The purpose is to reduce the subleading non-Clifford cost of physical placement while retaining subextensive Jordan--Wigner (JW) work, a missing part of the construction in \cite{SummerJamet2026}. An optimal grouping on each coordinate axis works at every lattice length with no divisibility requirement. Synchronized trees move whole packets of cells, and their CSWAP counts telescopes to the number of data qubits minus the size of the final, bounded root register. Similar to ASER, fermionic permutation signs are pulled through the later axis stages and implemented as gauges around the local operator. A single parity-copy module supplies their spectator parities after gathering, including at periodic seams. For fixed support and supplied global fermion parity, a gather-and-scatter costs $2N+O(\log N)$ Toffoli-equivalent non-Clifford gates. Proper JW encoding schedule and JW switches act only after the corresponding region has been gathered, yielding $O(N/L_{\max})$ additional JW data-handling Clifford gates.

\input{appendices/app_maser/sections/problem.tex}
\input{appendices/app_maser/sections/groups.tex}
\input{appendices/app_maser/sections/router.tex}

\input{appendices/app_maser/sections/fermions.tex}
\input{appendices/app_maser/sections/switches.tex}
\input{appendices/app_maser/sections/resources.tex}

%% file: appendices/app_maser/sections/problem.tex
\subsection{Problem and main result}\label{sec:problem}
The axis-sequential router and reference-support-adapted JW schedule in
the main text separate physical
placement from a local operator implementation. Their leading routing
cost is linear in the data-register size. Here we refine the placement
network so that its remaining non-Clifford cost is logarithmic, while
keeping the extra fermionic Clifford work subextensive. Let us review some of the notations:
\begin{equation}\label{eq:model}
 \mathcal L=\prod_{i=1}^{d}\mathbb Z_{L_i},\qquad
 B=\prod_{i=1}^{d}\{0,\ldots,\rho_i-1\},\qquad
 N=W\prod_{i=1}^{d}L_i .
\end{equation}
A cell contains $W$ data qubits, a fixed subset of size $W_{\rm f}$ of which may encode
fermionic occupations. We will assume for convenience that this is the whole set; otherwise, one would have to adjust the circuits and counts below to only apply on the fermionic occupations wherever applicable. The dimension $d$, cell size $W$ and box widths
$\rho_i$ are fixed as $N$ grows, and $L_i\geq\rho_i$.
The reference kernels $K_a$ are supported in $B$; the label $a$ chooses
a local operator. With $T_{\Rvec}$ denoting physical translation by the
vector $\Rvec\in\mathcal L$, the intended Hamiltonian is
\begin{equation}\label{eq:hamiltonian}
 H=\sum_{a,\Rvec} w_a(\Rvec)\,
 T_{\Rvec}K_aT_{\Rvec}^{\dagger}.
\end{equation}
Coefficient preparation supplies the amplitudes determined by
$w_a(\Rvec)$. In this improvement, we derive and count the resources of the new router and its address and sign corrections.

For fermions, the kernels are assumed to be even: they commute with total fermion parity. Recall $P_\Sigma=\prod_{p\in\Sigma}Z_p$ for the parity of the fermionic modes in a region $\Sigma$, and $P_\Sigma=(-1)^{p_\Sigma}$ on a parity eigenspace. The bit $p_{\mathcal L}$ of the full register is assumed to be supplied. A fixed particle-number sector provides it directly. A coherent input spanning both parity sectors can instead supply a persistent copied parity bit, initialized once using $O(N)$ CNOTs. The per-route bounds below use that supplied interface.

The external JW order, the order in which the Hamiltonian is encoded on the full register, is chosen once as a lexicographic order of the coordinate axes, with the longest axis outermost; its cyclic cuts will  be specified in \cref{sec:roots}. Inside a cell, mode order is fixed.
An encoding switch changes that ordering on a specified set of occupation
wires through its inversion-CZ phase, as derived in the main text. The main result is:

\begin{theorem}[MASER resource bound]\label{thm:main}
For the setting above, define
\begin{equation}\label{eq:chi-main}
 h_i=\lfloor L_i/\rho_i\rfloor,\qquad
 \chi_i=\left\lceil L_i/h_i\right\rceil,\qquad
 S_0=W\prod_i\chi_i .
\end{equation}
Here $\chi_i$ counts the coordinate groups on axis $i$, and $|\Sigma_0|$
counts the data qubits in the final root register $\Sigma_0$, the cell whose coordinates are all roots.
There is a coherent implementation of each translated even local operator
using an axis-sequential physical router $\Router_{\Rvec}$, fixed JW
switches, and parity-controlled gauges at the gathered local interface.
The routing, a tree network, uses exactly $N-S_0$ ordinary CSWAPs per route, gather or scatter. A bounded final adapter restores the relative site and
mode labels. Write $L_{\max}=\max_i L_i$, and let $w_{\rm work}$ count
the peak temporary qubits for routing, address arithmetic and sign
corrections; the data, input-address and local-encoder registers are
counted separately. Including all address arithmetic and fermionic phase
corrections, a query, with one gather and one scatter, has
\begin{align}
 C_{\rm nonCliff}&=2N+O(\log N), \label{eq:main-nc}\\
 C_{\rm JW,data}&=O(N/L_{\max}),&
 w_{\rm work}&=O(\log N), \label{eq:main-cliff}
\end{align}
The first gate count uses the convention that
one Toffoli or CCZ has unit cost; an ordinary CSWAP has a one-Toffoli
implementation. The second counts additional JW CNOT/CZ gates on data
and parity records. Address logic also uses $O(\log N)$ Clifford gates.
\end{theorem}

Relative to \cite{SummerJamet2026}, it is the highly efficient implementation of the theorem above with the compilation improvements that distinguish us with prior work. In particular, the total additional Clifford work from JW switches is
$O(N/L_{\max}+\log N)=o(N)$.
For $d\geq2$, it is at most $O(N^{1-1/d})$.
Clifford gates inside the ordinary CSWAPs retain their extensive count, though mitigated through merging tricks discussed in the main text.

The construction uses a selection-tree primitive similar
to that of \cite{SummerJamet2026}, but
coordinated across whole coordinate packets. The proof proceeds in four steps:
\cref{sec:groups} constructs optimal coordinate groups;
\cref{sec:router} proves the routing and address bounds;
\cref{sec:fermionslocinterface} reduces the exchange signs to packet parities
and pulls them to the local interface; and \cref{sec:switches}
gives the JW switches and the complete circuit identity.
\cref{sec:resources} collects the costs and gives the star example.

At circuit level, a gather axis block is slightly different from ASER and it has a new computation/uncomputation, having to do with address bit manipulations:
$\mathsf A_i\to F_i^\dagger\to\mathsf E_i\to \cJ_{i-1}^\dagger$:
$\mathsf A_i$ computes binary tree addresses, $F_i^\dagger$ applies physical
CSWAPs, $\mathsf E_i$ erases those address records, and $\cJ_{i-1}^\dagger = \cJ_{i-1}$ switches
the JW encoding on the retained region. Similar to ASER, after all axes, a parity-copy
operation $\mathcal C_{\rm par}$ supplies the controls for a gauge,
the local selected operation, and the same gauge again. Its records
are then erased and the route reversed. \cref{fig:complete-circuit}
shows this organization, including the bounded local adapter.

%% file: appendices/app_maser/sections/groups.tex
\subsection{Optimal coordinate groups without divisibility}\label{sec:groups}
On an axis of length $L$, a \emph{coordinate grouping of width $\rho$}
assigns a label $c(x)$ to each $x\in\mathbb Z_L$ such that every cyclic
interval of $\rho$ consecutive positions has distinct labels. We call the sets of positions with equal labels \emph{groups}, and the set of labels the \emph{palette}. Group $c$ consists of the positions with label $c$.
One tree will select at most one packet from each group.

\begin{proposition}[Minimum number of coordinate groups]\label{prop:colors}
For $1\leq\rho\leq L$, the minimum number of groups is
\begin{equation}\label{eq:optimal-colors}
 \chi(L,\rho)=\left\lceil
 \frac{L}{\lfloor L/\rho\rfloor}\right\rceil\leq 2\rho-1.
\end{equation}
A construction attaining this minimum has constant-complexity
coordinate and leaf-index formulas for fixed $\rho$.
\end{proposition}
This is the chromatic number of the $(\rho-1)$-th power of the cycle $C_L$, which equals $\rho+\lceil v/k\rceil$ for $L=k\rho+v$, $0\le v<\rho$ \cite{Prowse2003Choosability}; we include the proof because its construction is used below.
\begin{proof}
Positions of one group must be separated, around the cycle,
by at least $\rho$ positions. Each group therefore has at most $h=\lfloor L/\rho\rfloor$ positions, giving the lower bound $\lceil L/h\rceil$. Write
\begin{equation}\label{eq:block-parameters}
 n_{\rm blk}=\lfloor L/h\rfloor,\qquad b=L-n_{\rm blk}h,\qquad 0\leq b<h.
\end{equation}
Partition the cycle, in order, into $h-b$ blocks of length $n_{\rm blk}$ followed
by $b$ blocks of length $n_{\rm blk}+1$. Put position $c$ of every block into group $c$. The common groups $0,\ldots,n_{\rm blk}-1$ have one position in every block.
The extra group $n_{\rm blk}$, when present, has positions only in the long blocks.
The cyclic gap between consecutive occurrences of any group is at
least $n_{\rm blk}\geq\rho$, so every required interval has distinct labels.
The number of groups is $n_{\rm blk}+[b>0]=\lceil L/h\rceil$.
Finally, $L<(h+1)\rho$ implies $\lceil L/h\rceil\leq2\rho-1$.
\end{proof}

For $\rho=3$ the construction uses three groups when $3\mid L$ and four
groups for every other $L\geq6$. \cref{fig:coloring} gives a
nondivisible example and its periodic seam. For the full reference box,
the tuple of coordinate labels
\begin{equation}\label{eq:product-color}
 c(\bm x)=\bigl(c_1(x_1),\ldots,c_d(x_d)\bigr)
\end{equation}
distinguishes all cells in every translated $B$. Its palette has
$\prod_i\chi_i$ labels. \cref{prop:colors} optimizes each
coordinate grouping. 

\begin{remark}\label{remark:smallercoloringpaletteforstar}
A sparse support, such as a star, may admit a
smaller global palette. It can retain subextensive JW work if its trees
can also be coordinated into bounded-width axis stages with the parity
reduction proved below; but recall that regular geometric stages also provide predictable wire groups for hardware placement and scheduling across systems of interest (\cref{sec:outlook}). Quantifying that practical advantage is a direction for future implementation studies.
\end{remark}

\input{appendices/app_maser/figures/coloring.tex}

\subsubsection{Coordinate formulas and fixed roots}\label{sec:roots}
Let $x_{\rm lb}=n_{\rm blk}(h-b)$ be the first position in a long block. The group and
block index of position $x$ are
\begin{equation}\label{eq:color-rank}
 \begin{aligned}
 c(x)&=
 \begin{cases}
 x\bmod n_{\rm blk},&x<x_{\rm lb},\\
 (x-x_{\rm lb})\bmod(n_{\rm blk}+1),&x\geq x_{\rm lb},
 \end{cases}\\
 j(x)&=
 \begin{cases}
 \lfloor x/n_{\rm blk}\rfloor,&x<x_{\rm lb},\\
 h-b+\lfloor(x-x_{\rm lb})/(n_{\rm blk}+1)\rfloor,&x\geq x_{\rm lb}.
 \end{cases}
 \end{aligned}
\end{equation}
Each common group has $h$ leaves, indexed by $j=0,\ldots,h-1$.
The extra group has $b$ leaves, indexed initially by $j-(h-b)$.
The coordinate in group $c$ and block $j$ is
\begin{equation}\label{eq:inverse-color}
 x(c,j)=
 \begin{cases}
 n_{\rm blk}j+c,&j<h-b,\\
 x_{\rm lb}+(n_{\rm blk}+1)(j-h+b)+c,&j\geq h-b.
 \end{cases}
\end{equation}
The extra group occurs only in the second case. Choose the root of common group $c$ at coordinate $c$, but if the extra
group exists, choose its \textit{last} position, at coordinate $L-1$, as its
root and cyclically relabel that group's leaves so this occurrence has
leaf index zero. Thus the root positions are
\begin{equation}\label{eq:root-set}
 \Xi_{\rm phys}=
 \begin{cases}
 \{0,\ldots,n_{\rm blk}-1\},&b=0,\\
 \{L-1,0,\ldots,n_{\rm blk}-1\},&b>0.
 \end{cases}
\end{equation}
They are consecutive around the cycle. The JW order of the axis is its cyclic order cut at one position, the \emph{JW cut}; set it at $0$ in the first case and at $L-1$ in the second. This achieves a key property in our enumeration: In the resulting linear
packet order, all roots come first. Write the cut as $x^{\rm cut}=0$ when
$b=0$ and $x^{\rm cut}=L-1$ otherwise. The coordinates used in the
fermionic sign formula are $\widehat x=(x-x^{\rm cut})\bmod L$ and
$\widehat R=(R-x^{\rm cut})\bmod L$; the tree addresses still use
\cref{eq:color-rank} in the original coordinates.
Note the extra group has bounded size even on a large lattice. Indeed,
writing $L=h\rho+v$ with $0\leq v<\rho$ gives
$b=v-h\lfloor v/h\rfloor<\rho$. 

%% file: appendices/app_maser/figures/coloring.tex
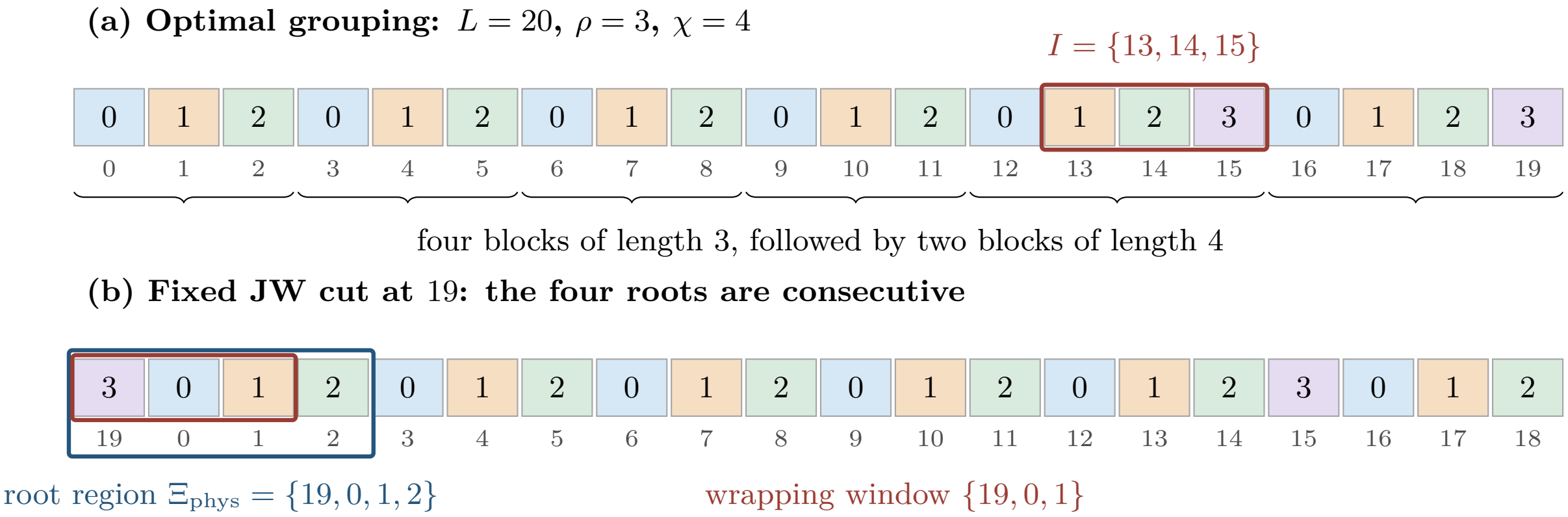
\begin{figure}[ht]
\centering
\begin{tikzpicture}[x=.76cm,y=1cm,font=\small]
\node[paneltitle] at (0,1.25) {(a) Optimal grouping: $L=20$, $\rho=3$, $\chi=4$};
\foreach \x in {0,...,19}{
 \pgfmathtruncatemacro{\c}{\x<12 ? mod(\x,3) : mod(\x-12,4)}
 \fill[g\c] (\x,0) rectangle ++(.94,.58);
 \draw[black!35] (\x,0) rectangle ++(.94,.58);
 \node at (\x+.47,.29) {$\c$};
 \node[font=\scriptsize,black!70] at (\x+.47,-.23) {\x};
}
\foreach \l/\r in {0/2.94,3/5.94,6/8.94,9/11.94,12/15.94,16/19.94}{
 \draw[decorate,decoration={brace,mirror,amplitude=3pt}]
 (\l,-.47)--(\r,-.47);
}
\node[anchor=north,align=center] at (10,-.72)
 {four blocks of length $3$, followed by two blocks of length $4$};
\draw[inkred,very thick,rounded corners=1pt] (12.96,-.04) rectangle (15.98,.62);
\node[inkred,anchor=south] at (14.47,.72) {$I=\{13,14,15\}$};

\node[paneltitle] at (0,-1.5) {(b) Fixed JW cut at $19$: the four roots are consecutive};
\foreach \j in {0,...,19}{
 \pgfmathtruncatemacro{\x}{mod(\j+19,20)}
 \pgfmathtruncatemacro{\c}{\x<12 ? mod(\x,3) : mod(\x-12,4)}
 \fill[g\c] (\j,-2.75) rectangle ++(.94,.58);
 \draw[black!35] (\j,-2.75) rectangle ++(.94,.58);
 \node at (\j+.47,-2.46) {$\c$};
 \node[font=\scriptsize,black!70] at (\j+.47,-2.98) {\x};
}
\draw[inkblue,very thick,rounded corners=1pt] (-.07,-3.16) rectangle (4.01,-2.08);
\node[inkblue,anchor=north] at (1.97,-3.28) {root region $\Xi_{\rm phys}=\{19,0,1,2\}$};
\draw[inkred,very thick,rounded corners=1pt] (-.025,-2.79) rectangle (2.97,-2.13);
\node[inkred,anchor=north] at (11,-3.28) {wrapping window $\{19,0,1\}$};
\end{tikzpicture}
\caption{A minimum-size coordinate palette on a nondivisible axis.
Numbers inside cells are group labels; numbers below are physical coordinates.
Braces in (a) show the short and long blocks. Red outlines mark valid
three-position windows, including one that crosses the \textit{physical}
periodic seam. The fixed JW cut in (b), part of the external encoding convention, makes the chosen root positions consecutive.}
\label{fig:coloring}
\end{figure}

%% file: appendices/app_maser/sections/router.tex
\subsection{Synchronized packet trees}\label{sec:router}
\subsubsection{The gather schedule and its swap count}
Number the axes so that $L_1\le\cdots\le L_d$, and process them in the order $d,d-1,\ldots,1$, so that the longest axis is gathered first. Recall the notion of a packet: a packet at stage $i$ contains
all coordinates on axes $1,\ldots,i-1$, all roots retained from axes
$i+1,\ldots,d$, and all $W$ qubits in each cell. Exchanging two packets
means exchanging their corresponding occupation and spin wires.
The same bit controls every physical CSWAP in that
packet exchange. The computation of this bit will be discussed later.

Let $\Sigma_i$ be the fixed region in which stage $i$ operates.
It has all $L_j$ coordinates for $j\leq i$ and only $\chi_j$ root
coordinates for $j>i$. Its data-qubit count is
\begin{equation}\label{eq:regions}
 |\Sigma_i|
 =W\prod_{j\leq i}L_j\prod_{j>i}\chi_j,\qquad
 |\Sigma_d|=N,\qquad |\Sigma_0|=W\prod_j\chi_j.
\end{equation}
The packets have $|\Sigma_i|/L_i$ qubits. A group with $n$ leaves has a
selection tree with $n-1$ packet exchanges. Summing over all groups,
\begin{equation}\label{eq:stage-count}
 C_i=\frac{|\Sigma_i|}{L_i}\sum_{c=0}^{\chi_i-1}(n_{i,c}-1)
 =\frac{|\Sigma_i|}{L_i}(L_i-\chi_i)=|\Sigma_i|-|\Sigma_{i-1}|.
\end{equation}
This is a count of ordinary physical CSWAPs, including every wire in
every exchanged packet. Consequently,
\begin{equation}\label{eq:telescoping}
 C_{\rm tree}^{\rm gather}=\sum_{i=1}^{d}C_i=N-|\Sigma_0|.
\end{equation}
This equation is simply a repeat of \cite{SummerJamet2026} for the specific instantiation we have. After the final axis, the selected box lies in the $|\Sigma_0|$-qubit root
register, after which a \emph{local adapter} will perform potentially one last routing. 
This local adapter has a bounded number of input role patterns
and acts on a bounded number of wires. 
Its Toffoli cost is therefore $O(1)$ in $N$.
\cref{fig:geometry} shows the two-axis construction for a star kernel.

\input{appendices/app_maser/figures/geometry}

\input{appendices/app_maser/sections/addresses.tex}

%% file: appendices/app_maser/figures/geometry.tex
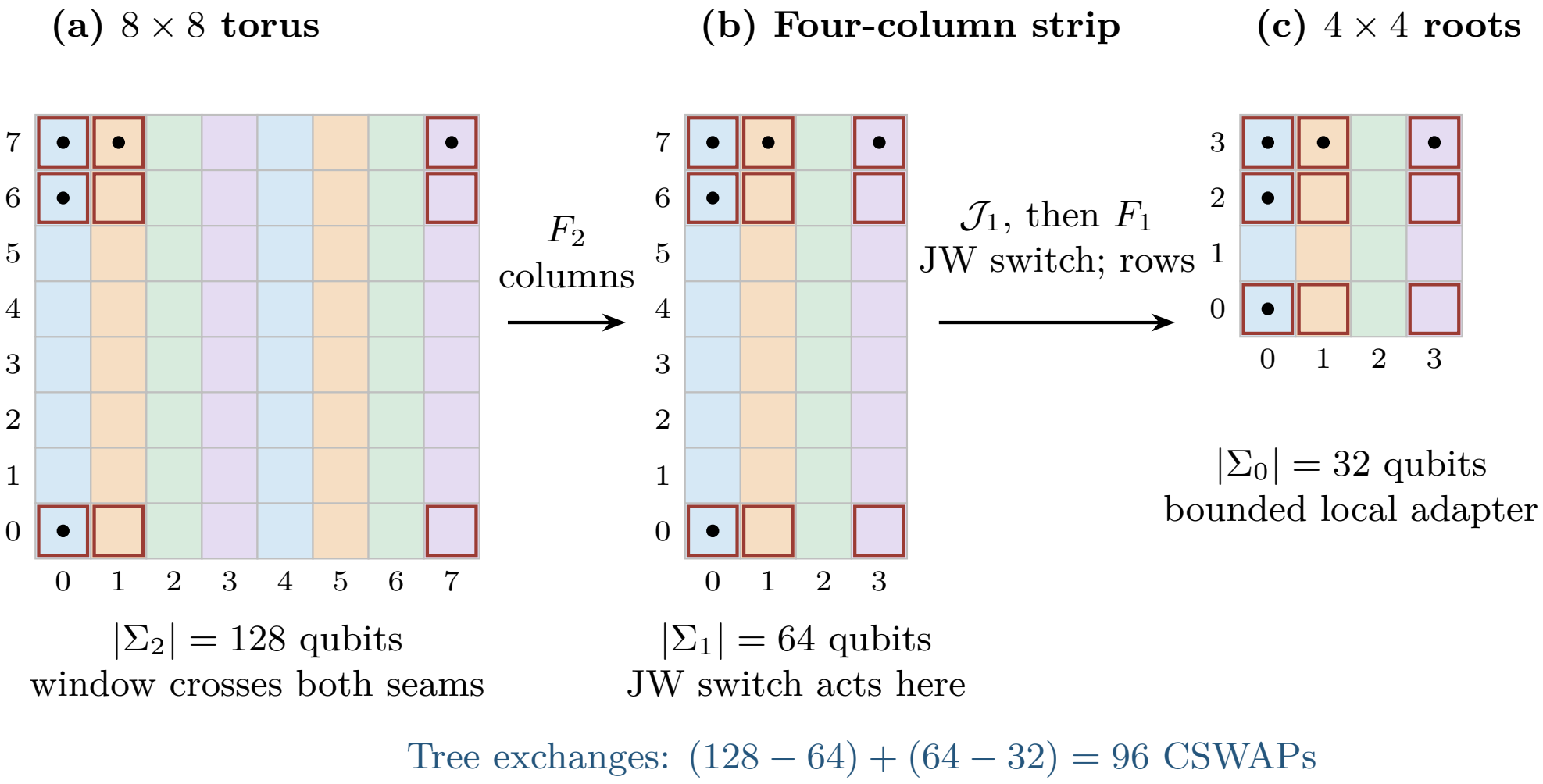
\begin{figure}[htbp]
\centering
\begin{tikzpicture}[font=\small]
\node[paneltitle] at (0,4.5) {(a) $8\times8$ torus};
\node[paneltitle] at (5.5,4.5) {(b) Four-column strip};
\node[paneltitle] at (10.2,4.5) {(c) $4\times4$ roots};
\begin{scope}[x=.47cm,y=.47cm]
 \foreach \x in {0,...,7}{
  \pgfmathtruncatemacro{\c}{mod(\x,4)}
  \foreach \y in {0,...,7}{
   \fill[g\c] (\x,\y) rectangle ++(1,1);
   \draw[black!25] (\x,\y) rectangle ++(1,1);
  }
  \node[font=\scriptsize] at (\x+.5,-.4) {\x};
 }
 \foreach \y in {0,...,7}{\node[font=\scriptsize] at (-.4,\y+.5) {\y};}
 \foreach \x in {7,0,1}{\foreach \y in {6,7,0}{
  \draw[inkred,line width=.8pt] (\x+.06,\y+.06) rectangle ++(.88,.88);
 }}
 \foreach \x/\y in {0/7,7/7,1/7,0/6,0/0}{
  \fill[black] (\x+.5,\y+.5) circle[radius=.115];
 }
\end{scope}
\begin{scope}[shift={(5.5,0)},x=.47cm,y=.47cm]
 \foreach \x in {0,...,3}{\foreach \y in {0,...,7}{
  \fill[g\x] (\x,\y) rectangle ++(1,1);
  \draw[black!25] (\x,\y) rectangle ++(1,1);
 }}
 \foreach \x in {0,...,3}{\node[font=\scriptsize] at (\x+.5,-.4) {\x};}
 \foreach \y in {0,...,7}{\node[font=\scriptsize] at (-.4,\y+.5) {\y};}
 \foreach \x in {3,0,1}{\foreach \y in {6,7,0}{
  \draw[inkred,line width=.8pt] (\x+.06,\y+.06) rectangle ++(.88,.88);
 }}
 \foreach \x/\y in {0/7,3/7,1/7,0/6,0/0}{
  \fill[black] (\x+.5,\y+.5) circle[radius=.115];
 }
\end{scope}
\begin{scope}[shift={(10.2,1.88)},x=.47cm,y=.47cm]
 \foreach \x in {0,...,3}{\foreach \y in {0,...,3}{
  \fill[g\x] (\x,\y) rectangle ++(1,1);
  \draw[black!25] (\x,\y) rectangle ++(1,1);
 }}
 \foreach \x in {0,...,3}{\node[font=\scriptsize] at (\x+.5,-.4) {\x};}
 \foreach \y in {0,...,3}{\node[font=\scriptsize] at (-.4,\y+.5) {\y};}
 \foreach \x in {3,0,1}{\foreach \y in {2,3,0}{
  \draw[inkred,line width=.8pt] (\x+.06,\y+.06) rectangle ++(.88,.88);
 }}
 \foreach \x/\y in {0/3,3/3,1/3,0/2,0/0}{
  \fill[black] (\x+.5,\y+.5) circle[radius=.115];
 }
\end{scope}
\draw[flow] (4.0,2)--(5.0,2);
\node[align=center,font=\small] at (4.5,2.6) {$F_2$\\columns};
\draw[flow] (7.65,2)--(9.65,2);
\node[align=center,font=\small] at (8.65,2.7) {$\cJ_1$, then $F_1$\\JW switch; rows};
\node[align=center] at (1.88,-.85) {$|\Sigma_2|=128$ qubits\\window crosses both seams};
\node[align=center] at (6.44,-.85) {$|\Sigma_1|=64$ qubits\\JW switch acts here};
\node[align=center] at (11.14,.6) {$|\Sigma_0|=32$ qubits\\bounded local adapter};
\node[align=center,font=\small,inkblue] at (7.0,-1.7)
 {Tree exchanges: $(128-64)+(64-32)=96$ CSWAPs};
\end{tikzpicture}
\caption{Two-axis gathering for a star with center $(0,7)$ on an
$8\times8$ torus. Dots mark its five sites; red cell outlines show its
padded $3\times3$ box. Fill colors mark the column groups. The first
stage moves whole two-spin columns; the second moves rows of the
four-column strip. Source column $7$ reaches root $3$, and source
rows $6,7,0$ reach roots $2,3,0$. The signs of both stages are
implemented together at the final local interface, as detailed in
\cref{fig:complete-circuit}.
The final local adapter restores the center and neighbor roles. Compare to the hybridized ASER construction in the main text (\cref{fig:hybrid}); here, both stages use the multi-tree construction.}
\label{fig:geometry}
\end{figure}

%% file: appendices/app_maser/sections/addresses.tex
\subsubsection{Coherent leaf addresses}\label{sec:addresses}
The trees need to be controlled on some computed bits. The reversible address circuit $\mathsf A_i$ implemented here prepares a binary leaf register for every tree
on the current axis. All these registers are available before that
axis's first data exchange $F_i$. Together with arithmetic scratch
$\mathsf{leaf}_{\rm arith}$ they form
$\mathsf{leaf}=(\mathsf{leaf}_{i,0},\ldots,\mathsf{leaf}_{i,\chi_i-1},\mathsf{leaf}_{\rm arith})$.
This register is cleared by $\mathsf E_i$ after the physical tree and reused for the next axis $F_{i-1}$. We will discuss the implementation in a simple example first, and then generalize.

\paragraph{A divisible first axis.}
For axis $d$, abbreviate $L=L_d$, $\rho=\rho_d$ and $R=R_d$.
Suppose $L=\rho h$ and write
\begin{equation}\label{eq:quotient-remainder}
 R=\rho u+v,\qquad 0\leq u<h,\quad 0\leq v<\rho.
\end{equation}
The remainder $v$ is the anchor's group and $u$ is its leaf index.
Group $c$ has leaves at $c+\rho j$, $j=0,\ldots,h-1$.
The cyclic interval starting at $R$ contains one packet of every
group, whose required leaf is
\begin{equation}\label{eq:divisible-leaf}
 \ell_c(R)=\bigl(u+[c<v]\bigr)\bmod h.
\end{equation}
Indeed, groups $c\geq v$ have their packet in block $u$, and groups $c<v$ in the next block; we had a similar \cref{eq:hyb-leaf} for the ASER's hybridization. The reversible circuit $\mathsf A_d$ therefore prepares
\begin{equation}\label{eq:leaf-prepare}
 |R\rangle\bigotimes_{c=0}^{\rho-1}|0\rangle_{\mathsf{leaf}_{d,c}}
 \ \longmapsto\
 |R\rangle\bigotimes_{c=0}^{\rho-1}|\ell_c(R)\rangle_{\mathsf{leaf}_{d,c}},
\end{equation}
with $\lceil\log_2h\rceil$ qubits in each binary register $\mathsf{leaf}_{d,c}$.
Arithmetic workspace is implicit here. 
For $L=24$, $\rho=3$ and $R=8$, the fields are
\[
\begin{array}{c|ccc}
 \text{group }c&0&1&2\\ \hline
 \text{selected source}&9&10&8\\
 \ell_c\text{ in binary}&011&011&010
\end{array}
\]
and all three selected packets are gathered. Note $N/L$ is the number of data qubits in a whole-axis packet.
For each group define the fixed SWAP tower
\begin{equation}\label{eq:first-color-tower}
 \cT_c=
 \prod_{j=0}^{\lfloor h/2\rfloor-1}\prod_{\iota=1}^{N/L}
 \SWAP_{(c+2\rho j,\iota),\,(c+\rho(2j+1),\iota)} .
\end{equation}
Here $\iota$ labels the lower-axis coordinates and the qubit within a
cell. The complete \textit{first} tree level is
\begin{equation}\label{eq:outer-first-layer}
 \cT_{\rm out}=\prod_{c=0}^{\rho-1}\mathsf C_{\mathsf{leaf}_{d,c,0}}(\cT_c),
 \qquad
 \mathsf C_b(\cT)=|0\rangle\langle0|_b\otimes I+
        |1\rangle\langle1|_b\otimes \cT .
\end{equation}
The bit $\mathsf{leaf}_{d,c,0}$ directly controls every physical CSWAP in the first level of that group's tree. The group fixes the wires,
so these gates have one quantum control. \cref{fig:leaf-controls}
shows the case of three groups.

\input{appendices/app_maser/figures/leaf_controls.tex}

In general, at level $m$ of a tree on $n$ leaves, the exchanges are
\begin{equation}\label{eq:tree-level}
 (2^{m+1}j,\;2^{m+1}j+2^m),
 \qquad j\geq0,\quad 2^{m+1}j+2^m<n,
\end{equation}
all controlled by bit $m$ of that tree's stored leaf address.
Executing levels from low to high selects the desired leaf.

Let us also compute the exposed outer level of the router.
At a matching query boundary $\cT_{\rm out}\Theta  \cT_{\rm out}$
with an ancillary-only middle operation $\Theta $,
all $\cT_c$ commute with $\Theta $ and with one another.
The construction in \cref{sec:reuse} essentially records each tower
eigenvalue in a qubit $\tau_c$, replaces its two controlled occurrences
by $\CZ_{\mathsf{leaf}_{d,c,0},\tau_c}$ on either side of $\Theta $, and erases
the record by an $X$ measurement and the correction $\cT_c^{\mu_c}$.
The two occurrences together use
$C_{\rm CSWAP}^{\rm out}$ Toffoli equivalents for extraction, where
\begin{equation}\label{eq:outer-size}
 C_{\rm CSWAP}^{\rm out}=\rho (N/L)\lfloor h/2\rfloor
 (=N/2\quad\text{if }h\text{ is even}.)
\end{equation}

\paragraph{All axes and nondivisible lengths.}
We now discuss the general case. At axis $i$, the same procedure uses the groups of
\cref{sec:roots}. Let $n_{i,c}$ be the number of leaves of
group $c$, and let $j_i^{\rm root}(x)$ be its leaf index after the
fixed relabeling that puts the root at index zero.
For $x_\xi=(R_i+\xi)\bmod L_i$, $0\leq \xi<\rho_i$, compute its group
$c_i(x_\xi)$ and leaf index. For each $c$, form the equality flag
$e_{\xi,c}=[c_i(x_\xi)=c]$ and perform the bitwise updates
\begin{equation}\label{eq:leaf-demultiplex}
 \mathsf{leaf}_{i,c,m}\ \longleftarrow\
 \mathsf{leaf}_{i,c,m}\oplus\bigl(e_{\xi,c}\,j_{i,m}^{\rm root}(x_\xi)\bigr).
\end{equation}
Each update is a Toffoli in the address circuit. Note at most one
candidate matches a given group; an absent group retains leaf zero.
The equality flags are temporary, while the binary leaf fields persist
through the axis operation. The trees then read these fields directly.
Their pruned sizes may differ, but \cref{eq:tree-level} still applies,
and the axis swap count remains $|\Sigma_i|-|\Sigma_{i-1}|$.

The common groups have $h_i$ leaves and the possible extra group has
$b_i<\rho_i$ leaves. \cref{eq:color-rank,eq:inverse-color}, with the bounded root relabeling, give all
required indices and source coordinates. Addition, comparison
and division by the bounded integers $n_{\mathrm{blk},i},n_{\mathrm{blk},i}+1$ use $O(\log L_i)$
Toffolis and workspace. For the division, similar to \cref{par:addcomp_aser_hybridize}'s division by 5, a bit scan maintains a
bounded-size remainder and emits one quotient bit at each step;
retaining its intermediate records makes this reversible.
Including fixup and recomputation on the inverse route, the total is
\begin{equation}\label{eq:address-cost}
 C_{\rm addr}=O\!\left(\sum_i\log L_i\right)=O(\log N).
\end{equation}
Lastly, for nondivisible lengths, the exposed first-level size is
$C_{\rm CSWAP}^{\rm out}=(N/L_d)\sum_c\lfloor n_{d,c}/2\rfloor$;
the same commuting-tower reuse applies to those pairs.

\paragraph{Clearing and reusing the fields.}
Let $\mathrm{addr}_i(R_i)$ collect the leaf fields and temporary
address records prepared by $\mathsf A_i$.
The physical tree $F_i$ reads these records without changing them
or $\Rvec$. Immediately after $F_i$, the corrected address erasure
$\mathsf E_i$ gives
\begin{equation}\label{eq:address-erasure}
 \sum_{\Rvec}|\Rvec\rangle
 |\mathrm{addr}_i(R_i)\rangle_{\mathsf{leaf}}|\psi_{\Rvec}\rangle
 \ \longmapsto\
 \sum_{\Rvec}|\Rvec\rangle|0\rangle_{\mathsf{leaf}}
 |\psi_{\Rvec}\rangle .
\end{equation}
Compute AND records into clean helpers
and erase them in reverse dependency order by $X$ measurement and
reactive CZ corrections.
Thus the stage schedule is
$\mathsf A_i\to F_i\to\mathsf E_i\to \cJ_{i-1}$,
where $\cJ_{i-1}$ is the JW switch defined in \cref{sec:switches}.
The fermionic gauges are applied only after all axes have been gathered,
as proved in \cref{sec:pull-through}. 
Their bounded sign flags
are computed from $\Rvec$ at that interface, using the same
arithmetic pool.
The same pool serves the next axis; the inverse route recomputes each
axis's fields when needed. In particular, its peak leaf storage is
\begin{equation}\label{eq:leaf-workspace}
 w_{\rm leaf}^{\rm peak}
 =\max_i w_i^{\rm leaf},\qquad
 w_i^{\rm leaf}=\sum_{c=0}^{\chi_i-1}\lceil\log_2n_{i,c}\rceil .
\end{equation}
For divisible axes this is
$\max_i \rho_i\lceil\log_2h_i\rceil$.
More details on the workspace are available in \cref{sec:resource-workspace}.

%% file: appendices/app_maser/figures/leaf_controls.tex
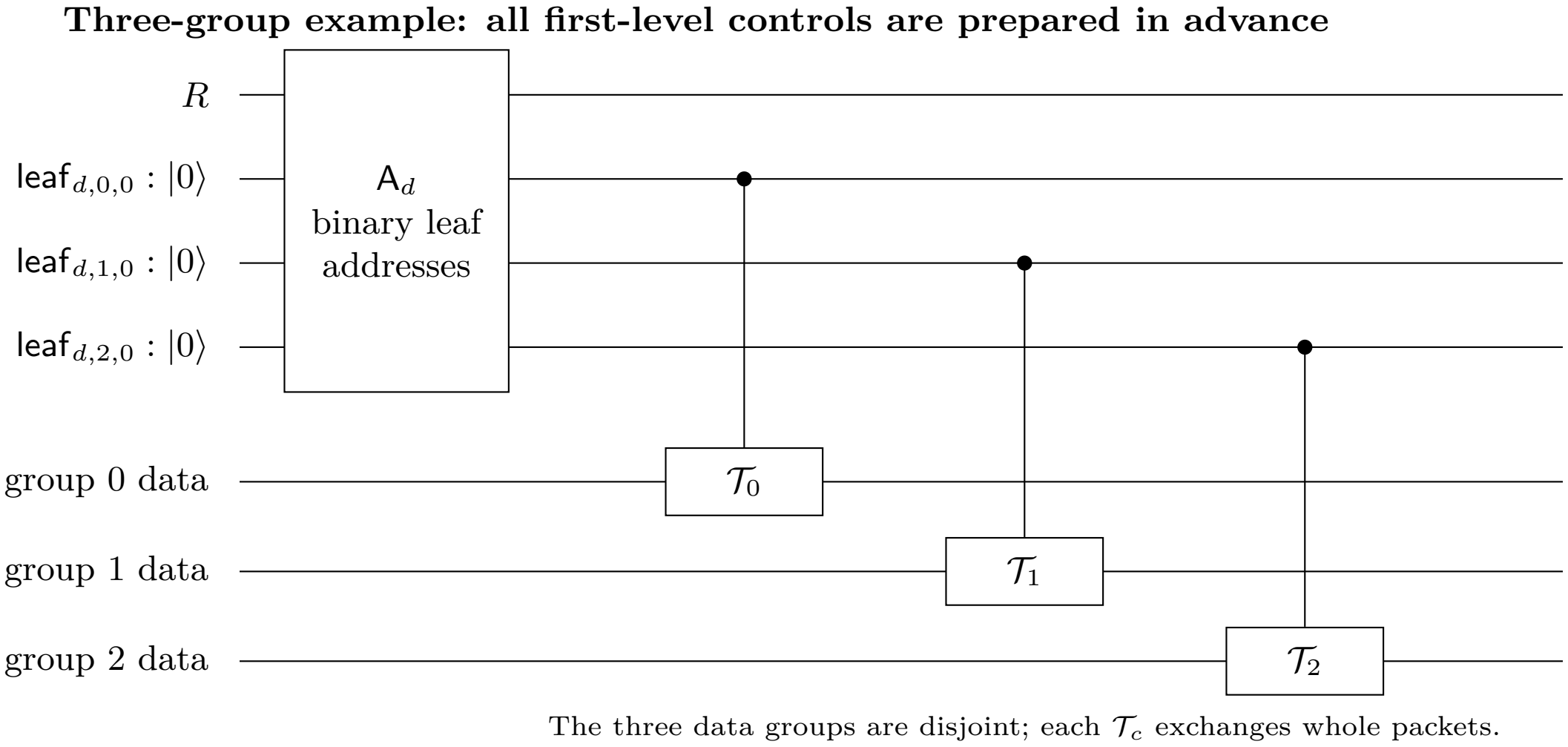
\begin{figure}[htbp]
\centering
\begin{tikzpicture}[x=1cm,y=1cm,font=\small]
\node[paneltitle] at (-1.7,.65)
 {Three-group example: all first-level controls are prepared in advance};
\foreach \y in {0,-.75,-1.5,-2.25,-3.45,-4.25,-5.05}
 {\draw (0,\y)--(11.8,\y);}
\node[anchor=east] at (-.15,0) {$R$};
\node[anchor=east] at (-.15,-.75) {$\mathsf{leaf}_{d,0,0}:\ket0$};
\node[anchor=east] at (-.15,-1.5) {$\mathsf{leaf}_{d,1,0}:\ket0$};
\node[anchor=east] at (-.15,-2.25) {$\mathsf{leaf}_{d,2,0}:\ket0$};
\foreach \y/\c in {-3.45/0,-4.25/1,-5.05/2}
 {\node[anchor=east] at (-.15,\y) {group $\c$ data};}
\node[gate,minimum width=2cm,minimum height=3.05cm]
 at (1.4,-1.125) {$\mathsf A_d$\\binary leaf\\addresses};
\foreach \x/\yf/\yd/\c in {4.5/-.75/-3.45/0,7/-1.5/-4.25/1,9.5/-2.25/-5.05/2}{
 \node[gate,minimum width=1.4cm] (t\c) at (\x,\yd) {$\cT_{\c}$};
 \draw (\x,\yf)--(t\c.north);
 \node[ctrl] at (\x,\yf){};
}
\node[font=\scriptsize,align=center] at (7,-5.65)
 {The three data groups are disjoint; each $\cT_c$ exchanges whole packets.};
\end{tikzpicture}
\caption{The first physical tree level for $\rho=3$ and $L=3h$.
Only the lowest bit of each binary leaf register is drawn;
$\mathsf A_d$ also prepares the higher bits.
Each controlled $\cT_c$ consists of the ordinary CSWAPs in
\cref{eq:first-color-tower}. }
\label{fig:leaf-controls}
\end{figure}

%% file: appendices/app_maser/sections/fermions.tex
\subsection{Fermionic signs at the local interface}\label{sec:fermionslocinterface}
Similar to ASER, we first identify the sign of one packet permutation which has a more involved derivation. We then pull every
axis' reduced correction to the gathered reference region. Finally, again, similar to ASER, we compile the signs using a parity copy and local gauge.

\subsubsection{One-stage reduction}
In this section, we derive an explicit formula for the fermionic sign from permutation at a given stage.
Fix axis $i$ and suppress its index temporarily. There are $L=L_i$
packets, each containing $|\Sigma_i|/L_i$ data qubits.
The packet $\Omega_u$ contains the wires at axis coordinate
$(x^{\rm cut}_i+u)\bmod L_i$, with every lower-axis coordinate and the
retained higher-axis roots. Thus $u$ labels a whole packet; for example, for the
outer axis in two dimensions it labels a whole column.
Let $F=F_i^\dagger$ be the gather of this axis and $\pi$ the packet permutation it implements, in coordinates
measured from the fixed JW cut $x^{\rm cut}=x^{\rm cut}_i$. Define
\[
 \widehat x_u=\pi^{-1}(u),\qquad
 x_u=(x^{\rm cut}+\widehat x_u)\bmod L,\qquad
 p_u=\bigoplus_{v\in\Omega_u}n_v.
\]
Here $x_u$ is the original coordinate of the packet delivered to
output slot $u$, and $p_u$ is its occupation parity \textit{after} gathering.
With $\widehat R=(R-x^{\rm cut})\bmod L$, define the selected input ranks
and output root ranks by
\[
 I=\{(\widehat R+\xi)\bmod L:0\leq \xi<\rho\},\qquad
 \Xi=\{0,\ldots,\chi-1\},\qquad
 \Xi_{\rm sel}=\{u\in \Xi:\widehat x_u\in I\}.
\]
The kernel width $\rho$ counts selected source packets, while $\chi$
counts all retained roots, including unused ones. Now, the exact fermionic permutation $T_F$ is
\begin{equation}\label{eq:full-lift}
 \begin{aligned}
 T_F&=F D_F^{\rm in}=D_F^{\rm out}F,&
 D_F^{\rm out}&=F D_F^{\rm in}F^\dagger,\\
 D_F^{\rm out}&=(-1)^{\rm{Inv}_{\rm full}},&
 \rm Inv_{\rm full}&=\bigoplus_{u<v}[\widehat x_u>\widehat x_v]\,p_up_v .
 \end{aligned}
\end{equation}
The input and output superscripts refer to the use of occupations before and after $F$,
respectively. Recall that exchanging two packets passes every occupied mode of
one across every occupied mode of the other, giving $(-1)^{p_up_v}$.
Multiplying over inversions gives \cref{eq:full-lift}.
For a wrapping interval, the high-coordinate selected roots are
\[
 \Xi_{\rm hi}=
 \begin{cases}
 \{u\in \Xi_{\rm sel}:\widehat x_u\geq\widehat R\},&
       \widehat R+\rho>L,\\
 \varnothing,&\widehat R+\rho\leq L,
 \end{cases}
 \qquad p_{\rm hi}=\bigoplus_{u\in \Xi_{\rm hi}}p_u .
\]
See \cref{fig:seam} for some illustration. Define the Boolean flags
$\eta_{uv}=[\widehat x_u>\widehat x_v]$ and $\vartheta_u=[u\in \Xi_{\rm hi}]$.
They are stored in the central flag register $\zeta_i \in \zeta = (\zeta_1,\ldots,\zeta_d)$:
the reversible circuit $\mathsf W$ computes them after gathering,
and $\mathsf E_{\mathsf W}$ erases them after the two gauges
(\cref{sec:phase-circuit}).
The root inversion polynomial and root parity are
\begin{equation}\label{eq:root-phase}
 \mathrm{Inv}_\Xi=\bigoplus_{0\leq u<v<\chi}\eta_{uv}\,p_up_v,
 \qquad p_\Xi=\bigoplus_{u<\chi}p_u .
\end{equation}
Recall $p_\Sigma$ denotes the parity of the region $\Sigma$ in which the stage acts. Below is the expression we need to prove for the fermionic sign formula.

\begin{lemma}\label{lem:parity}
For every even fermionic operator $O$ supported in the selected source
packets, write $O_\Xi=T_FOT_F^\dagger$. Define the reduced output-side
correction
\begin{align}\label{eq:reduced-phase}
 g=\mathrm{Inv}_\Xi\oplus p_{\rm hi}(p_\Sigma\oplus p_\Xi), \qquad D=(-1)^g
\end{align}
Then
\begin{equation}\label{eq:corrected-gather}
 FOF^\dagger=D O_\Xi D^\dagger,\qquad
 (D F)O(D F)^\dagger=O_\Xi.
\end{equation}
\end{lemma}
\begin{proof}
Split $\rm Inv_{\rm full}$ into root--root, exterior--exterior and cross
terms. The root--root term is $\rm Inv_\Xi$. Terms involving only spectator
packets commute with $O_\Xi$. For a nonwrapping $I$, an exterior source lies before every selected
source or after every selected source. Its cross term with the
selected roots is therefore their total parity times an exterior
parity. It commutes with $O_\Xi$ because $O$ is even. For a wrapping $I$, every exterior source lies between its low and high
portions. The cross term involving selected roots is exactly
\[
 p_{\rm hi}p_{\rm out},\qquad
 p_{\rm out}=\bigoplus_{v\notin \Xi}p_v=p_\Sigma\oplus p_\Xi.
\]
Consequently $(-1)^{{\rm Inv}_{\rm full}\oplus g}$ commutes with $O_\Xi$. \cref{eq:full-lift} then proves
\cref{eq:corrected-gather}.
\end{proof}
The symbols $D_F^{\rm in/out}$ denote the full permutation signs;
$D$ denotes the reduced correction whose conjugation suffices
for the selected even operator. This notation will be used in the final theorem.

\input{appendices/app_maser/figures/seam.tex}

\subsubsection{Pulling through axes}\label{sec:pull-through}
Restore the axis index: $\Omega_{i,u}$, $I_i$, $\Xi_i$,
$\Xi_{i,\rm sel}$ and $\Xi_{i,\rm hi}$ are the stage-$i$ instances of the
sets above. The retained root packets partition the next region:
\begin{equation}\label{eq:packet-partition}
 \Sigma_{i-1}=\bigsqcup_{u=0}^{\chi_i-1}\Omega_{i,u}.
\end{equation}
Write $D_i=(-1)^{g_i}$ for \cref{eq:reduced-phase} at this
stage. Its data dependence is solely through the parities of
$\Omega_{i,u}$ and $\Sigma_i$.

Let $\cJ_{i-1}$ denote the diagonal JW switch following axis $i$; its construction is given in \cref{sec:switches}. The physical scatter is
\begin{equation}\label{eq:bare-router}
 \Gather_{\Rvec}=(F_d \cJ_{d-1})\cdots (F_2\cJ_1)(F_1\cJ_0),
 \qquad
 \Gather_{<i}=(F_{i-1}\cJ_{i-2})\cdots (F_2\cJ_1)(F_1\cJ_0),
\end{equation}
where $\cJ_0 = I$. The gather is $\Gather_{\Rvec}^\dagger$.
Fermionic translations require handling the fermionic sign, which is done by $D_i$ interleaved at each stage. Same as ASER, we move $D_i$ to the final local interface by the conjugation
\begin{equation}\label{eq:pulled-sign}
 \overline{D}_i
 =\Gather_{<i}^\dagger D_i\Gather_{<i}.
\end{equation}
This conjugation simplifies exactly. Every later tree
$F_j$, $j<i$, changes only a lower coordinate inside each fixed
$\Omega_{i,u}$; it preserves that set and its parity. It also
preserves $\Sigma_i$. The $\cJ_j$ are diagonal and commute with
$D_i$. Hence
\begin{equation}\label{eq:packet-invariance}
 [F_j,D_i]=[\cJ_{j},D_i]=0\quad(j<i),
 \qquad \overline{D}_i=D_i.
\end{equation}
This invariance permits the signs to be pulled inward. In particular,
for two axes,
\begin{equation}\label{eq:two-axis-pull}
 F_2D_2\cJ_1 F_1D_1
 =F_2 \cJ_1 F_1 \underbrace{(F_1^\dagger D_2F_1)}_{\overline D_2=D_2}D_1.
\end{equation}
Thus, setting $D_{\Rvec}=D_d \cdots D_1$, the axiswise
corrected product equals
\begin{equation}\label{eq:collected-signs}
 (F_dD_d\cJ_{d-1})\cdots (F_1D_1)
 =\Gather_{\Rvec}D_{\Rvec}.
\end{equation}
\cref{eq:collected-signs} is the derivation of the implemented
schedule: all $D_i$ are evaluated at the final local interface.

\subsubsection{Parity copy and a local gauge}\label{sec:central-gauge}
Let $\Sigma_0$ be the bounded register containing all final roots,
before the local adapter. For a set of occupation wires $\Omega$, write
$p_\Omega=\bigoplus_{v\in \Omega}n_v$.
For $i\geq2$, define the fixed spectator supports and their parity bits
\begin{equation}\label{eq:spectator-supports}
 \Omega_{i,u}^{\rm ext}=\Omega_{i,u}\setminus \Sigma_0,\qquad
 p_{i,u}^{\rm ext}=p_{\Omega_{i,u}^{\rm ext}}.
\end{equation}
The spectator register $b$ has one bit $b_{i,u}$ for each nonempty
$\Omega_{i,u}^{\rm ext}$. The parity-copy circuit acts as
\begin{equation}\label{eq:central-copy}
 \mathcal C_{\rm par}\ket0_b\ket{\bm n}
 =\ket{\bm e(\bm n)}_b\ket{\bm n} .
\end{equation}
Empty supports need no work bit. For $i=1$ the packets already lie
inside $\Sigma_0$, so set $p_{1,u}^{\rm ext}=b_{1,u}=0$.
All copied supports are contained in
$\Sigma_{d-1}\setminus \Sigma_0$. Thus, the bits $b_{i,u}$ are computed by $\mathcal{C}_{\rm par}$. They will be reused in $p_{i,u}$ calculation below.

ASER's enclosing parities contain the whole local action and are
conserved. A MASER packet can contain only part of $\Sigma_0$: a hopping
between root columns changes both column parities. We therefore store
the unchanged exterior parts and recover the current full packet
parities $p_{i,u}=p_{\Omega_{i,u}}$ by local CNOTs:
\begin{equation}\label{eq:local-parities}
 \begin{aligned}
 p_{i,u}
 &=b_{i,u}\oplus p_{\Omega_{i,u}\cap \Sigma_0},\\
 p_{\Sigma_i}
 &=
 \begin{cases}
 \displaystyle\bigoplus_{v<\chi_{i+1}}p_{i+1,v},&i<d,\\
 p_{\mathcal L},&i=d.
 \end{cases}
 \end{aligned}
\end{equation}
The second line follows from \cref{eq:packet-partition};
the outermost region uses the supplied global bit.
For a local occupation string $\bm n_0$, substitute these parities
and the stage-indexed flags into \cref{eq:reduced-phase}:
\begin{equation}\label{eq:local-gauge-polynomial}
 \begin{aligned}
 g_{\Rvec}(\bm n_0,\bm b)
 =\bigoplus_i\Bigg[
 &\bigoplus_{u<v}\eta_{i,uv}p_{i,u}p_{i,v}\\[-2pt]
 &{}\oplus
 \left(\bigoplus_u \vartheta_{i,u}p_{i,u}\right)
 \left(p_{\Sigma_i}\oplus\bigoplus_u p_{i,u}\right)
 \Bigg].
 \end{aligned}
\end{equation}
The controlled local gauge is
\begin{equation}\label{eq:central-gauge}
 \mathcal G_{\Rvec}
 =\sum_{\bm b}\ket{\bm b}\bra{\bm b}\otimes G_{\Rvec,\bm b},
 \qquad
 G_{\Rvec,\bm b}\ket{\bm n_0}
 =(-1)^{g_{\Rvec}(\bm n_0,\bm b)}\ket{\bm n_0}.
\end{equation}
It acts only on $\Sigma_0$ and the bounded parity/control registers.
To bring everything together for the final local equation, denote by ${\rm Ad}_{\Rvec}$ the local adapter, which is system dependent but always local and $O(1)$ in size, restores the kernel's site and mode
labels within $\Sigma_0$. Let $U_a^{\rm loc}=\JW_{\rm loc}(U_a)$ be
the selected even local unitary, and define
\begin{equation}\label{eq:adapted-local}
 U_{\Rvec,a}^{\Sigma_0}
 ={\rm Ad}_{\Rvec} U_a^{\rm loc}{\rm Ad}_{\Rvec}^\dagger.
\end{equation}
Since this unitary leaves every $\Omega_{i,u}^{\rm ext}$ unchanged, the copied
spectator records remain valid even when it changes individual
packet parities. In particular, we get the same implementation in ASER, of the fermionic signs $D_{\Rvec}$ through a parity record and local gauge $\mathcal G_{\Rvec}\mathcal C_{\rm par}$:
\begin{equation}\label{eq:central-erasure}
 \begin{split}
 &\mathcal C_{\rm par}^\dagger\mathcal G_{\Rvec}
 (I_b\otimes U_{\Rvec,a}^{\Sigma_0})
 \mathcal G_{\Rvec}\mathcal C_{\rm par}
 (\ket0_b\ket\phi)\\
 &\hspace{12mm}
 =\ket0_b\,D_{\Rvec}U_{\Rvec,a}^{\Sigma_0}
                 D_{\Rvec}\ket\phi .
 \end{split}
\end{equation}
To see the erasure directly, an argument similar to that starting in \cref{eq:paritygaugegivessigns} applies. Simply, resolve $\ket\phi$ into spectator-parity
blocks. A branch is $\ket{\bm e}_b\ket{\phi_{\bm e}}$ after copying.
Both gauges and $U_{\Rvec,a}^{\Sigma_0}$ keep its spectator parity equal to
$\bm e$, so the inverse copy XORs $\bm e$ back to zero. Next, we discuss an efficient implementation of the gauge.

\subsubsection{Gauge gates and measured fixup}\label{sec:phase-circuit}
The flag register $\zeta=(\zeta_1,\ldots,\zeta_d)$ holds each axis's
inversion and seam flags in $\zeta_i$. The reversible circuit $\mathsf W$ computes
\[
 \ket{\Rvec}\ket0_\zeta
 \longmapsto
 \ket{\Rvec}\ket{\bm\eta(\Rvec),\bm \vartheta(\Rvec)}_\zeta ,
\]
with arithmetic records suppressed. It uses $O(\log N)$ arithmetic
workspace, retained until $\mathsf E_{\mathsf W}$ erases the flags
and records after the two gauges.

For one gauge, process the axes successively using the helper register
$\mathsf{h}=(\mathsf{h}_p,\mathsf{h}_\Sigma,\mathsf{h}_{\rm hi})$. Its $\chi_i$ bits in $\mathsf{h}_p$ hold the
current packet parities $\bm p_i$, and $\mathsf{h}_\Sigma$ holds the enclosing
parity $p_{\Sigma_i}$, computed by the CNOTs in
\cref{eq:local-parities}. A CCZ on the bits holding
$(\eta_{i,uv},p_{i,u},p_{i,v})$ supplies each root-inversion term.
For the seam term, load the last helper:
\begin{equation}\label{eq:seam-helper}
 \ket0_{\mathsf{h}_{\rm hi}}\longmapsto
 \ket{\bigoplus_{u<\chi_i}\vartheta_{i,u}p_{i,u}}_{\mathsf{h}_{\rm hi}} .
\end{equation}
This uses at most $\chi_i$ Toffolis. Apply CZs from $\mathsf{h}_{\rm hi}$
to $\mathsf{h}_\Sigma$ and every bit of $\mathsf{h}_p$, then erase $\mathsf{h}_{\rm hi}$ by an
$X$ measurement with outcome $\mu$ and the Clifford correction
\begin{equation}\label{eq:helper-erase}
 \prod_{u<\chi_i}\CZ_{\vartheta_{i,u},p_{i,u}}^\mu .
\end{equation}
Erase the linear parity helpers by $X$ measurements and $Z$ corrections
on the local wires and copied bits used to form them.
Including this fixup, one gauge uses at most
\begin{equation}\label{eq:phase-noncliff}
 \sum_i\left[\binom{\chi_i}{2}\ \CCZ+\chi_i\ \Toff\right],
\end{equation}
with $O(1)$ local Clifford work and temporary qubits.
It is important to note that the measured erasure clears the \textit{helpers} while retaining the applied
gauge phase; the other gauge evaluates that phase after the local
operator has acted.

After the second gauge, replace the inverse copy in
\cref{eq:central-erasure} by measured erasure
$\mathsf E_{\rm par}$: measure each $b_{i,u}$ in the $X$ basis
and, for outcome $\mu_{i,u}$, apply
$\prod_{v\in \Omega_{i,u}^{\rm ext}}Z_v^{\mu_{i,u}}$.
This cancels the measurement phase and resets $b$, removing the
inverse CNOT fan-in. \cref{fig:phase-circuit} shows the organization of this section's implementation of the gauge.

\input{appendices/app_maser/figures/phase_circuit.tex}

%% file: appendices/app_maser/figures/seam.tex
\begin{figure}[ht]
\centering
\begin{tikzpicture}[x=1.28cm,y=1cm,font=\small]
\node[paneltitle] at (0,1.85)
 {(a) $L=10$ packets; kernel width $\rho=3$; interval start $R=8$};
\node[anchor=west] at (0,1.35) {$I=\{8,9,0\}$ crosses the JW cut at $0$};
\foreach \x in {0,...,9}{
 \def\fc{black!5}
 \ifnum\x=0 \def\fc{seamlow}\fi
 \ifnum\x>7 \def\fc{seamhigh}\fi
 \fill[\fc] (\x,0) rectangle ++(.91,.55);
 \draw[black!40] (\x,0) rectangle ++(.91,.55);
 \node at (\x+.455,.275) {$\x$};
}
\draw[decorate,decoration={brace,amplitude=3pt}] (8,.64)--(9.91,.64);
\node[anchor=south] at (8.95,.81) {high part};
\node[anchor=south] at (.455,.7) {low part};
\node[anchor=west,align=left] at (1.1,-.48)
 {spectator sources $1,\ldots,7$ lie between the two parts};

\node[paneltitle] at (0,-1.4)
 {(b) One admissible gather with $\chi=4$ roots};
\foreach \j/\x in {0/8,1/3,2/0,3/9,4/1,5/2,6/4,7/5,8/6,9/7}{
 \def\fc{black!5}
 \ifnum\x=0 \def\fc{seamlow}\fi
 \ifnum\x>7 \def\fc{seamhigh}\fi
 \fill[\fc] (\j,-2.55) rectangle ++(.91,.55);
 \draw[black!40] (\j,-2.55) rectangle ++(.91,.55);
 \node at (\j+.455,-2.275) {$\x$};
 \node[font=\scriptsize,anchor=north] at (\j+.455,-2.72) {$u=\j$};
}
\draw[inkblue,thick,rounded corners=1pt] (-.05,-2.61) rectangle (3.96,-1.94);
\draw[decorate,decoration={brace,mirror,amplitude=4pt},inkblue]
 (0,-3.12)--(3.91,-3.12);
\node[anchor=north,inkblue] at (1.95,-3.36) {$\Xi=\{0,1,2,3\}$ output positions};
\draw[decorate,decoration={brace,mirror,amplitude=4pt}]
 (4,-3.12)--(9.91,-3.12);
\node[anchor=north] at (6.95,-3.36) {$p_{\rm out}=p_\Sigma\oplus p_\Xi$};
\end{tikzpicture}
\caption{Parameters and parity sets in \cref{lem:parity}.
The kernel selects $\rho=3$ consecutive source packets out of $L=10$,
whereas the gather retains $\chi=4$ root slots.
The box labels in (b) are source coordinates $x_u=\widehat x_u$
because the cut is $x^{\rm cut}=0$;
the small labels below them are output positions $u$.
This illustrative permutation is an arbitrary admissible completion
for \cref{lem:parity}. \cref{sec:roots} specifies the
coordinate-group router's own roots and JW cut.
The parity $p_u$ belongs to the packet at output $u$.
Here $\Xi_{\rm hi}=\{0,3\}$, $p_{\rm hi}=p_0\oplus p_3$ and
$p_\Xi=p_0\oplus p_1\oplus p_2\oplus p_3$.
The spare root at output $1$ carries spectator source $3$.
Every exterior source lies between the selected low and high parts,
giving the phase $(-1)^{p_{\rm hi}p_{\rm out}}$.}
\label{fig:seam}
\end{figure}
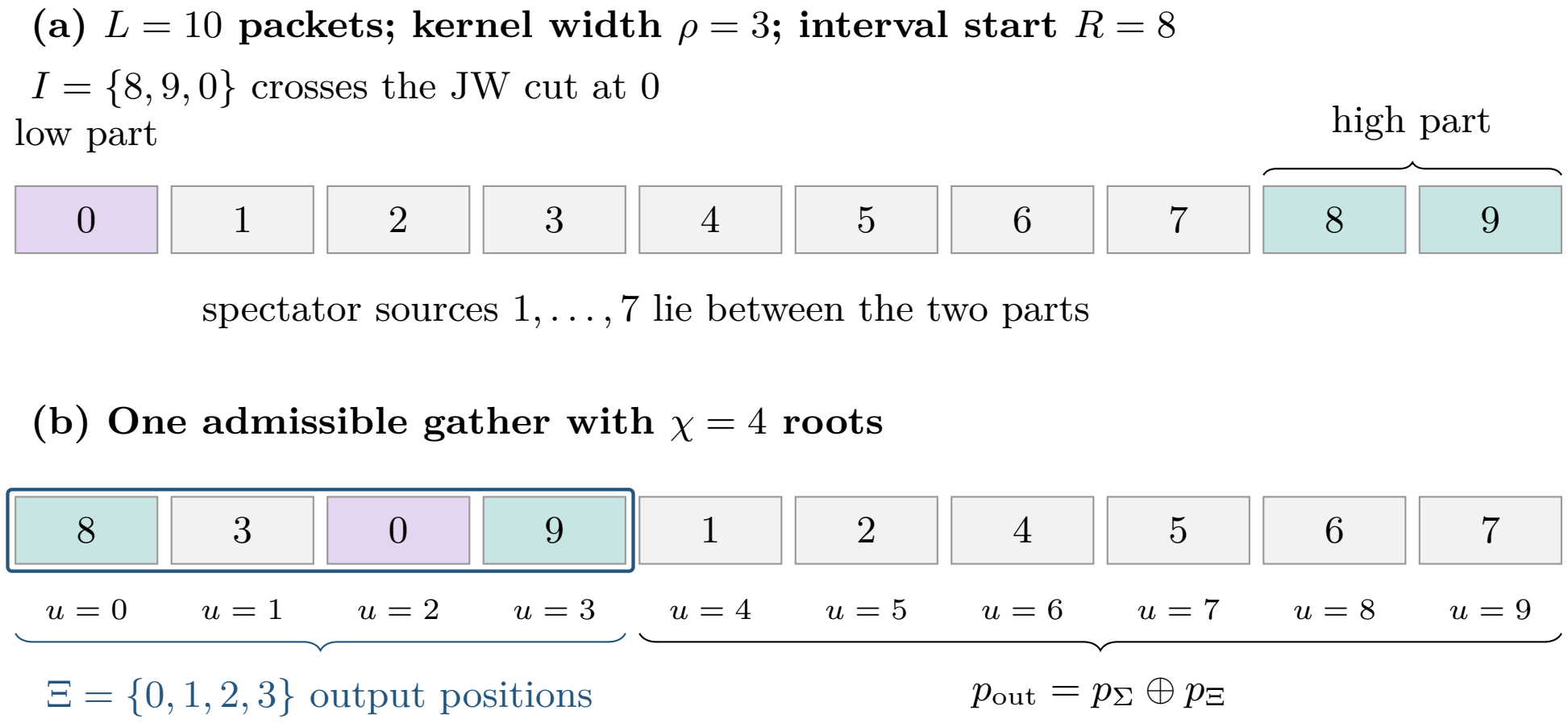

%% file: appendices/app_maser/figures/phase_circuit.tex
\begin{figure}[ht]
\centering
\begin{tikzpicture}[x=1cm,y=1cm,font=\small]
\node[paneltitle] at (-1.4,1) {(a) One axis contribution to the central gauge};
\foreach \y in {0,-.8,-1.6}{\draw (0,\y)--(11.9,\y);}
\node[anchor=east] at (-.15,0) {flags $\zeta_i$};
\node[anchor=east] at (-.15,-.8) {helpers $\mathsf h:\ket0$};
\node[anchor=east] at (-.15,-1.6) {$\Sigma_0,\bm b,p_{\mathcal L}$};
\node[gate,minimum width=1.8cm,minimum height=1.4cm] at (2,-1.2)
 {copy $\bm p_i,p_{\Sigma_i}$};
\node[gate,minimum width=2.15cm,minimum height=1.4cm] at (5.7,-.4)
 {$D_i:\ (-1)^{g_i}$\\{\scriptsize root CCZs + seam}};
\node[gate,minimum width=2.1cm,minimum height=1.4cm] at (9.2,-1.2)
 {$M_X$; $Z$ fixes\\reset helpers};
\node[anchor=west] at (12.05,-.8) {$\ket0$};
\node[font=\scriptsize,anchor=north] at (5.7,-1.9)
 {copies use only the bounded root register and the supplied parity records};

\node[paneltitle] at (-1.4,-2.7) {(b) Seam part of $D_i$};
\foreach \y in {-3.55,-4.25,-4.95,-5.65}{\draw (0,\y)--(11.9,\y);}
\node[anchor=east] at (-.15,-3.55) {$\zeta_i:\bm \vartheta_i$};
\node[anchor=east] at (-.15,-4.25) {$\mathsf{h}_p:\bm p_i$};
\node[anchor=east] at (-.15,-4.95) {$\mathsf{h}_{\rm hi}:\ket0$};
\node[anchor=east] at (-.15,-5.65) {$\mathsf{h}_\Sigma:p_{\Sigma_i}$};
\node[gate,minimum width=2.2cm,minimum height=1.95cm] at (1.6,-4.25)
 {$\mathsf{h}_{\rm hi}\leftarrow$\\$\bigoplus_u \vartheta_{i,u}p_{i,u}$};
\draw (3.5,-4.95)--(3.5,-5.65);
\node[ctrl] at (3.5,-4.95){};\node[ctrl] at (3.5,-5.65){};
\node[gate,minimum width=1.5cm] (zs) at (5.2,-4.25) {$Z^{\otimes\chi_i}$};
\node[ctrl] at (5.2,-4.95){};\draw (5.2,-4.95)--(zs.south);
\node[gate,minimum width=.8cm] (mx) at (7.0,-4.95) {$M_X$};
\node[gate,minimum width=1.1cm] at (9.5,-4.95) {reset};
\node[gate,minimum width=2cm,minimum height=1.25cm] (fix) at (9.9,-3.9)
 {$\prod_u\CZ_{\vartheta_{i,u},p_{i,u}}^\mu$};
\draw[double,double distance=1.2pt,-{Stealth[length=1.6mm]}]
 (mx.east)--(7.9,-4.95)--(7.9,-3.9)--(fix.west);
\node[font=\scriptsize,anchor=south] at (7.7,-4.9) {$\mu$};
\node[anchor=west] at (12.05,-4.95) {$\ket0$};
\end{tikzpicture}
\caption{Local implementation of the collected gauge.
Panel (a) is repeated for each axis inside $\mathcal G_{\Rvec}$,
after the full route and the single spectator-parity copy. \cref{eq:local-parities} forms the current packet parities
from local occupations and the retained bits $\bm b$ (right before this circuit, $\mathcal C_{\rm par}$ has acted).
Panel (b) implements the seam term with at most $\chi_i$ Toffolis,
followed by Clifford gates and measured helper erasure.
The root-inversion part of $D_i$ in (a) is
$\prod_{u<v}\CCZ_{\eta_{i,uv},p_{i,u},p_{i,v}}$.
Wire labels in (b) identify the flag bits in $\zeta_i$ and the values
held by the three parts of the helper register $\mathsf h$.
The helpers are recomputed afresh for the gauge after the local
operator; the spectator bits stay valid throughout.
Filled dots denote controls or CZ endpoints.}
\label{fig:phase-circuit}
\end{figure}
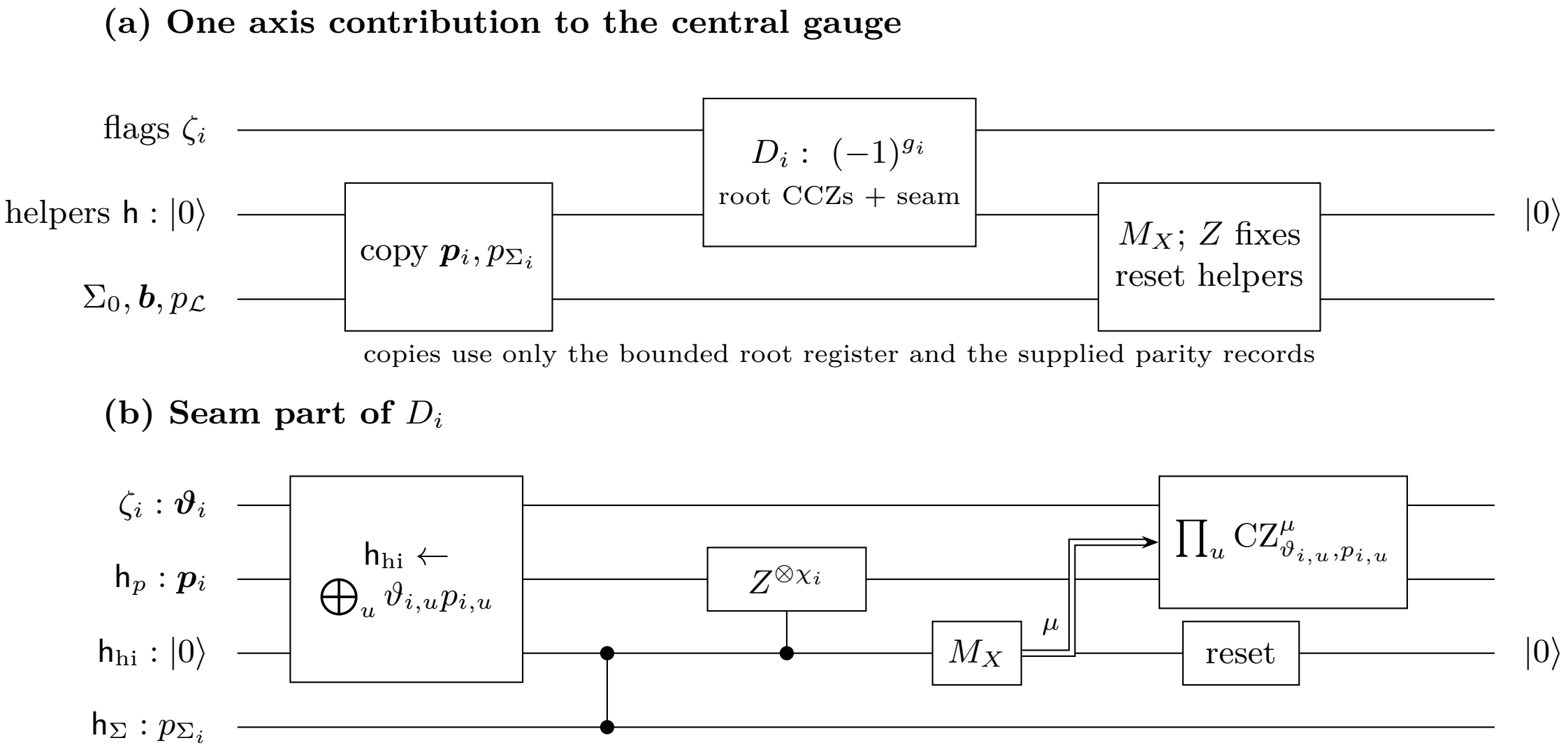

%% file: appendices/app_maser/sections/switches.tex
\subsection{JW switches and the complete operator identity}\label{sec:switches}
Immediately after stage $i$, the root coordinate on that axis has
$\chi_i$ values. The current JW order lists these roots first, followed
by the remaining physical coordinates and the roots of higher axes.
Switch to the order with the remaining physical coordinates first,
followed by the new root coordinate and then the higher-axis roots.
This makes the next axis' packets consecutive. Let
\[
 L_{<i}=\prod_{j<i}L_j,\qquad
 W\cdot \chi_{>i}=W\prod_{j>i}\chi_j,
\]
where $W$ is the number of fermionic modes per cell.
The switch interlaces $\chi_i$ streams, each containing $L_{<i}$ blocks
of $W\cdot \chi_{>i}$ fermionic modes. If $z_{j,t}$ is the parity of
block $t$ in stream $a$, its inversion phase is
\begin{equation}\label{eq:frame-phase}
 \cJ_{i-1}=(-1)^{
  \displaystyle\bigoplus_{j<j'}\ \bigoplus_{u<t}z_{j,t}z_{j',u}}.
\end{equation}
The permutation of the mode order reverses precisely those pairs
with $j<j'$ and $u<t$, which proves this expression by the JW
inversion rule.

For $j'=1,\ldots,\chi_i-1$, maintain a running record
$r_{j'}(t)=\bigoplus_{u<t}z_{j',u}$. At position $t$, apply CZ gates
between each $r_{j'}(t)$ and the fermionic occupation wires in blocks
$(j,t)$ with $j<j'$. Then update $r_{j'}$ by CNOT fan-in from block
$(j',t)$. The phase at this position is
$(-1)^{\oplus_{j<j'}z_{j,t}r_{j'}(t)}$, and multiplying over $t$ gives
\cref{eq:frame-phase}. Updates after the final position are omitted.
At the end, erase each running parity by $X$ measurement and its
Pauli-$Z$ correction, as in \cref{sec:phase-circuit}. Per application, the switch uses
\begin{equation}\label{eq:frame-counts}
 \begin{aligned}
 C_{\CNOT}(\cJ_{i-1})
 &=W\cdot \chi_{>i}(\chi_i-1)(L_{<i}-1),\\
 C_{\CZ}(\cJ_{i-1})
 &=W\cdot \chi_{>i}\binom{\chi_i}{2}(L_{<i}-1),
 \end{aligned}
\end{equation}
and at most $\chi_i-1$ running-parity qubits. The CZs at $t=0$ act on zero records and are omitted. Compare with the similar result for ASER (\cref{prop:jw-switch}).
Its gates are all Clifford. The inverse switch has the same phase
and uses the same construction. \cref{fig:frame-step} shows
one scan step for three streams.

\input{appendices/app_maser/figures/frame_step.tex}

\subsection{Composition and the implemented circuit}\label{sec:composition}
Before $F_d$, the translated support is contained in $\rho_d$
consecutive input packets. The gather retains $\chi_d$ root packets,
including any unused roots. \cref{lem:parity} supplies the signs
for the selected ones. The switch $\cJ_{d-1}$ changes their
encoding to the next packet order. The remaining coordinates are
unchanged, so the selected interval at axis $d-1$ is again consecutive
inside $\Sigma_{d-1}$. Repeating the argument through axis $1$,
and then applying the bounded adapter, proves
\begin{equation}\label{eq:operator-identity}
 \JW_{\rm ext}(T_{\Rvec}OT_{\Rvec}^{\dagger})
 =(\Gather_{\Rvec}D_{\Rvec}{\rm Ad}_{\Rvec})\JW_{\rm loc}(O){\rm {Ad}}_{\Rvec}^\dagger D_{\Rvec}^\dagger\Gather_{\Rvec}^\dagger
\end{equation}
for every even reference operator $O$.
To recap, each implemented axis block is
\begin{equation}\label{eq:axis-physical-block}
 \mathsf B_i^\dagger =\mathsf E_iF_i^\dagger \mathsf A_i.
\end{equation}
It implements just $F_i$ on the data, with its derived address
workspace reset. The gather schedule is
$\mathsf B_d^\dagger \to \cJ_{d-1}^\dagger \to\cdots\to\mathsf B_1^\dagger$.
On return, use the reverse order, recomputing each axis's leaf
fields from $\Rvec$ to apply $F_i^\dagger$ and erasing them again.
Combining \cref{eq:operator-identity} with the central erasure
identity \cref{eq:central-erasure} gives the actual selected branch:
\begin{equation}\label{eq:compiled-branch}
 \begin{split}
 V_{\Rvec,a}={}&
 (I_b\otimes\Gather_{\Rvec})
 \mathcal C_{\rm par}^\dagger\mathcal G_{\Rvec}
 (I_b\otimes U_{\Rvec,a}^{\Sigma_0})
 \mathcal G_{\Rvec}\mathcal C_{\rm par}
 (I_b\otimes\Gather_{\Rvec}^\dagger),\\
 V_{\Rvec,a}(\ket0_b\ket\psi)
 ={}&\ket0_b\,
 \JW_{\rm ext}(T_{\Rvec}U_aT_{\Rvec}^\dagger)\ket\psi .
 \end{split}
\end{equation}
Thus, this finishes the implementation of
\begin{equation}\label{eq:select}
 \SELECT=\sum_{\Rvec,a}\ket{\Rvec,a}\bra{\Rvec,a}
 \otimes V_{\Rvec,a}.
\end{equation}
\cref{fig:complete-circuit} is another black-box view of this process. It separates the physical route,
the JW switches, and the central parity/gauge module. Its wire $w$
is a reusable workspace pool: it holds $f$ during an axis block,
the running records $r_b$ during a JW switch, and the flag register
$\zeta$, spectator register $b$, helpers $\mathsf h$, arithmetic scratch
and bounded adapter-role bits at the center. The lifetimes and peak
size are counted in \cref{sec:resource-workspace}. The drawing
uses measured erasure $\mathsf E_{\rm par}$ in place of
$\mathcal C_{\rm par}^\dagger$, and includes the address-only
$\mathsf W,\mathsf E_{\mathsf W}$ for the central gauge flags.
Apart from the fixed JW switches, data operations between axes are
ordinary CSWAPs, inheriting the simplicity of ASER. 

\input{appendices/app_maser/figures/complete_circuit.tex}

%% file: appendices/app_maser/figures/frame_step.tex
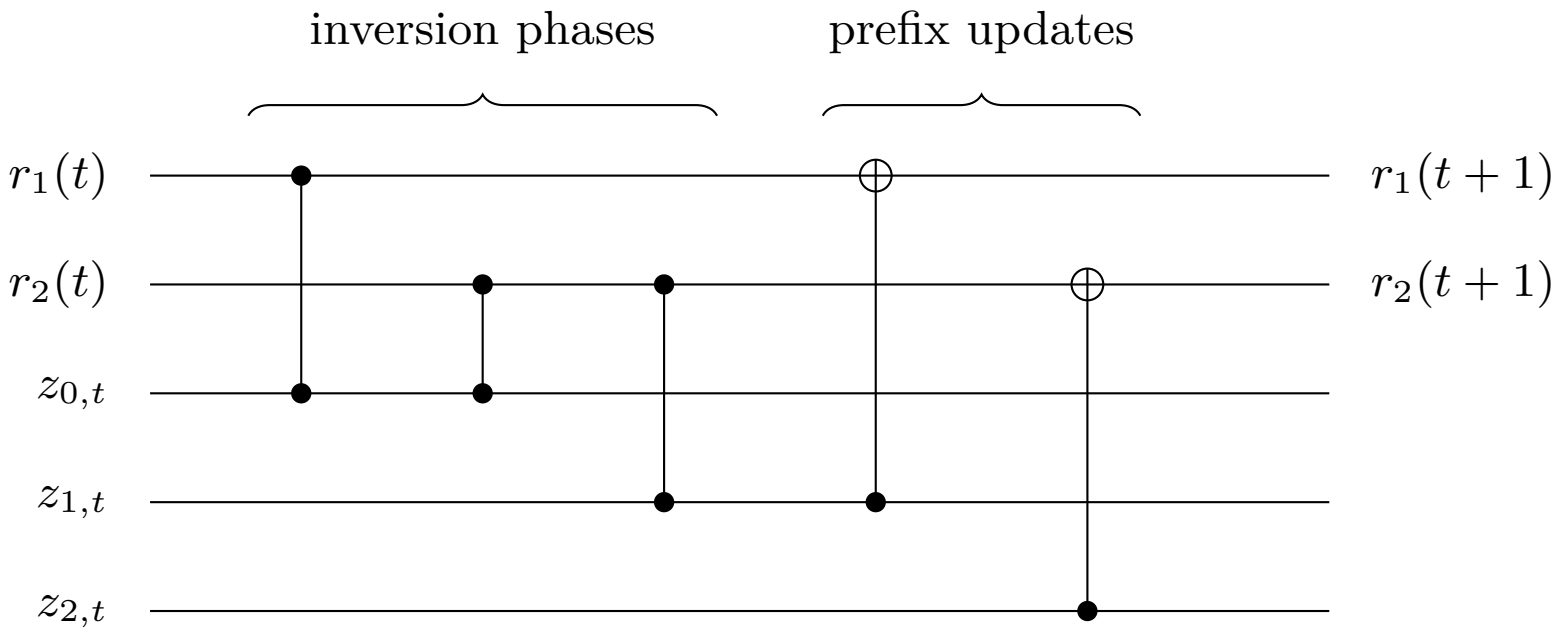
\begin{figure}[ht]
\centering
\begin{tikzpicture}[x=1cm,y=.72cm,font=\small]
\foreach \y in {0,-1,-2,-3,-4}{\draw (0,\y)--(7.8,\y);}
\foreach \y/\lab in {0/{r_1(t)},-1/{r_2(t)},-2/{z_{0,t}},-3/{z_{1,t}},-4/{z_{2,t}}}
 {\node[anchor=east] at (-.15,\y) {$\lab$};}
\foreach \x/\top/\bot in {1/0/-2,2.2/-1/-2,3.4/-1/-3}{
 \draw (\x,\top)--(\x,\bot);
 \node[ctrl] at (\x,\top){};\node[ctrl] at (\x,\bot){};
}
\foreach \x/\t/\c in {4.8/0/-3,6.2/-1/-4}{
 \draw (\x,\c)--(\x,\t);
 \node[ctrl] at (\x,\c){};
 \draw[fill=white] (\x,\t) circle[radius=.105cm];
 \draw (\x-.105,\t)--(\x+.105,\t);
 \draw (\x,\t-.146)--(\x,\t+.146);
}
\node[anchor=west] at (7.95,0) {$r_1(t+1)$};
\node[anchor=west] at (7.95,-1) {$r_2(t+1)$};
\draw[decorate,decoration={brace,amplitude=4pt}] (.65,.55)--(3.75,.55);
\node[anchor=south] at (2.2,.95) {inversion phases};
\draw[decorate,decoration={brace,amplitude=4pt}] (4.45,.55)--(6.55,.55);
\node[anchor=south] at (5.5,.95) {prefix updates};
\end{tikzpicture}
\caption{One step of the fixed JW switch for three streams.
The first three gates apply the phase
$(-1)^{z_{0,t}r_1(t)+z_{0,t}r_2(t)+z_{1,t}r_2(t)}$.
The CNOTs then update the running parities. At the physical-wire
level, a gate involving $z_{a,t}$ is a fanout or fan-in over its
block's fermionic occupation wires. The last-step updates are
omitted, and the final running records are erased with Pauli
corrections. All gates are Clifford.}
\label{fig:frame-step}
\end{figure}

%% file: appendices/app_maser/figures/complete_circuit.tex
\begin{figure}[ht]
\centering
\begin{tikzpicture}[x=1cm,y=1cm,font=\small,
 target/.style={draw,circle,fill=white,inner sep=0pt,minimum size=3.2mm}]
\node[paneltitle] at (-1.1,.85)
 {(a) A query: the signs are applied around the local action};
\foreach \y in {0,-.75,-1.5,-2.25}{\draw (0,\y)--(14.2,\y);}
\node[anchor=east] at (-.15,0) {$a,\Rvec$};
\node[anchor=east] at (-.15,-.75) {$w:\ket0$};
\node[anchor=east] at (-.15,-1.5) {$\cS_{\mathrm{loc}}$};
\node[anchor=east] at (-.15,-2.25) {$\cS\setminus\cS_{\mathrm{loc}}$};
\foreach \x/\lab in {0.8/{\Gather_{\Rvec}^\dagger},13.35/{\Gather_{\Rvec}}}{
 \node[gate,minimum width=1.1cm,minimum height=1.9cm] (r) at (\x,-1.5) {$\lab$};
 \draw (\x,0)--(r.north);\node[ctrl] at (\x,0){};
}
\foreach \x/\lab in {2.3/{\mathsf W},11.85/{\mathsf E_{\mathsf W}}}{
 \node[gate,minimum width=1.05cm,minimum height=1.15cm] at (\x,-.375) {$\lab$};
}
\node[gate,minimum width=1.15cm] (cp) at (3.8,-2.25) {$\mathcal C_{\rm par}$};
\node[target] (cpt) at (3.8,-.75) {};
\draw (cpt.north)--(cpt.south) (cpt.west)--(cpt.east);
\draw (cpt.south)--(cp.north);
\node[gate,minimum width=1.15cm] (ep) at (10.2,-.75) {$\mathsf E_{\rm par}$};
\node[gate,minimum width=1.15cm] (ez) at (10.2,-2.25) {$Z^{\bm\mu}$};
\draw[double,double distance=1.2pt] (ep.south)--(ez.north);
\foreach \x in {5.25,8.75}{
 \node[gate,minimum width=1.15cm,minimum height=1.15cm] at (\x,-1.125) {$\mathcal G_{\Rvec}$};
}
\node[gate,minimum width=1.65cm] (u) at (7,-1.5) {$U_{\Rvec,a}^{\Sigma_0}$};
\draw (7,0)--(u.north);\node[ctrl] at (7,0){};
\node[anchor=west] at (14.3,-.75) {$\ket0$};
\node[font=\scriptsize,anchor=north] at (7,-2.75)
 {$U_{\Rvec,a}^{\Sigma_0}={\rm Ad}_{\Rvec}U_a^{\rm loc}{\rm Ad}_{\Rvec}^{\dagger}$: local adapter conjugating operator};

\node[paneltitle] at (-1.1,-3.65)
 {(b) The two-axis physical gather $\Gather_{\Rvec}^\dagger=\mathsf B_1^\dagger \cJ_1^\dagger\mathsf B_2^\dagger$};
\foreach \y in {-4.35,-5.1,-5.85}{\draw (0,\y)--(14.2,\y);}
\node[anchor=east] at (-.15,-4.35) {$\Rvec$};
\node[anchor=east] at (-.15,-5.1) {$w:\ket0$};
\node[anchor=east] at (-.15,-5.85) {$\cS$};
\foreach \x/\lab in {2/\mathsf B_2^\dagger,12/\mathsf B_1^\dagger}{
 \node[gate,minimum width=1.8cm,minimum height=1.15cm] (b) at (\x,-5.475) {$\lab$};
 \draw (\x,-4.35)--(b.north);\node[ctrl] at (\x,-4.35){};
}
\node[fixedgate,minimum width=1.8cm,minimum height=1.15cm]
 at (7,-5.475) {$\cJ_1^\dagger$};
\node[anchor=west] at (14.3,-5.1) {$\ket0$};
\node[font=\scriptsize,align=center,anchor=north] at (2,-6.5)
 {whole-column CSWAPs\\with address compute/erase};
\node[font=\scriptsize,align=center,anchor=north] at (7,-6.5)
 {strip JW switch\\with reusable scratch};
\node[font=\scriptsize,align=center,anchor=north] at (12,-6.5)
 {strip-row CSWAPs\\with address compute/erase};

\node[paneltitle] at (-1.1,-7.8)
 {(c) One axis block $\mathsf B_i^\dagger =\mathsf E_iF_i^\dagger \mathsf A_i$};
\foreach \y in {-8.55,-9.3,-10.05}{\draw (0,\y)--(14.2,\y);}
\node[anchor=east] at (-.15,-8.55) {$R_i$};
\node[anchor=east] at (-.15,-9.3) {$\mathsf{leaf}:\ket0$};
\node[anchor=east] at (-.15,-10.05) {$\cS$};
\foreach \x/\lab in {2/{\mathsf A_i},12/{\mathsf E_i}}{
 \node[gate,minimum width=1.8cm,minimum height=1.15cm]
 at (\x,-8.925) {$\lab$};
}
\node[gate,minimum width=1.8cm] (f) at (7,-10.05) {$F_i^\dagger $};
\draw (7,-9.3)--(f.north);\node[ctrl] at (7,-9.3){};
\node[anchor=west] at (14.3,-9.3) {$\ket0$};
\end{tikzpicture}
\caption{MASER compilation.
The router contains only the physical trees and the interleaved fixed
JW switches. Panel (c) exposes the single system register $\cS$ operation $F_i$ in each
axis block: $\mathsf A_i$ and $\mathsf E_i$ act on the address/work
registers. The reused pool $w$ holds $\mathsf{leaf}$ in an axis block,
running-parity records in a JW switch, and $\zeta,b,\mathsf h$ together
with arithmetic and adapter scratch at the center.
$\mathsf W$ and $\mathsf E_{\mathsf W}$ compute and erase the gauge
flags (\cref{fig:phase-circuit}); $\mathcal C_{\rm par}$ copies spectator parities only after
the gather. Each $\mathcal G_{\Rvec}$ acts on $\Sigma_0$ and its controls (\cref{fig:phase-circuit}).
Measured erasure $\mathsf E_{\rm par}$ resets the spectator records
after the second gauge.}\label{fig:complete-circuit}
\end{figure}
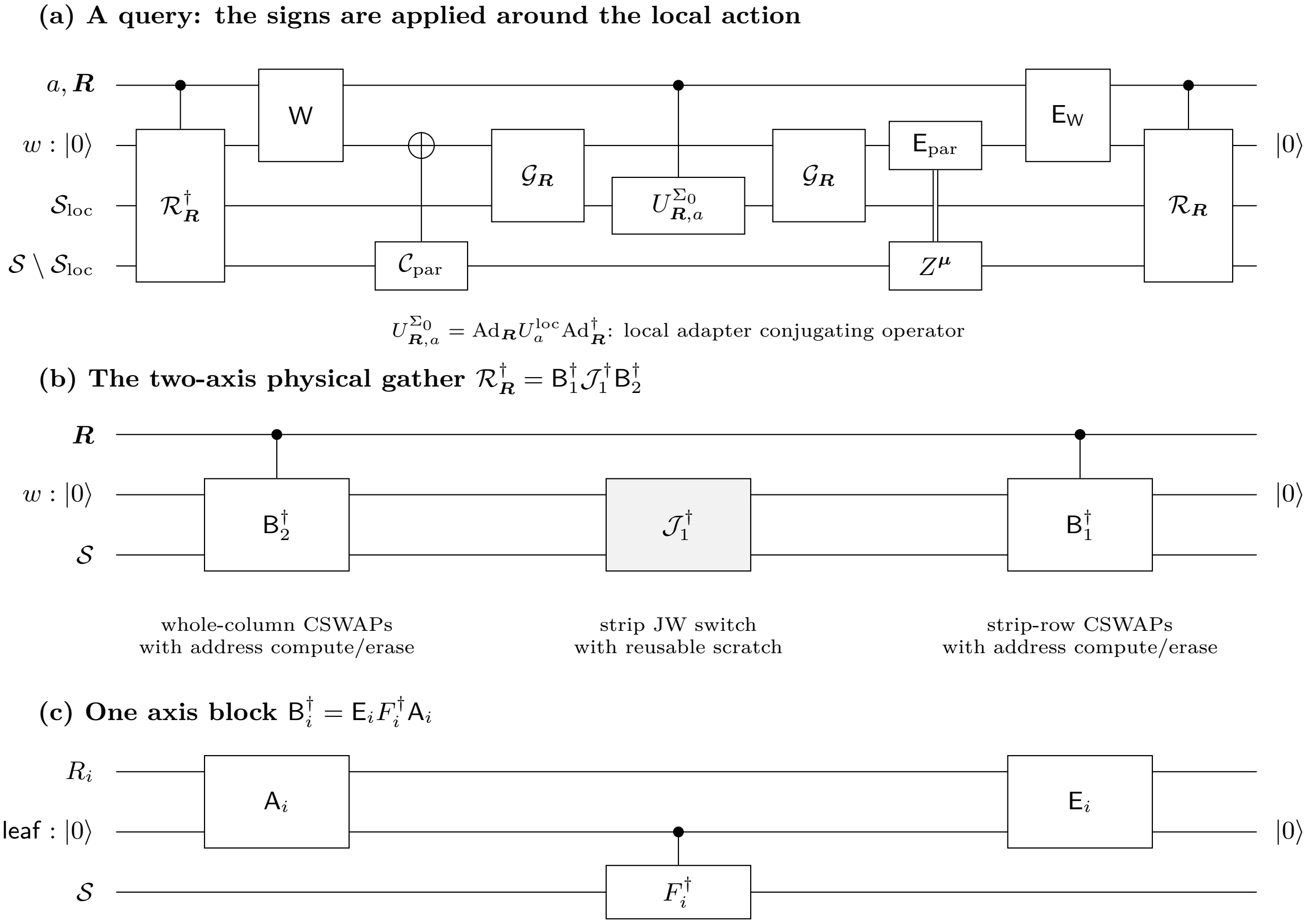

%% file: appendices/app_maser/sections/resources.tex
\subsection{\texorpdfstring{\cref{thm:main}}{Theorem M.1} proof, Resources, and the Hubbard-star example}\label{sec:resources}
\subsubsection{Complete routing bounds}
\cref{eq:telescoping} counts every physical exchange in
the trees. \cref{eq:address-cost} bounds the leaf arithmetic,
including fixup and recomputation. Computing the central flags
adds $O(\log N)$ non-Clifford gates. The two gauges each cost at most
\cref{eq:phase-noncliff}, and the two local adapters have bounded
size $O(1)$. 
Thus
\begin{equation}\label{eq:total-nc}
 C_{\rm nonCliff}^{\rm query}
 =2(N-|\Sigma_0|)+O(\log N)
   +2\sum_i\left[\binom{\chi_i}{2}+\chi_i\right]+O(1)
 =2N+O(\log N).
\end{equation}
Literal or synthesized $T$ gates in a local encoder are included
when forming a complete query estimate; they enter through that
encoder's size and precision. A generic Pauli based local encoder would only have $T$ gates as part of its PREP, establishing the above as the \textit{full} SELECT Toffoli-equivalent count.

Let us now count the Clifford gates outside of the Fredkin decomposition of the CSWAPs. 
Let $w_b$ count the qubits in spectator register $b$.
The spectator supports at a given level partition
$\Sigma_{i-1}\setminus \Sigma_0$. Therefore the single central copy has
\begin{equation}\label{eq:central-copy-count}
 \begin{aligned}
 w_b&=\sum_{i=2}^{d}\sum_{u<\chi_i}[\Omega_{i,u}^{\rm ext}\text{ contains a fermionic mode}]
       \leq\sum_{i=2}^{d}\chi_i=O(1),\\
 C_{\CNOT}(\mathcal C_{\rm par})
 &=\sum_{i=2}^{d}(|\Sigma_{i-1}|-|\Sigma_0|).
 \end{aligned}
\end{equation}
The local gauge's parity copies and the adapter
add $O(1)$ Clifford gates. In particular, the complete query uses
$2\sum_i C_{\CNOT}(\cJ_i)+C_{\CNOT}(\mathcal C_{\rm par})+O(1)$
additional data/parity CNOTs, before address logic; the two sets of
JW-switch CZs are given by \cref{eq:frame-counts}.
Since $d$ is fixed and the regions are nested,
\begin{equation}\label{eq:subextensive}
 C_{\rm JW,data}
 =O\!\left(\sum_{i=0}^{d-1}|\Sigma_i|\right)
 =O(|\Sigma_{d-1}|)
 =O\!\left(\frac{N\chi_d}{L_d}\right)
 =O(N/L_{\max}).
\end{equation}
Choose axis $d$ to have length $L_{\max}$.
Because $L_{\max}\geq(N/W)^{1/d}$, this gives the claimed
$O(N^{1-1/d})$ bound for $d\geq2$.
Finally, boolean address logic adds $O(\log N)$ Clifford gates.

Together with \cref{eq:compiled-branch}, this finishes the proof of 
\cref{thm:main} on the gate counts and implementation. We now prove the workspace qubit count.

\paragraph{Workspace by lifetime.}\label{sec:resource-workspace}
Let $w_i^{\rm arith}=O(\log L_i)$ count the arithmetic-work qubits of
$\mathsf A_i$, beyond the $w_i^{\rm leaf}$ bits of
\cref{eq:leaf-workspace}. They are erased by $\mathsf E_i$
immediately after $F_i$. The switch then uses at most $\chi_i-1$
running-parity qubits from the same pool. The inverse route
recomputes each axis's fields from the unchanged input address.

At the center, let $w_{\mathsf W}=O(\log N)$ count the gauge flags
and their retained address-arithmetic history. There are $w_b$
persistent spectator-parity bits computed above. Each gauge uses at most
$w_{\mathsf{h}}=\max_i(\chi_i+2)$ helper qubits, which are cleared before
the local adapter acts.

The local adapter needs to restore the roles by doing potentially fermionic permutation. The coordinate-product construction allows the local adapter to
restore them one coordinate at a time. For axis $i$, compute the
$\rho_i$ selected coordinates' root labels, apply the corresponding
permutation within the bounded root register, and erase those
labels.  Include the bounded fermionic corrections with that permutation. 
Each label takes $\lceil\log_2\chi_i\rceil$ bits in a construction similar to that behind \cref{eq:leaf-workspace}.
The same register is therefore reused across axes, giving
\[
 w_{\rm role}^{\rm peak}
 =\max_i\left\{\rho_i\lceil\log_2\chi_i\rceil\right\}=O(1).
\]

Let $w_i^{\rm role\text{-}arith}=O(\log L_i)$ count the temporary
arithmetic qubits needed to compute and erase axis $i$'s role
labels, excluding the labels themselves. A sufficient peak
workspace for the adapter is
\[
 w_{\rm adapter}^{\rm peak}
 =\max_i\left\{
   \rho_i\lceil\log_2\chi_i\rceil
   +w_i^{\rm role\text{-}arith}
 \right\}+O(1).
\]
These qubits can reuse the gauge-helper workspace $w_t$. The gauge flags
and spectator records remain live across both modules. Thus
\begin{equation}\label{eq:workspace}
 \begin{aligned}
 w_{\rm addr}^{\rm peak}
 &=\max_i(w_i^{\rm leaf}+w_i^{\rm arith}),\\
 w_{\rm work}
 &\leq
 \max\left\{
   w_{\rm addr}^{\rm peak},\
   \max_i(\chi_i-1),\
   w_{\mathsf W}+w_b+
   \max\{w_{\mathsf{h}},w_{\rm adapter}^{\rm peak}\}
 \right\}+O(1)\\
 &=O(\log N).
 \end{aligned}
\end{equation}
This finishes the proof for \cref{thm:main}.
Note the original address
$\Rvec$ retains $\sum_i\lceil\log_2L_i\rceil$ qubits throughout
and is separate from this work count, and so is the
outer-level contraction, which retains at most $\chi_d$ additional tower
eigenvalue records across the contracted boundary.

\begin{table}[ht]
\centering
\begin{tabularx}{\linewidth}{@{}lXX@{}}
\toprule
Module & Non-Clifford cost & Additional Clifford work\\
\midrule
Trees, one gather & $N-|\Sigma_0|$ Toffoli equivalents & $O(N)$ inside CSWAPs\\
Leaf and gauge address circuits & $O(\log N)$ & $O(\log N)$\\
Two central gauges $\mathcal G_{\bm R}$ & At most
$2\sum_i[\binom{\chi_i}{2}+\chi_i]$ & $O(1)$ on local/control wires\\
Central parity copy and erasure $\mathcal C_{\rm par}$ & $0$ &
\cref{eq:central-copy-count}; Pauli corrections\\
JW switches, one pass & $0$ & \cref{eq:frame-counts}\\
Local adapter, one pass & $O(1)$ & $O(1)$\\
\bottomrule
\end{tabularx}
\caption{Routing resources before adding a chosen local encoder.}\label{tab:resources}
\end{table}

\subsubsection{Hubbard-star}\label{sec:star}
The five-site Hubbard star has
a center and four nearest neighbors, with two fermionic modes per
site. In a $3\times3$ box its cell support is
\[
 \{(1,1),(0,1),(2,1),(1,0),(1,2)\},
 \qquad W=2,\qquad \rho_1=\rho_2=3.
\]
For an $L_x\times L_y$ torus, gather whole columns first and then
rows of the retained strip. With
$\chi_x=\chi(L_x,3)$ and $\chi_y=\chi(L_y,3)$, that means
\begin{equation}\label{eq:star-count}
 C_x=2L_y(L_x-\chi_x),\qquad
 C_y=2\chi_x(L_y-\chi_y),\qquad
 C_x+C_y=N-2\chi_x\chi_y.
\end{equation}
The JW switch is confined to $\chi_x$ columns. Its per-pass costs are
\begin{equation}\label{eq:star-frame-count}
 C_{\CNOT}=2(\chi_x-1)(L_y-1),\qquad
 C_{\CZ}=2\binom{\chi_x}{2}(L_y-1).
\end{equation}
\begin{table}[ht]
\centering
\begin{tabular}{@{}rrrrrr@{}}
\toprule
Lattice & $N$ & $(\chi_x,\chi_y)$ & Root sites &
Gather tree CSWAPs & Switch CNOT/CZ\\
\midrule
$8\times8$ &128&$(4,4)$&16&96&42 / 84\\
$20\times20$&800&$(4,4)$&16&768&114 / 228\\
$22\times20$&880&$(4,4)$&16&848&114 / 228\\
$30\times30$&1800&$(3,3)$&9&1782&116 / 174\\
$32\times32$&2048&$(4,4)$&16&2016&186 / 372\\
\bottomrule
\end{tabular}
\caption{Exact tree CSWAP and JW-switch Clifford counts for the star's bounding
box, with the $x$ axis gathered first. The table lists one pass.
The $22\times20$ case illustrates that neither side must be
divisible by three or five.}\label{tab:star}
\end{table}
The box construction uses the Cartesian product of its coordinate
groups, and hence has $3\times 3 = 9$, $3\times 4 = 12$ or $4\times 4 = 16$ root sites once both lengths
are at least six. For a sparse star this is a larger palette than
some support-specific grouping; for example, following the strictest prescription of \cite{SummerJamet2026} in the case of a star interaction, we would have to use only 5 groups/colors. A 5-coloring exists if and only if $5 |L_x,5|L_y$ \cite[Corollary 17]{sopena2010coloring}. However, it may not necessarily come with the benefit of the explicit and general
axis schedule and address formulas that accompany the resource counts above, and more importantly, the potential for future optimizations as discussed in layout and walltime in \cref{sec:outlook}.

\subsection{MASER and SOS operator encoding}
For MASER, there is nothing different from ASER when it comes to SOS encoding. Suppose $K-eI=\sum_\alpha O_\alpha^\dagger O_\alpha$, with factors
of definite fermion parity. We define the isometry
\[
 \iota_{\Rvec}\ket\psi=
 \mathcal G_{\Rvec}\mathcal C_{\rm par}
 \bigl(\ket0_b\otimes\Gather_{\Rvec}^\dagger \ket\psi\bigr),
 \qquad
 B_{\Rvec,\alpha}=(I_b\otimes O_\alpha^{\rm loc}{\rm Ad}_{\Rvec}^\dagger)\iota_{\Rvec}.
\]
The local factor may be supplied through its own block encoding.
Applying \cref{eq:central-erasure,eq:operator-identity}
to its even Gram operator gives
\begin{equation}\label{eq:sos-gram}
 B_{\Rvec,\alpha}^{\dagger}B_{\Rvec,\alpha}
 =\JW_{\rm ext}\!\left(
 T_{\Rvec}O_\alpha^\dagger O_\alpha T_{\Rvec}^{\dagger}
 \right)
\end{equation}
on the supplied input sector. 
While an odd factor can change the local and total fermion parity, our
arguments use only the even Gram identity.

%% file: appendices/app_nonlocalinteractions.tex
\section{Long-range interactions as synthetic dimensions}\label[appsec]{app:nonlocalinteractions}

Our ASER/MASER construction assumes a bounded Euclidean reference box $B=\prod_j\{0,\ldots,\rho_j-1\}$. Why is that necessary? Viewing the router's nested active region from the full lattice perspective, we would expect that the outermost routing layer shrinks the active region by about a half. That is not the case when, say $\rho_1 \sim L/2$; the translation will still leave the entire lattice as active.

We apply the old trick that non-local in one dimension can be viewed as nearest neighbor in a higher dimension. Say we have a hopping of range $\sim L/2$. We consider that hopping as essentially a unit step in another dimension. Below we state the requirements under which this works, showing that the Euclidean boundedness is not a physical requirement; rather, if one can achieve boundedness in some synthetic translation coordinates, the same cost constructions and scalings for ASER/MASER apply. The construction needs a bounded number of displacement types, so that $d_{\rm syn}$ and the box widths stay bounded; it does not apply as it stands to interactions whose number of displacement types grows with the lattice, such as all-to-all or Coulomb couplings.

Let the physical translation group be a finite Abelian group $G$ of order $V$, and let the kernel contain relative displacement vectors
\[
  \delta_j \in \cD_K \subset G.
\]
Displacements $\delta_j$ are with respect to the supercell, and $|\cD_K|$ is of course finite. 
\begin{example}
In the case of a periodic $L\times L$ Fermi--Hubbard, $G = \mbbZ_L \times \mbbZ_L$ and we have only two displacement vectors $(1,0), (0,1)$. Adding a long-range $\sim L/2$ hopping along $x$ supplies a third $\delta = (x_{\rm long} , 0)$ for some $x_{\rm long}\sim L/2$. If the kernel has high degree monomials, each may supply multiple $\delta$'s into $\cD_K$.   
\end{example}

Now choose generators $g_1,\ldots,g_{d_{\rm syn}}\in G$ that include the physical short directions and any promoted long displacements. This is to declare a long-range hopping as its own unit step in a higher-dimensional lattice, so this is certainly not a minimal generating set and one should expect $d_{\rm syn}$ to be larger than the dimension of the ambient lattice in which $g_j$'s live. Define
\begin{equation}
  \Phi:\mathbb Z^{d_{\rm syn}}\longrightarrow G,
  \qquad
  \Phi(\mathbf z)=\sum_{j=1}^{d_{\rm syn}}z_jg_j \ .
  \label{eq:Phi-synthetic}
\end{equation}
The map $\Phi$ has a nontrivial null space, the \emph{relation lattice} $\Gamma:=\{\mathbf z\in\mathbb Z^{d_{\rm syn}}:\Phi(\mathbf z)=0\}$, which sets the boundary conditions of the synthetic lattice. When the generators span $G$,
\begin{equation}
  G\cong\mathbb Z^{d_{\rm syn}}/\Gamma.
  \label{eq:quotient-lattice}
\end{equation}
A physically long displacement becomes a unit synthetic step if it is promoted to one of the $g_j$.

\begin{example}
On a one-dimensional ring $G=\mathbb Z_L$ containing displacements $1$ and $\Delta$, define
\[
  \Phi_\Delta(u,v)=u+v\Delta\pmod L.
\]
Then
\[
  \mathbb Z_L\cong\mathbb Z^2/\ker\Phi_\Delta,
\]
and the two interactions are nearest-neighbor steps $\mathbf{e}_1$ and $\mathbf{e}_2$ in the synthetic quotient.
\end{example}

\emph{Boundary conditions.} A rectangular fundamental domain $\{0,\ldots,n_1-1\}\times\cdots\times\{0,\ldots,n_{d_{\rm syn}}-1\}$ of $\Gamma$ is a product of cycles only when $\Gamma=n_1\mathbb Z\oplus\cdots\oplus n_{d_{\rm syn}}\mathbb Z$. In general it is glued with \textit{twists}: leaving the domain along one axis re-enters it shifted along other axes. In the running example, $x=z_2+(L/2)z_1$, so the step after $z_2=L/2-1$ leads from $(z_1,z_2)$ to $(z_1+1,0)$. ASER and MASER are derived for products of cycles, where a translation is a product of independent cyclic shifts of the axes. With a twist, the packets that wrap around an axis are in addition shifted along the axes that the twist feeds, by amounts set by the address. If every twist feeds only innermost axes of bounded length, which are gathered last, these extra shifts act on a bounded region at the end of the gather and are absorbed into the local adapter, together with their fermionic signs. Each such axis is kept at its full length until the adapter, $\rho_j=n_j$; with a smaller width the gather could drop a site that the twist moves along that axis. We assume this in \cref{def:routing-locality}; it holds in the running example, where the twist feeds axis $1$ and $n_1=2$. The same argument extends (M)ASER from periodic and open boundary conditions to twisted ones of this kind.

The remaining task is to find a low-boundary reference box and a routing with nested active regions, explained below. Given a generator set $\{g_j\}$, define its word length
\[
  n_{\{g_j\}}(x):=\min_{\Phi(\mathbf z)=x}\norm{\mathbf z}_1
\]
and the synthetic diameter of a hyperedge $\mathfrak e$, containing the set of sites involved in an interaction (of any degree) in $K$, by
\begin{equation}
  \operatorname{diam}_{\{g_j\}}(\mathfrak e)
  :=\max_{u,v\in \mathfrak e}n_{\{g_j\}}(u-v).
  \label{eq:synthetic-diameter}
\end{equation}
A bounded number of long displacement types then has bounded synthetic diameter. What is not automatic is a router whose cost per pass is $N+o(N)$, as for ASER, or $N+O(\log N)$, as for MASER; the certificate below formalizes this.

\begin{definition}[SELECT-routing locality certificate]\label{def:routing-locality}
A family of translated kernels is SELECT-routing local if there exist:
\begin{enumerate}
  \item an efficiently computable synthetic-coordinate representation $G\cong\mathbb Z^{d_{\rm syn}}/\Gamma$;
  \item a fundamental domain with coordinate lengths $n_1,\ldots,n_{d_{\rm syn}}$ and kernel widths $\rho_1,\ldots,\rho_{d_{\rm syn}}$, whose twists feed only innermost axes of bounded length, each kept at its full length ($\rho_j=n_j$) until the adapter;
  \item a sequence of JW orders adapted to a routing with nested active regions (\cref{sec:fermionsJWschedule}); and
  \item $o(N)$ arithmetic, JW switch, parity, and local adapter and sign gauge cost,
\end{enumerate}
such that the routing count is $N+o(N)$ per pass (see equations below).
\end{definition}
A similar certificate can be written for MASER. For a rectangular domain with dyadic $n_i$, the CSWAP count equation is
\begin{equation}
 C_{\SWAP}^{\rm gather}
 =W\sum_{i=1}^{d_{\rm syn}}
 \left(\prod_{j<i}n_j\right)
 \left(\prod_{j>i}\rho_j\right)
 \left[n_i-1+(\rho_i-1)(\log_2n_i-1)\right].
 \label{eq:synthetic-exact-count}
\end{equation}
For such a domain, define
\begin{equation}
  \alpha_i:=\prod_{j>i}\frac{\rho_j}{n_j},
  \qquad \alpha_{d_{\rm syn}}:=1.
  \label{eq:alpha-defect}
\end{equation}
The normalized routing formula is
\begin{equation}
  \frac{C_{\SWAP}^{\rm gather}}{N}
  =\sum_{i=1}^{d_{\rm syn}}\alpha_i
  \left[1+O\!\left(\frac{\rho_i\log n_i}{n_i}\right)\right].
  \label{eq:synthetic-normalized-count}
\end{equation}
A sufficient coefficient-one condition is
\begin{align}
  \sum_{i<d_{\rm syn}}\alpha_i&=o(1),\label{eq:synthetic-condition1}\\
  \sum_{i=1}^{d_{\rm syn}}\alpha_i\frac{\rho_i\log n_i}{n_i}&=o(1).
  \label{eq:synthetic-condition2}
\end{align}
The JW switch after stage $i$ acts on $V\alpha_i$ cells, so \cref{eq:synthetic-condition1} also makes the total frame-switch cost subextensive. In the running example, take $x_{\rm long}=L/2$ with $L$ even; any $x_{\rm long}=L/n_1$ with bounded $n_1$ works the same way. The coordinates $z_1\in\{0,1\}$, $z_2\in\{0,\ldots,L/2-1\}$ and $z_3=y$, with $x=z_2+(L/2)z_1$, cut the ring along $x$ in half and stack the halves. The lattice is then three-dimensional with $n_1=2$, $n_2=L/2$ and $n_3=L$, and the long hopping, the short hopping along $x$ and the hopping along $y$ are unit steps along axes 1, 2 and 3, so $\rho_1=\rho_2=\rho_3=2$. With axis 3 gathered first, $\alpha_3=1$, $\alpha_2=2/L$ and $\alpha_1=8/L^2$, so \cref{eq:synthetic-condition1,eq:synthetic-condition2} hold. The twist between axes 2 and 1 feeds axis 1, which is gathered last and has length two.

%% file: appendices/app_downfolded_kernels.tex
\section{Reference kernels for downfolded lattice models}\label[appsec]{app:downfolded-kernels}

Below are examples that are covered by the multi-texture definition:

\begin{itemize}
\item \emph{Three-band cuprates.} 
The Emery model keeps the Cu $d_{x^2-y^2}$ and O $p_x,p_y$ orbitals separately~\cite{Emery1987}. Hirayama \emph{et al.} derived their relative energies, Cu-O and O-O hoppings, and screened density repulsions for HgBa$_2$CuO$_4$ and La$_2$CuO$_4$~\cite{Hirayama2019}. Assigning the right $p_x$ and upper $p_y$ orbitals to each Cu cell, its kernel $K_{\rm cell}$ contains the three orbital energies and onsite repulsions. For nearest bonds, $K_{pd}$ collects hopping and density repulsion on the four Cu-O bonds near Cu, and $K_{pp}$ collects the four O-O bonds of the surrounding oxygens. Only the Cu cell and its left and lower neighbors enter the $2\times2$ reference box.
\item \emph{One-band cuprates.} The one-band model of HgBa$_2$CuO$_4$ retains a single Cu-O antibonding Wannier orbital per cell and screened onsite and intersite repulsions~\cite{Hirayama2019}. Downfolding the Emery model with the density matrix renormalization group or with neural quantum states also gives density-assisted hopping~\cite{JiangScalapinoWhite2023,LangeTirpitzBohrdt2026}. Take the onsite kernel $K_U=U n_{i\uparrow}n_{i\downarrow}$ in a reference cell $i$. On a representative Cu-Cu bond $ij$, combine hopping and density repulsion into
\[
 K_{ij}=V_{ij}n_i n_j
 -\sum_\sigma\Bigl(
   \bigl[t_{ij}+t_{n,ij}(n_{i\bar\sigma}+n_{j\bar\sigma})\bigr]
   c^\dagger_{i\sigma}c_{j\sigma}+\mathrm{h.c.}\Bigr).
\]
Up to the third nearest-neighbor hoppings or interactions cutoff, the reference box is $3\times3$.
\item \emph{Two-band cuprates.} A second Wannier orbital with Cu $d_{3z^2-r^2}$ and apical O $p_z$ character can hybridize with the in-plane Cu-O antibonding orbital~\cite{Hirayama2018}. The level-renormalized parameters for HgBa$_2$CuO$_4$ give a model for studying how apical oxygen affects the in-plane dispersion~\cite{Hirayama2019}.
The two orbital energies and screened onsite repulsions enter in the kernel, so it has the same reference box as the one-band cuprates model.  
\item \emph{The $t_{2g}$ model of SrVO$_3$.} Retaining the three V orbitals $d_{xy},d_{yz},d_{zx}$ makes it possible to study how screening sets the local repulsion and Hund exchange~\cite{Vaugier2012}. The one-site kernel $K_{\rm loc}$ contains intraorbital and interorbital repulsion, Hund exchange, and pair hopping between orbitals~\cite{Ribic2014}. For nearest-neighbor hopping, $K_x,K_y,K_z$ connect that V site to its three positive-axis neighbors with orbital-dependent amplitudes. These four sites span a $2\times2\times2$ box.
\item \emph{Anisotropic triangular Hubbard model for $\kappa$-(BEDT-TTF)$_2$Cu$_2$(CN)$_3$.} Each molecular dimer contributes one half-filled antibonding Wannier orbital. Nakamura \emph{et al.} obtained screened density repulsions between dimers and three principal interdimer hoppings. Approximating two of the hoppings by $t$ gives $|t'/t|\simeq 0.80$ for the third~\cite{Nakamura2009}.
Place the repulsion kernel $K_U$ on the reference dimer cell. Its three bond kernels $K_{\bm\delta}$ carry hopping and density repulsion at displacements $\bm\delta=\bm e_1,\bm e_2,\bm e_1+\bm e_2$ in a $2\times2$ box of dimer cells. The first two carry $t$. The $t'$ diagonal closes a triangle with two translated $t$ bonds, frustrating antiferromagnetic exchange.
\item \emph{$t$-$t'$-$t''$-$J$ model for hole-doped Ca$_2$CuO$_2$Cl$_2$.} One could project a first-principles cuprates Hamiltonian onto a local spin doublet and a Zhang-Rice singlet, giving one effective orbital with no double occupancy~\cite{YinKu2009}. The $t$-$t'$-$t''$-$J$ truncation keeps projected hopping through the third Cu neighbor shell and nearest-neighbor exchange $J(\bm s_i\cdot\bm s_j-n_i n_j/4)$ to describe a doped hole moving through the antiferromagnetic plane. The reference box is $3\times3$, same as the one-band cuprate model.
\item \emph{Kondo-Heisenberg model for cubic CeIn$_3$.} To study its magnetic excitations, Simeth \emph{et al.} downfolded a periodic Anderson model using first-principles conduction bands and hybridizations~\cite{Simeth2023}. The Ce $4f$ crystal-field doublet $\Gamma_7$ supplies a local spin $\bm S_i$. 
For a short-range example, one can put the onsite conduction energies and hopping on the three positive axial bonds in $K_{\rm kin}$, and Ce-Ce exchange on those bonds in $K_{\rm H}$. The seven cells span a common $3\times3\times3$ box centered on the Ce spin.
\end{itemize}

For the seven periodic models above, the couplings are
included in the reference kernels $K_a$. All weights in \cref{eq:multitexture}
are $w_a(\bm R)=1$, so the kernels combine into $K=\sum_a K_a$ and
\[
 H=\sum_{\bm R\in\mathcal L} T_{\bm R}K T_{\bm R}^{\dagger},
 \qquad \bigcup_a\supp K_a\subseteq B .
\]
\Cref{fig:textures} shows how spatially varying weights change the
contribution of a kernel from one placement to the next.
Each left panel shows the material or its effective lattice. Each right panel
isolates the operators to be translated and outlines their common reference
box $B$. Box dimensions count unit cells. Each hopping bond includes its
Hermitian conjugate.

\begingroup
\input{appendices/downfolded_kernels/downfolding_styles.tex}

\subsection{Planar models in a \texorpdfstring{$2\times2$}{2 by 2} box}

In the copper--oxygen plane, a cell contains three orbitals and the local
bonds cross cell boundaries. In the organic layer, each molecular dimer
supplies one orbital and the anisotropy distinguishes the bonds.

\input{appendices/downfolded_kernels/downfolding_planar.tex}

\subsection{Three neighbor shells on the copper square lattice}

For Cu spacing $a$, the first three shells have lengths $a$, $\sqrt{2}\,a$,
and $2a$. Each shell has two bond directions up to translation and reversal.
The six representatives in the right panels therefore generate every retained
bond once. The two diagonals share a plaquette. The curved lines connect
Cu cells two spacings apart along an axis and pass over the intermediate cell.

\input{appendices/downfolded_kernels/downfolding_square.tex}

\subsection{Orbital and spin kernels on cubic lattices}

The vanadate and the cerium compound both have nearest-neighbor terms along
three cubic axes. A V site carries three itinerant orbitals. A Ce cell
contains a localized moment coupled to conduction electrons.

\input{appendices/downfolded_kernels/downfolding_cubic.tex}
\endgroup

%% file: appendices/downfolded_kernels/downfolding_styles.tex
\definecolor{kernelteal}{HTML}{14695F}
\tikzset{
  kernel grid/.style={draw=black!29,line width=.45pt},
  kernel frame/.style={draw=black!60,line width=.55pt,dash pattern=on 2.2pt off 2pt},
  kernel first/.style={draw=inkblue,line width=1.4pt,line cap=round},
  kernel second/.style={draw=inkred,line width=1.2pt,dash pattern=on 3.2pt off 1.55pt},
  kernel third/.style={draw=kernelteal,double=white,double distance=.65pt,line width=.5pt},
  kernel text/.style={anchor=west,inner sep=0pt,align=left,font=\small},
  kernel small/.style={font=\footnotesize,inner sep=1.4pt},
  kernel site/.pic={\fill[inkblue] (0,0) circle[radius=2.65pt];},
  kernel unused/.pic={\draw[draw=black!39,fill=white,line width=.5pt] (0,0) circle[radius=1.9pt];},
  kernel ring/.pic={\draw[draw=inkblue,line width=.85pt] (0,0) circle[radius=5.4pt];},
  kernel Cu/.pic={\path[fill=inkblue] (-2.8pt,-2.8pt) rectangle (2.8pt,2.8pt);},
  kernel px/.pic={\draw[draw=inkred,fill=white,line width=.8pt] (0,0) ellipse[x radius=3.35pt,y radius=1.85pt];},
  kernel py/.pic={\draw[draw=inkred,fill=white,line width=.8pt] (0,0) ellipse[x radius=1.85pt,y radius=3.35pt];},
  kernel axial/.pic={\draw[draw=inkred,fill=white,line width=.85pt] (0,2.7pt)--(2.7pt,0)--(0,-2.7pt)--(-2.7pt,0)--cycle;},
  kernel dimer/.pic={
    \begin{scope}[rotate=27]
      \foreach \offset in {-1.7pt,1.7pt}
        \draw[draw=inkblue,fill=white,line width=.75pt]
          (\offset,0) ellipse[x radius=1.15pt,y radius=3.55pt];
    \end{scope}
  }
}

\newenvironment{kernelpanels}[3]{\begin{tikzpicture}[x=1cm,y=1cm,font=\small]
  \path[use as bounding box] (0,0) rectangle (16.1,#3);
  \node[anchor=north west,inner sep=0pt] at (0,#3) {\textbf{(a)}\enspace #1};
  \node[anchor=north west,inner sep=0pt] at (6.15,#3) {\textbf{(b)}\enspace #2};
}{\end{tikzpicture}}

\newcommand{\kernelkey}[4]{\begin{scope}[shift={(10.82,#1)}]
    #2
    \node[kernel text] at (.58,.01) {#3};
    \node[kernel text,font=\footnotesize] at (.58,-.37) {#4};
  \end{scope}}
\newcommand{\kernelsample}[1]{\draw[#1] (-.31,0)--(.31,0);}

%% file: appendices/downfolded_kernels/downfolding_planar.tex
\begin{figure}[ht]
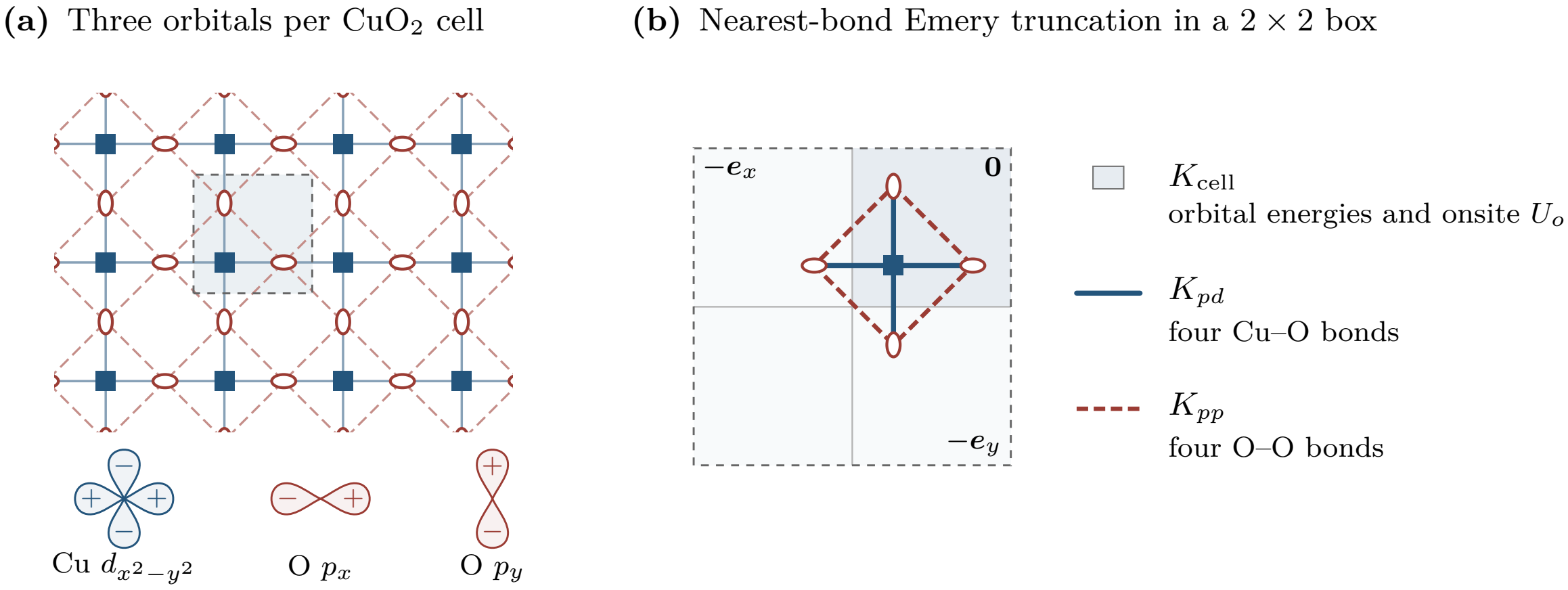

\centering
\begin{kernelpanels}{Three orbitals per CuO$_2$ cell}{Nearest-bond Emery truncation in a $2\times2$ box}{5.62}
  \begin{scope}[shift={(1.02,1.95)},x=1.16cm,y=1.16cm]
    \clip (-.43,-.43) rectangle (3.43,2.43);
    \fill[inkblue!9] (.74,.74) rectangle (1.74,1.74);
    \foreach \i in {-1,...,4}{
      \foreach \j in {-1,...,3}{
        \begin{scope}[shift={(\i,\j)}]
          \draw[draw=inkblue!55,line width=.65pt] (-.5,0)--(.5,0) (0,-.5)--(0,.5);
          \draw[kernel second,draw=inkred!58,line width=.6pt]
            (.5,0)--(0,.5)--(-.5,0)--(0,-.5)--cycle;
        \end{scope}
      }
    }
    \foreach \i in {-1,...,4}{
      \foreach \j in {-1,...,3}{
        \pic at (\i,\j) {kernel Cu};
        \pic at (\i+.5,\j) {kernel px};
        \pic at (\i,\j+.5) {kernel py};
      }
    }
    \draw[kernel frame] (.74,.74) rectangle (1.74,1.74);
  \end{scope}
  \foreach \cx/\angle/\phase/\ink in {
    1.20/0/+/inkblue,1.20/180/+/inkblue,1.20/90/-/inkblue,1.20/270/-/inkblue,
    3.12/0/+/inkred,3.12/180/-/inkred,4.80/90/+/inkred,4.80/270/-/inkred}{
    \begin{scope}[shift={(\cx,.80)},rotate=\angle]
      \draw[draw=\ink,fill=\ink!7,line width=.55pt]
        (0,0) .. controls (.11,.05) and (.24,.17) .. (.36,.15)
              .. controls (.52,.13) and (.52,-.13) .. (.36,-.15)
              .. controls (.24,-.17) and (.11,-.05) .. (0,0);
      \node[inner sep=0pt,font=\scriptsize,text=\ink] at (.32,0) {$\phase$};
    \end{scope}
  }
  \node[kernel small] at (1.20,.12) {Cu $d_{x^2-y^2}$};
  \node[kernel small] at (3.12,.12) {O $p_x$};
  \node[kernel small] at (4.80,.12) {O $p_y$};

  \begin{scope}[shift={(8.72,3.08)},x=1.55cm,y=1.55cm]
    \fill[inkblue!3] (-1.26,-1.26) rectangle (.74,.74);
    \fill[inkblue!11] (-.26,-.26) rectangle (.74,.74);
    \draw[kernel grid] (-.26,-1.26)--(-.26,.74) (-1.26,-.26)--(.74,-.26);
    \draw[kernel frame] (-1.26,-1.26) rectangle (.74,.74);
    \draw[kernel first] (-.5,0)--(.5,0) (0,-.5)--(0,.5);
    \draw[kernel second] (.5,0)--(0,.5)--(-.5,0)--(0,-.5)--cycle;
    \pic at (0,0) {kernel Cu};
    \foreach \v in {-.5,.5}{
      \pic at (\v,0) {kernel px};
      \pic at (0,\v) {kernel py};
    }
    \node[kernel small,anchor=north east] at (.72,.72) {$\bm0$};
    \node[kernel small,anchor=north west] at (-1.24,.72) {$-\bm e_x$};
    \node[kernel small,anchor=south east] at (.72,-1.24) {$-\bm e_y$};
  \end{scope}
  \kernelkey{3.94}{\filldraw[fill=inkblue!11,draw=black!55] (-.15,-.11) rectangle (.15,.11);}
    {$K_{\rm cell}$}{orbital energies and onsite $U_o$}
  \kernelkey{2.81}{\kernelsample{kernel first}}
    {$K_{pd}$}{four Cu--O bonds}
  \kernelkey{1.68}{\kernelsample{kernel second}}
    {$K_{pp}$}{four O--O bonds}
\end{kernelpanels}
\caption{\textbf{Nearest-bond Emery truncation for HgBa$_2$CuO$_4$ and La$_2$CuO$_4$.}
Squares mark Cu and ovals mark O~\cite{Emery1987}. The shaded cell contains
one Cu and its right and upper oxygens. The five orbitals in (b) occupy three
cells. The four Cu--O spokes and four O--O bonds carry hopping and density repulsion.
The lobes in (a) fix one real orbital gauge in every cell. Relative to the
east Cu--O hopping, the east, west, north, and south signs are $+,-,-,+$.
The O--O hopping signs alternate around the diamond. The material
downfolding also gives a Cu--Cu density repulsion, omitted here~\cite{Hirayama2019}.}
\label{fig:downfold-emery}
\end{figure}

\begin{figure}[ht]
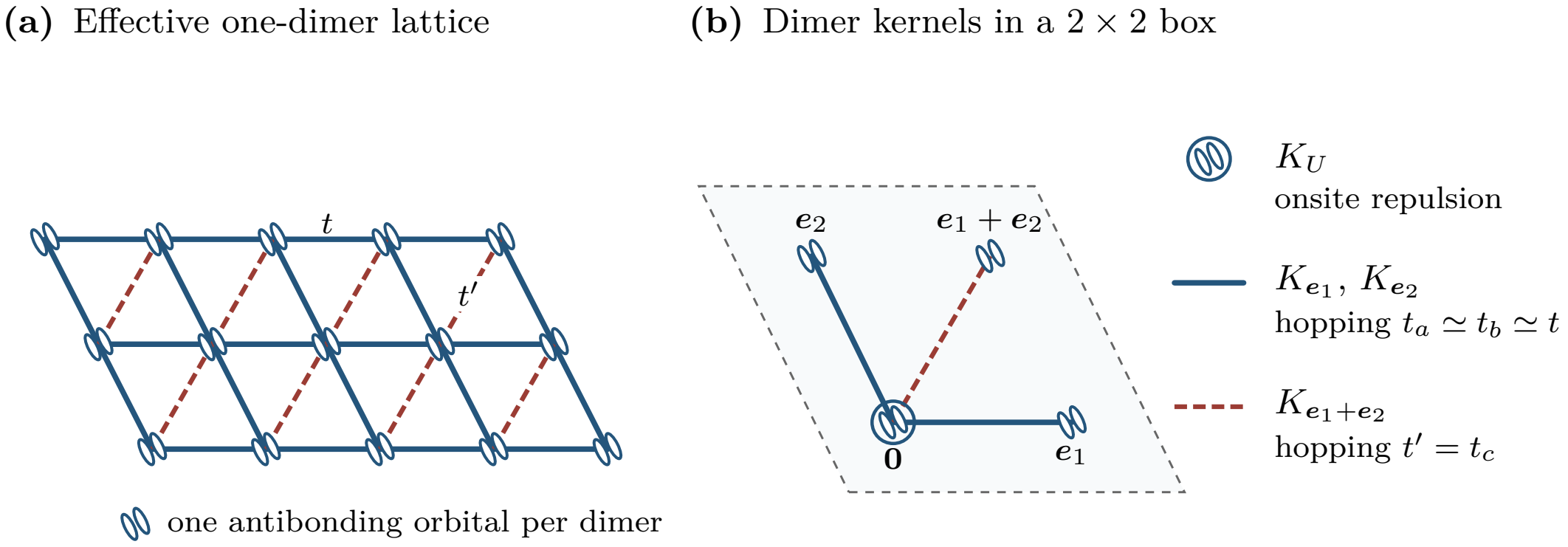

\centering
\begin{kernelpanels}{Effective one-dimer lattice}{Dimer kernels in a $2\times2$ box}{5.05}
  \begin{scope}[shift={(1.35,1.07)},x={(1.02cm,0cm)},y={(-.48cm,.94cm)}]
    \foreach \j in {0,1,2}{\draw[kernel first] (0,\j)--(4,\j);}
    \foreach \i in {0,...,4}{\draw[kernel first] (\i,0)--(\i,2);}
    \foreach \i in {0,...,3}{
      \foreach \j in {0,1}{\draw[kernel second] (\i,\j)--(\i+1,\j+1);}
    }
    \foreach \i in {0,...,4}{
      \foreach \j in {0,1,2}{\pic at (\i,\j) {kernel dimer};}
    }
    \node[kernel small,above] at (2.48,2) {$t$};
    \node[kernel small,fill=white] at (3.48,1.48) {$t'$};
  \end{scope}
  \pic at (1.20,.40) {kernel dimer};
  \node[kernel text,font=\footnotesize] at (1.48,.40) {one antibonding orbital per dimer};

  \begin{scope}[shift={(7.99,1.31)},x={(1.60cm,0cm)},y={(-.73cm,1.49cm)}]
    \filldraw[kernel frame,fill=inkblue!3]
      (-.44,-.42)--(1.44,-.42)--(1.44,1.42)--(-.44,1.42)--cycle;
    \draw[kernel first] (1,0)--(0,0)--(0,1);
    \draw[kernel second] (0,0)--(1,1);
    \foreach \i/\j in {0/0,1/0,0/1,1/1}{\pic at (\i,\j) {kernel dimer};}
    \pic at (0,0) {kernel ring};
    \node[kernel small,below=5pt] at (0,0) {$\bm 0$};
    \node[kernel small,below=4.5pt] at (1,0) {$\bm e_1$};
    \node[kernel small,above=4.5pt] at (0,1) {$\bm e_2$};
    \node[kernel small,above=4.5pt] at (1,1) {$\bm e_1+\bm e_2$};
  \end{scope}
  \kernelkey{3.67}{\pic {kernel ring};\pic {kernel dimer};}
    {$K_U$}{onsite repulsion}
  \kernelkey{2.56}{\kernelsample{kernel first}}
    {$K_{\bm e_1},\, K_{\bm e_2}$}{hopping $t_a\simeq t_b\simeq t$}
  \kernelkey{1.45}{\kernelsample{kernel second}}
    {$K_{\bm e_1+\bm e_2}$}{hopping $t'=t_c$}
\end{kernelpanels}
\caption{\textbf{Anisotropic triangular Hubbard model for
$\kappa$-(BEDT-TTF)$_2$Cu$_2$(CN)$_3$.} The crystal cell contains two dimers.
Each site of the effective lattice represents one half-filled antibonding
orbital. Taking $t_a\simeq t_b\simeq t$, $t_c=t'$ and neglecting $t_d$ gives
$|t'/t|\simeq0.80$. Each translated triangle has two $t$ edges and one $t'$
edge. The three bond kernels retain the corresponding density repulsions.
The calculated screened interaction has an approximately $1/r$ tail beyond
this cutoff~\cite{Nakamura2009}.}
\label{fig:downfold-dimer}
\end{figure}

%% file: appendices/downfolded_kernels/downfolding_square.tex
\newcommand{\coppershells}[2][kernel site]{\begin{scope}[shift={(7.24,.62)},x=1.02cm,y=1.02cm]
    \fill[inkblue!3] (-.41,-.41) rectangle (2.41,2.41);
    \draw[kernel frame] (-.41,-.41) rectangle (2.41,2.41);
    \foreach \v in {.5,1.5}{
      \draw[kernel grid,draw=black!16] (\v,-.41)--(\v,2.41) (-.41,\v)--(2.41,\v);
    }
    \draw[kernel third] (0,0) .. controls (.4,-.32) and (1.6,-.32) .. (2,0);
    \draw[kernel third] (0,0) .. controls (-.32,.4) and (-.32,1.6) .. (0,2);
    \draw[kernel first] (1,0)--(0,0)--(0,1);
    \draw[kernel second] (0,0)--(1,1) (1,0)--(0,1);
    \foreach \i/\j in {2/1,1/2,2/2}{\pic at (\i,\j) {kernel unused};}
    \foreach \i/\j in {0/0,1/0,0/1,1/1,2/0,0/2}{\pic at (\i,\j) {#1};}
    #2
  \end{scope}}
\newcommand{\coppergrid}{\foreach \i in {0,...,4}{\draw[kernel grid] (\i,0)--(\i,2);}
  \foreach \j in {0,1,2}{\draw[kernel grid] (0,\j)--(4,\j);}
}

\begin{figure}[H]
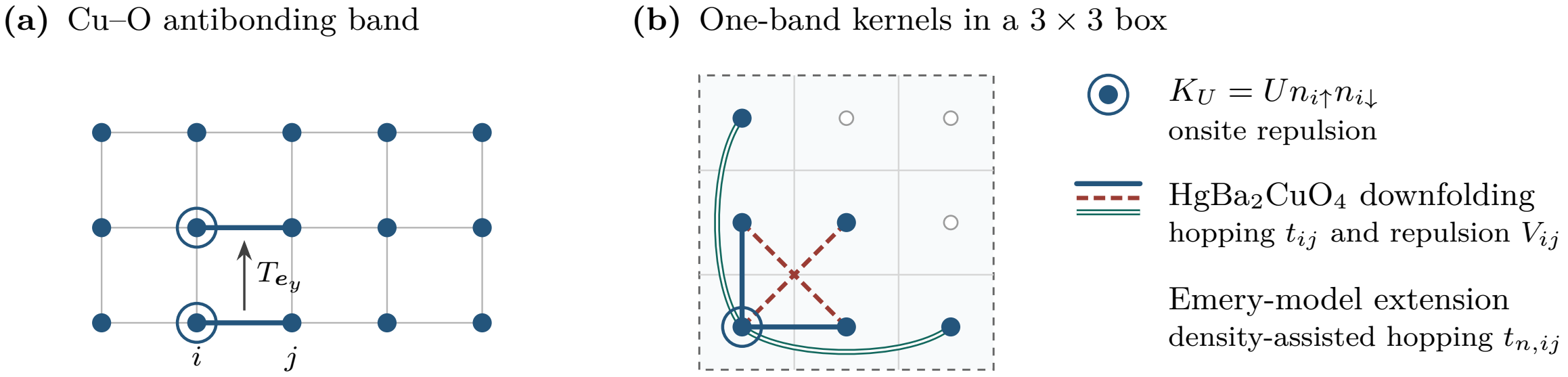

\centering
\begin{kernelpanels}{Cu--O antibonding band}{One-band kernels in a $3\times3$ box}{3.77}
  \begin{scope}[shift={(.98,.66)},x=.93cm,y=.93cm]
    \coppergrid
    \draw[kernel first] (1,0)--(2,0) (1,1)--(2,1);
    \foreach \i in {0,...,4}{
      \foreach \j in {0,1,2}{\pic at (\i,\j) {kernel site};}
    }
    \pic at (1,0) {kernel ring};
    \pic at (1,1) {kernel ring};
    \draw[-{Stealth[length=2mm]},draw=black!75,line width=.65pt]
      (1.50,.13)--(1.50,.87);
    \node[kernel small,anchor=west] at (1.57,.48) {$T_{\bm e_y}$};
    \node[kernel small,below=5pt] at (1,0) {$i$};
    \node[kernel small,below=5pt] at (2,0) {$j$};
  \end{scope}
  \coppershells{\pic at (0,0) {kernel ring};}
  \kernelkey{2.89}{\pic {kernel ring};\pic {kernel site};}
    {$K_U=U n_{i\uparrow}n_{i\downarrow}$}{onsite repulsion}
  \kernelkey{1.88}{\draw[kernel first] (-.31,.14)--(.31,.14);
                   \kernelsample{kernel second}
                   \draw[kernel third] (-.31,-.14)--(.31,-.14);}
    {HgBa$_2$CuO$_4$ downfolding}{hopping $t_{ij}$ and repulsion $V_{ij}$}
  \kernelkey{.86}{}
    {Emery-model extension}{density-assisted hopping $t_{n,ij}$}
\end{kernelpanels}
\caption{\textbf{One-band HgBa$_2$CuO$_4$ model and its density-assisted extension.}
The highlighted bond translates by one cell. Solid, dashed, and double
lines mark the first, second, and third shells. The Hg-specific calculation
gives $U$, $t_{ij}$, and screened $V_{ij}$~\cite{Hirayama2019}. Separate
many-body downfoldings of the Emery model give an additional hopping
amplitude $t_{n,ij}(n_{i\bar\sigma}+n_{j\bar\sigma})$ on the same bond
support~\cite{JiangScalapinoWhite2023,LangeTirpitzBohrdt2026}.}
\label{fig:downfold-oneband}
\end{figure}

\tikzset{kernel orbital pair/.pic={
  \draw[draw=black!48,fill=white,line width=.5pt,rounded corners=2.5pt]
    (-4.1pt,-7.7pt) rectangle (4.1pt,7.7pt);
  \pic at (0pt,-4pt) {kernel site};
  \pic at (0pt,4pt) {kernel axial};
}}
\begin{figure}[H]
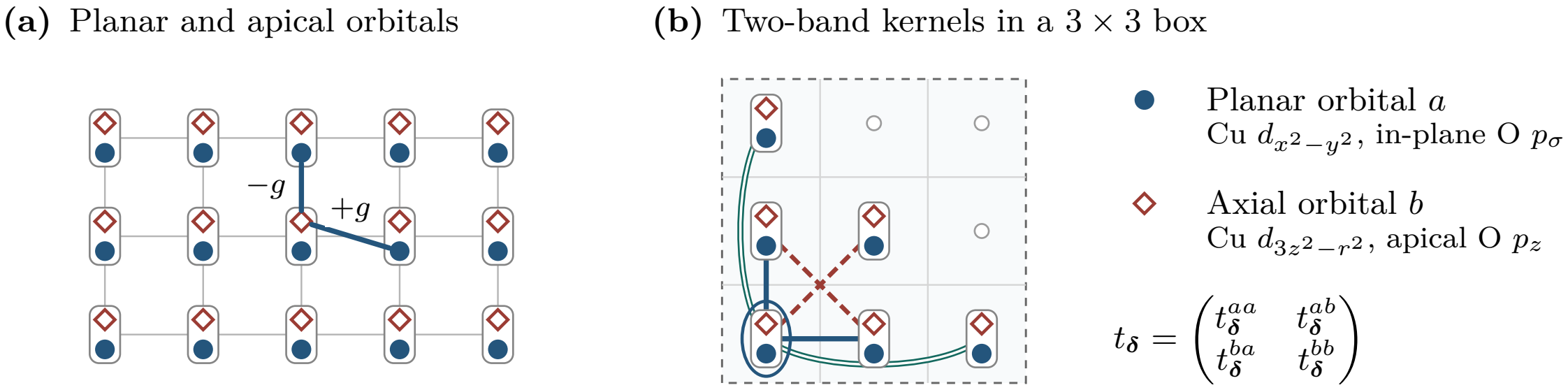

\centering
\begin{kernelpanels}{Planar and apical orbitals}{Two-band kernels in a $3\times3$ box}{3.77}
  \begin{scope}[shift={(.98,.66)},x=.93cm,y=.93cm]
    \coppergrid
    \foreach \i in {0,...,4}{
      \foreach \j in {0,1,2}{\pic at (\i,\j) {kernel orbital pair};}
    }
    \draw[kernel first,shorten <=2.9pt,shorten >=2.9pt]
      ([yshift=4pt]2,1)--([yshift=-4pt]3,1)
      node[midway,above=1.8pt,kernel small,fill=white] {$+g$};
    \draw[kernel first,shorten <=2.9pt,shorten >=2.9pt]
      ([yshift=4pt]2,1)--([yshift=-4pt]2,2)
      node[midway,left=2pt,kernel small,fill=white] {$-g$};
  \end{scope}
  \coppershells[kernel orbital pair]{\draw[draw=inkblue,line width=.85pt] (0,0) ellipse[x radius=6.5pt,y radius=10.1pt];}
  \kernelkey{2.88}{\pic {kernel site};}
    {Planar orbital $a$}{Cu $d_{x^2-y^2}$, in-plane O $p_\sigma$}
  \kernelkey{1.90}{\pic {kernel axial};}
    {Axial orbital $b$}{Cu $d_{3z^2-r^2}$, apical O $p_z$}
  \node[kernel text] at (10.52,.61)
    {$\displaystyle t_{\bm\delta}=
      \begin{pmatrix}t_{\bm\delta}^{aa}&t_{\bm\delta}^{ab}\\
                      t_{\bm\delta}^{ba}&t_{\bm\delta}^{bb}\end{pmatrix}$};
\end{kernelpanels}
\caption{\textbf{Two-band model of HgBa$_2$CuO$_4$.} A dot--diamond pair
denotes the same two Wannier orbitals in both panels~\cite{Hirayama2018}.
In a symmetry-adapted basis the planar orbital changes sign under a quarter
turn and the axial orbital preserves its sign. Thus
$g=t_{\bm e_x}^{ab}=-t_{\bm e_y}^{ab}$, as drawn in (a). Onsite and
in-plane diagonal mixing vanish~\cite[Table~IV]{Hirayama2019}. The ring in
(b) encloses the two orbital energies and screened local interactions.}
\label{fig:downfold-twoband}
\end{figure}

\begin{figure}[H]
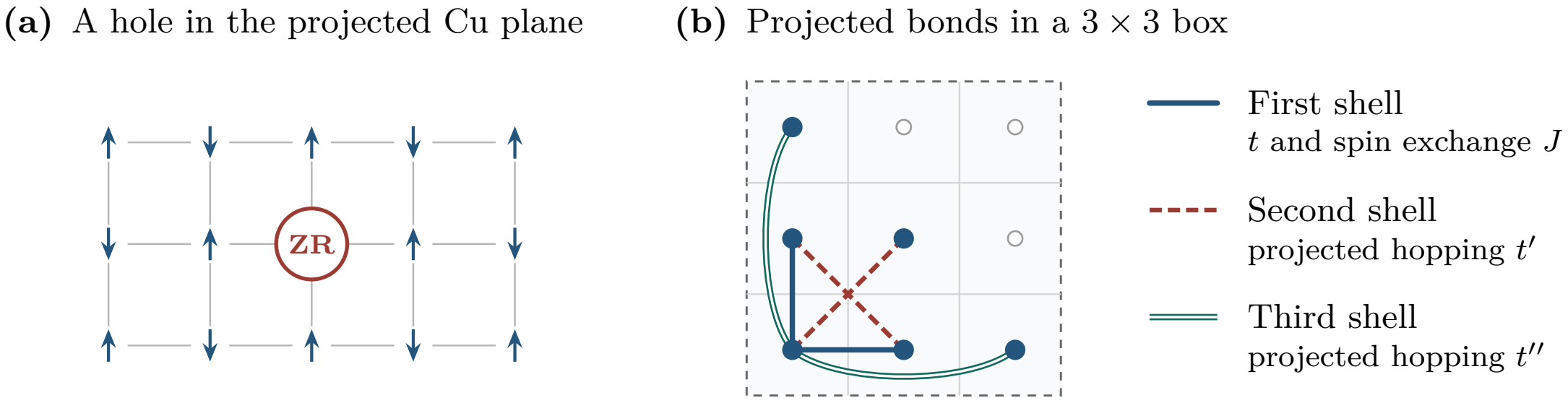

\centering
\begin{kernelpanels}{A hole in the projected Cu plane}{Projected bonds in a $3\times3$ box}{3.77}
  \begin{scope}[shift={(.98,.66)},x=.93cm,y=.93cm]
    \coppergrid
    \foreach \i in {0,...,4}{
      \foreach \j in {0,1,2}{
        \pgfmathsetmacro{\spinheight}{.16*(1-2*mod(\i+\j,2))}
        \fill[white] (\i,\j) circle[radius=5pt];
        \draw[draw=inkblue,line width=.8pt,-{Stealth[length=1.7mm,width=1.35mm]}]
          (\i,\j-\spinheight)--(\i,\j+\spinheight);
      }
    }
    \node[circle,fill=white,draw=inkred,line width=1pt,text=inkred,
      minimum size=6.5mm,inner sep=.5pt,font=\scriptsize\bfseries] at (2,1) {ZR};
  \end{scope}
  \coppershells{}
  \kernelkey{2.88}{\kernelsample{kernel first}}
    {First shell}{$t$ and spin exchange $J$}
  \kernelkey{1.90}{\kernelsample{kernel second}}
    {Second shell}{projected hopping $t'$}
  \kernelkey{.92}{\kernelsample{kernel third}}
    {Third shell}{projected hopping $t''$}
\end{kernelpanels}
\caption{\textbf{Projected $t$--$t'$--$t''$--$J$ truncation for Ca$_2$CuO$_2$Cl$_2$.}
The arrows show one spin configuration. ZR marks the spinless Cu--O
Zhang--Rice singlet that represents the effective hole~\cite{ZhangRice1988}.
The projected operator $\tilde c_{i\sigma}=c_{i\sigma}(1-n_{i\bar\sigma})$
excludes double occupancy. Only the first shell carries
$J(\bm s_i\cdot\bm s_j-n_i n_j/4)$. The material downfolding also yields a
nearest-neighbor repulsion omitted in this truncation~\cite{YinKu2009}.}
\label{fig:downfold-projected}
\end{figure}

%% file: appendices/downfolded_kernels/downfolding_cubic.tex
\newcommand{\kernelcube}[3]{\foreach \u in {#1,#2}{
    \foreach \v in {#1,#2}{
      \draw[#3] (#1,\u,\v)--(#2,\u,\v)
                (\u,#1,\v)--(\u,#2,\v)
                (\u,\v,#1)--(\u,\v,#2);
    }
  }}

\newcommand{\vanadiumorbital}[3]{\begin{scope}[shift={(#1,.89)}]
    \begin{scope}[#2]
      \draw[kernel grid] (-.85,0)--(.85,0) (0,-.85)--(0,.85);
      \foreach \sx/\sy/\shade in {1/1/65,-1/-1/65,1/-1/9,-1/1/9}{
        \path[fill=inkblue!\shade,draw=inkblue,line width=.45pt]
          (0,0) .. controls ({.40*\sx},{.04*\sy}) and ({.71*\sx},{.32*\sy})
                .. ({.55*\sx},{.55*\sy})
                .. controls ({.32*\sx},{.71*\sy}) and ({.04*\sx},{.40*\sy}) .. (0,0);
      }
    \end{scope}
    \node[kernel small] at (0,-.73) {$#3$};
  \end{scope}}

\begin{figure}[H]
\centering
\begin{kernelpanels}{V in its oxygen octahedron}{V-site kernels in a $2\times2\times2$ box}{5.37}
  \begin{scope}[shift={(2.82,3.03)},x={(1.32cm,-.31cm)},y={(-.76cm,-.57cm)},z={(0cm,1.06cm)}]
    \path[fill=inkblue!6] (0,0,1)--(1,0,0)--(0,1,0)--cycle;
    \path[fill=inkblue!11] (0,0,-1)--(1,0,0)--(0,1,0)--cycle;
    \draw[kernel grid] (1,0,0)--(0,1,0)--(-1,0,0)--(0,-1,0)--cycle;
    \foreach \i/\j in {1/0,0/1,-1/0,0/-1}{
      \draw[kernel grid] (0,0,1)--(\i,\j,0)--(0,0,-1);
    }
    \draw[draw=inkblue!60,line width=.75pt]
      (-1,0,0)--(1,0,0) (0,-1,0)--(0,1,0) (0,0,-1)--(0,0,1);
    \foreach \i/\j/\k in {1/0/0,-1/0/0,0/1/0,0/-1/0,0/0/1,0/0/-1}{
      \draw[draw=inkred,fill=white,line width=.85pt] (\i,\j,\k) circle[radius=3.2pt];
    }
    \node[circle,fill=inkblue,text=white,font=\scriptsize\bfseries,inner sep=1.4pt] at (0,0,0) {V};
    \node[kernel small,right=5pt] at (0,0,1) {O};
  \end{scope}
  \vanadiumorbital{1.18}{x={(.62cm,-.13cm)},y={(-.49cm,-.30cm)}}{d_{xy}}
  \vanadiumorbital{2.84}{x={(-.49cm,-.30cm)},y={(0cm,.62cm)}}{d_{yz}}
  \vanadiumorbital{4.50}{x={(0cm,.62cm)},y={(.62cm,-.13cm)}}{d_{zx}}

  \begin{scope}[shift={(8.07,2.66)},x={(1.58cm,-.35cm)},y={(-.93cm,-.66cm)},z={(0cm,1.40cm)}]
    \kernelcube{0}{1}{kernel frame}
    \draw[kernel first] (0,0,0)--(1,0,0) (0,0,0)--(0,1,0) (0,0,0)--(0,0,1);
    \foreach \i/\j/\k in {1/1/0,1/0/1,0/1/1,1/1/1}{\pic at (\i,\j,\k) {kernel unused};}
    \foreach \i/\j/\k in {0/0/0,1/0/0,0/1/0,0/0/1}{\pic at (\i,\j,\k) {kernel site};}
    \pic at (0,0,0) {kernel ring};
    \node[kernel small,right=2pt] at (1,0,0) {$K_x$};
    \node[kernel small,below left] at (0,1,0) {$K_y$};
    \node[kernel small,above=2pt] at (0,0,1) {$K_z$};
    \coordinate (vanadium-x-bond) at (.62,0,0);
  \end{scope}
  \draw[draw=black!60,line width=.5pt] (vanadium-x-bond)--(9.05,1.47)--(8.79,1.24);
  \node[anchor=north,inner sep=1pt,font=\footnotesize] at (8.68,1.23)
    {$\begin{array}{@{}l@{\quad}c@{\quad}c@{\quad}c@{}}
       +x\ \text{bond} & d_{xy} & d_{yz} & d_{zx} \\
       |t|\ (\mathrm{eV}) & 0.263 & 0.027 & 0.263
     \end{array}$};
  \kernelkey{3.63}{\pic {kernel ring};\pic {kernel site};}
    {$K_{\rm loc}$}{intra- and interorbital repulsion,}
  \node[kernel text,font=\footnotesize] at (11.40,2.90) {Hund exchange, pair hopping};
  \kernelkey{2.09}{\kernelsample{kernel first}}
    {$K_x,\ K_y,\ K_z$}{orbital-dependent hopping}
\end{kernelpanels}
\caption{\textbf{The $t_{2g}$ model of SrVO$_3$.} The three V-centered Wannier
orbitals share the onsite interaction kernel $K_{\rm loc}$~\cite{Vaugier2012}.
Four V sites in the eight-cell box support this kernel and the three positive
axial hopping bonds. Along $x$, the $d_{xy}$ and $d_{zx}$ orbitals hop more
strongly than $d_{yz}$. The magnitudes shown are from one cubic three-band
parametrization~\cite[Table~V]{Ribic2014}. Cyclic permutation gives the $y$
and $z$ bonds.}
\label{fig:downfold-vanadate}
\end{figure}

\begin{figure}[H]
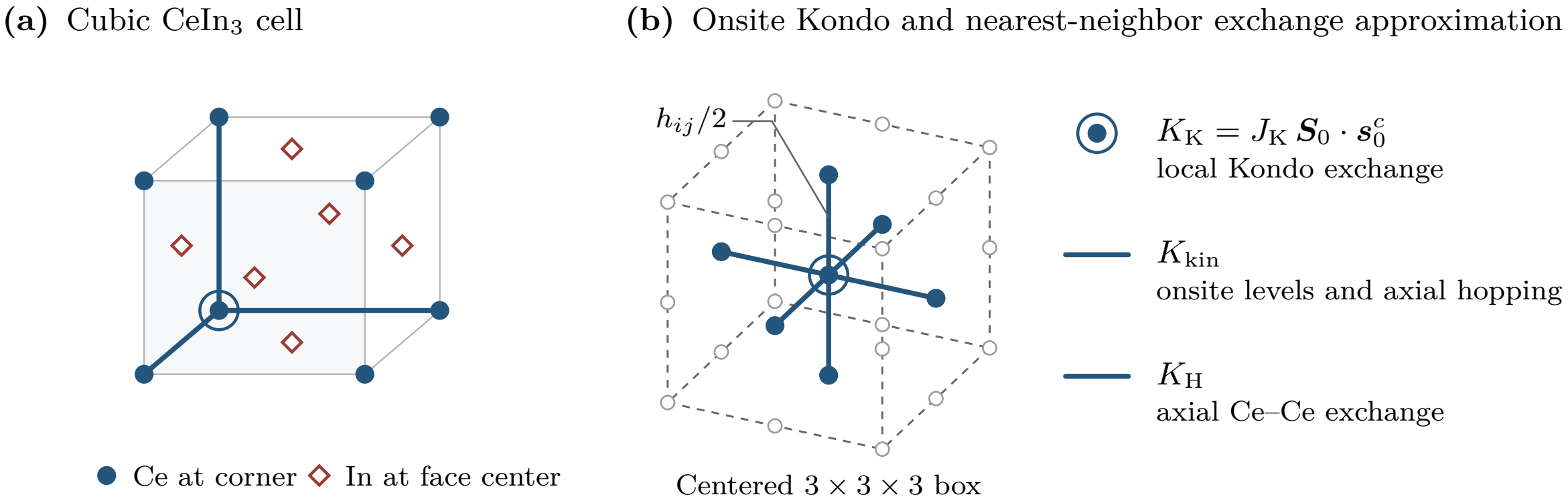

\centering
\begin{kernelpanels}{Cubic CeIn$_3$ cell}{Onsite Kondo and nearest-neighbor exchange approximation}{5.12}
  \begin{scope}[shift={(2.15,2.11)},x={(2.18cm,0cm)},y={(-.74cm,-.63cm)},z={(0cm,1.91cm)}]
    \path[fill=inkblue!4] (0,1,0)--(1,1,0)--(1,1,1)--(0,1,1)--cycle;
    \kernelcube{0}{1}{kernel grid}
    \draw[kernel first] (0,0,0)--(1,0,0) (0,0,0)--(0,1,0) (0,0,0)--(0,0,1);
    \foreach \i in {0,1}{
      \foreach \j in {0,1}{
        \foreach \k in {0,1}{\pic at (\i,\j,\k) {kernel site};}
      }
    }
    \pic at (0,0,0) {kernel ring};
    \foreach \i/\j/\k in {0/.5/.5,1/.5/.5,.5/0/.5,.5/1/.5,.5/.5/0,.5/.5/1}{
      \pic at (\i,\j,\k) {kernel axial};
    }
  \end{scope}
  \pic at (1.04,.48) {kernel site};
  \node[kernel text,font=\footnotesize] at (1.29,.48) {Ce at corner};
  \pic at (3.14,.48) {kernel axial};
  \node[kernel text,font=\footnotesize] at (3.39,.48) {In at face center};

  \begin{scope}[shift={(8.17,2.46)},x={(1.06cm,-.23cm)},y={(-.53cm,-.50cm)},z={(0cm,.99cm)}]
    \kernelcube{-1}{1}{kernel frame}
    \foreach \i in {-1,0,1}{
      \foreach \j in {-1,0,1}{
        \foreach \k in {-1,0,1}{\pic at (\i,\j,\k) {kernel unused};}
      }
    }
    \draw[kernel first] (-1,0,0)--(1,0,0) (0,-1,0)--(0,1,0) (0,0,-1)--(0,0,1);
    \foreach \i/\j/\k in {0/0/0,1/0/0,-1/0/0,0/1/0,0/-1/0,0/0/1,0/0/-1}{
      \pic at (\i,\j,\k) {kernel site};
    }
    \pic at (0,0,0) {kernel ring};
    \coordinate (cerium-spoke) at (0,0,.58);
  \end{scope}
  \draw[draw=black!60,line width=.5pt] (cerium-spoke)--(7.61,3.98)--(7.22,3.98);
  \node[kernel small,anchor=east] at (7.22,3.98) {$h_{ij}/2$};
  \node[kernel small] at (8.17,.38) {Centered $3\times3\times3$ box};
  \kernelkey{3.86}{\pic {kernel ring};\pic {kernel site};}
    {$K_{\rm K}=J_{\rm K}\,\bm S_0\cdot\bm s^c_0$}{local Kondo exchange}
  \kernelkey{2.66}{\kernelsample{kernel first}}
    {$K_{\rm kin}$}{onsite levels and axial hopping}
  \kernelkey{1.46}{\kernelsample{kernel first}}
    {$K_{\rm H}$}{axial Ce--Ce exchange}
\end{kernelpanels}
\caption{\textbf{Short-range Kondo--Heisenberg approximation for CeIn$_3$.}
The material model retains the Ce $4f$ doublet $\Gamma_7$ and two low-energy
conduction bands, with a momentum-dependent Kondo vertex and longer-range
magnetic exchange~\cite{Simeth2023}. Here the Kondo exchange acts onsite,
and conduction hopping and Ce--Ce exchange are restricted to axial nearest
neighbors. A solid edge in (a) carries the full bond operator $h_{ij}$.
Each spoke in (b) carries $h_{ij}/2$, with the onsite terms counted once at
the center.}
\label{fig:downfold-cerium}
\end{figure}

\noindent
For uniform weights, the two assignments of the Hermitian bond operator
$h_{ij}=h_{ji}$ give the same lattice Hamiltonian. Relabeling the cell index gives
\[
  \sum_{i}\sum_{\mu=x,y,z} h_{i,i+\bm e_\mu}
  =\sum_i \frac12\sum_{\mu=x,y,z}
     \bigl(h_{i,i+\bm e_\mu}+h_{i-\bm e_\mu,i}\bigr).
\]
Thus a positive-axis kernel occupies four cells, while its centered form
occupies seven of the 27 cells in the outlined box.
\clearpage